\pdfoutput=1
\documentclass[11pt,letterpaper]{article}
\usepackage[letterpaper,margin=1in]{geometry}
\newcommand{\coderepo}{\url{https://github.com/Mirsohi/Certified-QBM-Learning}}
\usepackage[numbers,sort&compress]{natbib}

\usepackage[utf8]{inputenc}
\usepackage{amssymb,amsthm,mathtools,bm}
\usepackage{booktabs,array,multirow}
\usepackage{graphicx}
\usepackage{xcolor}
\usepackage{enumitem}
\usepackage{verbatim}
\usepackage{longtable}
\usepackage[expansion=false]{microtype}
\usepackage[hidelinks]{hyperref}
\hypersetup{pdftitle={Learning Quantum Boltzmann Machines from Certified Phase-Estimation Gibbs Samplers},pdfauthor={Kourosh Mirsohi}}
\makeatletter\g@addto@macro\UrlSpecials{\do\_{\textunderscore}}\makeatother
\setlist{leftmargin=*,topsep=3pt,itemsep=1pt}
\theoremstyle{plain}
\newtheorem{theorem}{Theorem}
\newtheorem{proposition}[theorem]{Proposition}
\newtheorem{lemma}[theorem]{Lemma}
\newtheorem{corollary}[theorem]{Corollary}
\newtheorem{conjecture}[theorem]{Conjecture}
\theoremstyle{definition}
\newtheorem{definition}[theorem]{Definition}
\theoremstyle{remark}
\newtheorem{remark}[theorem]{Remark}

\newcommand{\Tr}{\operatorname{Tr}}
\newcommand{\E}{\mathbb E}
\newcommand{\R}{\mathbb R}
\newcommand{\osc}{\operatorname{osc}}
\newcommand{\spec}{\operatorname{spec}}
\newcommand{\ket}[1]{\lvert #1\rangle}
\newcommand{\bra}[1]{\langle #1\rvert}
\newcommand{\Dtr}{D_{\mathrm{tr}}}
\newcommand{\far}{\mathrm{far}}
\newcommand{\acc}{\mathrm{acc}}
\newcommand{\id}{\mathrm{id}}
\newcommand{\Eref}{E_{\mathrm{ref}}}
\newcommand{\Emin}{E_{\min}}
\newcommand{\Emax}{E_{\max}}
\newcommand{\jlo}{j_{\mathrm{lo}}}
\newcommand{\cP}{\mathcal P}
\newcommand{\cS}{\mathcal S}
\newcommand{\Loss}{L}
\newcommand{\rhot}{\widetilde\rho}
\newcommand{\Et}{\widetilde E}
\newcommand{\Om}{\Omega}
\newcommand{\Omver}{\Om_{\rm ver}}
\newcommand{\dfar}{\delta_{\rm far}}
\begin{document}

\title{Learning Quantum Boltzmann Machines from\\ Certified Phase-Estimation Gibbs Samplers}
\author{Kourosh Mirsohi\\[2pt]
{\normalsize Department of Computer Science}\\
{\normalsize University of California, Irvine}}
\date{}
\maketitle

\begin{abstract}
Training a fully visible quantum Boltzmann machine (QBM) whose Hamiltonian is linear in its parameters requires Gibbs-state expectation values at each gradient step. Finite-resolution quantum phase estimation (QPE) can bias these values, so sampler design affects both learning accuracy and resource cost. We express the accepted state of a windowed QPE sampler as a Gibbs state reweighted by an energy-dependent distortion. Its logarithmic spread controls trace distance and gradient bias, yielding projected-gradient guarantees with separate optimisation, sampler-bias and shot-noise terms. An autocorrelation formulation enables convex window design under throughput and far-leakage constraints. Dual bounds and interval arithmetic verify $18$ windows over a continuous spectral interval and certify $14$ within $25\%$ of the constrained minimum log spread. Under explicit kernel conditions, standard decoding has a boundary-induced distortion floor; extended decoding reduces this obstruction. In small Ising and transverse-field Ising simulations, the tested smooth windows with extended decoding match exact-Gibbs training loss to the reported precision. In a four-qubit example, the expected ideal evolution-cost bound is within $5\%$ of the trajectory-evaluated cost for the prescribed training budget, although the corresponding loss guarantee remains conservative.
\end{abstract}

\section{Introduction}\label{sec:intro}
A quantum Boltzmann machine (QBM) models data by the Gibbs state of a parametrised Hamiltonian \citep{Amin2018,Kieferova2017}, generalising the classical Boltzmann machine \citep{Ackley1985}. For a Hamiltonian linear in its parameters, training by quantum relative entropy is a convex optimisation problem with explicit gradients and known sample-complexity guarantees \citep{Coopmans2024,Anshu2021}. Each gradient step nevertheless requires expectation values in the Gibbs state of the current model. Preparing an approximate state introduces systematic gradient error, even when its expectation values are measured without shot noise.

In the quantum-phase-estimation (QPE) \citep{Kitaev1995,Cleve1998} rejection sampler \citep{Poulin2009}, finite energy resolution affects both the accepted state and the acceptance probability. The initial amplitudes of the control register, called the \emph{window}, determine the energy-estimation kernel. A window that estimates individual energies accurately need not minimise the error of the resulting thermal state: the Boltzmann acceptance rule weights estimation errors asymmetrically. Sampler design should therefore account for its effect on learning, as well as its preparation cost.

We study the following problem: given a QBM family and a spectral interval valid throughout training, choose and verify a QPE window and decoding rule that meet a target training accuracy with a certified resource budget. The key observation is that the accepted state is the Gibbs state reweighted by an energy-dependent distortion $q(E)$. Its overall scale determines acceptance, while the range of $\log q(E)$ controls state error. This separates the quantities needed to analyse learning accuracy and sampling cost.  Throughout, the QBM is fully visible, its Hamiltonian is linear in the parameters, and the data expectations are assumed known; hidden-unit QBMs are not covered.

Our contributions are as follows.
\begin{itemize}
\item \textbf{Learning guarantees.} We derive the exact reweighting induced by windowed QPE and apply the sharp Hilbert-metric inequality \citep{Reeb2011,CohenFausti2023} to bound trace distance and gradient bias. Projected stochastic gradient descent then admits an expected-loss bound with optimisation, sampler-bias and $1/S$ shot-noise terms, where $S$ is the number of accepted samples per measurement setting. We also give a high-probability bound and a bound on the expected ideal Hamiltonian-evolution cost (Section~\ref{sec:theory}). These are design-time certificates, fixed before training, not predictions of the realised loss.
\item \textbf{Certified window design.} An autocorrelation formulation makes window design convex; pure and mixed control states have the same achievable sampler statistics. Finite LP relaxations give lower bounds, while interval arithmetic verifies each selected window over the entire spectral interval. Under throughput and far-leakage constraints, all $18$ tested LP witnesses are certified feasible and $14$ are within $25\%$ of the constrained minimum log spread (Section~\ref{sec:design}).
\item \textbf{Boundary effects and resource trade-offs.} We identify a boundary-induced distortion floor for standard decoding under explicit kernel conditions, and show how extended decoding reduces it. Small Ising and transverse-field Ising (TFIM) experiments connect this mechanism to training behaviour. Verified certificates support design selection, and provable intervals that move with the parameters reduce expected ideal evolution cost by $149\times$ relative to a fixed provable interval in an Ising example (Sections~\ref{sec:floor}--\ref{sec:exp}).
\end{itemize}
In short, we formulate window selection for a finite-resolution QPE rejection sampler as constrained thermal-distortion minimisation, verify the resulting bounds over a continuous spectral enclosure, and propagate these certificates to biased QBM learning and expected Hamiltonian-evolution cost; the individual ingredients (windowed QPE, spectral factorisation, the Hilbert-metric inequality, biased stochastic gradients) are established. Tuned conventional windows also train well; certification provides guarantees rather than an empirical training advantage. Proofs and additional experiments appear in the appendix. The experiment code, stored windows and result files are available at \coderepo; the certificate-verification pipeline of Appendix~\ref{app:exp} is not yet in that repository.

\section{Related work}\label{sec:related}
\paragraph{QBM learning and Gibbs sampling.}
Relative-entropy QBM training was introduced in \citep{Amin2018,Kieferova2017}, and Gibbs-state preparation was earlier proposed for training classical Boltzmann machines \citep{Wiebe2014}. Stochastic gradient descent with unbiased gradient estimates is analysed in \citep{Coopmans2024}, and sample-efficient Hamiltonian learning from Gibbs states in \citep{Anshu2021,Haah2022,Bakshi2024}. Other approaches include variational QBMs \citep{Zoufal2021} and evolved QBMs \citep{Minervini2026}. Our analysis makes the gradient bias of a chosen finite-resolution sampler explicit. Biased sampling-based gradients are familiar from classical Boltzmann machines, where contrastive divergence and persistent chains trade bias for cost \citep{Hinton2002,CarreiraPerpinan2005,Tieleman2008}; here the bias comes from finite energy resolution and is bounded before training. We consider the QPE rejection sampler \citep{Poulin2009} in the specific form analysed here (maximally mixed input, measured energy register, Boltzmann acceptance, independent restart after each rejection), and our resource statements apply to that primitive only; quantum Metropolis \citep{Temme2011}, the algorithms in \citep{Chowdhury2017} and Lindbladian dynamics \citep{Kastoryano2016,Chen2023} use different preparation mechanisms and are outside the present analysis.

\paragraph{Finite-resolution analyses of the QPE sampler.}
The Poulin--Wocjan sampler has been analysed with textbook (uniform-window) phase estimation and median boosting, including Hamiltonian-simulation error \citep{ChiangWocjan2010}. That analysis writes the output as a Gibbs-type state weighted by the two binary fractions nearest to each energy, bounds its trace distance by a case analysis, and chooses an energy precision proportional to $\varepsilon/\beta$, so that the control register grows with the target accuracy. We instead fix the register size and treat arbitrary pure or mixed windows and all outcomes. The accepted state is then an exact reweighting whose distortion is linear in the control autocorrelation (Theorem~\ref{thm:main-transfer}), and a single window-dependent number, the log spread, controls the error through a sharp bound. This exposes the boundary floor of standard decoding and the effect of extended decoding, turns window design into a convex programme with verified continuum bounds, and lets the bounds propagate to learning and cost guarantees.

\paragraph{Windowed phase estimation.}
Windowing improves QPE confidence and resource bounds \citep{Greenaway2024,Rendon2022}, while coherent phase estimation can also use singular-value transformation \citep{Rall2021}. QPE outcome distributions can be described through the Fourier transform of the control-state amplitudes, which yields the control states that minimise the asymptotic variance or the tail probability of the estimate \citep{ImaiHayashi2009}. Discrete prolate spheroidal sequences (DPSS) concentrate spectral energy in a frequency band \citep{Slepian1978}. Optimal tapers for coherent QPE, with an efficiently preparable taper state and an error analysis for using the estimate as a control and uncomputing it, are derived in \citep{Patel2026}; an efficient DPSS-based QPE with optimal confidence interval is given in \citep{Kristjuhan2026}, and QPE-based spectral filters are studied in \citep{Sakuma2026}. We use a different criterion: the distortion of the postselected thermal state under throughput and leakage constraints, certified over a continuous energy interval and propagated to learning, with conventional tapers \citep{Harris1978,Dolph1946,KaiserSchafer1980} as baselines. The preparation results of \citep{Patel2026,Kristjuhan2026} make the window-preparation cost we exclude relevant to future comparisons.

\paragraph{Analytical and numerical tools.}
The autocorrelation representation and spectral factorisation are established tools in filter design \citep{Wu1999,Dumitrescu2007}, and Fourier-analytic descriptions of QPE outcomes in terms of the control state go back to \citep{ImaiHayashi2009}; what is specific here is that the distortion of the accepted thermal state is linear in the control autocorrelation, which makes window design for that state convex. Because every admissible autocorrelation is realised by a pure control state (Theorem~\ref{thm:main-cert}(i)), passing from the convex variable back to a window loses nothing; discrete design problems instead need a rounding step with a certified bound \citep[e.g.][]{Mirsohi2026triangle}. Our trace-distance step uses Hilbert's projective metric \citep{Birkhoff1957,Bushell1973} and the sharp inequality between it and trace distance, proved for quantum states in \citep[Prop.~7]{Reeb2011} and for probability measures in \citep{CohenFausti2023}; an earlier, non-sharp form appears in \citep{AtarZeitouni1997}. The learning analysis builds on inexact-gradient methods \citep{Devolder2014,Schmidt2011,Ajalloeian2020,Hu2021} and standard stochastic optimisation rates \citep{Nemirovski2009,Lan2012}. Interval and ball arithmetic \citep{Moore2009,Rump2010,Johansson2017} turn the computed window designs into bounds valid over a continuous energy interval. Certified bounds avoid relying on empirical diagnostics, which can miss sampler error: in Bayesian graph alignment, score traces can appear converged while posterior marginals remain inaccurate \citep{GorgiMirsohi2026audit,GorgiMirsohi2026LoG}, and on discrete posteriors several MCMC runs can agree while all missing the same high-mass region \citep{Mirsohi2026silent}.

\section{Problem setup}\label{sec:setup}
The paper follows a certificate chain: sampler $\to$ distortion $\to$ log spread $\to$ trace distance $\to$ gradient bias $\to$ loss and evolution time.  Here we define its first links; Section~\ref{sec:theory} proves the rest, Section~\ref{sec:design} minimises and certifies the log spread, and Section~\ref{sec:exp} tests it.

\paragraph{Model and loss.}
A QBM on $n$ qubits ($d=2^n$ dimensions) is the Gibbs state $\rho_\theta=e^{-\beta H_\theta}/Z_\theta$, $Z_\theta=\Tr e^{-\beta H_\theta}$, of a Hamiltonian $H_\theta=\sum_{\ell=1}^m\theta_\ell A_\ell$ at inverse temperature $\beta>0$, with fixed Hermitian generators of operator norm $\|A_\ell\|_\infty\le1$ (e.g.\ Pauli strings) and parameters $\theta\in\Theta=[-R,R]^m$.  Given a data state $\sigma$ (a density matrix; a classical data distribution is a diagonal one), training minimises the quantum relative entropy $\Loss(\theta)=S(\sigma\Vert\rho_\theta)=\Tr[\sigma\log\sigma]-\Tr[\sigma\log\rho_\theta]$, which is convex in $\theta$, with
\begin{equation}
 \nabla_\ell\Loss(\theta)=\beta\big(\langle A_\ell\rangle_\sigma-\langle A_\ell\rangle_{\rho_\theta}\big),\qquad \langle A\rangle_\rho=\Tr[\rho A].
 \label{eq:grad}
\end{equation}
The data term is assumed known; the model term needs the Gibbs state at every step and is estimated by measurement, with the generators grouped into $n_{\rm set}$ commuting families (measurement settings), each measured in a common eigenbasis.  We compare states by the trace distance $\Dtr(\rho,\rho')=\frac12\|\rho-\rho'\|_1$.

\paragraph{The QPE Gibbs sampler.}
The sampler needs an \emph{enclosure}: an interval $I=[\Emin,\Emax]$ of width $\Delta E=\Emax-\Emin$ containing the spectrum of every $H_\theta$, $\theta\in\Theta$.  Provable from $\Theta$ alone are the box $|E|\le mR$ and, for each $\theta$, the interval $|E|\le\|\theta\|_a:=\sum_\ell a_\ell|\theta_\ell|$, $a_\ell=\|A_\ell\|_\infty$; tighter enclosures are assumptions.  The phase map $\phi(E)=g+(1-2g)(E-\Emin)/\Delta E$ places $I$ inside $[g,1-g]$, leaving a \emph{guard band} of relative width $g\in(0,\frac12)$ at both ends of the phase circle.  QPE is run on $U=e^{2\pi i\phi(H_\theta)}$ with a control register of $N$ basis states $\ket t$ ($N$ a power of two, $\log_2N$ qubits), prepared in a \emph{window} $\ket f=\sum_{t<N}f_t\ket t$ or, more generally, in a mixed state $\rho_c$.  The uniform window is textbook QPE; smooth windows (\emph{tapers}) concentrate the outcome distribution, and we use the one-parameter Kaiser, Dolph--Chebyshev and DPSS tapers of classical signal processing \citep{KaiserSchafer1980,Dolph1946,Slepian1978}.  For an eigenstate of energy $E$, QPE returns the outcome $j\in\{0,\dots,N-1\}$ with probability
\begin{equation}
 K_f(j\mid E)=\Big|\tfrac{1}{\sqrt N}\sum_{t}f_te^{2\pi it(\phi(E)-j/N)}\Big|^2,
 \label{eq:kernel}
\end{equation}
the \emph{kernel} (for $\rho_c$, $K_{\rho_c}(j\mid E)=\bra{v_j}\rho_c\ket{v_j}$ with $(v_j)_t=N^{-1/2}e^{-2\pi it(\phi(E)-j/N)}$).  Outcome (``bin'') $j$ is decoded to the energy $\Et_j=\Emin+h(j-gN)$, with bin width $h=\Delta E/(N(1-2g))$.  Two dimensionless numbers govern the analysis: the \emph{temperature per bin} $\eta=\beta h$ and the \emph{thermal range} $B=\beta\Delta E$.

One \emph{attempt} of the sampler prepares the system in the maximally mixed state and the control register in $\rho_c$, runs QPE and measures $j$.  If $j$ lies in an accepted set $\cP$, it keeps the system with probability $b_j=e^{-\beta(\Et_j-\Eref)}$; otherwise it restarts.  The reference energy $\Eref\le\min_{j\in\cP}\Et_j$ keeps every $b_j\le1$.  We compare two decoding rules, written A and B in tables and window identifiers.  \textbf{Standard decoding} (rule A) rejects both guard bands: $\cP=\{j:g\le j/N\le1-g\}$ and $\Eref=\Emin$.  \textbf{Extended decoding} (rule B) rejects only the lowest bins, which receive outcomes wrapped around from the top of the spectrum: $\cP=\{\jlo,\dots,N-1\}$ with $\jlo=\max(1,\lceil gN\rceil-m_{\rm ext})$ for an extension of $m_{\rm ext}\ge0$ bins ($m_{\rm ext}=3$ below), and $\Eref=\Et_{\jlo}$.

\paragraph{Accepted state, distortion and log spread.}
For every $H_\theta$, whether or not its terms commute, the accepted state is exactly
\begin{equation}
 \rhot_\theta=\frac{\sum_a W(E_a)\Pi_a}{\sum_a W(E_a)\Tr\Pi_a},\quad W(E)=\sum_{j\in\cP}K_{\rho_c}(j\mid E)\,b_j ,
 \label{eq:intro-state}
\end{equation}
where $\Pi_a$ are the eigenprojectors of $H_\theta$ with eigenvalues $E_a$ (Lemma~\ref{lem:app-model}).  Writing $W(E)=e^{-\beta(E-\Emin)}q(E)$ defines the \emph{distortion}
\begin{equation}
 q(E)=e^{-\beta(\Emin-\Eref)}\sum_{j\in\cP}K_{\rho_c}(j\mid E)\,e^{-\beta(\Et_j-E)} .
 \label{eq:q}
\end{equation}
A constant factor in $q$ cancels in \eqref{eq:intro-state}; by this \emph{gauge} freedom the choice of $\Eref$ only rescales the acceptance probability (Lemma~\ref{lem:app-gauge}), and what matters is how much $q$ varies.  The acceptance probability per attempt is $p_\acc(\theta)=p_\id(\theta)\Tr[\rho_\theta\,q(H_\theta)]$.  Here $p_\id(\theta)=2^{-n}\Tr e^{-\beta(H_\theta-\Emin)}$ is the acceptance of an ideal sampler that accepts with probability $e^{-\beta(E-\Emin)}$, so $q(E)$ is the sampler's acceptance of an eigenstate of energy $E$ relative to the ideal sampler's, its \emph{relative throughput}.  With the oscillation $\osc_Xf=\sup_Xf-\inf_Xf$ of $f$ over $X$, the \emph{log spread} and the \emph{relative throughput floor} over a set $G$ of energies are
\begin{equation}
 \Om(\rho_c;G)=\osc_G\log q,\qquad q_{\min}(G)=\inf_{G}q ,
\end{equation}
so $p_\acc\ge q_{\min}p_\id$; $\spec H$ is the spectrum of $H$.

\paragraph{Far leakage.}
A window can make $q$ flat by collecting weight from bins that decode far below the true energy, whose Boltzmann factors are large; such windows are fragile (Section~\ref{sec:leak}).  Let $q^{\far}_D(E)$ be \eqref{eq:q} restricted to accepted bins decoding more than $D$ bins below $E$, a Boltzmann-weighted leakage.  The \emph{far-leakage share} and \emph{constraint} are
\begin{equation}
 s'_D(G)=\sup_Gq^{\far}_D\big/\inf_Gq\ \le\ \dfar .
 \label{eq:far}
\end{equation}
We use $D=4$ and $\dfar=10^{-3}$. These values are a design choice that excludes windows whose flatness relies on amplified leakage (Section~\ref{sec:leak}); they are not assumptions of the learning theorem, which needs only verified bounds on log spread and throughput, so windows that violate them remain valid learning inputs. We did not study how the conclusions depend on $D$, $\dfar$ or the extension $m_{\rm ext}$. We call a window \emph{leakage-feasible} when it satisfies \eqref{eq:far}; the design problem also imposes a throughput floor (Section~\ref{sec:verify}).

\paragraph{Grid evaluation and resources.}
On a design grid $G=\{E_i\}\subset I$ one has $q_i=\Tr(M_i\rho_c)$ and $q^{\far}_i=\Tr(M_i^{\far}\rho_c)$ for explicit positive semidefinite $N\times N$ matrices $M_i,M_i^{\far}$ (Definition~\ref{def:app-lp}).  A value computed on a finite grid (Appendix~\ref{app:exp}) is \emph{grid-evaluated}: for $\Om$ it is a lower bound on the continuum value $\Om(\rho_c;I)$ of that window, but neither an upper bound nor a proof of feasibility (continuum values come from Section~\ref{sec:verify}).  One attempt is binary QPE, with $\log_2N$ bit-controlled powers $U,U^2,\dots,U^{N/2}$, and takes Hamiltonian-evolution time $\tau(N-1)$, $\tau=2\pi(1-2g)/\Delta E$, for every window.  We count only this ideal time, not window preparation, basis changes, simulation precision \citep{LowChuang2019,Childs2021}, compilation or fault tolerance.  In experiments we report the \emph{trajectory-evaluated expected ideal Hamiltonian-evolution time} (\emph{expected ideal evolution cost} for short): we evaluate evolution cost along each simulated training trajectory using the expected number of rejection-sampling attempts at each iterate; this is not a sampled execution time or classical wall-clock runtime.  Every cost in this paper is an ideal cost in this sense.  The omitted per-attempt overheads are common to all windows and enclosures with the same register size $N$, so comparisons at fixed $N$ are unaffected by them; comparisons across register sizes are not, and depend on the implementation.

In these terms, the problem of Section~\ref{sec:intro} is to choose $\rho_c$ and the decoding rule so that $\Om(\rho_c;I)$ is provably small, with verified $q_{\min}(I)$ and $s'_D(I)\le\dfar$, and to bound the resulting loss and cost.

\section{Error transfer and the learning guarantee}\label{sec:theory}
\begin{theorem}[Sampler distortion and error transfer]\label{thm:main-transfer}
For the sampler of Section~\ref{sec:setup}, let $H=\sum_a E_a\Pi_a$ and suppose $q(E_a)>0$ on its spectrum. The accepted state satisfies
\[
\widetilde\rho
=\frac{\sum_a e^{-\beta E_a}q(E_a)\Pi_a}{\sum_a e^{-\beta E_a}q(E_a)\Tr\Pi_a}.
\]
The distortion $q$ is linear in the control-state autocorrelation
$r_{\rho_c}(d)=\sum_u(\rho_c)_{u+d,u}$ (sum over $0\le u,u+d\le N-1$); its Fourier representation is given in Lemma~\ref{lem:app-fourier}.
Writing $\Omega=\osc_{\spec H}\log q$ and $\rho_\beta=e^{-\beta H}/\Tr e^{-\beta H}$, we have
\[
\Dtr(\rho_\beta,\widetilde\rho)\le\tanh(\Omega/4).
\]
Consequently, replacing $\rho_\beta$ by $\widetilde\rho$ changes gradient coordinate $\ell$ by at most $2\beta\|A_\ell\|_\infty\tanh(\Omega/4)$.
The trace-distance inequality is the sharp Hilbert-metric bound, proved for quantum states in \citep[Prop.~7]{Reeb2011} and for probability measures in \citep[Theorem~5.1]{CohenFausti2023}; here it is applied to the two eigenspace distributions.
\end{theorem}
The sampler identity and autocorrelation representation follow from Lemmas~\ref{lem:app-model} and~\ref{lem:app-fourier}; the error bounds are established in Theorem~\ref{thm:app-trace} and Corollary~\ref{cor:app-bias}. Multiplying $q$ by a positive constant leaves the accepted state unchanged but rescales the acceptance probability (Lemma~\ref{lem:app-gauge}).

\paragraph{A uniform error certificate.}
One number per window certifies the whole family: since $\osc_{\spec H}\log q\le\Om(\rho_c;I)$ and $\tanh(\Om/4)\le\Om/4$, a log spread of $10^{-3}$ on $I$ guarantees a trace distance of at most $2.5\times10^{-4}$ for \emph{every} Hamiltonian with spectrum in $I$.  The bound is sharp over all distortions with this log spread, not per Hamiltonian or observable; a distorted state need not bias every gradient.  For a convex loss, the gradient-bias bound contributes an additive term to the learning guarantee (Theorem~\ref{thm:main-learning}).

\begin{theorem}[Learning and resource guarantees]\label{thm:main-learning}
Consider the QBM and measurement settings of Section~\ref{sec:setup}, with $\Theta=[-R,R]^m$ and $\|A_\ell\|_\infty\le1$. Let $I$ contain $\spec H_\theta$ for every $\theta\in\Theta$. Suppose a chosen window has verified bounds $\Omega(\rho_c;I)\le\Omega^*$ and $\inf_Iq\ge q_{\min}>0$.
At each step, estimate the model expectations using $S$ independent accepted samples per setting. Projected gradient descent from $\theta_0=0$, with step $1/(\beta^2m)$ and average $\bar\theta_T=T^{-1}\sum_{t=1}^T\theta_t$, satisfies
\begin{equation}\label{eq:main-learning}
\E L(\bar\theta_T)-\min_\Theta L
\le \frac{\beta^2R^2m^2}{2T}
 +2B_\Theta\tanh\frac{\Omega^*}{4}+\frac1S,
\end{equation}
where
\[
B_\Theta=\beta\big(\sup_\Theta\lambda_{\max}(H_\theta)-\inf_\Theta\lambda_{\min}(H_\theta)\big)
\le2\beta Rm.
\]
With probability at least $1-\delta_{\rm p}$, the same bound holds with $1/S$ replaced by
\[
2\beta R\sqrt{\frac{2\sum_k(\sum_{\ell\in k}a_\ell)^2\log(2/\delta_{\rm p})}{ST}}
+\frac{c_{T,\delta_{\rm p}}}{S},
\]
where $a_\ell=\|A_\ell\|_\infty$, $k$ indexes the settings and $c_{T,\delta}=1+2\sqrt{\log(2/\delta)/T}+2\log(2/\delta)/T$.
Both guarantees also hold for the best iterate. The expected total evolution time obeys
\[
\E\mathcal T_{\rm tot}\le\frac{Tn_{\rm set}S\tau(N-1)}{q_{\min}p_{\rm id}^{\rm floor}},
\qquad \tau=\frac{2\pi(1-2g)}{\Delta E},
\]
where $p_{\rm id}^{\rm floor}=\inf_{\theta\in\Theta}p_{\rm id}(\theta)$. For traceless generators and $I=[-Rm,Rm]$, this floor is exactly $e^{-\beta Rm}$, attained at $\theta=0$.
\end{theorem}
Theorem~\ref{thm:app-learning-var} gives the full statement and proof; Lemma~\ref{lem:app-jensen} supplies the acceptance floor. The guarantees concern the training objective, rather than generalisation or the last iterate. They require bounds over the entire enclosure: grid evaluations and lower bounds on the design optimum do not provide $\Omega^*$ or $q_{\min}$.  Theorem~\ref{thm:main-learning} is a design-time certificate and resource bound: it holds before training, for every data state and every iterate path in $\Theta$, given only verified window bounds.  It is not a prediction of the realised loss.  In the four-qubit experiment of Section~\ref{sec:exp} the observed loss lies more than two orders of magnitude below the loss bound, while the measured gradient error and the evolution cost are close to their certified budgets (Tables~\ref{tab:fullchaingrad} and~\ref{tab:fullchainres}).

\paragraph{The three terms.}
Verified bounds on log spread and throughput determine a learning guarantee and resource budget before training starts.  The terms are the optimisation error ($\propto1/T$); the bias $2B_\Theta\tanh(\Om^*/4)\approx B_\Theta\Om^*/2$ (thermal range times log spread, over two), a certificate floor that more steps or shots do not reduce; and a $1/S$ shot-noise contribution to the expected-loss bound.  It uses only that each generator's outcome has variance at most $1$, so it is free of $\beta$, $m$ and the grouping into settings.  For a target $\varepsilon$ above the floor, with residual accuracy $\varepsilon'=\varepsilon-2B_\Theta\tanh(\Om^*/4)$, $TS=O(\beta^2R^2m^2/\varepsilon'^2)$ samples per setting suffice (Corollary~\ref{cor:app-resources-var}), compared with the coordinate-wise guarantee of Corollary~\ref{cor:app-resources}. Compared with our own coordinate-wise, uniform-error analysis, and when each bias allowance is a fixed fraction of the target, the accuracy dependence improves from cubic to quadratic, up to logarithmic factors; this compares two sufficient bounds of this paper and is not an improvement on known stochastic convex optimisation rates; for traceless generators on the box the acceptance floor $e^{-\beta Rm}$ is attained at $\theta=0$.  The technique is that of biased projected SGD (Section~\ref{sec:related}); specific to QPE are the design-time certificates for every allowed iterate and a shot term valid for any grouping.  For windows satisfying Proposition~\ref{prop:main-floor}, when its boundary correction is small, the full-interval learning certificate retains a bias term of approximately $0.34$ times the family's thermal range, regardless of register size (Section~\ref{sec:floor}).  Extended decoding reduces this obstruction to certification.

\paragraph{Provable enclosures along the trajectory.}
The acceptance floor $e^{-\beta Rm}$ is set by the box's lower end $-Rm$, far below a typical iterate's spectrum.  Iterate $t$ may instead use $I_t=[-\|\theta_t\|_a,-\|\theta_t\|_a+\Delta E]$, $\Delta E\ge2\sup_\Theta\|\theta\|_a$, which contains $\spec H_{\theta_t}$.  Window certificates depend only on $(N,g,B,\text{rule})$, not on where the enclosure lies (Lemma~\ref{lem:app-transfer}), and $I_t$ is provable for every $\theta\in\Theta$, not only along an observed trajectory, so Theorem~\ref{thm:main-learning} holds verbatim and uniformly over $\Theta$ (Proposition~\ref{prop:app-shift}).  Only the lower end adapts: the thermal range $B$, hence resolution and bias floor, is still set by the whole domain, so on the box the a priori cost bound is unchanged; the expected ideal evolution cost and its bound evaluated along the realised trajectory improve.

\section{Designing and verifying windows}\label{sec:design}
\subsection{A convex programme and verified bounds}\label{sec:verify}
Theorem~\ref{thm:main-transfer} makes $q$ linear in the autocorrelation $r(d)=r_{\rho_c}(d)$, so window design on a grid is a semi-infinite linear formulation, implemented through finite linear-programme (LP) relaxations:
\begin{equation}
\begin{aligned}
 \min_{x,\,R_{\rm LP}}\ R_{\rm LP}\ \ \text{s.t.}\ &1\le q_i(x)\le R_{\rm LP},\ q^{\far}_{i}(x)\le\dfar\ (\forall i),\\
 &p_x(\vartheta)\ge0\ \ \forall\vartheta,\quad r(0)\le1/q_{\rm floor},
\end{aligned}
\label{eq:lp}
\end{equation}
in $x=(r(0),\Re r(1{:}N{-}1),\Im r(1{:}N{-}1))\in\R^{2N-1}$, where $r(d)=r_{\rho_c}(d)/q_{\min}(G)$ is the homogenised autocorrelation (so $r(0)\le1/q_{\rm floor}$, whereas $r_{\rho_c}(0)=1$).  Here $p_x(\vartheta)=\sum_{|d|<N}r(d)e^{id\vartheta}\ge0$ says that $r$ is an admissible autocorrelation and $q_{\rm floor}=10^{-3}$ is a throughput floor; normalising $\min_iq_i=1$ makes $r(0)=1/q_{\min}$, and the optimal log spread on the grid is $\log R^*_{\rm LP}$.  Positivity of $p_x$ is exactly a linear matrix inequality (a semidefinite programme, SDP, of size $N$) or, sampled with cutting planes at its exact minima, a set of linear inequalities; the design grid and the sampling only drop constraints of the continuum problem, so the dual bounds it from below.  A \emph{witness} is the pure window obtained from the LP solution by spectral factorisation, which constructs a pure window with a given admissible autocorrelation.  In Theorem~\ref{thm:main-cert}, $\lambda_i,\mu_i,\xi_i\ge0$ are the dual multipliers of the lower, upper and far-leakage constraints of \eqref{eq:lp}, and $\nu\ge0$ corresponds to the throughput constraint.  Interval arithmetic, and ball arithmetic with midpoint--radius intervals, round outward (directed rounding), so their enclosures contain every exact result.

\begin{theorem}[Convex design and verification]\label{thm:main-cert}
For the sampler of Section~\ref{sec:setup}:

\textnormal{(i) Convex design.} Every admissible autocorrelation is realised by a pure control state. Pure and mixed windows therefore have the same achievable sampler statistics, and minimising log spread subject to throughput and far-leakage constraints admits the convex formulation~\eqref{eq:lp} in $2N-1$ real variables.

\textnormal{(ii) Lower and upper certificates.} Dual bounds from finite LP relaxations lower-bound the constrained continuum optimum. For nonnegative multipliers with $\sum_i\mu_i>0$, an explicit correction for the dual residual $\varrho$ gives the lower bound
\[
e^{\Omega(\rho_c;I)}\ge
\frac{\sum_i\lambda_i-\dfar\sum_i\xi_i-(\nu+\|\varrho\|_1)/q_{\rm floor}}{\sum_i\mu_i}
\]
for every window with $q_{\min}(I)\ge q_{\rm floor}$ and $s'_D(I)\le\dfar$ (Lemma~\ref{lem:app-verified}). Interval evaluation makes this bound rigorous; $\Omega_{\rm ver}$ is the logarithm of its lower endpoint when that endpoint exceeds one.
For a selected window $f$, cell-wise enclosures independently give $\Omega(f;I)\le\Omega_{\rm hi}$, $\inf_Iq\ge q_{\min}^{\rm lo}$ and $s'_D(I)\le s_D'^{\rm hi}$ under the arithmetic assumptions below. If these bounds prove feasibility and $\Omega_{\rm hi}\le1.25\Omega_{\rm ver}$, the window is certified within $25\%$ of the constrained minimum log spread.

\textnormal{(iii) Thermal truncation.} Let $E_0^+$ upper-bound the ground energy of an $n$-qubit Hamiltonian $H$ with $\spec H\subseteq I$ and let $c\ge0$. On $\mathcal S_c=[E_{\min},E_0^++(n\ln2+c)/\beta]$, suppose $q\in[q^S_{\min},e^{\Omega_S}q^S_{\min}]$ with $q^S_{\min}>0$. If $W(E)\le W_{\rm cap}$ above $\mathcal S_c$, then
\[
\begin{aligned}
\Dtr(\rho_\beta,\widetilde\rho)\le{}&\tanh\frac{\Omega_S}{4}\\
&+\max\Big\{e^{-c},\frac{2^nW_{\rm cap}e^{\beta(E_0^+-E_{\min})}}{q^S_{\min}}\Big\}.
\end{aligned}
\]
\end{theorem}
Proofs appear in Theorems~\ref{thm:app-pm}, \ref{thm:app-dual} and~\ref{thm:app-trunc}, Lemmas~\ref{lem:app-verified}, \ref{lem:app-enclosure-window} and~\ref{lem:app-arb}, and Corollaries~\ref{cor:app-interval} and~\ref{cor:app-recipe}. Substituting grid-evaluated quantities into (iii) gives an estimate of the bound, not a verified numerical certificate.

\paragraph{Verification and vocabulary.}
We evaluate the dual bound of (ii) in interval arithmetic (\texttt{mpmath}, the ``interval checker''), using the solver's multipliers as exact rationals.  This absorbs every coefficient and rounding error, so $\Omver$ needs neither dual feasibility nor an error analysis (Corollary~\ref{cor:app-interval}), only M1: the interval library is correct.  The cell-wise upper certification runs in FLINT/Arb (the ``arb path'') under assumptions A1: a correct library, and A2: IEEE-754 rounding of $+,-,\times$ (Lemma~\ref{lem:app-arb}); a fast-Fourier-transform evaluation only cross-checks.  We use three labels.  A window has \emph{verified bounds} if $\Om_{\rm hi}$ and $q_{\min}^{\rm lo}$ hold on all of $I$; valid bounds need not establish feasibility.  It is \emph{certified feasible} if the enclosure also proves $q_{\min}(I)\ge q_{\rm floor}$ and $s'_D(I)\le\dfar$, and \emph{certified near-optimal} if in addition $\Om_{\rm hi}\le1.25\,\Omver$ (otherwise \emph{loose}).  All other values are \emph{grid-evaluated}; a bound computed from verified inputs (e.g.\ a cost) is \emph{certified}.  Witnesses are re-solved with a stricter tolerance $\dfar'<\dfar$ so the enclosure can prove feasibility.

\begin{table}[t]\centering\scriptsize\setlength{\tabcolsep}{2.9pt}
\caption{\textbf{Verified windows are within $25\%$ of the constrained optimum at $N=16$; tuned tapers are $1.6$--$4.7\times$ worse there.}  Grid-evaluated $\Om$ of tuned tapers (best of six; $\ddagger$: none feasible) and of the selected (task-aware) window; its verified bound $\Om_{\rm hi}$ (rounded up); the lower bound $\Omver$ for every feasible window (rounded down); gap $=\Om_{\rm hi}/\Omver-1$ (ratio if loose); baseline\,/\,selected $=$ best taper over selected (grid).  Extended decoding, $g=0.1$.}
\label{tab:eta}
\resizebox{\textwidth}{!}{%
\begin{tabular}{@{}rrr rr l l r r r r l@{}}
\toprule
$N$ & $B$ & $\eta$ & Kaiser & Chebyshev & \shortstack[l]{best taper\\(any)} & \shortstack[l]{selected\\$\Om$ (grid)} & $\Om_{\rm hi}$ & $\Om_{\rm ver}$ & gap & \shortstack[r]{baseline\\/\,selected} & status\\
\midrule
32 & 8 & 0.312 & 3.9e-5 & 1.2e-5 & 5.3e-6 (Cheb.+ramp) & 4.8e-7 (witness) & 1.77e-5 & 1.2e-7 & 143$\times$ & 11.1 & certified feasible (loose)\\
32 & 12 & 0.469 & 4.8e-4 & 1.0e-4 & 3.3e-5 (Cheb.+ramp) & 1.5e-5 (best found) & -- & -- & -- & 2.1 & grid-evaluated\\
32 & 16 & 0.625 & 7.1e-3 & 6.5e-4 & 6.5e-4 (Cheb.+ramp) & 1.3e-4 (best found) & -- & -- & -- & 5.0 & grid-evaluated\\
32 & 24 & 0.938 & 3.31 & 0.887 & 0.0423 (Cheb.+ramp)$^{\ddagger}$ & none found & -- & -- & -- & -- & none feasible found\\
32 & 32 & 1.250 & 11.7 & 8.69 & 0.516 (Cheb.+ramp)$^{\ddagger}$ & none found & -- & -- & -- & -- & none feasible found\\
\midrule
16 & 1 & 0.078 & 1.6e-3 & 3.0e-3 & 1.3e-3 (Kaiser+ramp) & 8.4e-4 (witness) & 8.64e-4 & 7.29e-4 & 19\% & 1.6 & certified near-optimal\\
16 & 2 & 0.156 & 3.0e-3 & 5.3e-3 & 2.3e-3 (Kaiser+ramp)$^{\ddagger}$ & 1.1e-3 (witness) & 1.13e-3 & 9.50e-4 & 19\% & 2.1 & certified near-optimal\\
16 & 4 & 0.312 & 8.6e-3 & 0.0115 & 5.7e-3 (Kaiser+ramp)$^{\ddagger}$ & 3.1e-3 (witness) & 3.20e-3 & 2.57e-3 & 24\% & 1.9 & certified near-optimal\\
16 & 8 & 0.625 & 0.0915 & 0.0416 & 0.0416 (Chebyshev)$^{\ddagger}$ & 8.9e-3 (witness) & 9.03e-3 & 7.57e-3 & 20\% & 4.7 & certified near-optimal\\
\bottomrule
\end{tabular}
}
\end{table}

\paragraph{Why far leakage must be constrained.}\label{sec:leak}
Without \eqref{eq:far} the optimum of rule A at $N=32$, $B=8$ has $\Om=1.77\times10^{-6}$ but $s'_D=1$: its worst-case far-leakage contribution equals its minimum total distortion, and at the worst-case grid energy essentially all of its accepted weight ($\sup_Eq^{\far}_D/q=1$ to six digits) comes from bins decoding far below the true energy, amplified by up to $e^{B}$.  A uniform floor of $10^{-6}$ added to every kernel value raises its $\Om$ to $7.3\times10^{-4}$, a $400$-fold loss, whereas the constrained optimum ($\approx\log2$, Section~\ref{sec:floor}) is unchanged to three digits.  For this uniform-floor model, exact two-sided bounds (Proposition~\ref{prop:app-universal}) show that a window with small $\Om$ keeps it at thermal range $B$ only if the floor is $\lesssim\Om\,Nq_{\min}(1-e^{-\eta})e^{-B}$.

\subsection{An accuracy floor of standard decoding, and extended decoding}\label{sec:floor}
At the lower end of the enclosure the true bin position is $gN$, but under rule A the first accepted bin is $\lceil gN\rceil$, a distance $a=\lceil gN\rceil-gN$ above it, and every accepted weight is at most $1$ there.  A kernel with most of its mass below the first accepted bin therefore loses acceptance at $\Emin$ that interior energies do not lose:

\begin{proposition}[Boundary floor of standard decoding]\label{prop:main-floor}
Under standard decoding (rule A), suppose the QPE kernel at $E_{\min}$ places at least half its mass below the first accepted bin. Set $a=\lceil gN\rceil-gN$ and
\[
\epsilon_+=e^{-\eta(N-3\lceil gN\rceil+1+a)}.
\]
If $\epsilon_+<1$, $\lceil gN\rceil\le N(1-2g)$ and $q>0$ on $I$, the full-interval log spread satisfies
\[
\Omega_{\rm A}\ge\log2+\log(1-\epsilon_+).
\]
Extended decoding (rule B) leaves only the $j_{\rm lo}$ lowest bins rejected. For its fixed accepted set, shifting the reference energy from $E_{\min}$ to the lowest accepted decoded energy leaves the accepted state unchanged and multiplies every accept weight by the constant gauge factor $e^{-\eta(gN-j_{\rm lo})}$.
\end{proposition}
The boundary inequality is Proposition~\ref{prop:app-floor}; the extended-decoding identity is Proposition~\ref{prop:app-modelB}. The gauge factor compares reference energies for the same accepted set, not the total acceptance rates of rules A and B.

Across the certified guard geometries ($N\in\{16,32\}$, $B\le8$), the constrained standard-decoding optimum is approximately $0.46$--$0.69$. At $N=32$, $g=0.1$, its verified bracket $[0.6926,0.6933]$ contains $\log(2-\dfar)=0.69265$. Extending this observation to all appropriate geometries is Conjecture~\ref{conj:app-floor}, not a consequence of the proposition.

\paragraph{Consequences.}
By Theorem~\ref{thm:main-transfer}, such a window's trace-distance guarantee is no better than $\tanh((\log2+\log(1-\epsilon_+))/4)$, which is $\approx\tanh(\log2/4)\approx0.17$ whenever $\epsilon_+$ is small ($<0.01$ for $N\ge16$, $B\ge6$, $g=0.1$), whatever the register size.  This bounds the worst case over $I$, not the error for a Hamiltonian whose spectrum avoids the edges, and it is not an impossibility result for standard decoding in general: the LP optimum below, whose verified bracket contains $\log(2-\dfar)$, lies outside the hypothesis (Appendix~\ref{app:details}).  The hypothesis concerns the kernel, not symmetry alone (Remark~\ref{rem:app-floor}), so we check it.  Tuned Kaiser, Dolph--Chebyshev and DPSS tapers meet it whenever $a\ge\frac12$ in our tests and lie above $\log2$; at $N=32$, $B\le8$ the verified brackets $0.6926\le\Om^*_{\rm A}\le0.6933$ contain $\log(2-\dfar)=0.69265$, and the sampled LP values agree with it to six digits (exact equality for the continuum problem is Conjecture~\ref{conj:app-floor}); when $a<\frac12$ the verified optima are $0.46$--$0.52$.  Extended decoding accepts additional low bins, and this is what reduces $\Om$; it must then move $\Eref$ down to the lowest accepted decoded energy, a gauge change that multiplies every accept weight by the constant of Proposition~\ref{prop:main-floor} ($0.25$ at $N=32$, $B=16$) and cannot by itself change $\Om$. The constant is not the ratio of rule-B to rule-A acceptance, which is $\E_p[q_{\rm B}]/\E_p[q_{\rm A}]$ (Lemma~\ref{lem:app-gauge}); tuned Kaiser then improves from $\Om=1.74$ to $7.1\times10^{-3}$ (grid-evaluated; Table~\ref{tab:eta}).

\begin{figure}[t]
\centering
\includegraphics[width=0.82\textwidth]{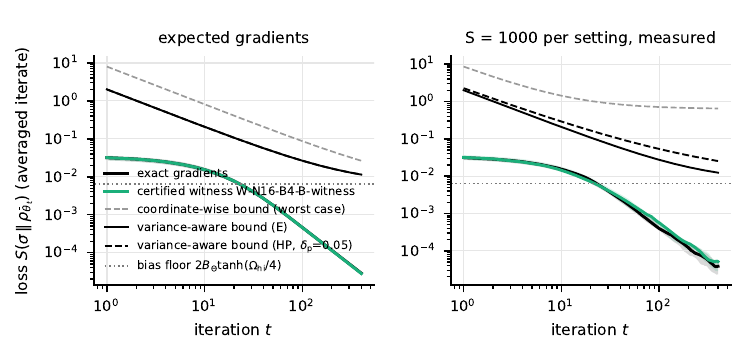}
\caption{\textbf{Learning with a certified Gibbs sampler.} Averaged-iterate training loss for the four-qubit TFIM experiment (Q3), using exact sampler expectations (left) or $S=1000$ accepted samples per measurement setting (right). Curves show medians over five teachers; shading shows interquartile ranges. The verified window matches the exact-Gibbs baseline to the plotted precision (legend ``exact gradients'': the exact-Gibbs sampler, measured with the same finite number of shots in the right panel), while the variance-aware loss bounds remain conservative. The same provable spectral enclosure and theorem-prescribed step size are used throughout. The full comparison, including larger sample budgets and gradient bias, is in Figure~\ref{fig:fullchain}.}
\label{fig:learning-overview}
\end{figure}

\section{Experiments}\label{sec:exp}
Three questions (Q1--Q3) test Sections~\ref{sec:theory}--\ref{sec:design}.  All experiments evaluate the sampler exactly, by default with $N\in\{16,32\}$, $g=0.1$ and extended decoding (Appendices~\ref{app:exp}--\ref{app:more}).  Windows: rectangular; the three tapers of Section~\ref{sec:setup}, tuned (one shape parameter each), also with a tuned linear phase ramp (``$+$ramp'': decoding shifted by a fraction of a bin); and the feasible LP witness, else the best feasible window found by optimising $f$ (``task-aware'').  Window identifiers \texttt{W-N$N$-B$B$-$\langle$rule$\rangle$-$\langle$name$\rangle$} appear in captions; Table~\ref{tab:status} (Appendix~\ref{app:more}) maps claims to windows and status.

\begin{table}[t]\centering\scriptsize\setlength{\tabcolsep}{6pt}
\caption{\textbf{Decoding affects training loss.} Final relative-entropy loss after $400$ steps with exact sampler expectations (no shot noise), median over $10$ teachers; parentheses give ratios to the exact-Gibbs baseline when $\ge1.05$. Here $N=32$, $B=16$, $g=0.1$ and $\eta=0.625$, with tight spectral enclosures. Task-aware denotes the stored $f$-domain window. Experimental details and identifiers are in Appendix~\ref{app:exp}.}
\label{tab:learn}
\begin{tabular}{@{}l rr@{}}
\toprule
window & Ising $n{=}6$ & TFIM $n{=}4$\\
\midrule
exact Gibbs states & 2.2e-7 & 3.4e-6\\
\multicolumn{3}{@{}l}{\emph{extended decoding (rule B)}}\\
\quad Kaiser & 2.2e-7 & 3.4e-6\\
\quad Dolph--Chebyshev & 2.2e-7 & 3.4e-6\\
\quad Kaiser$+$ramp & 2.2e-7 & 3.4e-6\\
\quad task-aware & 2.2e-7 & 3.4e-6\\
\quad rectangular & 3.43 & 0.049\\
\multicolumn{3}{@{}l}{\emph{standard decoding (rule A)}}\\
\quad Kaiser & 1.3e-6 (5.9$\times$) & 3.8e-6 (1.1$\times$)\\
\quad Dolph--Chebyshev & 1.7e-6 (7.7$\times$) & 4.0e-6 (1.2$\times$)\\
\quad Kaiser$+$ramp & 1.5e-5 (67$\times$) & 1.3e-5 (3.9$\times$)\\
\quad task-aware & 4.2e-5 (189$\times$) & 3.7e-5 (11$\times$)\\
\quad rectangular & 2.83 & 3.28\\
\bottomrule
\end{tabular}

\end{table}

\paragraph{Q1. Verification and optimality.}
We verify the LP witnesses for $N\in\{16,32\}$, both rules and $B\le8$, and run the tuned tapers through the same verifier.  All $18$ witnesses are certified feasible, $14$ of them certified near-optimal, and tuned tapers have $1.6$--$4.7\times$ larger log spread at $N=16$ (grid-evaluated; Table~\ref{tab:eta}).  The $14$ have gaps $0.1$--$1.6\%$ (standard decoding) and $9.9$--$24\%$ (extended; Tables~\ref{tab:lb}, \ref{tab:witness}).  The four extended-decoding witnesses at $N=32$, $g=0.1$ are loose: $\Om_{\rm hi}=1.5$--$1.8\times10^{-5}$ is $143$--$1466\times$ their $\Omver$, yet they are valid learning inputs under A1/A2.  The tapers' verified bounds (Table~\ref{tab:app-tapers}) do not certify them feasible at $N=16$ ($s'^{\rm hi}_D\ge2.9\times10^{-3}$; their grid-evaluated $s'_D$, a floating-point lower bound on $s'_D(I)$, also exceeds $\dfar$; $\Om_{\rm hi}=5.9\times10^{-3}$--$1.2\times10^{-2}$ at $B=4$, witness $3.193\times10^{-3}$) but certify them feasible at $N=32$, $B\le8$ and for the $B=16$ Chebyshev taper (at $B\le8$, $\Om_{\rm hi}\le3.8\times10^{-4}$ and $q_{\min}^{\rm lo}$ at or above the LP witnesses').  At $\eta\ge0.94$ no feasible window was found, a search failure, not a proof; there the truncation bound of Theorem~\ref{thm:main-cert}(iii), a \emph{grid-evaluated expression}, gives $6.1\times10^{-4}$ for tuned Chebyshev at $\eta=1.25$ (full interval: $0.975$).

\paragraph{Q2. Effect of decoding on training.}
A fully visible \emph{student} QBM is trained from $\theta=0$ by projected gradient descent with \emph{expected gradients} (exact expectations under each sampler, no shot noise) on data from random \emph{teacher} QBMs.  At the finer resolution, standard decoding produces a persistent loss gap in the tested runs, while extended decoding with the tested smooth windows matches the exact-Gibbs baseline (Table~\ref{tab:learn}).  The teachers are a classical $6$-qubit Ising ring with fields and a $4$-qubit TFIM ($m=12$, $10$ seeds); the student uses $R=1$, $400$ steps of tuned size and a tight enclosure ($1.25\times$ the teacher's spectral range).  With extended decoding every tested smooth window reaches the exact-state loss to three digits at both resolutions within the $400$-step horizon, which does not determine the eventual loss floor; the rectangular window fails.  With standard decoding the Ising loss stalls $5.9$--$189\times$ above exact at $\eta=0.625$ ($1.1$--$11\times$ for TFIM) but matches it at $\eta=1.25$.

\begin{table}[t]\centering\small\setlength{\tabcolsep}{3pt}
\caption{\textbf{Design selection by certified cost.} Minimum certified expected ideal evolution cost among tested designs and searched integer budgets for Q3 ($\delta_{\rm p}=0.05$). The final column is the maximum averaged-iterate loss over five teachers. Costs exclude one-off classical verification; budgets, verification times and comparison ratios are in Appendix~\ref{app:design}.}
\label{tab:design}
\begin{tabular}{@{}l l r r@{}}
\toprule
$\varepsilon$ & design ($N$, $B_c$, window) & cost & max.\ loss\\
\midrule
0.1 & 16, 8, LP witness & 6.4e5 & 5.9e-4\\
0.03 & 32, 8, Kaiser$+$ramp & 1.2e7 & 5.3e-5\\
0.01 & 32, 8, Kaiser$+$ramp & 1.2e8 & 7.8e-6\\
0.001 & 32, 8, LP witness & 1.3e10 & 9.3e-8\\
\bottomrule
\end{tabular}

\end{table}

\paragraph{Q3. Certified learning and resource costs.}
We run the full chain, select designs by certified cost and test shifted enclosures.  Figure~\ref{fig:learning-overview} shows the learning curves for the certified four-qubit experiment: training matches exact-Gibbs loss and the expected ideal evolution cost is $0.956$--$0.972\times$ the resource bound, but the loss bound is conservative.  \emph{Full chain} (Tables~\ref{tab:fullchain}--\ref{tab:fullchainres}): the verified witness \texttt{W-N16-B4-B-witness} ($\Om_{\rm hi}=3.193\times10^{-3}$, $q_{\min}^{\rm lo}=0.8377$), the provable box $|E|\le12$ ($\beta=1/6$), the theorem's step and projective measurements of the $4$-qubit TFIM teacher give averaged-iterate losses $2.8\times10^{-5}$ (expected gradients; exact states $2.9\times10^{-5}$) and $5.1\times10^{-5}$ ($S=1000$; maximum $5.9\times10^{-5}$).  Theorem~\ref{thm:main-learning} bounds them by $0.0124$ in expectation and $0.0254$ with probability $0.95$ ($210\times$ and $430\times$ the maximum; settings of sizes $|k|=8,4$, so $\sum_k|k|^2=80$; coordinate-wise: $0.651$, $1.1\times10^4\times$).  With one shot realisation per teacher these runs illustrate the theorem; they do not test its probability level.  The expectation bound splits into optimisation $0.005$, bias $0.0064$ and shot noise $0.001$.  The $5\%$ agreement therefore shows that the cost of running the prescribed budget is tightly bounded, not that this budget is close to the least needed for the observed loss.  

\emph{Design selection} (Table~\ref{tab:design}) picks $N=16$ with the enclosure padded to $B_c=8$ at loose targets, a verified $N=32$ Kaiser$+$ramp taper at $\varepsilon=0.03$--$0.01$ and the $N=32$ LP witness at $\varepsilon=0.001$.  The fixed design is infeasible below $\varepsilon=0.00639$; runs of the chosen designs end $2$--$4$ orders below $\varepsilon$, with expected ideal evolution cost $0.95$--$0.97\times$ the certified cost.  Against the coordinate-wise Corollary~\ref{cor:app-resources}, the sufficient budgets shrink by $2\times10^3$--$4\times10^4$ from the theorem (HP, $\varepsilon=0.1$--$0.02$; Table~\ref{tab:app-design}), $7.4\times$ from the exact acceptance floor and $1.0$--$4.6\times$ from the design choice; these factors compare sufficient bounds, not observed run times.  The optimised witness matters most where tapers give no usable certificate: at $N=16$ none is certified feasible, and below the fixed design's floor the strictest targets ($\varepsilon\le0.002$) select the $N=32$ LP witness for its smaller $\Om_{\rm hi}$; elsewhere certified tapers are within about $20\%$ in cost.  Certified costs depend on both the window and how tightly its quantities were enclosed (cell counts differ between candidates), so the selection does not show that a chosen window is intrinsically better.  \emph{Shifted enclosures} (Table~\ref{tab:app-shift}; Ising, $\beta=2/3$, box, verified \texttt{W-N32-B16-B-cheb}) reduce expected ideal evolution cost $149\times$ relative to the fixed-box baseline at the same losses to the displayed precision (a gain over that reference choice, not over other samplers).  In the TFIM full chain they need $3.2\times$ fewer attempts.

\section{Conclusion}\label{sec:concl}
The log spread of a QPE sampler's energy distortion links window design to QBM learning guarantees. Autocorrelation-based optimisation and interval verification supply the distortion and throughput bounds needed to control training loss and expected ideal evolution cost. Extended decoding reduces a boundary obstruction to these certificates, and parameter-dependent enclosures can improve acceptance without assuming knowledge of the exact spectrum. The experiments demonstrate the resulting guarantees on small systems and show that conventional smooth windows remain competitive in training loss.

\paragraph{Limitations.}
Only $14$ of the $18$ certified-feasible LP witnesses have a certified near-optimality gap; the truncated results and the LP and task-aware windows at $B\ge12$ use grid evaluations. The guarantees assume correct interval arithmetic and spectral enclosures valid throughout training. They concern averaged or best iterates and the training objective, not last-iterate performance or generalisation. Loss bounds remain conservative, and design selection is restricted to the tested candidates and searched budgets, with cost gains of $1.0$--$4.6\times$ over the fixed design. Shifting an enclosure preserves its width, so it improves acceptance rather than energy resolution. Acceptance can still be exponentially small at low temperature. The simulations assume known data expectations and exclude window preparation, compilation and hardware noise; no quantum advantage is established. Verification cost grows with $N$ and with the requested precision (a sufficient cell count scales as $1/\varepsilon_{\log}$ with a prefactor that grows with $N$ and $B$, Lemma~\ref{lem:app-enclosure-window}(iv)); our certificates cover $N\le32$, $B\le16$ ($2^{20}$--$2^{25}$ cells, up to $38$\,min per window), each reusable for every problem with the same $(N,g,B,\text{rule})$.

\paragraph{Open problems.}
The following questions are left open by this work.
\begin{itemize}
\item \emph{The two-sided boundary floor.} Prove Conjecture~\ref{conj:app-floor}: under standard decoding with $a\ge\frac12$, every far-leakage-feasible window has $\Om_{\rm A}\ge\log(2-\dfar)$ up to terms exponentially small in $B$. Proposition~\ref{prop:main-floor} covers only kernels with at least half their mass below the first accepted bin, and the LP optimiser lies outside that class.
\item \emph{Asymptotics and feasibility of optimal windows.} Characterise the constrained optimum $\Om^*(N,g,B)$ as $N\to\infty$ at fixed $\eta$, in the spirit of the concentration theory of DPSS \citep{Slepian1978}, and decide whether the full-interval objective is infeasible for $\eta\ge0.94$, where our search found no feasible window.
\item \emph{Scalable certification.} Our verified bounds enumerate cells, and their cost grows with $N$, $B$ and the requested precision. Certificates whose size grows slowly with $N$, for example algebraic (sum-of-squares) certificates that exploit the trigonometric-polynomial structure of the kernel, would extend the guarantees beyond $N=32$.
\item \emph{Other samplers.} Extend the distortion and log-spread analysis to samplers whose output is not an exact energy reweighting of the Gibbs state: inputs other than the maximally mixed state (Remark~\ref{rem:app-mixed-input}); coherent QPE with amplitude amplification, which could ease the small acceptance at low temperature; quantum Metropolis \citep{Temme2011}; and Lindbladian dynamics \citep{Kastoryano2016,Chen2023}.
\item \emph{Sharper learning theory.} Our bias term is an upper bound. Open directions are last-iterate bounds that use the curvature of the relative-entropy objective where it is strongly convex; QBMs with hidden units, whose objective is non-convex; and lower bounds on the learning error that a given distortion must cause.
\item \emph{End-to-end resources.} Combine the certified evolution cost with the costs of window preparation \citep{Patel2026,Kristjuhan2026}, Hamiltonian simulation \citep{LowChuang2019,Childs2021} and hardware noise, and with finite-sample estimates of the data expectations, which our simulations assume known; such a model is what a comparison with classical training would require.
\end{itemize}

\section*{AI use statement}\label{sec:aiuse}
Generative AI tools, including Anthropic's Claude and OpenAI Codex, were used to assist with code development and debugging, as well as manuscript editing, grammar, and language refinement. All scientific claims, mathematical results, and experimental findings were reviewed and validated by the author, who takes full responsibility for the final content.

\clearpage
\appendix
\setcounter{theorem}{0}
\renewcommand{\thetheorem}{\Alph{section}.\arabic{theorem}}
\renewcommand{\theHtheorem}{\Alph{section}.\arabic{theorem}}
\renewcommand{\theequation}{\Alph{section}.\arabic{equation}}
\renewcommand{\theHequation}{\Alph{section}.\arabic{equation}}
\setcounter{equation}{0}

\section{Theory: full statements and proofs}\label{app:theory}
\subsection*{Notation used in the main text}
Table~\ref{tab:notation} lists every symbol and term of the main text and associated appendix results, with definition locations; notation is consistent across the paper.  Windows carry one of three certification labels (Section~\ref{sec:verify}; Remark~\ref{rem:app-grid}(c)): \emph{verified bounds} ($\Om_{\rm hi}$ and $q_{\min}^{\rm lo}$ hold on all of $I$), \emph{certified feasible} (the enclosure also proves the throughput and leakage constraints) and \emph{certified near-optimal} (in addition $\Om_{\rm hi}\le1.25\,\Omver$; \emph{loose} otherwise); every other value is \emph{grid-evaluated}.
{\small
\begin{longtable}{@{}>{\raggedright\arraybackslash}p{0.21\textwidth}>{\raggedright\arraybackslash}p{0.57\textwidth}>{\raggedright\arraybackslash}p{0.16\textwidth}@{}}
\caption{Notation of the main text, in reading order.}\label{tab:notation}\\
\toprule
symbol / term & meaning & defined in\\
\midrule
\endfirsthead
\toprule
symbol / term & meaning & defined in\\
\midrule
\endhead
\bottomrule
\endfoot
QBM, QPE, TFIM, DPSS & quantum Boltzmann machine; quantum phase estimation; transverse-field Ising model; discrete prolate spheroidal sequence & Sections~\ref{sec:intro}--\ref{sec:related}\\
teacher, student & random QBM that generates the data; QBM being trained & Section~\ref{sec:exp}\\
expected gradients & gradients computed from exact expectations under each sampler's accepted state (no shot noise) & Section~\ref{sec:exp}\\
LP, SDP & linear programme; semidefinite programme & Section~\ref{sec:verify}\\
SGD & stochastic gradient descent & Section~\ref{sec:related}\\
$n$, $d=2^n$ & number of qubits; Hilbert-space dimension & Section~\ref{sec:setup}; Thm.~\ref{thm:main-learning}\\
$H_\theta=\sum_\ell\theta_\ell A_\ell$, $m$, $A_\ell$ & model Hamiltonian; number of generators; Hermitian generators, $\|A_\ell\|_\infty\le1$ & Section~\ref{sec:setup}\\
$\theta$, $\Theta=[-R,R]^m$, $R$ & parameters; parameter box and its radius & Section~\ref{sec:setup}\\
$\beta$ & inverse temperature & Section~\ref{sec:setup}\\
$\rho_\theta$, $Z_\theta$ & model Gibbs state $e^{-\beta H_\theta}/Z_\theta$; partition function & Section~\ref{sec:setup}\\
$\sigma$ & data state (density matrix) & Section~\ref{sec:setup}\\
$\Loss(\theta)=S(\sigma\Vert\rho_\theta)$ & training loss, quantum relative entropy & Section~\ref{sec:setup}\\
$\langle A\rangle_\rho$ & expectation $\Tr[\rho A]$ & Eq.~\eqref{eq:grad}\\
$n_{\rm set}$ & number of measurement settings (commuting families of generators) & Section~\ref{sec:setup}\\
$\Dtr$ & trace distance $\frac12\|\rho-\rho'\|_1$ & Section~\ref{sec:setup}\\
enclosure $I=[\Emin,\Emax]$, $\Delta E$ & interval containing every spectrum of the family; its width & Section~\ref{sec:setup}\\
provable box; $\|\theta\|_a$, $a_\ell$ & enclosure $|E|\le mR$; weighted norm $\|\theta\|_a=\sum_\ell a_\ell|\theta_\ell|$ with $a_\ell=\|A_\ell\|_\infty$, $\spec H_\theta\subseteq[-\|\theta\|_a,\|\theta\|_a]$; both valid without assumptions & Section~\ref{sec:setup}\\
$g$, guard band & guard fraction; unused phase band of relative width $g$ at each end & Section~\ref{sec:setup}\\
$\phi(E)$, $U$ & phase map; unitary $e^{2\pi i\phi(H_\theta)}$ on which QPE runs & Section~\ref{sec:setup}\\
$N$, $\log_2N$ & number of QPE outcomes (bins); number of control qubits & Section~\ref{sec:setup}\\
window $f$, $f_t$; $\rho_c$ & pure control state $\sum_tf_t\ket t$ and its amplitudes; general (mixed) control state & Section~\ref{sec:setup}\\
taper; Kaiser, Dolph--Chebyshev, DPSS & smooth window; one-parameter conventional taper families & Section~\ref{sec:setup}\\
$K_f(j\mid E)$, $K_{\rho_c}$, $v_j$ & kernel: probability of outcome $j$ for an eigenstate of energy $E$ & Eq.~\eqref{eq:kernel}\\
$j$, bin, $\Et_j$, $h$ & QPE outcome; decoded energy; bin width & Section~\ref{sec:setup}\\
$\eta=\beta h$, $B=\beta\Delta E$ & temperature per bin; thermal range & Section~\ref{sec:setup}\\
attempt; $\cP$, $b_j$, $\Eref$ & one QPE run with Boltzmann acceptance; accepted set; acceptance probabilities; reference energy & Section~\ref{sec:setup}\\
Rule A / rule B; $\jlo$, $m_{\rm ext}$ & standard (guard-band) and extended decoding; lowest accepted bin and extension (in bins) of rule B & Section~\ref{sec:setup}\\
$\rhot_\theta$ ($\rhot$), $W(E)$, $\Pi_a$, $E_a$ & accepted state; accepted weight; eigenprojectors and eigenvalues & Eq.~\eqref{eq:intro-state}\\
$q(E)$, distortion & energy-dependent reweighting factor, $W(E)=e^{-\beta(E-\Emin)}q(E)$ & Eq.~\eqref{eq:q}\\
gauge & freedom to rescale $q$ by a constant (e.g.\ by moving $\Eref$) without changing $\rhot$ & Section~\ref{sec:setup}\\
$\Om(\rho_c;G)$, $\osc$ & log spread $\osc_G\log q=\sup_G\log q-\inf_G\log q$ (osc $=$ oscillation, $\sup-\inf$) & Section~\ref{sec:setup}\\
$\spec H$ & set of eigenvalues of $H$ & Section~\ref{sec:setup}\\
relative throughput & $q(E)$ read as the acceptance of an eigenstate of energy $E$ relative to the ideal sampler's & Section~\ref{sec:setup}\\
$q_{\min}(G)$ & relative throughput floor $\inf_Gq$ & Section~\ref{sec:setup}\\
$p_\acc$, $p_\id$ & acceptance probability per attempt; acceptance of the ideal sampler & Section~\ref{sec:setup}\\
$q^{\far}_D$, $D$, $s'_D$, $\dfar$ & far part of $q$ (bins decoding $>D$ bins below $E$); far-leakage share; tolerance & Eq.~\eqref{eq:far}\\
leakage-feasible & window satisfying \eqref{eq:far}; certified design feasibility also requires the throughput floor & Section~\ref{sec:setup}\\
$G=\{E_i\}$, $q_i$, $q^{\far}_i$, $M_i$, $M^{\far}_i$ & design grid; grid values of $q$, $q^{\far}_D$; their matrices & Section~\ref{sec:setup}\\
grid-evaluated & computed on a finite grid; a lower bound for $\Om$, not an upper bound or a feasibility proof & Section~\ref{sec:setup}\\
$\tau$, $\tau(N-1)$ & evolution-time unit; ideal evolution time of one attempt & Section~\ref{sec:setup}\\
$H$, $\rho_\beta$ & a Hamiltonian with spectrum in $I$; its Gibbs state & Thm.~\ref{thm:main-transfer}\\
$r_{\rho_c}(d)$, $r(d)$ & autocorrelation of the control state at lag $d$ & Thm.~\ref{thm:main-transfer}\\
$\vartheta(E)$, $\widehat b_d$ & $2\pi\phi(E)$; Fourier coefficients of the acceptance probabilities & Lemma~\ref{lem:app-fourier}\\
$\Om^*$, $q_{\min}$ (in Thm.~\ref{thm:main-learning}) & known upper bound on $\Om(\rho_c;I)$; known lower bound on $\inf_Iq$ & Thm.~\ref{thm:main-learning}\\
$S$ & accepted samples per measurement setting & Thm.~\ref{thm:main-learning}\\
$k$, $|k|$ & a measurement setting; its number of generators & Thm.~\ref{thm:main-learning}, Section~\ref{sec:exp}\\
$T$, $\theta_t$, $\bar\theta_T$, $\delta_{\rm p}$ & number of steps; iterates; averaged iterate; failure probability & Thm.~\ref{thm:main-learning}\\
$B_\Theta$ & thermal range of the family, $\beta(\sup_\Theta\lambda_{\max}(H_\theta)-\inf_\Theta\lambda_{\min}(H_\theta))\le2\beta Rm$ & Thm.~\ref{thm:main-learning}\\
$c_{T,\delta}$ & factor of the high-probability shot term, $1+2\sqrt{\log(2/\delta)/T}+2\log(2/\delta)/T$ & Thm.~\ref{thm:main-learning}\\
$\E\,\mathcal T_{\rm tot}$ & expected total evolution time of training & Thm.~\ref{thm:main-learning}\\
expected ideal evolution cost & trajectory-evaluated expected Hamiltonian-evolution time, $\tau(N-1)$ per attempt & Section~\ref{sec:setup}\\
$p_\id^{\rm floor}$ & $\inf_\Theta p_\id\ge e^{-\beta(\sup_\Theta\Tr H_\theta/d-\Emin)}$ (Jensen floor; $=e^{-\beta Rm}$ for traceless generators on the box, attained at $\theta=0$) & Thm.~\ref{thm:main-learning}\\
$\varepsilon$, $\varepsilon'$ & target accuracy (excess training loss); $\varepsilon-2B_\Theta\tanh(\Om^*/4)$ & Section~\ref{sec:theory}\\
$I_t$, $\Delta E$ & shifted enclosure $[-\|\theta_t\|_a,-\|\theta_t\|_a+\Delta E]$ at iterate $t$; its fixed width, $\ge2\sup_\Theta\|\theta\|_a$ & Section~\ref{sec:theory}\\
$E_0$, $E_0^+$ & ground energy; any upper bound on it & Thm.~\ref{thm:main-cert}(iii)\\
$x$, $p_x(\vartheta)$, $R_{\rm LP}$, $q_{\rm floor}$ & LP variables (autocorrelation); positivity polynomial; LP objective; throughput floor & Eq.~\eqref{eq:lp}\\
witness & pure window obtained from the LP solution by spectral factorisation & Section~\ref{sec:verify}\\
$\lambda_i,\mu_i,\xi_i,\nu$ & dual multipliers of \eqref{eq:lp} & Section~\ref{sec:verify}\\
$\varrho$ & dual residual & Thm.~\ref{thm:main-cert}\\
$\Omver$ & interval-verified lower bound on the optimal log spread (valid for every feasible window) & Thm.~\ref{thm:main-cert}(ii)\\
$\Om_{\rm hi}$, $q_{\min}^{\rm lo}$, $s'^{\rm hi}_D$ & verified upper bound on $\Om(f;I)$; lower bound on $\inf_Iq$; upper bound on $s'_D(I)$ & Thm.~\ref{thm:main-cert}(ii)\\
verified bounds; certified feasible; certified near-optimal; loose; certified bound or cost & $\Om_{\rm hi}$, $q_{\min}^{\rm lo}$ valid on all of $I$; in addition $q_{\min}(I)\ge q_{\rm floor}$ and $s'_D(I)\le\dfar$ proved; in addition $\Om_{\rm hi}\le1.25\,\Omver$; certified feasible but not near-optimal; a bound computed from verified inputs & Section~\ref{sec:verify}\\
interval checker, arb path; M1, A1, A2 & the two verification programs and their assumptions & Section~\ref{sec:verify}, Table~\ref{tab:status}\\
$c$, $\cS_c$, $q^S_{\min}$, $\Om_S$, $W_{\rm cap}$ & truncation margin; truncated energy range; $q_{\min}$ and $\Om$ on it; cap on the accepted weight above it & Thm.~\ref{thm:main-cert}(iii)\\
grid-evaluated expression & a valid bound evaluated with grid values; not a rigorous number & Thm.~\ref{thm:main-cert}(iii)\\
$\dfar'$ & stricter far-leakage tolerance used when re-solving for a witness & Section~\ref{sec:verify}\\
$\epsilon$ & size of a kernel floor (robustness; distinct from the target accuracy $\varepsilon$) & Section~\ref{sec:leak}, Prop.~\ref{prop:app-universal}\\
$a$, $\epsilon_+$, $\Om_{\rm A}$ & offset of the first accepted bin; wrap-around correction; $\Om(\rho_c;I)$ under rule A & Section~\ref{sec:floor}, Prop.~\ref{prop:main-floor}\\
task-aware; $+$ramp & best feasible window found by optimisation (or the LP witness); taper with a linear phase ramp & Section~\ref{sec:exp}\\
\texttt{W-N$N$-B$B$-\allowbreak$\langle$rule$\rangle$-\allowbreak$\langle$name$\rangle$} & identifier of a stored window & Section~\ref{sec:exp}\\
tight enclosure & enclosure $1.25\times$ the teacher's spectral range (an oracle assumption) & Section~\ref{sec:exp}\\
$B_c$; HP & thermal range of a candidate design ($\ge B_\Theta$; $B_c>B_\Theta$ pads the enclosure upward); high-probability version of the bound & Table~\ref{tab:design}\\
full chain & training run with a verified window, the provable box and the theorem's step size & Section~\ref{sec:exp}\\
(approx.)\ equiripple & window whose sidelobes all have (approximately) equal height & Table~\ref{tab:status}\\
$c_{\rm lr}$, $\theta^\star$ & step-size constant; teacher parameters & Appendix~\ref{app:exp}\\
\end{longtable}
}

\providecommand{\Emin}{E_{\min}}
\providecommand{\Emax}{E_{\max}}
\providecommand{\Eref}{E_{\mathrm{ref}}}
\providecommand{\Pacc}{\mathcal P}
\providecommand{\R}{\mathbb R}
\providecommand{\C}{\mathbb C}
\providecommand{\Z}{\mathbb Z}
\providecommand{\Id}{\mathbf 1}
\providecommand{\norm}[1]{\lVert #1\rVert}
\providecommand{\abs}[1]{\lvert #1\rvert}
\providecommand{\inner}[2]{\langle #1,#2\rangle}
\providecommand{\Proj}{\Pi_\Theta}
\providecommand{\Ls}{L_{\mathrm s}}
\providecommand{\pid}{p_{\mathrm{id}}}
\providecommand{\pacc}{p_{\mathrm{acc}}}
\providecommand{\eb}{\varepsilon_{\mathrm{bias}}}
\providecommand{\es}{\varepsilon_{\mathrm{shot}}}
\providecommand{\Pgrid}{\mathcal G}

\subsection*{Notation and standing conventions}

Throughout, $H$ is a Hamiltonian on $\C^d$ ($d=2^n$ for $n$ qubits) with spectral
decomposition $H=\sum_a E_a\Pi_a$ into \emph{distinct} eigenvalues $E_a$ and
orthogonal eigenprojectors $\Pi_a$ ($\sum_a\Pi_a=\Id$, $\Tr\Pi_a\ge1$).  The
Gibbs state is $\rho_\beta=e^{-\beta H}/Z$, $Z=\Tr e^{-\beta H}$, and
$p_a=\Tr\Pi_a\,e^{-\beta E_a}/Z$ is the Gibbs weight of the $a$-th eigenspace.
A spectral \emph{enclosure} $I=[\Emin,\Emax]\supseteq\spec H$ is known,
$\Delta E=\Emax-\Emin$, $B=\beta\Delta E$.  With a guard fraction
$g\in(0,\tfrac12)$ and $N$ (a power of two) control-register states, the phase map, the bin
width and the temperature per bin are
\[
\phi(E)=g+(1-2g)\frac{E-\Emin}{\Delta E},\qquad
h=\frac{\Delta E}{N(1-2g)},\qquad \eta=\beta h ,
\]
and the \emph{bin position} of an energy is $x(E)=N\phi(E)=gN+(E-\Emin)/h$.
Bin $j\in\{0,\dots,N-1\}$ decodes to $\widetilde E_j=\Emin+h(j-gN)$, so that
$\widetilde E_j-E=h\,(j-x(E))$.  An \emph{accepted set} $\Pacc\subseteq\{0,\dots,N-1\}$
and a \emph{reference energy} $\Eref\le\min_{j\in\Pacc}\widetilde E_j$ define the
acceptance probabilities $b_j=e^{-\beta(\widetilde E_j-\Eref)}\in(0,1]$ for
$j\in\Pacc$ and $b_j=0$ otherwise.  The two decoding models used in the paper
are
\begin{itemize}
\item \textbf{Rule A} (standard decoding): $\Pacc=\{j:\ gN\le j\le N-gN\}$, i.e.\
$j_{\rm lo}=\lceil gN\rceil$, $j_{\rm hi}=\lfloor N-gN\rfloor=N-j_{\rm lo}$, and
$\Eref=\Emin$;
\item \textbf{Rule B} (extended decoding with extension $m_{\rm ext}\ge0$ bins; $m_{\rm ext}$ is unrelated to the number $m$ of generators):
$\Pacc=\{j_{\rm lo},\dots,N-1\}$ with $j_{\rm lo}=\max(1,\lceil gN\rceil-m_{\rm ext})$ and
$\Eref=\widetilde E_{j_{\rm lo}}$.
\end{itemize}
We write $\zeta:=-\beta(\Emin-\Eref)$ for the \emph{gauge exponent}
($\zeta=0$ under rule A, $\zeta=-\eta(gN-j_{\rm lo})$ under rule B); this is the
quantity called \texttt{gauge} in the code.  For a control state $\rho_c$ on
$\C^N$ we write $\vartheta(E)=2\pi\phi(E)$, $\vartheta_j=2\pi j/N$ and
$v_j(E)\in\C^N$, $v_j(E)_t=N^{-1/2}e^{-2\pi i t(\phi(E)-j/N)}$.

\subsection{Model lemma: the accepted state for an arbitrary Hamiltonian}

\begin{lemma}[Kernel and accepted state]\label{lem:app-model}
Let $U=e^{2\pi i\phi(H)}=\sum_a e^{2\pi i\phi(E_a)}\Pi_a$ and let the QPE circuit
act on control $\otimes$ system as
$U_{\rm QPE}=(F^\dagger\otimes\Id)\sum_{t=0}^{N-1}\ket t\bra t\otimes U^t$, where
$F$ is the quantum Fourier transform, $F\ket t=N^{-1/2}\sum_j e^{2\pi ijt/N}\ket j$.
Prepare the control register in $\rho_c$ and the system in the maximally mixed
state $\Id/d$, apply $U_{\rm QPE}$, measure the control register in the
computational basis (outcome $j$), and accept with probability $b_j$;
on rejection the whole attempt is repeated independently.  Then:
\begin{enumerate}
\item[(i)] $U_{\rm QPE}=\sum_a V_a\otimes\Pi_a$ with unitaries
$V_a=F^\dagger D_a$, $D_a=\sum_t e^{2\pi it\phi(E_a)}\ket t\bra t$, and for every
eigenvalue $E$ the outcome distribution conditioned on an eigenstate of energy
$E$ is the \emph{kernel}
\begin{equation}
K_{\rho_c}(j\mid E)=\bra{v_j(E)}\rho_c\ket{v_j(E)},\qquad \sum_jK_{\rho_c}(j\mid E)=1 .
\label{eq:app-kernel}
\end{equation}
For a pure control state $\rho_c=\ket f\bra f$,
\[
K_f(j\mid E)=\abs{a_f(j\mid E)}^2,\qquad a_f(j\mid E)=N^{-1/2}\sum_tf_te^{2\pi it(\phi(E)-j/N)} .
\]
\item[(ii)] The probability of acceptance per attempt and the accepted (conditional)
system state are, with $W(E):=\sum_{j\in\Pacc}K_{\rho_c}(j\mid E)\,b_j$,
\begin{equation}
\pacc=\frac1d\sum_aW(E_a)\Tr\Pi_a,\qquad
\widetilde\rho=\frac{\sum_aW(E_a)\,\Pi_a}{\sum_aW(E_a)\Tr\Pi_a}.
\label{eq:app-accepted}
\end{equation}
No commutation assumption on $H$ is used; the accepted state is diagonal in the
energy eigenbasis for every $H$.
\end{enumerate}
\end{lemma}

\begin{proof}
(i) $\sum_t\ket t\bra t\otimes U^t=\sum_t\ket t\bra t\otimes\sum_ae^{2\pi it\phi(E_a)}\Pi_a
=\sum_aD_a\otimes\Pi_a$, and $(F^\dagger\otimes\Id)\sum_aD_a\otimes\Pi_a=\sum_aV_a\otimes\Pi_a$.
Given an eigenstate $\ket\psi$ with $H\ket\psi=E_a\ket\psi$, the joint state after
the circuit is $V_a\rho_cV_a^\dagger\otimes\ket\psi\bra\psi$ and the outcome
probability is $\bra jV_a\rho_cV_a^\dagger\ket j=\bra{v_j}\rho_c\ket{v_j}$ with
$v_j=V_a^\dagger\ket j=D_a^\dagger F\ket j$, whose components are
$(D_a^\dagger F\ket j)_t=e^{-2\pi it\phi(E_a)}N^{-1/2}e^{2\pi itj/N}=v_j(E_a)_t$.
Normalisation follows because $\{V_a^\dagger\ket j\}_j$ is an orthonormal basis.
For pure $\rho_c=\ket f\bra f$, $\bra{v_j}f\rangle=N^{-1/2}\sum_tf_te^{2\pi it(\phi(E)-j/N)}=a_f(j\mid E)$.

(ii) With the maximally mixed input,
\[
U_{\rm QPE}\Big(\rho_c\otimes\frac{\Id}{d}\Big)U_{\rm QPE}^\dagger
=\frac1d\sum_{a,a'}V_a\rho_cV_{a'}^\dagger\otimes\Pi_a\Pi_{a'}
=\frac1d\sum_aV_a\rho_cV_a^\dagger\otimes\Pi_a ,
\]
because $\Pi_a\Pi_{a'}=\delta_{aa'}\Pi_a$.  Measuring $j$ leaves the system in the
unnormalised state
\[
\frac1d\sum_a\bra jV_a\rho_cV_a^\dagger\ket j\,\Pi_a=\frac1d\sum_aK_{\rho_c}(j\mid E_a)\Pi_a .
\]
Accepting with probability $b_j$ and summing over $j$ gives the unnormalised
accepted state
\[
\frac1d\sum_j b_j\sum_aK_{\rho_c}(j\mid E_a)\Pi_a=\frac1d\sum_aW(E_a)\Pi_a,
\]
whose trace is $\pacc$.  Since attempts are independent, the state conditioned on
acceptance is the normalisation of this operator, which is \eqref{eq:app-accepted}.
\end{proof}

\begin{remark}[Why the maximally mixed input matters]\label{rem:app-mixed-input}
For a general input $\omega$ the cross terms $\Pi_a\omega\Pi_{a'}$ with $a\neq a'$
survive and the post-measurement state is not diagonal in the energy basis;
the exact product form \eqref{eq:app-accepted} is a property of the maximally mixed
input.  An input $\omega$ commuting with $H$ removes the cross terms, but the accepted state is then
proportional to $\sum_aW(E_a)\Pi_a\omega\Pi_a$, which is diagonal in the energy basis and coincides with
\eqref{eq:app-accepted} only if $\Pi_a\omega\Pi_a=c\,\Pi_a$ with $c$ independent of $a$, i.e.\ only if
$\omega=I/d$; any other commuting input reweights the eigenspaces.  For noncommuting $H$ the formula
was also verified by full statevector simulation (correctness gates of the experimental appendix).
In practice the maximally mixed input can be realised by a uniformly random computational-basis state, or as the marginal of a pure state of the system and an ancilla. For a marginal $\omega$ one has $\|\omega-I/d\|_2^2=\Tr\omega^2-1/d$, so its purity measures the departure from the input assumed here; exact Haar statistics of such interval-marginal purities in multipartite systems are derived in \citep{Mirsohi2026haar}.
\end{remark}

\begin{definition}[Distortion $q$, absolute-throughput convention, gauge]\label{def:app-q}
The \emph{distortion} of the primitive is the ratio of the accepted weight to
the $\Emin$-referenced ideal Boltzmann weight,
\begin{equation}
q(E):=\frac{W(E)}{e^{-\beta(E-\Emin)}}
=e^{\zeta}\sum_{j\in\Pacc}K_{\rho_c}(j\mid E)\,e^{\beta(E-\widetilde E_j)}
=e^{\zeta}\sum_{j\in\Pacc}K_{\rho_c}(j\mid E)\,e^{-\eta\,(j-x(E))}.
\label{eq:app-q}
\end{equation}
The \emph{log spread} on a set $J$ is $\Omega(\rho_c;J)=\sup_J\log q-\inf_J\log q$
and the \emph{worst-case relative throughput} is $q_{\min}(J)=\inf_Jq$.
\end{definition}

\begin{lemma}[Gauge invariance and the acceptance identity]\label{lem:app-gauge}
\begin{enumerate}
\item[(i)] The accepted state is
\[
\widetilde\rho=\frac{\sum_ae^{-\beta E_a}q(E_a)\,\Pi_a}{\sum_ae^{-\beta E_a}q(E_a)\Tr\Pi_a};
\]
hence $\widetilde\rho$, $\Omega$ and every ratio $q(E)/q(E')$ are invariant under
$q\mapsto\varsigma q$, $\varsigma>0$, while $\pacc$ and $q_{\min}$ scale by $\varsigma$.
\item[(ii)] For a fixed accepted set, replacing $\Eref$ by $\Eref'$ (both
admissible, i.e.\ $\le\min_{\Pacc}\widetilde E_j$) multiplies every $b_j$, $W$, $q$
and $\pacc$ by $e^{\beta(\Eref'-\Eref)}$ and leaves $\widetilde\rho$ unchanged.
The same holds for a common shift $\widetilde E_j\mapsto\widetilde E_j+\Delta_0$ of all
decoded energies (factor $e^{-\beta\Delta_0}$).
\item[(iii)] (Acceptance identity.)  With $\pid:=\frac1d\Tr e^{-\beta(H-\Emin)}$
the acceptance probability of the ideal $\Emin$-referenced sampler,
\[
\pacc=\pid\;\E_p[q]:=\pid\sum_ap_a\,q(E_a)\ \ \ge\ \pid\,q_{\min}(\spec H)\ \ge\ \pid\,q_{\min}(I).
\]
\end{enumerate}
\end{lemma}
\begin{proof}
(i) Substitute $W(E)=e^{-\beta(E-\Emin)}q(E)$ into \eqref{eq:app-accepted}; the
common factor $e^{\beta\Emin}$ and any constant $\varsigma$ cancel in the normalisation.
(ii) $b_j\mapsto b_je^{\beta(\Eref'-\Eref)}$ is a constant rescaling of $W$;
apply (i).  (iii) $\pacc=\frac1d\sum_ae^{-\beta(E_a-\Emin)}q(E_a)\Tr\Pi_a
=\frac{Z e^{\beta\Emin}}d\sum_ap_aq(E_a)$ and $\pid=Ze^{\beta\Emin}/d$.
\end{proof}

\begin{remark}[Why the absolute-throughput convention]
Only the $E$-dependence of $q$ affects the state.  The normalisation in
\eqref{eq:app-q} fixes the gauge by comparing with the ideal sampler that
accepts an exact-energy eigenstate with probability $e^{-\beta(E-\Emin)}$: two
decoding models with different references are then compared at equal physical
acceptance per attempt (Lemma~\ref{lem:app-gauge}(iii)).  Under rule~A the factor
$e^{\zeta}$ equals one; under rule~B it equals $e^{-\eta(gN-j_{\rm lo})}$
(Proposition~\ref{prop:app-modelB}).
\end{remark}

\subsection{Trace-distance bound (Hilbert metric) and gradient bias}

\begin{theorem}[{Likelihood-ratio bound; \citep[Thm.~5.1]{CohenFausti2023}, self-contained proof}]\label{thm:app-trace}
Let $p$ be a probability distribution on a finite set and $\widetilde p_a=p_aq_a/\sum_bp_bq_b$
with $q_a\in[q_{\min},q_{\max}]$, $0<q_{\min}\le q_{\max}$, $r:=q_{\max}/q_{\min}$.
Then
\[
\Dtr(p,\widetilde p):=\tfrac12\sum_a\abs{p_a-\widetilde p_a}\ \le\ \frac{\sqrt r-1}{\sqrt r+1}=\tanh\Big(\frac{\log r}{4}\Big)\ \le\ \frac{\log r}{4},
\]
and the bound is attained: for every $r\ge1$ the two-point distribution
$p=(\tfrac{\sqrt r}{\sqrt r+1},\tfrac{1}{\sqrt r+1})$ with $q=(1,r)$ has
$\Dtr(p,\widetilde p)=(\sqrt r-1)/(\sqrt r+1)$.
Consequently, for the accepted state of Lemma~\ref{lem:app-model},
\[
\Dtr(\rho_\beta,\widetilde\rho)\ \le\ \tanh\big(\Omega(\rho_c;\spec H)/4\big)\ \le\ \tanh\big(\Omega(\rho_c;I)/4\big)
\qquad\text{for every enclosure } I\supseteq\spec H .
\]
\end{theorem}

\begin{proof}
Let $m=\sum_bp_bq_b\in[q_{\min},q_{\max}]$ and $A=\{a:\ q_a>m\}$, $P_A=\sum_{a\in A}p_a$.
Since $\sum_a(\widetilde p_a-p_a)=0$,
\[
\Dtr=\sum_{a\in A}(\widetilde p_a-p_a)=\frac1m\sum_{a\in A}p_a(q_a-m)=\frac1m\sum_{a\notin A}p_a(m-q_a).
\]
Bounding $q_a\le q_{\max}$ in the first sum and $q_a\ge q_{\min}$ in the second,
$\Dtr\le\frac1m\min\{P_A(q_{\max}-m),(1-P_A)(m-q_{\min})\}$.  For fixed $m$ the
minimum of two affine functions of $P_A$ is maximised where they are equal,
$P_A=(m-q_{\min})/(q_{\max}-q_{\min})$, giving
$\Dtr\le\frac{(m-q_{\min})(q_{\max}-m)}{m(q_{\max}-q_{\min})}$.  By homogeneity set
$q_{\min}=1$, $q_{\max}=r$; the function $m\mapsto(m-1)(r-m)/m=-m+(r+1)-r/m$ is
maximised at $m=\sqrt r$ with value $(\sqrt r-1)^2$, and
$(\sqrt r-1)^2/(r-1)=(\sqrt r-1)/(\sqrt r+1)$.  With $r=e^{\Omega}$,
$\tanh(\Omega/4)=(e^{\Omega/2}-1)/(e^{\Omega/2}+1)=(\sqrt r-1)/(\sqrt r+1)$, and
$\tanh u\le u$.  For the two-point example, $m=\sqrt r$ and
$\Dtr=\frac{1}{\sqrt r+1}\cdot\frac{r-\sqrt r}{\sqrt r}=\frac{\sqrt r-1}{\sqrt r+1}$.

For the last claim, $\rho_\beta=\sum_ap_a\Pi_a/\Tr\Pi_a$ and, by
Lemma~\ref{lem:app-gauge}(i), $\widetilde\rho=\sum_a\widetilde p_a\Pi_a/\Tr\Pi_a$ with
$\widetilde p_a\propto p_aq(E_a)$.  The two states commute and
$\rho_\beta-\widetilde\rho$ has eigenvalue $(p_a-\widetilde p_a)/\Tr\Pi_a$ with
multiplicity $\Tr\Pi_a$, so $\Dtr(\rho_\beta,\widetilde\rho)=\frac12\sum_a\abs{p_a-\widetilde p_a}$.
Apply the first part with $q_{\min}=\inf_{\spec H}q$, $q_{\max}=\sup_{\spec H}q$
and use monotonicity of $\tanh$ and $\spec H\subseteq I$.
\end{proof}

\begin{remark}[Hilbert projective metric; attribution]\label{rem:app-hilbert}
Since $\widetilde p_a/p_a\propto q(E_a)$, the log spread on the spectrum is the Hilbert projective
distance between the Gibbs and the sampler eigenspace distributions,
$\Omega(\rho_c;\spec H)=\log\max_a(\widetilde p_a/p_a)-\log\min_a(\widetilde p_a/p_a)=d_{\rm H}(p,\widetilde p)$.  The
first part of Theorem~\ref{thm:app-trace} is therefore the known sharp inequality
$\frac12\norm{\mu-\nu}_1\le\tanh(d_{\rm H}(\mu,\nu)/4)$ between total variation and the Hilbert metric
\citep[Prop.~7]{Reeb2011}, \citep[Theorem~5.1, Corollary~5.2.1 and Remark~15]{CohenFausti2023}, applied to the two commuting
states; an earlier, non-sharp bound of the same type appears in \citep[Lemma~1]{AtarZeitouni1997}.  The
proof above is included only to keep the appendix self-contained; no novelty is claimed for
the inequality.  What is specific to the sampler is the reduction of the state error to
$\Omega(\rho_c;\spec H)$ (Lemmas~\ref{lem:app-model} and~\ref{lem:app-gauge}).
\end{remark}

\begin{corollary}[Gradient bias]\label{cor:app-bias}
Let $H_\theta=\sum_{\ell=1}^m\theta_\ell A_\ell$ with Hermitian $A_\ell$, and
let $\widetilde\rho_\theta$ be the accepted state of the primitive run on
$H_\theta$ with log spread $\Omega_\theta:=\Omega(\rho_c;\spec H_\theta)$.  For
relative-entropy training (Theorem~\ref{thm:app-convex}) the exact gradient is
$\nabla_\ell L(\theta)=\beta(\Tr[\sigma A_\ell]-\Tr[\rho_\theta A_\ell])$ and the
oracle gradient $\widetilde\nabla_\ell L(\theta)=\beta(\Tr[\sigma A_\ell]-\Tr[\widetilde\rho_\theta A_\ell])$
satisfies
\[
\abs{\widetilde\nabla_\ell L(\theta)-\nabla_\ell L(\theta)}\ \le\ 2\beta\norm{A_\ell}_\infty\tanh(\Omega_\theta/4)\ \le\ 2\beta\norm{A_\ell}_\infty\tanh(\Omega(\rho_c;I)/4).
\]
\end{corollary}
\begin{proof}
$\abs{\Tr[(\widetilde\rho_\theta-\rho_\theta)A_\ell]}\le\norm{A_\ell}_\infty\norm{\widetilde\rho_\theta-\rho_\theta}_1
=2\norm{A_\ell}_\infty\Dtr(\rho_\theta,\widetilde\rho_\theta)$; apply Theorem~\ref{thm:app-trace}.
\end{proof}

\subsection{Learning theorem: relative-entropy training with a biased, finite-shot oracle}

\subsubsection{Convexity, gradient and smoothness}

\begin{theorem}[Structure of the relative-entropy loss]\label{thm:app-convex}
Let $A_1,\dots,A_m$ be Hermitian operators on $\C^d$, $H_\theta=\sum_\ell\theta_\ell A_\ell$,
$\rho_\theta=e^{-\beta H_\theta}/Z(\theta)$, and let $\sigma$ be any density
operator (the data state).  Define $L(\theta)=S(\sigma\,\|\,\rho_\theta)=\Tr[\sigma\log\sigma]-\Tr[\sigma\log\rho_\theta]$.
Then, for all $\theta\in\R^m$:
\begin{enumerate}
\item[(i)] $L(\theta)=\log Z(\theta)+\beta\sum_\ell\theta_\ell\Tr[\sigma A_\ell]-S(\sigma)$, with $S(\sigma)=-\Tr[\sigma\log\sigma]$;
\item[(ii)] $L$ is real-analytic and convex on $\R^m$;
\item[(iii)] $\nabla_\ell L(\theta)=\beta\big(\Tr[\sigma A_\ell]-\Tr[\rho_\theta A_\ell]\big)$;
\item[(iv)] the Hessian is $\beta^2$ times the Kubo--Mori--Bogoliubov (KMB) covariance matrix,
\[
\partial_k\partial_\ell L(\theta)=\beta^2C_{k\ell}(\theta),\qquad
C_{k\ell}=\int_0^1\Tr\big[\rho_\theta^{\,s}\,\bar A_k\,\rho_\theta^{\,1-s}\,\bar A_\ell\big]\,ds,\qquad
\bar A_\ell:=A_\ell-\Tr[\rho_\theta A_\ell]\,\Id ,
\]
and it satisfies $0\preceq\nabla^2L(\theta)\preceq\Ls\,\Id$ with
\begin{equation}
\Ls:=\beta^2\sum_{\ell=1}^m\norm{A_\ell}_\infty^2\qquad(\le\beta^2m\ \text{ if }\ \norm{A_\ell}_\infty\le1).
\label{eq:app-Ls}
\end{equation}
In particular $\nabla L$ is $\Ls$-Lipschitz on all of $\R^m$ and
$L(\theta')\le L(\theta)+\inner{\nabla L(\theta)}{\theta'-\theta}+\frac{\Ls}2\norm{\theta'-\theta}_2^2$.
\end{enumerate}
\end{theorem}

\begin{proof}
(i) $\log\rho_\theta=-\beta H_\theta-\log Z(\theta)\,\Id$, so
$-\Tr[\sigma\log\rho_\theta]=\beta\Tr[\sigma H_\theta]+\log Z(\theta)$.

(ii) The map $X\mapsto\log\Tr e^{X}$ on Hermitian matrices is convex: by the
Gibbs variational principle, for every density operator $\omega$,
$0\le S(\omega\|e^{X}/\Tr e^{X})=-S(\omega)-\Tr[\omega X]+\log\Tr e^{X}$ (Klein's
inequality), with equality at $\omega=e^X/\Tr e^X$; hence
$\log\Tr e^{X}=\max_\omega\{\Tr[\omega X]+S(\omega)\}$ is a supremum of affine
functions of $X$.  Composing with the affine map $\theta\mapsto-\beta H_\theta$
shows that $\log Z$ is convex; the remaining terms in (i) are affine.
Analyticity follows from that of the matrix exponential and of $\log$ on $(0,\infty)$.

(iii) By Duhamel's formula, $\partial_\ell e^{X(\theta)}=\int_0^1e^{sX}(\partial_\ell X)e^{(1-s)X}\,ds$,
so by cyclicity $\partial_\ell\Tr e^{-\beta H_\theta}=-\beta\Tr[A_\ell e^{-\beta H_\theta}]$
and $\partial_\ell\log Z=-\beta\Tr[\rho_\theta A_\ell]$.

(iv) Differentiating $\Tr[\rho_\theta A_\ell]=\Tr[A_\ell e^{-\beta H_\theta}]/Z$
once more with Duhamel's formula,
\[
\begin{aligned}
\partial_k\Tr[\rho_\theta A_\ell]
&=-\beta\int_0^1\Tr\Big[\frac{e^{-s\beta H_\theta}A_ke^{-(1-s)\beta H_\theta}}{Z}A_\ell\Big]\,ds
+\beta\Tr[\rho_\theta A_k]\Tr[\rho_\theta A_\ell]\\
&=-\beta\int_0^1\Tr[\rho_\theta^s\bar A_k\rho_\theta^{1-s}\bar A_\ell]\,ds ,
\end{aligned}
\]
where $e^{-s\beta H}e^{-(1-s)\beta H}/Z=\rho^s\rho^{1-s}$ and the centring
$\bar A$ absorbs the product of means because $\Tr[\rho^s\,\Id\,\rho^{1-s}\bar A_\ell]=\Tr[\rho\bar A_\ell]=0$.
Hence $\partial_k\partial_\ell L=-\beta\,\partial_k\Tr[\rho_\theta A_\ell]=\beta^2C_{k\ell}$.
Positive semidefiniteness of $C$ is convexity.  For the upper bound fix a unit
vector $u\in\R^m$ and set $X=\sum_\ell u_\ell\bar A_\ell$ (Hermitian,
$\Tr[\rho_\theta X]=0$).  In an eigenbasis of $\rho_\theta$ with eigenvalues
$\lambda_i>0$,
\[
u^{\!\top}Cu=\int_0^1\Tr[\rho^sX\rho^{1-s}X]\,ds=\sum_{i,j}\abs{X_{ij}}^2\int_0^1\lambda_i^s\lambda_j^{1-s}\,ds
=\sum_{i,j}\abs{X_{ij}}^2\,\mathrm{LM}(\lambda_i,\lambda_j),
\]
where $\mathrm{LM}(a,b)=(a-b)/(\log a-\log b)$ ($=a$ if $a=b$) is the logarithmic
mean.  Since $\mathrm{LM}(a,b)\le(a+b)/2$,
$u^{\!\top}Cu\le\sum_{i,j}\abs{X_{ij}}^2(\lambda_i+\lambda_j)/2=\Tr[\rho_\theta X^2]=\mathrm{Var}_{\rho_\theta}(Y)$
with $Y=\sum_\ell u_\ell A_\ell$; the KMB variance is bounded by the ordinary
variance.  Finally $\mathrm{Var}_\rho(Y)\le\Tr[\rho Y^2]\le\norm Y_\infty^2
\le\big(\sum_\ell\abs{u_\ell}\norm{A_\ell}_\infty\big)^2\le\sum_\ell\norm{A_\ell}_\infty^2$
by Cauchy--Schwarz.  The Lipschitz bound and the quadratic upper bound follow by
integrating the Hessian along segments.
\end{proof}

\begin{lemma}[Spectrum-agnostic enclosure]\label{lem:app-enclosure}
On the box $\Theta=[-R,R]^m$ one has $\spec H_\theta\subseteq I_{\rm box}:=[-R\sum_\ell\norm{A_\ell}_\infty,\,R\sum_\ell\norm{A_\ell}_\infty]$
for all $\theta\in\Theta$ ($=[-Rm,Rm]$ for $\norm{A_\ell}\le1$).  If moreover all
$A_\ell$ are traceless, the ground energy satisfies $E_0(\theta)\le0$ for every $\theta$.
\end{lemma}
\begin{proof}
$\norm{H_\theta}_\infty\le\sum_\ell\abs{\theta_\ell}\norm{A_\ell}_\infty$; and
$E_0(\theta)\le\Tr[H_\theta]/d=0$ for traceless generators.
\end{proof}

\subsubsection{Projected gradient descent with inexact gradients}

\begin{lemma}[Inexact projected gradient descent]\label{lem:app-pgd}
Let $\Theta\subset\R^m$ be closed and convex, $L:\R^m\to\R$ convex with
$\Ls$-Lipschitz gradient, $\theta^*\in\arg\min_\Theta L$ and $L^*=L(\theta^*)$.
Let $0<\gamma\le1/\Ls$ and
\[
\theta_{t+1}=\Proj\big(\theta_t-\gamma g_t\big),\qquad g_t=\nabla L(\theta_t)+e_t,\qquad t=0,1,\dots,T-1,
\]
where $\Proj$ is the Euclidean projection.  Then for every $\theta\in\Theta$ and every $t$,
\begin{equation}
L(\theta_{t+1})-L(\theta)\ \le\ \inner{e_t}{\theta-\theta_{t+1}}+\frac1{2\gamma}\Big(\norm{\theta_t-\theta}_2^2-\norm{\theta_{t+1}-\theta}_2^2\Big),
\label{eq:app-onestep}
\end{equation}
and consequently, with $\bar\theta_T=\frac1T\sum_{t=1}^T\theta_t$ (averaged iterate),
\emph{both} the averaged iterate and the best iterate are controlled by the same
telescoped right-hand side:
\begin{equation}
\max\Big\{L(\bar\theta_T)-L^*,\ \min_{1\le t\le T}L(\theta_t)-L^*\Big\}
\ \le\ \frac1T\sum_{t=1}^{T}\big(L(\theta_t)-L^*\big)
\ \le\ \frac{\norm{\theta_0-\theta^*}_2^2}{2\gamma T}+\frac1T\sum_{t=0}^{T-1}\inner{e_t}{\theta^*-\theta_{t+1}} .
\label{eq:app-pgd}
\end{equation}
(No inequality between $L(\bar\theta_T)$ and $\min_tL(\theta_t)$ is claimed; either may
be the smaller one.)  If $\Theta=[-R,R]^m$ and $\norm{e_t}_\infty\le\varepsilon_t$, then
$\inner{e_t}{\theta^*-\theta_{t+1}}\le\norm{e_t}_\infty\norm{\theta^*-\theta_{t+1}}_1\le2Rm\,\varepsilon_t$
and $\norm{\theta_0-\theta^*}_2^2\le4R^2m$, so that, for $\widehat\theta\in\{\bar\theta_T,\ \arg\min_{t\le T}L(\theta_t)\}$,
\begin{equation}
L(\widehat\theta)-L^*\ \le\ \frac{2R^2m}{\gamma T}+2Rm\,\max_{t<T}\varepsilon_t
\ \overset{\gamma=1/\Ls}{=}\ \frac{2\Ls R^2m}{T}+2Rm\,\max_{t<T}\varepsilon_t .
\label{eq:app-pgd-box}
\end{equation}
\end{lemma}

\begin{proof}
The projection step is $\theta_{t+1}=\arg\min_{\theta'\in\Theta}\{\inner{g_t}{\theta'-\theta_t}+\frac1{2\gamma}\norm{\theta'-\theta_t}^2\}$,
whose optimality condition is $\inner{g_t+\gamma^{-1}(\theta_{t+1}-\theta_t)}{\theta-\theta_{t+1}}\ge0$
for all $\theta\in\Theta$, i.e.
\[
\inner{g_t}{\theta_{t+1}-\theta}\le\frac1\gamma\inner{\theta_t-\theta_{t+1}}{\theta_{t+1}-\theta}
=\frac1{2\gamma}\Big(\norm{\theta_t-\theta}^2-\norm{\theta_{t+1}-\theta}^2-\norm{\theta_{t+1}-\theta_t}^2\Big),
\]
by the identity $2\inner{a-b}{b-c}=\norm{a-c}^2-\norm{b-c}^2-\norm{a-b}^2$.
The quadratic upper bound of Theorem~\ref{thm:app-convex}(iv) with $\Ls\le1/\gamma$ gives
\begin{align*}
L(\theta_{t+1})&\le L(\theta_t)+\inner{\nabla L(\theta_t)}{\theta_{t+1}-\theta_t}+\frac1{2\gamma}\norm{\theta_{t+1}-\theta_t}^2\\
&= L(\theta_t)+\inner{g_t}{\theta_{t+1}-\theta_t}-\inner{e_t}{\theta_{t+1}-\theta_t}+\frac1{2\gamma}\norm{\theta_{t+1}-\theta_t}^2 .
\end{align*}
Writing $\inner{g_t}{\theta_{t+1}-\theta_t}=\inner{g_t}{\theta_{t+1}-\theta}+\inner{g_t}{\theta-\theta_t}$
and inserting the optimality inequality,
\[
L(\theta_{t+1})\le L(\theta_t)+\inner{g_t}{\theta-\theta_t}-\inner{e_t}{\theta_{t+1}-\theta_t}
+\frac1{2\gamma}\big(\norm{\theta_t-\theta}^2-\norm{\theta_{t+1}-\theta}^2\big).
\]
Now $\inner{g_t}{\theta-\theta_t}-\inner{e_t}{\theta_{t+1}-\theta_t}
=\inner{\nabla L(\theta_t)}{\theta-\theta_t}+\inner{e_t}{\theta-\theta_{t+1}}$ and, by
convexity, $L(\theta_t)+\inner{\nabla L(\theta_t)}{\theta-\theta_t}\le L(\theta)$.
This is \eqref{eq:app-onestep}.  Put $\theta=\theta^*$ and sum over
$t=0,\dots,T-1$; the quadratic terms telescope to
$\frac1{2\gamma}(\norm{\theta_0-\theta^*}^2-\norm{\theta_T-\theta^*}^2)\le\frac1{2\gamma}\norm{\theta_0-\theta^*}^2$.
Dividing by $T$ bounds the average $\frac1T\sum_{t=1}^T(L(\theta_t)-L^*)$.  The
minimum of $T$ numbers is at most their average, and by convexity (Jensen)
$L(\bar\theta_T)\le\frac1T\sum_{t=1}^TL(\theta_t)$; both are therefore bounded by the
same right-hand side, which is \eqref{eq:app-pgd}.  The box statements use
$\abs{\theta^*_\ell-\theta_{t+1,\ell}}\le2R$.
\end{proof}

\subsubsection{The oracle and its error budget}

\begin{definition}[Windowed-QPE gradient oracle]\label{def:app-oracle}
Fix a control state $\rho_c$, a decoding model, an enclosure $I\supseteq\spec H_\theta$
for all $\theta\in\Theta$, and numbers $\Omega^*\ge\Omega(\rho_c;I)$,
$q_{\min}\le\inf_Iq$ that are \emph{upper} and \emph{lower} bounds over the whole
enclosure (for a chosen window these are supplied by the continuum enclosure of
Lemma~\ref{lem:app-enclosure-window}(iii); a grid evaluation or an optimiser's lower
bound does not supply them).  At iterate $\theta$ the oracle runs the primitive of
Lemma~\ref{lem:app-model} on $H_\theta$ until it has collected $S$ accepted
samples \emph{per measurement setting}; the $m$ observables are grouped into
$n_{\rm set}\le m$ commuting families (one setting per family, $n_{\rm set}=1$ for a
classical/diagonal QBM), each accepted sample is measured in the eigenbasis of
one family, and $\widehat A_\ell$ denotes the empirical mean of the $S$ outcomes
for $A_\ell$.  The oracle returns
$g_\ell=\beta\big(\Tr[\sigma A_\ell]-\widehat A_\ell\big)$, where the data
expectations $\Tr[\sigma A_\ell]$ are assumed known.
\end{definition}

\begin{lemma}[Error budget]\label{lem:app-budget}
Let $a_{\max}=\max_\ell\norm{A_\ell}_\infty$ and
\[
\eb:=2\beta a_{\max}\tanh(\Omega^*/4),\qquad
\es:=\beta a_{\max}\sqrt{\frac{2\log(2mT/\delta_{\rm p})}{S}} .
\]
Over $T$ iterations of the oracle of Definition~\ref{def:app-oracle}, with
probability at least $1-\delta_{\rm p}$, simultaneously for all $t<T$ and all $\ell$,
$\abs{g_{t,\ell}-\nabla_\ell L(\theta_t)}\le\eb+\es$.
\end{lemma}
\begin{proof}
$g_{t,\ell}-\nabla_\ell L(\theta_t)=\beta\big(\Tr[\rho_{\theta_t}A_\ell]-\Tr[\widetilde\rho_{\theta_t}A_\ell]\big)+\beta\big(\Tr[\widetilde\rho_{\theta_t}A_\ell]-\widehat A_\ell\big)$.
The first term is bounded by $\eb$ by Corollary~\ref{cor:app-bias} and
$\Omega_{\theta_t}\le\Omega(\rho_c;I)\le\Omega^*$.  Accepted samples are i.i.d.\ copies of
$\widetilde\rho_{\theta_t}$ (independent attempts conditioned on acceptance), and
each outcome of measuring $A_\ell$ lies in $[-\norm{A_\ell},\norm{A_\ell}]$ with
mean $\Tr[\widetilde\rho_{\theta_t}A_\ell]$.  Hoeffding's inequality gives
$\Pr[\abs{\widehat A_\ell-\Tr\widetilde\rho A_\ell}\ge u]\le2\exp(-Su^2/(2\norm{A_\ell}^2))$;
with $u=a_{\max}\sqrt{2\log(2mT/\delta_{\rm p})/S}$ this is $\le\delta_{\rm p}/(mT)$, and a
union bound over the $mT$ pairs $(t,\ell)$ gives the claim.
\end{proof}

\subsubsection{Learning theorem: coordinate-wise (worst-case) version}

The theorem of this subsubsection bounds every gradient coordinate uniformly
(Hoeffding's inequality and a union bound over coordinates and iterations) and pairs
the error with the iterates in $\ell_\infty/\ell_1$.  It remains true and is the
statement used at the gradient level (Lemma~\ref{lem:app-budget}).  At the loss level
it is superseded by the variance-aware Theorem~\ref{thm:app-learning-var} of
Section~\ref{sec:app-learning-var}.

\begin{theorem}[QBM training with a certified windowed-QPE oracle: coordinate-wise (worst-case) version]\label{thm:app-learning}
Let $H_\theta=\sum_{\ell=1}^m\theta_\ell A_\ell$ with $\norm{A_\ell}_\infty\le a_{\max}$,
$\Theta=[-R,R]^m$, $I\supseteq\spec H_\theta$ for all $\theta\in\Theta$ (e.g.\
$I=I_{\rm box}$ of Lemma~\ref{lem:app-enclosure}), $L(\theta)=S(\sigma\|\rho_\theta)$,
$L^*=\min_\Theta L$ and $\Ls=\beta^2\sum_\ell\norm{A_\ell}_\infty^2$.  Run
\[
\theta_{t+1}=\Proj\big(\theta_t-\gamma g_t\big),\qquad 0<\gamma\le1/\Ls,
\]
with $g_t$ from the oracle of Definition~\ref{def:app-oracle} (certificates
$\Omega^*$, $q_{\min}$ on $I$; $S$ accepted samples per setting; $T$ iterations).
Then with probability at least $1-\delta_{\rm p}$,
\begin{equation}
\begin{aligned}
L(\bar\theta_T)-L^*\ &\le\ \frac{2R^2m}{\gamma T}+2Rm\,(\eb+\es)\\
&=\ \frac{2\Ls R^2m}{T}+4\beta a_{\max}Rm\tanh\frac{\Omega^*}{4}+2\beta a_{\max}Rm\sqrt{\frac{2\log(2mT/\delta_{\rm p})}{S}}
\end{aligned}
\label{eq:app-main}
\end{equation}
for $\gamma=1/\Ls$; the same bound holds separately for the best iterate,
$\min_{t\le T}L(\theta_t)-L^*$ (Lemma~\ref{lem:app-pgd}).  For
$a_{\max}=1$ the first term is at most $2\beta^2R^2m^2/T$.  The expected total evolution time obeys
\eqref{eq:app-resource} of Section~\ref{sec:app-learning-var}.

\end{theorem}
\begin{proof}
Theorem~\ref{thm:app-convex} supplies convexity and $\Ls$-smoothness on $\R^m$;
Lemma~\ref{lem:app-budget} supplies $\norm{e_t}_\infty\le\eb+\es$ for all $t<T$ on
an event of probability $\ge1-\delta_{\rm p}$; on that event
Lemma~\ref{lem:app-pgd}, Eq.~\eqref{eq:app-pgd-box}, gives \eqref{eq:app-main}.
\end{proof}

\begin{corollary}[Resources for a target accuracy, coordinate-wise version]\label{cor:app-resources}
(Superseded at the loss level by Corollary~\ref{cor:app-resources-var}.)
In the setting of Theorem~\ref{thm:app-learning} with $a_{\max}=1$, let
$\varepsilon>\varepsilon_{\rm floor}:=4Rm\,\eb=8\beta Rm\tanh(\Omega^*/4)$.  Choose
\[
T=\Big\lceil\frac{4\Ls R^2m}{\varepsilon}\Big\rceil,\qquad
S=\Big\lceil\frac{2\beta^2\log(2mT/\delta_{\rm p})}{\big(\varepsilon/(4Rm)-\eb\big)^2}\Big\rceil .
\]
Then with probability $\ge1-\delta_{\rm p}$, $L(\bar\theta_T)-L^*\le\varepsilon$ (and
likewise $\min_{t\le T}L(\theta_t)-L^*\le\varepsilon$), and
$\E\,\mathcal T_{\rm tot}\le T\,n_{\rm set}S\,\tau(N-1)/(q_{\min}\pid^{\rm floor})$.
If the data state is itself a Gibbs state of the family, $\sigma=\rho_{\theta^\star}$
with $\theta^\star\in\Theta$ (teacher--student), then $L^*=0$ and by the quantum
Pinsker inequality $\Dtr(\sigma,\rho_{\bar\theta_T})\le\sqrt{\varepsilon/2}$.
\end{corollary}
\begin{proof}
The choice of $T$ makes the first term of \eqref{eq:app-main} at most $\varepsilon/2$
and the choice of $S$ makes $\es\le\varepsilon/(4Rm)-\eb$, so the second and third
terms sum to at most $\varepsilon/2$.  $S(\sigma\|\rho_{\theta^\star})=0$ gives $L^*=0$;
Pinsker: $S(\rho\|\omega)\ge\frac12\norm{\rho-\omega}_1^2=2\Dtr(\rho,\omega)^2$.
\end{proof}

\begin{remark}[Tight enclosures and the instance-dependent bias]\label{rem:app-tight}
The theorem assumes $\spec H_\theta\subseteq I$ for every $\theta\in\Theta$.  With
the box enclosure of Lemma~\ref{lem:app-enclosure} this is automatic.  With a
\emph{tight} enclosure (e.g.\ a modest widening of the data Hamiltonian's spectral
range) it is an assumption on the trajectory: the guarantee holds as long as
$\spec H_{\theta_t}\subseteq I$ for all iterates, and it fails otherwise, because an
eigenvalue outside $I$ has a phase $\phi(E)\notin[g,1-g]$ that wraps around and is
decoded at a wrong energy (Lemma~\ref{lem:app-model} is still exact, but the
kernel no longer sits near $x(E)$).  A large step from $\theta_0=0$ can push part of
the student spectrum outside a tight enclosure.  Monitoring the guard-band
rejection rate is a useful diagnostic but \emph{not} a certificate of enclosure
validity: the QPE outcome distribution depends on $E$ only through $\phi(E)\bmod1$,
so an eigenvalue shifted by a multiple of $Nh$ (aliasing) produces exactly the same
outcome probabilities, hence the same guard-rejection rate, while lying outside
$I$; a departure of less than $Nh$ raises the rejection rate only if the wrapped
phase lands in the guard band.  The provable box enclosure of
Lemma~\ref{lem:app-enclosure} is the rigorous alternative.
\end{remark}

\subsubsection{Variance-aware learning theorem and the exact acceptance floor}\label{sec:app-learning-var}

This subsubsection keeps the oracle of Definition~\ref{def:app-oracle} and replaces the
error analysis of Theorem~\ref{thm:app-learning} in three places: the bias is paired
with the iterates through the spectral range of the family
(Lemma~\ref{lem:app-pairing}), the shot noise enters through its variance and a
martingale argument rather than a union bound (Theorem~\ref{thm:app-learning-var}), and
the acceptance floor is computed exactly (Lemma~\ref{lem:app-jensen}).
Theorem~\ref{thm:app-learning-var} is an instance of projected stochastic gradient
descent with a bounded deterministic bias \citep{Devolder2014,Schmidt2011,Ajalloeian2020,Hu2021}
and of the standard stochastic rate \citep{Lan2012}; the technique is not claimed as new.
What is specific to the QPE oracle is that (a) the bias budget $2B_\Theta\tanh(\Omega^*/4)$
is certified at design time for every iterate the run can reach, (b) the shot term is
$1/S$ for any grouping of commuting measurements into settings, with the correlations
inside a setting handled rigorously (no empirical-variance plug-in), and (c) the
acceptance floor is exact, which makes the resource bound essentially tight.

\paragraph{Resource model.}  One attempt of the primitive is the standard binary QPE
circuit: the control register ($\log_2N$ qubits) is prepared in the window
state $\ket f$ (or $\rho_c$), and the multiplexed operation
$\sum_t\ket t\bra t\otimes U^t$ is implemented by the $\log_2N$ bit-controlled powers
$U^{2^k}$, $k=0,\dots,\log_2N-1$, with $U=e^{2\pi i\phi(H)}=e^{2\pi ig}e^{iH\tau}e^{-i\Emin\tau}$,
$\tau=2\pi(1-2g)/\Delta E$; the simulated Hamiltonian-evolution time of one
attempt is therefore $\tau\sum_{k=0}^{\log_2N-1}2^k=\tau(N-1)$, for every control window.
The count excludes the preparation of the window state, the measurement basis
changes for the $n_{\rm set}$ settings, and the cost of implementing
$e^{-iH\tau2^k}$ to a given precision.  Conditionally on the iterate $\theta_t$, the
number of attempts needed to collect $n_{\rm set}S$ accepted samples is
negative-binomial with mean $n_{\rm set}S/\pacc(\theta_t)$, so the expected total
evolution time of the run is
\begin{equation}
\E\,\mathcal T_{\rm tot}=\tau(N-1)\,n_{\rm set}S\ \E\Big[\sum_{t=0}^{T-1}\frac1{\pacc(\theta_t)}\Big]
\ \le\ \frac{T\,\tau(N-1)\,n_{\rm set}S}{q_{\min}\,\pid^{\rm floor}},\qquad
\pid^{\rm floor}:=\inf_{\theta\in\Theta}\pid(\theta),
\label{eq:app-resource}
\end{equation}
where the outer expectation is over the random (shot-noise-driven) trajectory,
where $\pid(\theta)=\frac1d\Tr e^{-\beta(H_\theta-\Emin)}$ is the acceptance
probability of the ideal sampler, and where the deterministic floor satisfies
\begin{equation}
\pid^{\rm floor}\ \ge\ \max\Big\{\exp\Big(-\beta\Big(\sup_{\theta\in\Theta}\frac{\Tr H_\theta}{d}-\Emin\Big)\Big),\ \frac1d\,e^{-\beta(E_0^+-\Emin)}\Big\}
\label{eq:app-pidfloor}
\end{equation}
for any $E_0^+\ge\sup_{\theta\in\Theta}E_0(\theta)$ ($E_0^+=0$ for traceless generators,
Lemma~\ref{lem:app-enclosure}).  The first term is the Jensen floor of
Lemma~\ref{lem:app-jensen}; it dominates the earlier term $e^{-\beta(\Emax-\Emin)}=e^{-B}$
because $\Tr H_\theta/d\le\Emax$.  For traceless generators $E_0^+=0=\Tr H_\theta/d$, so the
first term exceeds the second by the factor $d$, and on the box
($\Emin=-R\sum_\ell\norm{A_\ell}_\infty$) it equals $e^{-B/2}$ and is attained at
$\theta=0$, i.e.\ $\pid^{\rm floor}=e^{-B/2}$ exactly.  The realised trajectory
average $\frac1T\sum_t1/\pacc(\theta_t)$ is reported separately in the experiments
and is not a bound on the unconditional expectation.
(Proof of \eqref{eq:app-resource} and \eqref{eq:app-pidfloor}: conditionally on $\theta_t$ the expected number of
attempts is $n_{\rm set}S/\pacc(\theta_t)$ and each attempt costs $\tau(N-1)$; the tower
property gives the equality, and $\pacc(\theta_t)\ge\pid(\theta_t)q_{\min}\ge\pid^{\rm floor}q_{\min}$
(Lemma~\ref{lem:app-gauge}(iii)) gives the deterministic bound.  The first term of
\eqref{eq:app-pidfloor} is Lemma~\ref{lem:app-jensen}; the ground
eigenspace alone contributes
$\frac1d\Tr\Pi_0e^{-\beta(E_0-\Emin)}\ge\frac1de^{-\beta(E_0^+-\Emin)}$.)  These statements
hold verbatim under the standing assumptions (S1)--(S3) below.

\paragraph{Standing assumptions.}
\begin{itemize}
\item[(S1)] (Model.) $H_\theta=\sum_{\ell=1}^m\theta_\ell A_\ell$ with Hermitian $A_\ell$ and
$\norm{A_\ell}_\infty\le a_\ell$.  $\Theta\subseteq[-R,R]^m$ is closed and convex (the box,
or the domain $\Theta_\rho$ of Proposition~\ref{prop:app-shift}(b)).
$L(\theta)=S(\sigma\|\rho_\theta)$ is convex and $\Ls$-smooth with $\Ls:=\beta^2\sum_\ell a_\ell^2$
(Theorem~\ref{thm:app-convex}; $\beta^2\sum_\ell\norm{A_\ell}_\infty^2\le\Ls$).
$\theta^*\in\arg\min_\Theta L$ is a fixed choice and $L^*=L(\theta^*)$.
\item[(S2)] (Certified oracle.) At iterate $t$ the sampler of Lemma~\ref{lem:app-model}
runs on $H_{\theta_t}$ with an enclosure $I_t\supseteq\spec H_{\theta_t}$; $I_t$ may depend on
$\theta_t$ (it is $\mathcal F_t$-measurable, see (S3); e.g.\ the shifted enclosure of
Proposition~\ref{prop:app-shift}).  The bounds $\Omega(\rho_c;I_t)\le\Omega^*$ and
$\inf_{I_t}q\ge q_{\min}$ hold surely.  We write $\widetilde\rho_t$ for the accepted state of
this run.
\item[(S3)] (Shot noise.) The generators are partitioned into $n_{\rm set}$ settings
$k\in\mathcal K$, each a commuting family.  Write the oracle error as
$g_t-\nabla L(\theta_t)=b_t+\xi_t$ with
\[
b_{t,\ell}:=\beta\big(\Tr[\rho_{\theta_t}A_\ell]-\Tr[\widetilde\rho_tA_\ell]\big),\qquad
\xi_{t,\ell}:=\beta\big(\Tr[\widetilde\rho_tA_\ell]-\widehat A_{t,\ell}\big)
\]
(the bias vector $b_t\in\R^m$ is unrelated to the acceptance probabilities $b_j$).  Let
$\mathcal F_t$ be the $\sigma$-algebra generated by all samples drawn before iteration
$t$; $\theta_t$ and $I_t$, hence $b_t$, are $\mathcal F_t$-measurable.  Conditionally on
$\mathcal F_t$: for each setting $k$ the $S$ accepted samples are i.i.d.\ copies of
$\widetilde\rho_t$; each sample is measured projectively in a common eigenbasis of the
family $k$, and the outcome $a_{t,\ell,s}$ ($\ell\in k$, $s=1,\dots,S$) lies in
$\spec A_\ell\subseteq[-a_\ell,a_\ell]$ and has conditional mean
$\mu_{t,\ell}:=\Tr[\widetilde\rho_tA_\ell]$; samples of different settings and different
$s$ are independent; the outcomes $(a_{t,\ell,s})_{\ell\in k}$ of one sample may be
arbitrarily correlated.  $\widehat A_{t,\ell}=\frac1S\sum_sa_{t,\ell,s}$.
\end{itemize}
(S3) is what the oracle of Definition~\ref{def:app-oracle} produces: attempts are
independent, so the accepted states are i.i.d.\ copies of $\widetilde\rho_t$
(Lemma~\ref{lem:app-model}(ii)), and collecting a fixed number $S$ of successes does not
bias them (the state of the $s$-th success is independent of the number of failures
before it).  (S1)--(S3) hold for Theorem~\ref{thm:app-learning} as well, with
$I_t=I$ and $a_\ell=a_{\max}$.

\begin{lemma}[Consequences of (S3)]\label{lem:app-noise}
Under (S3), for every $t$ and $\ell$:
\begin{enumerate}
\item[(N1)] $\E[\xi_t\mid\mathcal F_t]=0$;
\item[(N2)] $\E[\xi_{t,\ell}^2\mid\mathcal F_t]=\beta^2\mathrm{Var}_{\widetilde\rho_t}(A_\ell)/S\le\beta^2a_\ell^2/S$,
hence $\E[\norm{\xi_t}_2^2\mid\mathcal F_t]\le\beta^2\sum_\ell a_\ell^2/S=\Ls/S$;
\item[(N3)] $Z_{t,\ell}:=\sqrt S\,\xi_{t,\ell}/(\beta a_\ell)$ is conditionally sub-Gaussian with
variance proxy one: $\E[e^{uZ_{t,\ell}}\mid\mathcal F_t]\le e^{u^2/2}$ for all $u\in\R$.
\end{enumerate}
\end{lemma}
\begin{proof}
(N1) Each outcome $a_{t,\ell,s}$ has conditional mean $\mu_{t,\ell}$.
(N2) The $S$ outcomes for $\ell$ are conditionally i.i.d.\ with variance
$\mathrm{Var}_{\widetilde\rho_t}(A_\ell)=\Tr[\widetilde\rho_tA_\ell^2]-\mu_{t,\ell}^2\le a_\ell^2$,
so their mean has conditional variance $\mathrm{Var}_{\widetilde\rho_t}(A_\ell)/S$.  Only the
diagonal terms $\xi_{t,\ell}^2$ enter $\norm{\xi_t}_2^2=\sum_\ell\xi_{t,\ell}^2$, so the
correlations between the outcomes of one setting play no role.
(N3) $Z_{t,\ell}=S^{-1/2}\sum_{s=1}^SX_s$ with $X_s:=(\mu_{t,\ell}-a_{t,\ell,s})/a_\ell$.  The
$X_s$ are conditionally i.i.d., have mean zero and take values in
$[(\mu_{t,\ell}-a_\ell)/a_\ell,(\mu_{t,\ell}+a_\ell)/a_\ell]$, an interval of length $2$.
Hoeffding's lemma gives $\E[e^{vX_s}\mid\mathcal F_t]\le e^{v^2\cdot2^2/8}=e^{v^2/2}$; with
$v=u/\sqrt S$ and conditional independence,
$\E[e^{uZ_{t,\ell}}\mid\mathcal F_t]=\prod_s\E[e^{(u/\sqrt S)X_s}\mid\mathcal F_t]\le e^{u^2/2}$.
\end{proof}

\begin{lemma}[Bias pairing via spectral range]\label{lem:app-pairing}
Define the \emph{thermal range} of the family over $\Theta$,
\[
B_\Theta:=\beta\Big(\sup_{\theta\in\Theta}\lambda_{\max}(H_\theta)-\inf_{\theta\in\Theta}\lambda_{\min}(H_\theta)\Big).
\]
Then $B_\Theta\le\beta\Delta E$ for every enclosure $I=[\Emin,\Emax]$ with
$I\supseteq\spec H_\theta$ for all $\theta\in\Theta$, and $B_\Theta\le2\beta R\sum_\ell a_\ell$
($\le2\beta Rm$ for $a_\ell\le1$).  Let $\widetilde\rho_\theta$ be the accepted state of the
sampler run on $H_\theta$ with any enclosure $I(\theta)\supseteq\spec H_\theta$, and
$b(\theta)_\ell:=\beta(\Tr[\rho_\theta A_\ell]-\Tr[\widetilde\rho_\theta A_\ell])$.  For every
$\theta,\theta',\theta''\in\Theta$,
\[
\abs{\inner{b(\theta)}{\theta'-\theta''}}\ \le\ 2B_\Theta\,\Dtr(\rho_\theta,\widetilde\rho_\theta)
\ \le\ 2B_\Theta\tanh\big(\Omega(\rho_c;\spec H_\theta)/4\big).
\]
\end{lemma}
\begin{proof}
(1) By linearity, $\inner{b(\theta)}{v}=\beta\Tr[\Delta X]$ with $\Delta:=\rho_\theta-\widetilde\rho_\theta$
and $X:=\sum_\ell v_\ell A_\ell=H_{\theta'}-H_{\theta''}$ for $v=\theta'-\theta''$.
(2) $\Delta$ is Hermitian and traceless; its Jordan decomposition $\Delta=\Delta_+-\Delta_-$
has $\Delta_\pm\succeq0$ and $\Tr\Delta_+=\Tr\Delta_-=\frac12\norm\Delta_1=\Dtr(\rho_\theta,\widetilde\rho_\theta)$.
(3) Hence $\Tr[\Delta X]=\Tr[\Delta_+X]-\Tr[\Delta_-X]\le\Dtr\,\lambda_{\max}(X)-\Dtr\,\lambda_{\min}(X)$;
the same holds for $-X$, so $\abs{\Tr[\Delta X]}\le\Dtr\,(\lambda_{\max}(X)-\lambda_{\min}(X))$.
(4) By Weyl's inequalities, $\lambda_{\max}(X)\le\lambda_{\max}(H_{\theta'})-\lambda_{\min}(H_{\theta''})$
and $\lambda_{\min}(X)\ge\lambda_{\min}(H_{\theta'})-\lambda_{\max}(H_{\theta''})$, so
$\lambda_{\max}(X)-\lambda_{\min}(X)\le\big(\lambda_{\max}(H_{\theta'})-\lambda_{\min}(H_{\theta'})\big)
+\big(\lambda_{\max}(H_{\theta''})-\lambda_{\min}(H_{\theta''})\big)\le2B_\Theta/\beta$.
(5) Theorem~\ref{thm:app-trace} gives the last inequality.
(6) For the bounds on $B_\Theta$: $\spec H_\theta\subseteq I$ for every $\theta\in\Theta$, and
$\norm{H_\theta}_\infty\le\sum_\ell\abs{\theta_\ell}a_\ell\le R\sum_\ell a_\ell$
(Lemma~\ref{lem:app-enclosure}).
\end{proof}

\begin{remark}[Reading of the bias pairing]
For the box, $2B_\Theta\tanh(\Omega^*/4)\le4\beta Rm\tanh(\Omega^*/4)$, which is the bias term
of Theorem~\ref{thm:app-learning} with $a_{\max}=1$; nothing changes numerically when
the upper bound $B_\Theta\le2\beta Rm$ is used.  For a family whose spectra do not fill
the box, or for the domain $\Theta_\rho$ of Proposition~\ref{prop:app-shift}(b), the
term is smaller.  In readable form the bias floor is
$2B_\Theta\tanh(\Omega^*/4)\approx B_\Theta\,\Omega^*/2$: thermal range times log spread over two.
\end{remark}

\begin{lemma}[Exact acceptance floor]\label{lem:app-jensen}
For every $\theta$ and every $\Emin$,
\[
\pid(\theta):=\frac1d\Tr e^{-\beta(H_\theta-\Emin)}\ \ge\ \exp\Big(-\beta\Big(\frac{\Tr H_\theta}{d}-\Emin\Big)\Big).
\]
Hence $\pid^{\rm floor}:=\inf_\Theta\pid\ge\exp\big(-\beta(\sup_\Theta\Tr H_\theta/d-\Emin)\big)$,
which is $\ge e^{-\beta(\Emax-\Emin)}$ because $\Tr H_\theta/d\le\Emax$.  For traceless
generators, $0\in\Theta$ and the box enclosure ($\Emin=-R\sum_\ell a_\ell$, $\Emax=-\Emin$,
$B=\beta(\Emax-\Emin)$),
\[
\inf_{\theta\in\Theta}\pid(\theta)=e^{-\beta R\sum_\ell a_\ell}=e^{-B/2},
\]
and the infimum is attained at $\theta=0$.
\end{lemma}
\begin{proof}
(1) Let $\lambda_1,\dots,\lambda_d$ be the eigenvalues of $H_\theta$ with multiplicity.
(2) By convexity of $\exp$ (Jensen's inequality with uniform weights $1/d$),
$\frac1d\sum_ie^{-\beta(\lambda_i-\Emin)}\ge\exp\big(\frac1d\sum_i-\beta(\lambda_i-\Emin)\big)=\exp\big(-\beta(\Tr H_\theta/d-\Emin)\big)$.
(3) For traceless generators $\Tr H_\theta=0$ for every $\theta$, so the bound is
$e^{\beta\Emin}$ uniformly; at $\theta=0$, $H_0=0$ gives $\pid(0)=e^{\beta\Emin}$, so the bound
is attained.
\end{proof}

\begin{theorem}[Variance-aware learning guarantee]\label{thm:app-learning-var}
Assume (S1)--(S3).  Let $0<\gamma\le1/\Ls$, $\theta_0\in\Theta$,
$\theta_{t+1}=\Proj(\theta_t-\gamma g_t)$ for $t=0,\dots,T-1$, and
$\bar\theta_T:=\frac1T\sum_{t=1}^T\theta_t$.
\begin{enumerate}
\item[(E)] In expectation,
\[
\E[L(\bar\theta_T)]-L^*\ \le\ \E\Big[\frac1T\sum_{t=1}^TL(\theta_t)\Big]-L^*
\ \le\ \frac{\norm{\theta_0-\theta^*}_2^2}{2\gamma T}+2B_\Theta\tanh\frac{\Omega^*}{4}+\frac{\gamma\Ls}{S}.
\]
With $a_\ell\le1$ and $\gamma=1/(\beta^2m)$ ($\le1/\Ls$; $=1/\Ls$ if $a_\ell=1$) the right-hand side is at most
$\beta^2m\norm{\theta_0-\theta^*}_2^2/(2T)+2B_\Theta\tanh(\Omega^*/4)+1/S$; from $\theta_0=0$ on
the box it is at most $\beta^2R^2m^2/(2T)+2B_\Theta\tanh(\Omega^*/4)+1/S$.
\item[(HP)] For $\delta_{\rm p}\in(0,1)$, with probability at least $1-\delta_{\rm p}$,
\[
\begin{aligned}
L(\bar\theta_T)-L^*\ \le\ &\frac{\norm{\theta_0-\theta^*}_2^2}{2\gamma T}+2B_\Theta\tanh\frac{\Omega^*}{4}\\
&+2\beta R\sqrt{\frac{2\sum_{k\in\mathcal K}\big(\sum_{\ell\in k}a_\ell\big)^2\log(2/\delta_{\rm p})}{ST}}
+\frac{\gamma\Ls}{S}\,c_{T,\delta_{\rm p}},
\end{aligned}
\]
where $c_{T,\delta}:=1+2\sqrt{\log(2/\delta)/T}+2\log(2/\delta)/T$.  With $a_\ell\le1$,
$\sum_k(\sum_{\ell\in k}a_\ell)^2\le\sum_k\abs k^2\le m^2$.
\end{enumerate}
Both (E) and (HP) also hold for the best iterate $\min_{1\le t\le T}L(\theta_t)$, because
the minimum is at most the average pathwise.  There is no $\log T$ and no union
bound over coordinates.
\end{theorem}

\begin{proof}
\emph{Step 0 (one-step inequality).}  Lemma~\ref{lem:app-pgd}, Eq.~\eqref{eq:app-onestep},
with $\theta=\theta^*$ and $e_t=b_t+\xi_t$ gives
\[
L(\theta_{t+1})-L^*\ \le\ \inner{b_t}{\theta^*-\theta_{t+1}}+\inner{\xi_t}{\theta^*-\theta_{t+1}}
+\frac1{2\gamma}\big(\norm{\theta_t-\theta^*}^2-\norm{\theta_{t+1}-\theta^*}^2\big).
\]
(Lemma~\ref{lem:app-pgd} uses only convexity and the $\Ls$-quadratic upper bound, which
hold under (S1).)

\emph{Step 1 (bias).}  By Lemma~\ref{lem:app-pairing} with $\theta=\theta_t$,
$\theta'=\theta^*$, $\theta''=\theta_{t+1}$ (all in $\Theta$) and enclosure $I_t$, and by
$\Omega(\rho_c;\spec H_{\theta_t})\le\Omega(\rho_c;I_t)\le\Omega^*$ (S2) and monotonicity of
$\tanh$: $\inner{b_t}{\theta^*-\theta_{t+1}}\le2B_\Theta\tanh(\Omega^*/4)$.

\emph{Step 2 (decoupling the noise from the step it moves).}  Let
$\theta'_{t+1}:=\Proj\big(\theta_t-\gamma(\nabla L(\theta_t)+b_t)\big)$; it is
$\mathcal F_t$-measurable.  $\Proj$ is nonexpansive, so
$\norm{\theta_{t+1}-\theta'_{t+1}}\le\gamma\norm{\xi_t}$.  Hence, by Cauchy--Schwarz,
\[
\inner{\xi_t}{\theta^*-\theta_{t+1}}=\inner{\xi_t}{\theta^*-\theta'_{t+1}}+\inner{\xi_t}{\theta'_{t+1}-\theta_{t+1}}
\ \le\ M_t+\gamma\norm{\xi_t}^2,\qquad M_t:=\inner{\xi_t}{\theta^*-\theta'_{t+1}} .
\]
Since $\theta^*-\theta'_{t+1}$ is $\mathcal F_t$-measurable, (N1) gives $\E[M_t\mid\mathcal F_t]=0$.
(Pairing $\xi_t$ with $\theta_t$ instead of $\theta'_{t+1}$ would not work: $\theta_{t+1}$
depends on $\xi_t$.)

\emph{Step 3 (telescoping).}  Summing Steps 0--2 over $t=0,\dots,T-1$ and dropping
$-\norm{\theta_T-\theta^*}^2/(2\gamma)\le0$,
\[
\sum_{t=1}^T\big(L(\theta_t)-L^*\big)\ \le\ \frac{\norm{\theta_0-\theta^*}^2}{2\gamma}+2T\,B_\Theta\tanh\frac{\Omega^*}4
+\sum_{t=0}^{T-1}M_t+\gamma\sum_{t=0}^{T-1}\norm{\xi_t}^2 .
\]
Divide by $T$; by convexity (Jensen) $L(\bar\theta_T)\le\frac1T\sum_{t=1}^TL(\theta_t)$, and
$\min_{1\le t\le T}L(\theta_t)\le\frac1T\sum_{t=1}^TL(\theta_t)$.

\emph{(E).}  Take expectations.  By the tower property $\E M_t=\E\,\E[M_t\mid\mathcal F_t]=0$
($M_t$ is bounded), and by (N2) $\E\norm{\xi_t}^2\le\Ls/S$, so the last two terms
contribute at most $\gamma\Ls/S$ after division by $T$.  The specialisations use
$1/\gamma=\beta^2m$, $\gamma\Ls\le1$ and, on the box, $\norm{\theta^*}_2^2\le R^2m$.

\emph{(HP), event 1: the martingale part.}  With $v_t:=\theta^*-\theta'_{t+1}$ write
\[
M_t=\sum_{k\in\mathcal K}\sum_{s=1}^SX_{t,k,s},\qquad
X_{t,k,s}:=\frac\beta S\sum_{\ell\in k}v_{t,\ell}\,(\mu_{t,\ell}-a_{t,\ell,s});
\]
this is $\inner{\xi_t}{v_t}$ because the settings partition the generators.  Since $v_t\in\Theta-\Theta$, $\abs{v_{t,\ell}}\le2R$.
\begin{itemize}
\item Order the triples $(t,k,s)$ lexicographically and filter by all preceding samples.
Each $X_{t,k,s}$ is a martingale difference: $(v_t,\mu_t)$ are $\mathcal F_t$-measurable, and
the sample $(k,s)$ is conditionally independent of the earlier samples of iteration $t$,
with mean $\mu_t$.
\item $\sum_{\ell\in k}v_{t,\ell}a_{t,\ell,s}\in[-W,W]$ with
$W=\sum_{\ell\in k}\abs{v_{t,\ell}}a_\ell\le2R\sum_{\ell\in k}a_\ell$, and $W$ is predictable.  So $X_{t,k,s}$ lies in a predictable interval of length
$c_k:=4\beta R\big(\sum_{\ell\in k}a_\ell\big)/S$.
\item The Azuma--Hoeffding inequality for martingale differences in predictable intervals
gives $\Pr\big(\sum_{t,k,s}X_{t,k,s}\ge u\big)\le\exp\big(-2u^2/\sum c^2\big)$, with
\[
\textstyle\sum c^2=TS\sum_kc_k^2=16\beta^2R^2T\sum_k\big(\sum_{\ell\in k}a_\ell\big)^2/S .
\]
\item Setting the right-hand side to $\delta_{\rm p}/2$: with probability $\ge1-\delta_{\rm p}/2$,
\[
\frac1T\sum_tM_t\ \le\ 2\beta R\sqrt{2\textstyle\sum_k\big(\sum_{\ell\in k}a_\ell\big)^2\log(2/\delta_{\rm p})/(ST)} .
\]
\end{itemize}

\emph{(HP), event 2: the squared noise.}  Let $w_\ell:=a_\ell^2/\sum_{\ell'}a_{\ell'}^2$ and
$Y_t:=S\norm{\xi_t}^2/(\beta^2\sum_\ell a_\ell^2)=\sum_\ell w_\ell Z_{t,\ell}^2$.
\begin{itemize}
\item[(i)] For $\lambda\in[0,\frac12)$, $\E[e^{\lambda Z_{t,\ell}^2}\mid\mathcal F_t]\le(1-2\lambda)^{-1/2}$.
Indeed, with $G\sim\mathcal N(0,1)$ independent of $Z=Z_{t,\ell}$,
$e^{\lambda Z^2}=\E_G\,e^{\sqrt{2\lambda}\,GZ}$; by Tonelli's theorem and (N3),
$\E_Z\E_Ge^{\sqrt{2\lambda}GZ}=\E_G\E_Ze^{\sqrt{2\lambda}GZ}\le\E_Ge^{\lambda G^2}=(1-2\lambda)^{-1/2}$.
\item[(ii)] By convexity of $\exp$ and $\sum_\ell w_\ell=1$,
$e^{\lambda Y_t}\le\sum_\ell w_\ell e^{\lambda Z_{t,\ell}^2}$, so
$\E[e^{\lambda Y_t}\mid\mathcal F_t]\le(1-2\lambda)^{-1/2}$ \emph{whatever the correlations
among the $Z_{t,\ell}$}.
\item[(iii)] $Y_0,\dots,Y_{t-1}$ are $\mathcal F_t$-measurable, so by the tower property over
$t$, $\E\,e^{\lambda\sum_tY_t}\le(1-2\lambda)^{-T/2}$, and
$\log\E\,e^{\lambda(\sum_tY_t-T)}\le-\frac T2\log(1-2\lambda)-\lambda T\le\frac{T\lambda^2}{1-2\lambda}$,
using $-\frac12\log(1-w)-\frac w2=\frac12\sum_{j\ge2}\frac{w^j}{j}\le\frac14\sum_{j\ge2}w^j=\frac{w^2}{4(1-w)}$
for $w=2\lambda\in[0,1)$.
\item[(iv)] Chernoff's bound with $\lambda^*:=\sqrt{x/T}/(1+2\sqrt{x/T})\in(0,\frac12)$ and
$u:=2\sqrt{Tx}+2x$: since $1-2\lambda^*=1/(1+2\sqrt{x/T})$,
$\lambda^*u-T\lambda^{*2}/(1-2\lambda^*)=\frac{2x(1+\sqrt{x/T})}{1+2\sqrt{x/T}}-\frac{x}{1+2\sqrt{x/T}}=x$,
so $\Pr\big(\sum_tY_t\ge T+2\sqrt{Tx}+2x\big)\le e^{-x}$ (the sub-gamma bound
\citep[Lemma~1]{LaurentMassart2000}, \citep[Section~2.4]{BLM2013}).
\item[(v)] Take $x=\log(2/\delta_{\rm p})$.  With probability $\ge1-\delta_{\rm p}/2$,
$\frac\gamma T\sum_t\norm{\xi_t}^2=\frac{\gamma\beta^2\sum_\ell a_\ell^2}{S}\cdot\frac1T\sum_tY_t\le\frac{\gamma\Ls}{S}\,c_{T,\delta_{\rm p}}$.
\end{itemize}
A union bound over the two events completes the proof.
\end{proof}

\begin{corollary}[Resources for a target accuracy]\label{cor:app-resources-var}
Take $a_\ell\le1$, $\gamma=1/\Ls$ and $\theta_0=0$ on the box, so that
$\norm{\theta^*}_2^2\le R^2m$.  Let $\varepsilon_{\rm floor}:=2B_\Theta\tanh(\Omega^*/4)$ and, for
$\varepsilon>\varepsilon_{\rm floor}$, $\varepsilon':=\varepsilon-\varepsilon_{\rm floor}$.
\begin{enumerate}
\item[(E)] $T=\lceil\beta^2R^2m^2/\varepsilon'\rceil$ and $S=\lceil2/\varepsilon'\rceil$ give
$\E L(\bar\theta_T)-L^*\le\varepsilon$: the optimisation term is at most $\varepsilon'/2$ and
$1/S\le\varepsilon'/2$.  This uses
$n_{\rm set}TS\le n_{\rm set}(\beta^2R^2m^2/\varepsilon'+1)(2/\varepsilon'+1)=O(n_{\rm set}\beta^2R^2m^2/\varepsilon'^2)$
accepted samples, and $\E\,\mathcal T_{\rm tot}\le T\,n_{\rm set}S\,\tau(N-1)/(q_{\min}\pid^{\rm floor})$
(Eq.~\eqref{eq:app-resource}, which holds verbatim under (S1)--(S3)).  The equal split is
optimal for the continuous relaxation: minimising $TS$ subject to $a/T+1/S\le\varepsilon'$
gives $a/T=1/S=\varepsilon'/2$ (arithmetic--geometric mean inequality).
\item[(HP)] Choose the integers $(T,S)$ that minimise $TS$ subject to the (HP) bound of
Theorem~\ref{thm:app-learning-var} being at most $\varepsilon$.  The bound is decreasing in
both $T$ and $S$, so a one-dimensional search over $T$ with bisection on $S$ finds the
minimiser; $TS=O\big(\beta^2R^2m^2(1+\log(1/\delta_{\rm p}))/\varepsilon'^2\big)$.
\end{enumerate}
Corollary~\ref{cor:app-resources} needs $TS=O\big(\beta^4R^4m^4\log(mT/\delta_{\rm p})/(\varepsilon\,\varepsilon_{\rm cw}'^{\,2})\big)$
with $\varepsilon'_{\rm cw}:=\varepsilon-8\beta Rm\tanh(\Omega^*/4)>0$.
When the respective bias allowances are bounded by a fixed fraction of $\varepsilon$, this is cubic in
$1/\varepsilon$, up to logarithmic factors, whereas the variance-aware bound is quadratic. The displayed
bounds also improve the polynomial dependence from $(\beta Rm)^4$ to $(\beta Rm)^2$.  Both comparisons are between the two sufficient bounds of this paper (the coordinate-wise, uniform-error analysis and the variance-aware one); the technique is standard biased projected SGD, and no improvement on known stochastic convex optimisation rates is claimed.
For a fixed nonzero bias floor, the explicit residual-accuracy expressions above should be used instead.  If $\sigma=\rho_{\theta^\star}$ with $\theta^\star\in\Theta$ (teacher--student), then
$L^*=0$ and, by Pinsker's inequality and Jensen's inequality ($\E\sqrt X\le\sqrt{\E X}$),
$\E\,\Dtr(\sigma,\rho_{\bar\theta_T})\le\sqrt{\varepsilon/2}$ in version (E), and
$\Dtr(\sigma,\rho_{\bar\theta_T})\le\sqrt{\varepsilon/2}$ with probability $\ge1-\delta_{\rm p}$ in version (HP).
\end{corollary}
\begin{proof}
Theorem~\ref{thm:app-learning-var} with the stated choices; the sample count and the
resource bound follow from Eq.~\eqref{eq:app-resource}, whose proof uses only the
negative-binomial mean given $\mathcal F_t$ and $\pacc(\theta_t)\ge q_{\min}\pid(\theta_t)$.
For the order of (HP): the martingale term is at most $\varepsilon'/3$ once
$ST\ge72\beta^2R^2m^2\log(2/\delta_{\rm p})/\varepsilon'^2$, and the other two terms are at most
$\varepsilon'/3$ each once $T\ge3\beta^2R^2m^2/(2\varepsilon')$ and $S\ge3c_{T,\delta_{\rm p}}/\varepsilon'$.
\end{proof}

\begin{remark}[What the variance-aware theorem changes]\label{rem:app-learning-var}
(i) At the step size $\gamma=1/\Ls$ the shot term $\gamma\Ls/S$ equals $1/S$: it is free of
$\beta$, $m$ and of the grouping into settings.  It uses only
$\mathrm{Var}(A_\ell)\le a_\ell^2$, which is nearly attained by Pauli generators at high
temperature, so the \emph{variance proxy} is tight; this does not make the noise term
tight at the loss level.
(ii) The optimisation term is $\Ls\norm{\theta_0-\theta^*}^2/(2T)$ and dominates for small
$T$; the bias floor $2B_\Theta\tanh(\Omega^*/4)$ is the only term that neither $T$ nor $S$
reduces.  (iii) Lemma~\ref{lem:app-budget}, Theorem~\ref{thm:app-learning} and
Corollary~\ref{cor:app-resources} remain valid and are used at the gradient level;
Theorem~\ref{thm:app-learning-var} and Corollary~\ref{cor:app-resources-var} supersede them
at the loss level.  (iv) The theorem covers the averaged and the best iterate only, not
the last iterate.
\end{remark}

\subsubsection{Certificate transfer, certified design selection and per-iterate enclosures}\label{sec:app-design-shift}

\begin{lemma}[Certificate transfer]\label{lem:app-transfer}
Fix $N$, $g$, the decoding rule, $\rho_c$ and $B>0$.  For every $\beta>0$ and every interval
$I=[\Emin,\Emin+B/\beta]$, the distortion of the sampler run with enclosure $I$ satisfies
$q_I(\Emin+uB/\beta)=q_\natural(u)$ for $u\in[0,1]$, where $q_\natural$ is the distortion in
normalised units ($\Emin=0$, $\Delta E=1$, inverse temperature $B$), the setting certified by
Lemma~\ref{lem:app-arb}.  The same holds for $q^{\far}_D$.  Hence $\Omega(\rho_c;I)\le\Omega_{\rm hi}$,
$\inf_Iq\ge q_{\min}^{\rm lo}$ and $s'_D(I)\le s'^{\rm hi}_D$ for the bounds certified in normalised units.
\end{lemma}
\begin{proof}
(1) For $E=\Emin+u\Delta E$ with $\Delta E=B/\beta$: $\phi(E)=g+(1-2g)u$,
$x(E)=gN+uN(1-2g)$, $h=\Delta E/(N(1-2g))$ and $\eta=\beta h=B/(N(1-2g))$.
(2) Hence $K_{\rho_c}(j\mid E)$ (a function of $\phi(E)$, Eq.~\eqref{eq:app-kernel}) depends on $u$
only; so do $e^{-\eta(j-x(E))}$, the accepted set (a function of $N$, $g$ and the rule), the
gauge exponent $\zeta$ ($0$ under rule~A, $-\eta(gN-j_{\rm lo})$ under rule~B) and the far set
$\{j:\ j-x(E)<-D\}$.
(3) Insert these into Eq.~\eqref{eq:app-q} and Definition~\ref{def:app-far}.
\end{proof}

\begin{definition}[Procedure: certified design and budget for a target accuracy]\label{def:app-procedure}
\emph{Inputs:} the problem (generators with norms $a_\ell$ and settings $k\in\mathcal K$, the domain
$\Theta$, $\beta$, $\delta_{\rm p}$, and a provable enclosure $[\Emin,E^+_{\max}]\supseteq\spec H_\theta$ for all
$\theta\in\Theta$ together with an upper bound on $B_\Theta$; for the box,
$\Emin=-R\sum_\ell a_\ell$, $E^+_{\max}=-\Emin$ and $B_\Theta\le2\beta R\sum_\ell a_\ell$); a target $\varepsilon$; and a
finite candidate set $\mathcal C$ of verified designs $c=(N,g,\text{rule},\rho_c,B_c)$ with
$B_c\ge\beta(E^+_{\max}-\Emin)$ (\emph{upward padding} is allowed), each carrying the bounds
$\Omega_{\rm hi}(c)$ and $q_{\min}^{\rm lo}(c)$ certified in normalised units at thermal range $B_c$
(Lemma~\ref{lem:app-arb}).  \emph{For each} $c\in\mathcal C$:
\begin{enumerate}
\item[(1)] $\varepsilon'_c:=\varepsilon-2B_\Theta\tanh(\Omega_{\rm hi}(c)/4)$; if $\varepsilon'_c\le0$, $c$ is infeasible;
\item[(2)] $(T_c,S_c):=$ the integer minimiser of $TS$ subject to the bound (E), or the bound
(HP) at $\delta_{\rm p}$, of Theorem~\ref{thm:app-learning-var} being at most $\varepsilon$,
over a specified finite search set $\mathcal B_c\subset\mathbb N_{\ge1}^2$ (Corollary~\ref{cor:app-resources-var}); discard $c$ if no searched budget is feasible;
\item[(3)] the certified cost
$C_c:=n_{\rm set}T_cS_c\cdot2\pi(1-2g)\beta(N-1)/\big(B_c\,q_{\min}^{\rm lo}(c)\,\pid^{\rm floor}\big)$, with
$\pid^{\rm floor}$ the floor of Lemma~\ref{lem:app-jensen} at $\Emin$.
\end{enumerate}
\emph{Output:} if at least one searched design and budget is feasible, $c^\star=\arg\min_cC_c$, with $(T_{c^\star},S_{c^\star})$ and $C_{c^\star}$: the minimum certified cost among the
tested designs $\mathcal C$ and the searched integer budgets.  The design $c^\star$ is
run with the padded enclosure $I_{c^\star}=[\Emin,\Emin+B_{c^\star}/\beta]$.
\end{definition}

The floor $\pid^{\rm floor}$ depends on $\Emin$ but not on $B_c$, and the attempt time
$\tau(N-1)=2\pi(1-2g)\beta(N-1)/B_c$ decreases with $B_c$; upward padding therefore leaves the ideal (Jensen) acceptance floor unchanged and shortens each attempt, at the price of a coarser energy resolution, which
enters only through the certified $\Omega_{\rm hi}(c)$ and $q_{\min}^{\rm lo}(c)$.  The actual
acceptance $\pid\,\E_p[q]$ can change, because $q$ and its certified lower bound $q_{\min}^{\rm lo}(c)$
depend on the padded enclosure; the certified cost accounts for this through $q_{\min}^{\rm lo}(c)$.

\begin{proposition}[Validity of the procedure]\label{prop:app-design}
For the chosen design $c^\star$ and the budget $(T_{c^\star},S_{c^\star})$ of
Definition~\ref{def:app-procedure}, run from $\theta_0=0$ with $\gamma=1/(\beta^2m)$ on the box with
$a_\ell\le1$: $\E L(\bar\theta_T)-L^*\le\varepsilon$ in version (E) (respectively
$L(\bar\theta_T)-L^*\le\varepsilon$ with probability $\ge1-\delta_{\rm p}$ in version (HP)), and
$\E\,\mathcal T_{\rm tot}\le C_{c^\star}$.
\emph{Scope:} $c^\star$ has the minimum certified cost among the tested designs and searched integer budgets,
\emph{for this bound}; it is not a global optimum over all windows, decoding rules or training schemes.  The ideal continuous-budget comparison is given separately in Proposition~\ref{prop:app-schedule}.
\end{proposition}
\begin{proof}
$I_{c^\star}\supseteq[\Emin,E^+_{\max}]\supseteq\spec H_\theta$ for every $\theta\in\Theta$ because
$B_{c^\star}/\beta\ge E^+_{\max}-\Emin$.  By Lemma~\ref{lem:app-transfer}, $\Omega(\rho_c;I_{c^\star})\le\Omega_{\rm hi}(c^\star)$ and
$\inf_{I_{c^\star}}q\ge q_{\min}^{\rm lo}(c^\star)$, so (S2) holds with $\Omega^*=\Omega_{\rm hi}(c^\star)$.  The bias
term uses the thermal range $B_\Theta$ of the family (Lemma~\ref{lem:app-pairing}), not the padded
$B_{c^\star}$.  Theorem~\ref{thm:app-learning-var} at $(T_{c^\star},S_{c^\star})$ gives the loss statement,
and Eq.~\eqref{eq:app-resource} with $\tau=2\pi(1-2g)\beta/B_{c^\star}$ and Lemma~\ref{lem:app-jensen}
gives $\E\,\mathcal T_{\rm tot}\le C_{c^\star}$.
\end{proof}

\begin{proposition}[Shifted enclosures]\label{prop:app-shift}
Let $\norm{\theta}_a:=\sum_\ell a_\ell\abs{\theta_\ell}$ (a weighted $\ell_1$ norm).  Then $\spec H_\theta\subseteq[-\norm{\theta}_a,\norm{\theta}_a]$ for every
$\theta\in\R^m$ (Lemma~\ref{lem:app-enclosure}, applied pointwise).  Fix $\Delta E\ge2\sup_{\theta\in\Theta}\norm{\theta}_a$
and a window certified at $B=\beta\Delta E$.  At iterate $t$ run the sampler with
$I_t:=[-\norm{\theta_t}_a,-\norm{\theta_t}_a+\Delta E]$.  Then:
\begin{enumerate}
\item[(i)] $\spec H_{\theta_t}\subseteq I_t$ surely, for every possible trajectory;
\item[(ii)] (S2) holds with $\Omega^*=\Omega_{\rm hi}$ and $q_{\min}=q_{\min}^{\rm lo}$ (Lemma~\ref{lem:app-transfer}), so
Theorem~\ref{thm:app-learning-var} holds verbatim, and so does Theorem~\ref{thm:app-learning}, whose proof
uses the enclosure only through $\Omega(\rho_c;I_t)\le\Omega^*$ and $\inf_{I_t}q\ge q_{\min}$; $B_\Theta$ is that
of $\Theta$ (e.g.\ $2\beta Rm$ for the box with $a_\ell\le1$);
\item[(iii)] with $\tau=2\pi(1-2g)\beta/B$,
\[
\E\,\mathcal T_{\rm tot}=n_{\rm set}S\,\tau(N-1)\,\E\sum_{t=0}^{T-1}\frac1{\pacc(\theta_t)}
\ \le\ \frac{n_{\rm set}S\,\tau(N-1)}{q_{\min}^{\rm lo}}\,\E\sum_{t=0}^{T-1}\exp\Big(\beta\Big(\norm{\theta_t}_a+\frac{\Tr H_{\theta_t}}{d}\Big)\Big).
\]
For traceless generators the summand is $e^{\beta \norm{\theta_t}_a}$.  Given the parameter path
$(\theta_t)_t$, the right-hand side without the outer expectation bounds the conditional expected
cost of the run actually performed (\emph{trajectory-certified} bound; no measurement of
$\pacc$ is needed).  A priori it is at most $T\,n_{\rm set}S\,\tau(N-1)\,e^{\beta\sup_\Theta\norm{\theta}_a}/q_{\min}^{\rm lo}$ for
traceless generators; on the box this equals the fixed-box bound with the Jensen floor.
\end{enumerate}
\emph{Variants.}  (a) Any $\mathcal F_t$-measurable choice among finitely many certified windows with
thermal ranges $B_k\ge2\beta \norm{\theta_t}_a$, run on $[-\norm{\theta_t}_a,-\norm{\theta_t}_a+B_k/\beta]$, is allowed, with
$\Omega^*:=\max_k\Omega_{\rm hi}(k)$ and $q_{\min}:=\min_kq_{\min}^{\rm lo}(k)$.
(b) (Domain $\Theta_\rho$.)  $\Theta_\rho:=\Theta\cap\{\norm{\theta}_a\le\rho\}$ is closed and convex.  For the box,
its Euclidean projection is $\theta_\ell=\mathrm{sign}(x_\ell)\min\{\max(\abs{x_\ell}-\lambda a_\ell,0),R\}$, with $\lambda=0$
if the clipped point satisfies $\norm{\theta}_a\le\rho$ and otherwise $\lambda>0$ the root of $\norm{\theta(\lambda)}_a=\rho$ (found
by bisection; $\norm{\theta(\lambda)}_a$ is continuous and nonincreasing in $\lambda$).  This allows $B\ge2\beta\rho$, gives
$B_{\Theta_\rho}\le2\beta\rho$ and the a priori factor $e^{\beta\rho}$; the guarantee is then relative to
$\min_{\Theta_\rho}L$.
\end{proposition}
\begin{proof}
(i) $-\norm{\theta_t}_a+\Delta E\ge \norm{\theta_t}_a$ because $\Delta E\ge2\norm{\theta_t}_a$.  (ii) $I_t$ is a function of
$\theta_t$, hence $\mathcal F_t$-measurable, and has length $\Delta E=B/\beta$; apply
Lemma~\ref{lem:app-transfer}.
(iii) $\pacc(\theta_t)=\pid(\theta_t)\E_p[q]\ge q_{\min}^{\rm lo}\pid(\theta_t)$ (Lemma~\ref{lem:app-gauge}(iii)
with $I_t$), and Lemma~\ref{lem:app-jensen} with $\Emin=-\norm{\theta_t}_a$ gives
\[
\pid(\theta_t)\ \ge\ e^{-\beta(\Tr H_{\theta_t}/d+\norm{\theta_t}_a)}.
\]
Each attempt takes $\tau(N-1)$.  The number of
attempts at iteration $t$ is negative-binomial with mean $n_{\rm set}S/\pacc(\theta_t)$ given
$\mathcal F_t$; apply the tower property as in Theorem~\ref{thm:app-learning}.  For the
trajectory-certified statement: attempts are independent, and the accepted states (hence
the path) are independent of the numbers of rejections that preceded them, so the
conditional mean is unchanged by conditioning on the path.  (a) The same argument with
$B_k$ in place of $B$.  (b) $\norm{\cdot}_a$ is a weighted $\ell_1$ norm, so $\Theta_\rho$ is convex; the
projection problem
\[
\min_\theta\ \tfrac12\norm{\theta-x}^2\quad\text{subject to}\quad\abs{\theta_\ell}\le R\ \ (\forall\ell),\qquad\textstyle\sum_\ell a_\ell\abs{\theta_\ell}\le\rho
\]
separates over $\ell$ once the multiplier $\lambda\ge0$ of the second constraint is fixed, and the
one-dimensional problems are solved by soft-thresholding at $\lambda a_\ell$ followed by
clipping to $[-R,R]$ (Karush--Kuhn--Tucker conditions).
\end{proof}

\begin{remark}[What the shifted enclosure does and does not give]\label{rem:app-shift}
The map $\theta\mapsto I(\theta)$ is a \emph{provable} enclosure for every $\theta$ in the domain: it
follows from $\norm{H_\theta}_\infty\le\norm{\theta}_a$, not from spectra observed along a trajectory.  The
window certificate is uniform because it depends on $(N,g,B,\text{rule})$ only
(Lemma~\ref{lem:app-transfer}).  Every iterate any run could reach is therefore covered,
deterministically, and the guarantee is uniform over $\Theta$: uniform validity rests on a
spectral enclosure that is proved for the whole parameter domain.  What it does \emph{not} give is the finer resolution of an oracle-tight
enclosure: the thermal range $B$, hence the resolution and the bias floor, is still set by the
whole domain, $\sup_\Theta2\beta\norm{\theta}_a$.  Only the lower end, which determines the Jensen lower bound on ideal acceptance (Lemma~\ref{lem:app-jensen}), adapts to the iterate.  On the box the a priori cost bound is unchanged;
the trajectory-evaluated expected cost and its trajectory-certified bound can improve.
\end{remark}

\begin{proposition}[State-independent schedules do not lower the certified cost]\label{prop:app-schedule}
Take $K$ certified designs with per-sample certified costs $c_k>0$ (evolution time per
accepted sample) and bias floors $b_k=2B_\Theta\tanh(\Omega_{\rm hi}(k)/4)$.  Consider a schedule
that uses design $k$ on a fraction $\alpha_k$ of the $T$ steps, in an order fixed in advance,
with $S$ samples per setting per step.  By Theorem~\ref{thm:app-learning-var}(E), whose Step~1 holds
per step with $b_{k(t)}$, $\E L(\bar\theta_T)-L^*\le a/T+\sum_k\alpha_kb_k+1/S$ with $a=\beta^2R^2m^2/2$ (box,
$\theta_0=0$, $\gamma=1/(\beta^2m)$, $a_\ell\le1$), and the certified cost is $n_{\rm set}TS\sum_k\alpha_kc_k$.
Minimising over continuous $T,S>0$ at fixed $\alpha$ gives
\[
C(\alpha)=\frac{4a\,n_{\rm set}\sum_k\alpha_kc_k}{\big(\varepsilon-\sum_k\alpha_kb_k\big)^2}\quad\text{on}\quad
\mathcal A:=\Big\{\alpha\in\Delta_K:\ \sum_k\alpha_kb_k<\varepsilon\Big\},
\]
where $\Delta_K$ is the probability simplex.  Then $\inf_{\mathcal A}C=\min\{C(e_k):\ b_k<\varepsilon\}$: no
state-independent mixture or schedule of designs has a smaller certified (E) cost than the
best single design.
\end{proposition}
\begin{proof}
(0) For fixed $\alpha$, minimising $TS$ subject to $a/T+1/S\le\varepsilon'$ with $\varepsilon'=\varepsilon-\sum_k\alpha_kb_k$
gives $a/T=1/S=\varepsilon'/2$ and $TS=4a/\varepsilon'^2$ (Corollary~\ref{cor:app-resources-var}(E)).
(1) $C$ is quasi-concave on the convex set $\mathcal A$: for $t\ge0$,
$\{\alpha\in\mathcal A:\ C(\alpha)\ge t\}=\{\alpha\in\mathcal A:\ \varphi_t(\alpha)\ge0\}$ with
$\varphi_t(\alpha)=\sum_k\alpha_kc_k-\frac{t}{4an_{\rm set}}(\varepsilon-\sum_k\alpha_kb_k)^2$, which is concave (linear minus
the square of an affine function), so its superlevel sets are convex.
(2) Fix $\alpha\in\mathcal A$ and $0<\eta'\le\varepsilon-\sum_k\alpha_kb_k$.  The polytope
$P_{\eta'}=\{\alpha'\in\Delta_K:\ \sum_k\alpha'_kb_k\le\varepsilon-\eta'\}\subseteq\mathcal A$ contains $\alpha$; its vertices are
simplex vertices $e_k$ with $b_k\le\varepsilon-\eta'$, or points on the face $\sum_k\alpha'_kb_k=\varepsilon-\eta'$, where
$C\ge4an_{\rm set}\min_kc_k/\eta'^2$.
(3) Write $\alpha$ as a convex combination of vertices of $P_{\eta'}$; quasi-concavity gives
$C(\alpha)\ge\min\{\min_{k:\,b_k\le\varepsilon-\eta'}C(e_k),\ 4an_{\rm set}\min_kc_k/\eta'^2\}$.
(4) As $\eta'\downarrow0$ the second term diverges, while the first is at least
$\min\{C(e_k):\ b_k<\varepsilon\}$, which is finite because $\sum_k\alpha_kb_k<\varepsilon$ forces $b_k<\varepsilon$ for some $k$
with $\alpha_k>0$.  Hence $C(\alpha)\ge\min\{C(e_k):\ b_k<\varepsilon\}$; the reverse inequality holds because every
feasible $e_k$ lies in $\mathcal A$.
\end{proof}

\begin{remark}[Reading of Proposition~\ref{prop:app-schedule}]
In the setting of the proposition (the expected-cost bound, constant $S$ and state-independent
mixtures of designs), accuracy annealing (cheap, less accurate samplers early) cannot lower the certified (E)
cost of the averaged iterate. State-dependent choices fall outside this comparison, including the
shifted enclosure of Proposition~\ref{prop:app-shift}, whose cost depends on $\theta_t$.  Our analysis controls
averaged and best iterates.  A corresponding last-iterate result would require a separate analysis; we do not
establish one here.
\end{remark}

\subsection{Autocorrelation reduction, pure--mixed equivalence, convex certification}\label{sec:app-convex}

\subsubsection{Reduction to the autocorrelation}

\begin{theorem}[Autocorrelation reduction]\label{thm:app-reduction}
For every control state $\rho_c$ on $\C^N$ define, for $\abs d\le N-1$,
\[
r_{\rho_c}(d)=\sum_u(\rho_c)_{u+d,u}\quad(0\le u,\,u+d\le N-1),\qquad
p_{\rho_c}(\vartheta)=\sum_{\abs d\le N-1}r_{\rho_c}(d)e^{id\vartheta}.
\]
Then
\[
K_{\rho_c}(j\mid E)=\frac1N\,p_{\rho_c}\big(\vartheta(E)-\vartheta_j\big),
\qquad r_{\rho_c}(-d)=\overline{r_{\rho_c}(d)},\qquad r_{\rho_c}(0)=1,\qquad p_{\rho_c}\ge0\ \text{on }[0,2\pi).
\]
For a pure state $\rho_c=\ket f\bra f$, $r_f(d)=\sum_uf_{u+d}\bar f_u$ and
$p_f(\vartheta)=\abs{\sum_tf_te^{it\vartheta}}^2$.  In terms of the bin offset
$\Delta=j-x(E)$ the kernel is the translation-covariant function
\begin{equation}
K_{\rho_c}(j\mid E)=\kappa(j-x(E)),\qquad \kappa(\Delta):=\frac1N\,p_{\rho_c}(-2\pi\Delta/N),
\label{eq:app-kappa}
\end{equation}
which is $N$-periodic in $\Delta$ and satisfies $\sum_{j=0}^{N-1}\kappa(j-x)=1$ for every real $x$.
\end{theorem}
\begin{proof}
$K_{\rho_c}(j\mid E)=\sum_{t,u}\overline{v_j(E)_t}(\rho_c)_{tu}v_j(E)_u
=\frac1N\sum_{t,u}(\rho_c)_{tu}e^{i(t-u)(\vartheta(E)-\vartheta_j)}$; grouping by
$d=t-u$ gives the first identity, and $\vartheta(E)-\vartheta_j=2\pi(x-j)/N$
gives \eqref{eq:app-kappa}.  Hermiticity of $\rho_c$ gives $r(-d)=\overline{r(d)}$
and $r(0)=\Tr\rho_c=1$.  Nonnegativity: $p_{\rho_c}(\vartheta)=N\bra{v(\vartheta)}\rho_c\ket{v(\vartheta)}\ge0$
with $v(\vartheta)_t=N^{-1/2}e^{-it\vartheta}$.  Normalisation:
$\sum_j\kappa(j-x)=\frac1N\sum_dr(d)e^{2\pi idx/N}\sum_je^{-2\pi idj/N}=r(0)=1$
because $\sum_je^{-2\pi idj/N}=N\delta_{d,0}$ for $\abs d<N$.
\end{proof}

\begin{lemma}[Fourier--autocorrelation representation]\label{lem:app-fourier}
Let $\widehat b_d:=\frac1N\sum_{j=0}^{N-1}b_je^{-id\vartheta_j}$ for $\abs d\le N-1$,
with $b_j=0$ off $\Pacc$.  Then
\[
W(E)=\sum_{j\in\Pacc}K_{\rho_c}(j\mid E)b_j=\sum_{\abs d\le N-1}r_{\rho_c}(d)\,\widehat b_d\,e^{id\vartheta(E)},
\qquad q(E)=e^{\beta(E-\Emin)}\,W(E),
\]
so that $q(E)$, and likewise the far-leakage part $q^{\far}_D(E)$ defined below, is a
\emph{real linear} functional of $x=(r(0),\Re r(1{:}N{-}1),\Im r(1{:}N{-}1))\in\R^{2N-1}$:
$q(E)=e^{\beta(E-\Emin)}\big[r(0)\widehat b_0+2\Re\sum_{d\ge1}r(d)\widehat b_de^{id\vartheta(E)}\big]$.
\end{lemma}
\begin{proof}
Insert Theorem~\ref{thm:app-reduction}: $\sum_jb_j\frac1Np(\vartheta-\vartheta_j)
=\sum_dr(d)e^{id\vartheta}\frac1N\sum_jb_je^{-id\vartheta_j}$.  Reality of $W$ and
$\widehat b_{-d}=\overline{\widehat b_d}$ give the second form.
\end{proof}

\begin{definition}[Far-leakage share]\label{def:app-far}
For $D>0$ bins, the part of $q$ contributed by accepted bins decoding more than
$D$ bins \emph{below} the true energy, and its two normalised versions, are
\[
q^{\far}_D(E)=e^{\zeta}\sum_{j\in\Pacc:\ j-x(E)<-D}K_{\rho_c}(j\mid E)\,e^{-\eta(j-x(E))},
\]
\[
s_D(E)=\frac{q^{\far}_D(E)}{q(E)},\qquad
s'_D(\Pgrid)=\frac{\sup_{E\in\Pgrid}q^{\far}_D(E)}{\inf_{E\in\Pgrid}q(E)} .
\]
Since $q(E)\ge\inf_{\Pgrid}q$ for every $E\in\Pgrid$, one has
$\sup_{E\in\Pgrid}s_D(E)\le s'_D(\Pgrid)$.  Throughout, the \emph{far-leakage
constraint} means the stronger form $s'_D(\Pgrid)\le\delta_{\rm far}$: this is the constraint
imposed by the linear programme (rows $q^{\far}_D(E_i)\le\delta_{\rm far}$ after the
normalisation $\min_iq_i=1$), and it is the hypothesis of the dual certificate
(Theorem~\ref{thm:app-dual}(i)--(ii)).  The pointwise share $\sup_Es_D(E)\le\delta_{\rm far}$
is the (weaker) constraint used by the $f$-domain penalty and reported as
\texttt{far\_share} in the experiments; a window is feasible for the LP problem only
if its \emph{realised} $s'_D$ is at most $\delta_{\rm far}$, and any window quoted against an LP
bound must be quoted together with its realised far share.
\end{definition}

\subsubsection{Pure equals mixed}

\begin{theorem}[Pure--mixed equivalence]\label{thm:app-pm}
Let $\mathcal P_N$ be the set of nonnegative trigonometric polynomials of degree
$\le N-1$ with mean one.  Then
\[
\{p_{\rho_c}:\ \rho_c\succeq0,\ \Tr\rho_c=1\}\ =\ \mathcal P_N\ =\ \{p_{\ket f\bra f}:\ \norm f_2=1\}.
\]
Consequently every functional of the primitive that depends on $\rho_c$ only
through $K_{\rho_c}$---$q$, $\Omega$, $q_{\min}$, $\pacc$, $s_D$, $s'_D$ and the accepted
state---takes the same set of values over pure and over mixed control states, and
every minimax window problem (with or without throughput and far-leakage
constraints, on any grid or interval) has the same optimal value over pure and
over mixed control states.
\end{theorem}
\begin{proof}
The first set is contained in $\mathcal P_N$ by Theorem~\ref{thm:app-reduction}
(nonnegativity, degree, $r(0)=1$), and contains the third trivially.  Conversely,
by the Fej\'er--Riesz theorem every nonnegative trigonometric polynomial
$p(\vartheta)=\sum_{\abs d\le N-1}c_de^{id\vartheta}$ can be written as
$p(\vartheta)=\abs{F(e^{i\vartheta})}^2$ with a polynomial $F(z)=\sum_{t=0}^{N-1}f_tz^t$
(which may be chosen with all roots in the closed unit disc).  Then
$p=p_{\ket f\bra f}$ and $\norm f_2^2=\frac1{2\pi}\int_0^{2\pi}p=c_0=1$.
\end{proof}

The spectral factor in the proof is not unique: choosing one root from each reciprocal pair of the
polynomial $z^{N-1}\sum_dr(d)z^d$ gives up to $2^{N-1}$ windows with the same kernel, hence identical sampler
statistics, that differ only in their amplitude profile $\abs{f_t}$.

\subsubsection{The convex programme and its dual certificate}

\begin{definition}[Homogenised window programme]\label{def:app-lp}
Fix a design grid $\Pgrid=\{E_1,\dots,E_n\}\subset I$, a far-leakage distance
$D$, a tolerance $\delta_{\rm far}$, and optionally a throughput floor $\alpha>0$.  With
the linear functionals $q_i(x)$, $q^{\far}_{i}(x)$ of Lemma~\ref{lem:app-fourier}
(evaluated at $E_i$) and $p_x(\vartheta)=x_0+2\Re\sum_{d\ge1}r(d)e^{id\vartheta}$,
\begin{equation}
\begin{aligned}
\text{(P)}\qquad \min_{x\in\R^{2N-1},\,R_{\rm LP}\in\R}\ R_{\rm LP}\quad\text{s.t.}\quad
& p_x(\vartheta)\ge0\ \ \forall\vartheta\in[0,2\pi),\\
& 1\le q_i(x)\le R_{\rm LP}\quad (i=1,\dots,n),\\
& q^{\far}_{i}(x)\le\delta_{\rm far}\quad (i=1,\dots,n),\qquad [\text{P2 only:}]\ \ x_0\le1/\alpha .
\end{aligned}
\label{eq:app-P}
\end{equation}
The \emph{sampled} programme (P$_{\rm s}$) replaces the positivity constraint by
$p_x(\vartheta_k)\ge0$ on a finite sample set $\{\vartheta_k\}$; it is a linear
programme.  The \emph{Gram} programme (P$_{\rm G}$) replaces it by
$x=x(\rho)$ for some $\rho\succeq0$, i.e.\ $q_i=\Tr(M_i\rho)$ with
$M_i=e^{\zeta}\sum_{j\in\Pacc}e^{-\eta(j-x(E_i))}\ket{v_j(E_i)}\bra{v_j(E_i)}\succeq0$
and analogously $M_i^{\far}$; it is a semidefinite programme.
\end{definition}

\begin{proposition}[Equivalence, convexity, bounds]\label{prop:app-lp}
\begin{enumerate}
\item[(i)] (P) and (P$_{\rm G}$) are convex and have the same optimal value
$R^*_{\rm LP}$, and $\Omega^*_{\Pgrid}:=\log R^*_{\rm LP}$ is the minimum over all control states of
$\Omega(\rho_c;\Pgrid)$ subject to $s'_D(\Pgrid)\le\delta_{\rm far}$ (and $q_{\min}(\Pgrid)\ge\alpha$
in P2).  At an optimum $\min_iq_i(x)=1$ and $x_0=r(0)=1/q_{\min}(\Pgrid)$ of the
corresponding normalised state.
\item[(ii)] (Relaxation.)  In exact arithmetic, with $R^*_{\rm LP,s}$ the value of (P$_{\rm s}$) and
$\Omega^*_I:=\inf\{\Omega(\rho_c;I):\ s'_D(I)\le\delta_{\rm far}\ [\,q_{\min}(I)\ge\alpha\,]\}$ the continuum problem,
\[
\log R^*_{\rm LP,s}\ \le\ \log R^*_{\rm LP}\ =\ \Omega^*_{\Pgrid}\ \le\ \Omega^*_I ;
\]
the programs minimise ratios $R_{\rm LP}$, and the comparison with log spreads is made after taking logarithms.  (A
floating-point solver value is not a certificate; the rigorous lower bound is
obtained from its multipliers by Lemma~\ref{lem:app-verified} and
Corollary~\ref{cor:app-interval}.)
\item[(iii)] (Upper bound.)  Let $x$ be any point with $p_x\ge0$ on the whole
circle (for instance the spectral factor of a solution of (P$_{\rm s}$), after the
repair $x_0\mapsto x_0+\epsilon$ if $\min_\vartheta p_x=-\epsilon<0$), and let
$f$ be a spectral factor.  Then $\Omega(f;\Pgrid)\ge\Omega^*_{\Pgrid}$ provided $f$
satisfies the far-leakage (and throughput) constraints on $\Pgrid$, and
$\Omega(f;I)\ge$ the continuum value provided $f$ satisfies them on $I$.  A grid
evaluation gives $\Omega(f;\Pgrid)\le\Omega(f;I)$ and checks the constraints only on
$\Pgrid$; the continuum quantities $\Omega(f;I)$, $\inf_Iq$ and $s'_D(I)$ are enclosed
rigorously by Lemma~\ref{lem:app-enclosure-window}.
\end{enumerate}
\end{proposition}
\begin{proof}
(i) By Theorem~\ref{thm:app-pm} and the Gram form of Fej\'er--Riesz
($p_x\ge0\iff x=x(\rho)$ for some $\rho\succeq0$: one direction is
Theorem~\ref{thm:app-reduction}, the other takes $\rho=ff^\dagger$), the feasible
sets of (P) and (P$_{\rm G}$) in $x$ coincide.  All constraints and the objective
are linear in $(x,R_{\rm LP})$ except $p_x\ge0$, which defines a closed convex cone; hence
convexity.  Every constraint is homogeneous of degree one in $x$ except the
normalisation $q_i\ge1$: for a normalised control state with $q_{\min}(\Pgrid)=\alpha'$,
$s'_D\le\delta_{\rm far}$ and $\Omega(\Pgrid)=\log R'$, the point $x(\rho_c)/\alpha'$ is
feasible with objective $R_{\rm LP}=R'$ and $x_0=1/\alpha'$; conversely a feasible $(x,R_{\rm LP})$
with $\min_iq_i(x)=\mu\ge1$ can be rescaled to $x/\mu$ with objective $R_{\rm LP}/\mu\le R_{\rm LP}$,
so at an optimum $\mu=1$ and $x/x_0$ is a normalised state with
$\Omega(\Pgrid)=\log R_{\rm LP}$, $s'_D\le\delta_{\rm far}$.
(ii) Sampling positivity enlarges the feasible set.  For the continuum
statement, take $\rho_c$ feasible for the continuum problem, scaled so that
$\inf_Iq=1$: then $\min_{\Pgrid}q\ge1$, $\max_{\Pgrid}q\le\sup_Iq$,
$q^{\far}_i\le\delta_{\rm far}\inf_Iq=\delta_{\rm far}$ and $x_0\le1/\alpha$, so it is feasible for (P)
with objective $\le e^{\Omega(\rho_c;I)}$.
(iii) $p_x+\epsilon\ge0$ is again a nonnegative trigonometric polynomial with a
spectral factor; a feasible point of a minimisation problem has objective value
at least the optimum.
\end{proof}

\begin{theorem}[Dual certificate]\label{thm:app-dual}
Let $\lambda,\mu,\xi\in\R^n_{\ge0}$ with $\sum_i\mu_i=1$ and $\nu\ge0$.
\begin{enumerate}
\item[(i)] (SDP form.)  If
\begin{equation}
\sum_{i=1}^n(\mu_i-\lambda_i)M_i+\sum_{i=1}^n\xi_iM_i^{\far}+\nu\,\Id\ \succeq\ 0,
\label{eq:app-cert}
\end{equation}
then every control state $\rho_c$ (pure or mixed) with $s'_D(\Pgrid)\le\delta_{\rm far}$ and
$q_{\min}(\Pgrid)\ge\alpha$ satisfies
\[
e^{\Omega(\rho_c;\Pgrid)}\ \ge\ \sum_i\lambda_i-\delta_{\rm far}\sum_i\xi_i-\frac{\nu}{\alpha}
\]
(with $\nu=0$ when no throughput floor is imposed, and $\xi=0$ when no far-leakage
constraint is imposed).
\item[(ii)] (LP form.)  Let $a_i,a_i^{\far},\pi_k\in\R^{2N-1}$ be the coefficient
vectors with $q_i(x)=\inner{a_i}x$, $q_i^{\far}(x)=\inner{a_i^{\far}}x$ and
$p_x(\vartheta_k)=\inner{\pi_k}x$.  If there are $\nu_k\ge0$ with
\begin{equation}
\sum_i(\mu_i-\lambda_i)a_i+\sum_i\xi_ia_i^{\far}+\nu\,e_0=\sum_k\nu_k\pi_k
\qquad(e_0=(1,0,\dots,0)),
\label{eq:app-cert-lp}
\end{equation}
the same conclusion holds for every control state.  In particular every dual
feasible point of the sampled LP certifies a lower bound valid for \emph{all}
control states, not only for those feasible for the sampled problem.
\item[(iii)] If the far-leakage constraint is imposed in the pointwise share
form $q^{\far}_i\le\delta_{\rm far} q_i$ instead, replace $\xi_iM_i^{\far}$ by
$\xi_i(M_i^{\far}-\delta_{\rm far} M_i)$ in \eqref{eq:app-cert}; the certified bound is then
$e^{\Omega}\ge\sum_i\lambda_i-\nu/\alpha$.
\end{enumerate}
\end{theorem}
\begin{proof}
(i) Take the trace of \eqref{eq:app-cert} against $\rho_c\succeq0$, $\Tr\rho_c=1$:
$0\le\sum_i\mu_iq_i-\sum_i\lambda_iq_i+\sum_i\xi_iq^{\far}_i+\nu
\le q_{\max}-q_{\min}\sum_i\lambda_i+\delta_{\rm far} q_{\min}\sum_i\xi_i+\nu$, using
$q_i\le q_{\max}$, $q_i\ge q_{\min}$, $q^{\far}_i\le\delta_{\rm far} q_{\min}$; divide by
$q_{\min}\ge\alpha$.  (ii) Pair \eqref{eq:app-cert-lp} with $x=x(\rho_c)$: the
right-hand side is $\sum_k\nu_kp_{\rho_c}(\vartheta_k)\ge0$ because
$p_{\rho_c}\ge0$ everywhere, and $\inner{e_0}x=r(0)=1$; conclude as in (i).
(iii) The same computation gives $\sum_i\xi_i(q^{\far}_i-\delta_{\rm far} q_i)\le0$ in place
of the $\delta_{\rm far} q_{\min}\sum\xi_i$ term.
\end{proof}

\begin{remark}[Reading off certificates from an LP solver]
For the LP \eqref{eq:app-P} solved to optimality in exact arithmetic, the dual objective
$\sum_i\lambda_i-\delta_{\rm far}\sum_i\xi_i-\nu/\alpha$ equals the primal optimum $R^*_{\rm LP,s}$;
reporting $\sum_i\lambda_i$ alone \emph{overstates} the certified bound by
$\delta_{\rm far}\sum_i\xi_i+\nu/\alpha$ whenever a far-leakage or throughput constraint is
active.  A floating-point solver returns multipliers that satisfy the dual
equality \eqref{eq:app-cert-lp} only up to a residual, and the primal value it
reports is not by itself a certificate; Lemma~\ref{lem:app-verified} turns approximate
multipliers into a rigorous bound.
\end{remark}

\subsubsection{Verified dual bound from approximate multipliers}

\begin{lemma}[Verified dual bound]\label{lem:app-verified}
Fix a design grid $\Pgrid=\{E_1,\dots,E_n\}\subset I$, positivity samples
$\{\vartheta_k\}_{k=1}^K$, a far-leakage tolerance $\delta_{\rm far}$ and a throughput floor
$q_{\rm floor}>0$.  Let $a_i,a_i^{\far},\pi_k\in\R^{2N-1}$ be the coefficient vectors of
Theorem~\ref{thm:app-dual}(ii) and $e_0=(1,0,\dots,0)$.  Let
$\lambda,\mu,\xi\in\R^n_{\ge0}$, $\nu\ge0$ and $\nu_1,\dots,\nu_K\ge0$ be \emph{arbitrary}
nonnegative numbers (for instance solver multipliers after clipping negative
entries to zero), with $s_\mu:=\sum_i\mu_i>0$, and define the \emph{residual}
\begin{equation}
\varrho:=\sum_{i=1}^n(\mu_i-\lambda_i)\,a_i+\sum_{i=1}^n\xi_i\,a_i^{\far}+\nu\,e_0-\sum_{k=1}^K\nu_k\,\pi_k\ \in\R^{2N-1}.
\label{eq:app-residual}
\end{equation}
Then every control state $\rho_c$ (pure or mixed) with $q_{\min}(I)\ge q_{\rm floor}$ and
$s'_D(I)\le\delta_{\rm far}$ satisfies
\begin{equation}
e^{\Omega(\rho_c;I)}\ \ge\ e^{\Omega(\rho_c;\Pgrid)}\ \ge\
\frac{\sum_i\lambda_i-\delta_{\rm far}\sum_i\xi_i-\big(\nu+\norm{\varrho}_1\big)/q_{\rm floor}}{\sum_i\mu_i}.
\label{eq:app-verified}
\end{equation}
The bound holds for the continuum problem (positivity on the whole circle, $\Omega$
and the constraints on $I$) although only grid energies and sampled angles enter
its computation, and it requires no feasibility, optimality or exact dual
equality of the multipliers.  If the coefficient vectors are themselves computed
with errors, $\norm{a_i-\widehat a_i}_1\le\varepsilon_a$, $\norm{a_i^{\far}-\widehat a_i^{\far}}_1\le\varepsilon_a$,
$\norm{\pi_k-\widehat\pi_k}_1\le\varepsilon_\pi$, and $\widehat\varrho$ is formed from the computed
vectors, then \eqref{eq:app-verified} holds with $\norm{\varrho}_1$ replaced by
$\norm{\widehat\varrho}_1+\varepsilon_a\sum_i(\lambda_i+\mu_i+\xi_i)+\varepsilon_\pi\sum_k\nu_k$.
\end{lemma}
\begin{proof}
Let $x$ be the coordinate vector of $r_{\rho_c}$ scaled so that $\min_{i}q_i(x)=1$,
i.e.\ $x=x(\rho_c)/q_{\min}(\Pgrid)$.  Then $x_0=r(0)/q_{\min}(\Pgrid)=1/q_{\min}(\Pgrid)\le1/q_{\min}(I)\le1/q_{\rm floor}$;
$\abs{x_d}\le x_0$ for every coordinate, because $r(d)=\frac1{2\pi}\int_0^{2\pi}p(\vartheta)e^{-id\vartheta}\,d\vartheta$
with $p\ge0$ gives $\abs{r(d)}\le r(0)$; $q^{\far}_i(x)\le\sup_Iq^{\far}_D/\inf_Iq\le\delta_{\rm far}$;
$p_x(\vartheta_k)\ge0$ for every $k$; and $\max_iq_i(x)=e^{\Omega(\rho_c;\Pgrid)}\le e^{\Omega(\rho_c;I)}$.
Pairing \eqref{eq:app-residual} with $x$,
\[
\inner{\varrho}{x}=\sum_i\mu_iq_i(x)-\sum_i\lambda_iq_i(x)+\sum_i\xi_iq^{\far}_i(x)+\nu x_0-\sum_k\nu_kp_x(\vartheta_k),
\]
so, using $q_i(x)\ge1$, $q^{\far}_i(x)\le\delta_{\rm far}$, $x_0\le1/q_{\rm floor}$ and $p_x(\vartheta_k)\ge0$,
\[
s_\mu\max_iq_i(x)\ \ge\ \sum_i\mu_iq_i(x)\ \ge\ \sum_i\lambda_i-\delta_{\rm far}\sum_i\xi_i-\frac{\nu}{q_{\rm floor}}-\abs{\inner{\varrho}{x}},
\qquad \abs{\inner{\varrho}{x}}\le\norm{\varrho}_1\norm x_\infty\le\frac{\norm{\varrho}_1}{q_{\rm floor}} .
\]
Divide by $s_\mu$.  For perturbed coefficients, $\inner{\widehat\varrho}{x}$ differs from
$\inner{\varrho}{x}$ by at most $\norm x_\infty\big(\varepsilon_a\sum_i(\lambda_i+\mu_i+\xi_i)+\varepsilon_\pi\sum_k\nu_k\big)$.
\end{proof}

\begin{remark}[Implementation]\label{rem:app-verified-impl}
(a) The LP \eqref{eq:app-P} should be solved with the explicit constraint
$x_0\le1/q_{\rm floor}$ (throughput floor $q_{\rm floor}$, multiplier $\nu$); the coordinate
bounds $\abs{x_d}\le x_0$ need not be imposed in the LP, they are used only in the
verification.  (b) After solving, clip all multipliers to $[0,\infty)$, form
$\varrho$ from \eqref{eq:app-residual} with the same coefficient vectors that were
passed to the solver, and report
$\Omega_{\rm ver}:=\log\big[\big(\sum_i\lambda_i-\delta_{\rm far}\sum_i\xi_i-(\nu+\norm{\varrho}_1)/q_{\rm floor}\big)/\sum_i\mu_i\big]$;
this is a valid lower bound for every window with $q_{\min}(I)\ge q_{\rm floor}$ and
$s'_D(I)\le\delta_{\rm far}$, and it is meaningful only when the argument of the
logarithm exceeds one.  (c) $\varrho$ must be computed with rounding-error control.  For recursive summation \citep[Chapter~4]{Higham2002} in
IEEE-754 arithmetic with unit roundoff $u$ ($=2^{-53}$ in double precision, round to nearest) and $(M-1)u<1$,
$\abs{\mathrm{fl}(\sum_iy_i)-\sum_iy_i}\le\gamma_{M-1}\sum_i\abs{y_i}$ with $\gamma_{M-1}=(M-1)u/(1-(M-1)u)$,
applied coordinate-wise ($M$ = number of summands per coordinate) and added to
$\norm{\varrho}_1$; this also requires the summands $y_i$ themselves to be enclosed.  Higher
precision alone is not a rounding-error certificate.  The canonical checker avoids this recipe
altogether: it evaluates $\varrho$ in interval arithmetic (Corollary~\ref{cor:app-interval}).  (d) The coefficient errors $\varepsilon_a$ are the dominant
floating-point limitation: the entries of $a_i$ are of size $e^{\beta(E_i-\Emin)}\abs{\widehat b_d}$,
so double-precision evaluation gives $\varepsilon_a\approx(2N-1)\,\epsilon_{\rm mach}\,e^{B}\max_d\abs{\widehat b_d}$
(times a small constant), which makes $\Omega_{\rm ver}$ informative only when the
right-hand side of \eqref{eq:app-verified} exceeds one by more than
$\varepsilon_a\sum_i(\lambda_i+\mu_i+\xi_i)/q_{\rm floor}$; interval evaluation of the
coefficients removes the estimate but not the size of the term.  (e) Since the
grid and the sampled positivity are relaxations, refining either can only raise
the LP value; $\Omega_{\rm ver}$ is valid at every refinement level.
\end{remark}

\begin{corollary}[Interval form of the verified bound]\label{cor:app-interval}
Let $[a_i]$, $[a_i^{\far}]$, $[\pi_k]$ be interval vectors (componentwise intervals with
floating-point endpoints) such that $a_i\in[a_i]$, $a_i^{\far}\in[a_i^{\far}]$, $\pi_k\in[\pi_k]$
componentwise, obtained by evaluating the exact formulas of
Lemma~\ref{lem:app-fourier} and Definition~\ref{def:app-far}
(a far row may include a bin with $\widetilde E_j=E_i-Dh$ exactly when $E_i<\Emax$: it
then equals $\lim_{E\downarrow E_i}q^{\far}_D(E)\le\sup_Iq^{\far}_D$, and
Lemma~\ref{lem:app-verified} applies unchanged)
($\widehat b_d=\frac1N\sum_jb_je^{-id\vartheta_j}$, $b_j=e^{-\beta(\widetilde E_j-\Eref)}$,
$e^{\beta(E_i-\Emin)}$, $\cos$, $\sin$) in interval arithmetic with outward rounding.
Let $\lambda,\mu,\xi\in\R^n_{\ge0}$, $\nu\ge0$, $\nu_k\ge0$ be exact rational numbers
(e.g.\ the binary floating-point values returned by the solver after clipping
negative entries to zero; they need not be dual-feasible, optimal, or satisfy
$\sum_i\mu_i=1$, but the sum of the upper-constraint multipliers must be positive,
$\sum_i\mu_i>0$), and let $\delta_{\rm far}$, $q_{\rm floor}$ be exact rationals.  Compute in
interval arithmetic
\[
[\varrho]:=\sum_i(\mu_i-\lambda_i)[a_i]+\sum_i\xi_i[a_i^{\far}]+\nu e_0-\sum_k\nu_k[\pi_k],\qquad
\overline{\norm\varrho}_1:=\sum_{d}\max\{\abs{\underline{[\varrho]_d}},\abs{\overline{[\varrho]_d}}\},
\]
and let $[\underline Y,\overline Y]$ be the interval evaluation (outward rounding) of
\[
Y:=\Big(\sum_i\lambda_i-\delta_{\rm far}\sum_i\xi_i-\big(\nu+\overline{\norm\varrho}_1\big)/q_{\rm floor}\Big)\Big/\sum_i\mu_i .
\]
If $\underline Y>0$, let $\underline{\Omega}_{\rm ver}$ be the lower endpoint of the interval
evaluation of $\log[\underline Y,\overline Y]$; then $\Omega(\rho_c;I)\ge\underline{\Omega}_{\rm ver}$ for every
control state with $q_{\min}(I)\ge q_{\rm floor}$ and $s'_D(I)\le\delta_{\rm far}$, and the bound is
informative (positive) exactly when $\underline Y>1$.  If $\underline Y\le0$ the corollary
gives no bound beyond the trivial $\Omega\ge0$, and the row is reported as \emph{not
informative}.  In particular the coefficient-error
terms $\varepsilon_a\sum_i(\lambda_i+\mu_i+\xi_i)+\varepsilon_\pi\sum_k\nu_k$ of
Lemma~\ref{lem:app-verified} and all rounding errors in forming $\varrho$, $\norm\varrho_1$,
the quotient and the logarithm are absorbed: no separate forward-error analysis of the
exponential, trigonometric or Fourier coefficients is needed.
\end{corollary}
\begin{proof}
The exact residual $\varrho$, formed from the exact coefficient vectors with the same
exact multipliers, is a fixed real vector; since $a_i\in[a_i]$ etc.\ componentwise and
interval arithmetic with outward rounding is inclusion-monotone, $\varrho\in[\varrho]$
componentwise and hence $\norm\varrho_1\le\overline{\norm\varrho}_1$.
Lemma~\ref{lem:app-verified}, applied with the \emph{exact} coefficient vectors (so
that $\varepsilon_a=\varepsilon_\pi=0$) and these multipliers, gives
$e^{\Omega(\rho_c;I)}\ge[\sum_i\lambda_i-\delta_{\rm far}\sum_i\xi_i-(\nu+\norm\varrho_1)/q_{\rm floor}]/\sum_i\mu_i
\ge[\sum_i\lambda_i-\delta_{\rm far}\sum_i\xi_i-(\nu+\overline{\norm\varrho}_1)/q_{\rm floor}]/\sum_i\mu_i=Y$
(the division is defined because $\sum_i\mu_i>0$).  The interval evaluation contains
$Y$, so $Y\ge\underline Y>0$; the logarithm is then defined and increasing on
$[\underline Y,\overline Y]$, its interval evaluation contains $\log Y$, and
$\Omega(\rho_c;I)\ge\log Y\ge\underline\Omega_{\rm ver}$.
\end{proof}

\begin{remark}[What the interval form relies on]
Only two things: (i) the exactness of the formulas that define the coefficient
vectors (Lemma~\ref{lem:app-fourier}), and (ii) the inclusion property of the
interval library used---every arithmetic operation and every elementary function
($\exp$, $\cos$, $\sin$, $\log$, division) returns an interval containing the exact
result for all inputs in the argument intervals (outward rounding).  The
multipliers are treated as the exact rational numbers they are; the LP solver's
accuracy, feasibility and duality gap play no role in the validity of
$\underline\Omega_{\rm ver}$, only in its size (a poor multiplier vector gives a large
$\overline{\norm\varrho}_1$ or a bracket below one, i.e.\ an uninformative but still
valid bound).  The grid and the sampled positivity are relaxations, so the bound
is for the continuum problem (Lemma~\ref{lem:app-verified}).
\end{remark}

\subsubsection{Continuum enclosure of a window}

\begin{lemma}[Continuum enclosure of a window]\label{lem:app-enclosure-window}
Let $f\in\C^N$ with $\norm f_2=1$, let $a_j(E)=N^{-1/2}\sum_{t=0}^{N-1}f_te^{2\pi it(\phi(E)-j/N)}$
and $K(j\mid E)=\abs{a_j(E)}^2$, and let $w_j(E)=e^{\zeta}e^{-\beta(\widetilde E_j-E)}$,
$j\in\Pacc$, be the accept weights, so that
\[
q(E)=\sum_{j\in\Pacc}K(j\mid E)\,w_j(E),\qquad
q^{\far}_D(E)=\sum_{j\in F(E)}K(j\mid E)\,w_j(E),
\]
where $F(E)=\{j\in\Pacc:\ j-x(E)<-D\}$ is the set of far bins.
\begin{enumerate}
\item[(i)] (Amplitude Lipschitz bound.)  For all $j$ and $E$,
\[
\Big|\frac{da_j}{dE}(E)\Big|\ \le\ L_a:=\frac{2\pi(1-2g)}{\Delta E}\,N^{-1/2}\sum_{t=0}^{N-1}t\,\abs{f_t}
\ \le\ \frac{2\pi(1-2g)(N-1)}{\Delta E} ,
\]
independently of $j$ and $E$; in bin units, $\Lambda:=L_ah=2\pi N^{-3/2}\sum_tt\abs{f_t}\le2\pi(N-1)/N$.
\item[(ii)] (Per-cell enclosure.)  Let $C=[E_c-h_c/2,E_c+h_c/2]$ be a cell and let
$\widehat a_j$ be computed values with $\big|\widehat a_j-\abs{a_j(E_c)}\big|\le\tau_{\rm fp}$
(floating-point tolerance).  Put $\tau_C:=L_ah_c/2+\tau_{\rm fp}$.  Then for every $E\in C$
and every $j$,
\[
K^{\rm lo}_j:=\big(\widehat a_j-\tau_C\big)_+^2\ \le\ K(j\mid E)\ \le\ \big(\widehat a_j+\tau_C\big)^2=:K^{\rm hi}_j .
\]
More generally, if only an interval $[\alpha_j^{\rm lo},\alpha_j^{\rm hi}]\ni\abs{a_j(E_c)}$ is known,
the same holds with $K^{\rm lo}_j=(\alpha_j^{\rm lo}-L_ah_c/2)_+^2$ and
$K^{\rm hi}_j=(\alpha_j^{\rm hi}+L_ah_c/2)^2$.
The accept weights are increasing in $E$, so $w_j(E)\in[w_j^{\rm lo},w_j^{\rm hi}]:=[w_j(E_c-h_c/2),w_j(E_c+h_c/2)]$,
and the far set is increasing in $E$, $F(E)\subseteq F(E_c+h_c/2)$ for $E\in C$.  Hence, for all $E\in C$,
\begin{gather*}
q_{\rm lo}(C):=\sum_{j\in\Pacc}K^{\rm lo}_jw_j^{\rm lo}\ \le\ q(E)\ \le\ \sum_{j\in\Pacc}K^{\rm hi}_jw_j^{\rm hi}=:q_{\rm hi}(C),\\
q^{\far}_D(E)\ \le\ \sum_{j\in F(E_c+h_c/2)}K^{\rm hi}_jw_j^{\rm hi}=:q^{\far}_{\rm hi}(C) .
\end{gather*}
\item[(iii)] (Rigorous bounds on the continuum.)  If the cells $\{C\}$ cover $I$, then
\[
\Omega(f;I)\le\log\max_Cq_{\rm hi}(C)-\log\min_Cq_{\rm lo}(C),\qquad
\inf_Iq\ge\min_Cq_{\rm lo}(C),\qquad
s'_D(I)\le\frac{\max_Cq^{\far}_{\rm hi}(C)}{\min_Cq_{\rm lo}(C)} ,
\]
and the discontinuities of $q^{\far}_D$ at the far-bin thresholds $x(E)=j+D$ are
covered without any one-sided limit, because the bound uses the largest far set on the cell.
\item[(iv)] (Cell count.)  To leading order in the cell width $h_c$, $\log(q_{\rm hi}(C)/q_{\rm lo}(C))\le(\eta+2\Lambda G)\,h_c/h$ with
$G:=\sqrt{e^{\zeta}e^{\eta D}/((1-e^{-\eta})q_{\min})}+\sqrt{s'_D\,e^{\zeta}e^{\eta(N-gN-j_{\rm lo})}/((1-e^{-\eta})q_{\min})}$, provided
$\tau_{\rm fp}\ll\Lambda h_c/h$; the term $\eta h_c/h=\beta h_c$ is exact and comes from the variation of the accept weights across the cell.  Hence a target width $\varepsilon_{\log}$ of $\log q$ on every cell is guaranteed by
$M\approx(\eta+2\Lambda G)N(1-2g)/\varepsilon_{\log}=(B+2\Lambda G\,N(1-2g))/\varepsilon_{\log}$ cells over $I$, and enclosing $\Omega(f;I)$ to relative accuracy $\vartheta$
needs $\varepsilon_{\log}\lesssim\vartheta\,\Omega(f;I)$.  This count is sufficient (it comes from a first-order upper bound on the cell width); it is not a lower bound on the cells a checker needs.
\end{enumerate}
\end{lemma}
\begin{proof}
(i) Differentiate under the sum: $\frac{da_j}{dE}=N^{-1/2}\sum_tf_t\,2\pi it\phi'(E)e^{2\pi it(\phi(E)-j/N)}$
with $\phi'=(1-2g)/\Delta E$; take absolute values.  The last inequality uses
$t\le N-1$ and $\sum_t\abs{f_t}\le\sqrt N$ (Cauchy--Schwarz).  (ii) By integrating the
derivative, $\abs{a_j(E)-a_j(E_c)}=\big|\int_{E_c}^{E}a_j'\big|\le L_a\abs{E-E_c}\le L_ah_c/2$ (the
mean value theorem applied to $\Re a_j$ and $\Im a_j$ separately would give only
$\sqrt2L_a$), so $\abs{a_j(E)}\in[(\abs{a_j(E_c)}-L_ah_c/2)_+,\abs{a_j(E_c)}+L_ah_c/2]$; add
$\tau_{\rm fp}$; square.  $w_j(E)=e^{\zeta}e^{\beta(E-\widetilde E_j)}$ is increasing in $E$, and
$j<x(E)-D\le x(E_c+h_c/2)-D$ shows $F(E)\subseteq F(E_c+h_c/2)$; all terms are nonnegative,
so the sums are enclosed termwise.  (iii) $\sup_Iq\le\max_Cq_{\rm hi}$, $\inf_Iq\ge\min_Cq_{\rm lo}$,
$\sup_Iq^{\far}_D\le\max_Cq^{\far}_{\rm hi}$, and $\log(u/v)\le\log\sup/\inf$.
(iv) $w_j^{\rm hi}=e^{\beta h_c}w_j^{\rm lo}$ for every $j$, so
$\log(q_{\rm hi}(C)/q_{\rm lo}(C))=\beta h_c+\log\big(\sum_jK^{\rm hi}_jw_j^{\rm lo}/\sum_jK^{\rm lo}_jw_j^{\rm lo}\big)$ exactly, with $\beta h_c=\eta h_c/h$.
$K^{\rm hi}_j-K^{\rm lo}_j\le4\tau_C\abs{a_j(E_c)}+8\tau_C^2$, so to first order the second term is at most
$4\tau_C\sum_j\abs{a_j(E_c)}w_j^{\rm lo}/q_{\rm lo}(C)$ with $\tau_C\approx\Lambda h_c/(2h)$.  Applying Cauchy--Schwarz
separately to the near bins ($j-x\ge-D$, $\sum_{\rm near}w_j\le e^{\zeta}e^{\eta D}/(1-e^{-\eta})$) and the far bins
($\sum_{\far}\abs{a_j}^2w_j=q^{\far}_D\le s'_Dq$, $\sum_{\far}w_j\le e^{\zeta}e^{\eta(N-gN-j_{\rm lo})}/(1-e^{-\eta})$), and
$\sqrt q/q_{\rm lo}\le1/\sqrt{q_{\min}}$ (to leading order), bounds this by $2\Lambda G\,h_c/h$; and $M=N(1-2g)h/h_c$.
\end{proof}

\begin{remark}[Logical structure: mathematics versus evaluation]\label{rem:app-structure}
Lemma~\ref{lem:app-enclosure-window} is an unconditional mathematical statement: for
any partition of $I$ into cells and any numbers (or intervals) known to bound
$\abs{a_j(E_c)}$ at the cell centres, the per-cell quantities of (ii) bound $q$ and
$q^{\far}_D$ on the whole cell, and (iii) bounds $\Omega(f;I)$, $\inf_Iq$ and $s'_D(I)$; no
floating-point or library assumption is part of it.  Its \emph{numerical application}
needs computed enclosures of $\abs{a_j(E_c)}$ at the $M$ cell centres, of $L_a$ and of the
weights $w_j$ at the cell endpoints, and an outward-rounded evaluation of the sums,
extremes, quotient and logarithm in (iii).  We provide two evaluations.  The
\emph{canonical} one is the interval-only path of Lemma~\ref{lem:app-arb}: it uses ball
arithmetic and directed rounding only, its output is rigorous under the correctness
of the ball-arithmetic library and IEEE-754 rounding of $+,-,\times$, and it produces
every reported enclosure.  A second evaluation by fast Fourier transform (FFT), which relies on additional
floating-point library assumptions and is used only as a cross-check, agrees with it to within
$2.4\times10^{-11}$ in $\Omega_{\rm hi}$ at equal cell counts.
\end{remark}

\begin{lemma}[Interval-only evaluation of the enclosure (canonical verification path)]\label{lem:app-arb}
Let the window be given by stored binary64 coefficients $f_{{\rm s},t}$, taken as exact
binary rationals, and let the certified window be $\widetilde f=f_{\rm s}/\norm{f_{\rm s}}_2$.
Let $g\in\{1/10,1/20\}$, $\delta_{\rm far}$ and $B$ be the exact rationals of the decimal
problem, use normalised units $\Emin=0$, $\Delta E=1$, and let the cells be
$C_c=[c/M,(c+1)/M]$, $c=0,\dots,M-1$, $M=2^L$, with centres $E_c=(c+\frac12)/M$.
Compute:
\begin{enumerate}
\item[(1)] in ball arithmetic, from exact rational arguments: $\widetilde f$; an upper bound
$\overline L_a$ of $L_a$; the weight factors $u_j=e^{\beta(\Eref-\widetilde E_j)}$, so that
$w_j(E)=u_je^{\beta E}$; and the factors $e^{\beta c_0/M}$ and $e^{\beta k/M}$ ($0\le k\le b$), whose products, formed with directed rounding in step (3), bound $e^{\beta E}$ at the cell endpoints;
\item[(2)] in ball arithmetic and without an FFT, the amplitudes at the cell centres by
batched matrix products: for $b$ consecutive cells starting at $c_0$,
\[
A=QG,\qquad Q_{kt}=e^{2\pi i\,tk\delta},\quad \delta=(1-2g)/M,\qquad
G_{tj}=N^{-1/2}\,\widetilde f_t\,e^{2\pi it\phi(E_{c_0})}\,e^{-2\pi itj/N},
\]
so that $A_{kj}=a_j(E_{c_0+k})$, all trigonometric values being evaluated at exact
rational multiples of $\pi$; and balls $[\abs{a_j(E_c)}_{\rm lo},\abs{a_j(E_c)}_{\rm hi}]$
containing $\abs{a_j(E_c)}$;
\item[(3)] either in ball arithmetic, or in binary64 after exporting the ball endpoints
with one directed-rounding step (to the next representable number in the direction
of the side the result must bound) after every correctly rounded addition,
subtraction and multiplication: with $\rho=\overline L_a/(2M)$,
$K^{\rm lo}_j=(\abs{a_j(E_c)}_{\rm lo}-\rho)_+^2$, $K^{\rm hi}_j=(\abs{a_j(E_c)}_{\rm hi}+\rho)^2$,
the sums $q_{\rm lo}(C_c)$, $q_{\rm hi}(C_c)$ and $q^{\far}_{\rm hi}(C_c)$ of
Lemma~\ref{lem:app-enclosure-window}(ii) with lower (upper) bounds of the weights
at the left (right) cell endpoint, and with the far set decided in exact rational
arithmetic as the closed set $\{j\in\Pacc:\ \widetilde E_j+Dh\le(c+1)/M\}\supseteq F(E)$ for
$E\in C_c$;
\item[(4)] in ball arithmetic from the resulting (exact) binary64 numbers, with
$\overline q:=\max_cq_{\rm hi}(C_c)$, $\underline q:=\min_cq_{\rm lo}(C_c)$ and
$\overline q^{\,\far}:=\max_cq^{\far}_{\rm hi}(C_c)$: the upper ends $\Omega_{\rm hi}$ of
$\log\overline q-\log\underline q$ and $s'^{\rm hi}_D$ of $\overline q^{\,\far}/\underline q$, and
$q_{\min}^{\rm lo}=\underline q$.
\end{enumerate}
Assume
\begin{itemize}
\item[(A1)] every ball returned by the ball-arithmetic library (FLINT/arb) contains the
exact result of the operation or function applied to all points of its argument
balls, and the conversion of a ball's midpoint and radius to binary64 is faithful
(the result is one of the two binary64 numbers adjacent to the exact value);
\item[(A2)] (only if step (3) is carried out in binary64) IEEE-754 binary64 addition,
subtraction and multiplication are correctly rounded.
\end{itemize}
Then, rigorously, $\Omega(\widetilde f;I)\le\Omega_{\rm hi}$, $\inf_Iq\ge q_{\min}^{\rm lo}$ and
$s'_D(I)\le s'^{\rm hi}_D$.  No assumption on elementary-function libraries or on an FFT
enters.
\end{lemma}
\begin{proof}
By (A1) every ball of steps (1), (2) and (4) contains the exact value: $\overline L_a\ge L_a$,
the balls of $u_j$ and $e^{\beta E}$ contain the exact weight factors, and, since
$\phi(E_{c_0+k})=\phi(E_{c_0})+k\delta$, the ball of $A_{kj}$ contains
$N^{-1/2}\sum_t\widetilde f_te^{2\pi it(\phi(E_{c_0+k})-j/N)}=a_j(E_{c_0+k})$, hence the ball of its
modulus contains $\abs{a_j(E_c)}$.  Converting a ball endpoint to binary64 and taking
one directed step outward gives a number on the correct side, by (A1) for the
conversion and (A2) for the subsequent operations: a correctly rounded result differs
from the exact one by at most half a unit in the last place, and one step to the
adjacent representable number in the required direction restores the inequality (for
a faithful conversion likewise, the exact value lying between the result and its
neighbour).
Because $h_c=1/M$ is a power of two, $\rho=\overline L_a/(2M)\ge L_ah_c/2$ is computed
exactly.  The proof of Lemma~\ref{lem:app-enclosure-window}(ii) uses only
$\abs{a_j(E)}\in[(\abs{a_j(E_c)}-L_ah_c/2)_+,\abs{a_j(E_c)}+L_ah_c/2]$ on the cell, which the
endpoints $\abs{a_j(E_c)}_{\rm lo}-\rho$ and $\abs{a_j(E_c)}_{\rm hi}+\rho$ bound outward.  All exact
summands are nonnegative, sums and products of lower (upper) bounds of nonnegative
quantities are lower (upper) bounds, and a lower bound that the directed rounding
pushes below zero only decreases $q_{\rm lo}$; hence $q_{\rm lo}(C_c)\le q(E)\le q_{\rm hi}(C_c)$
and $q^{\far}_D(E)\le q^{\far}_{\rm hi}(C_c)$ for $E\in C_c$, the closed far set containing
$F(E)$ because $\widetilde E_j<E-Dh\le(c+1)/M-Dh$.  Lemma~\ref{lem:app-enclosure-window}(iii)
and (A1) for the logarithm and the quotient in step (4) complete the proof.
\end{proof}

\begin{remark}[Implementation of the canonical path]\label{rem:app-arb-impl}
The path of Lemma~\ref{lem:app-arb} is implemented in
\texttt{experiments/qbm\_enclosure\_arb.py} with python-flint (FLINT/arb) balls of
$64$ bits, batches of $b=4096$ cells ($Q$ built once per window, $G$ once per batch),
and step (3) in binary64 with \texttt{np.nextafter} after every addition, subtraction
and multiplication and without library reductions (the sums over accepted bins are
accumulated term by term, each addition followed by a rounding step); no division,
square root, elementary function or FFT is evaluated in binary64.  The stored window
coefficients, the dyadic cell endpoints and the decimal $g$, $\delta_{\rm far}$ enter as
exact rationals, and the far sets are decided in exact rational arithmetic, so tie
bins need no separate argument.  The largest radius of an amplitude-modulus ball was
$2.6\times10^{-18}$.  All reported continuum enclosures ($\Omega_{\rm hi}$, $q_{\min}^{\rm lo}$,
$s'^{\rm hi}_D$) are the outputs of this path.
\end{remark}

\begin{remark}[Validity versus tightness of the enclosures]\label{rem:app-grid}
\emph{(a) Validity.}  Lemma~\ref{lem:app-enclosure-window}, evaluated by the interval-only
path of Lemma~\ref{lem:app-arb}, turns a grid witness into rigorous continuum
statements: the three quantities of (iii) are exactly the inputs that
Theorem~\ref{thm:app-learning-var} needs ($\Omega^*\ge\Omega(f;I)$, $q_{\min}\le\inf_Iq$) and that the
far-leakage feasibility of an upper-bound witness requires ($s'_D(I)\le\delta_{\rm far}$).
These bounds are valid for every cell count; more cells only make them tighter.  In
particular the four extended-decoding witnesses at $N=32$, $g=0.1$, $B\in\{1,2,4,8\}$ have
loose but rigorous enclosures ($\Omega_{\rm hi}\approx1.5$--$1.8\times10^{-5}$ at $2^{24}$ cells), and they are valid
learning inputs: by Corollary~\ref{cor:app-bias} the systematic gradient bias is at most
$2\beta\norm{A_\ell}\tanh(\Omega_{\rm hi}/4)\le9\times10^{-6}\,\beta\norm{A_\ell}$, and the throughput
floor $q_{\min}\ge q_{\min}^{\rm lo}$ ($0.48$--$0.91$ for these rows; the smallest is $0.4855$) enters the resource bound
\eqref{eq:app-resource}.

\emph{(b) Tightness.}  How close a witness is to optimal is measured by the gap between its $\Omega_{\rm hi}$ and
the interval-verified lower bound of Corollary~\ref{cor:app-interval}.  By Lemma~\ref{lem:app-enclosure-window}(iv),
resolving a rule-B witness with $\Omega\sim10^{-7}$ at $N=32$, $B=8$ ($G\approx11$) to $10\%$ relative accuracy
with these first-order sufficient cell counts would need $\sim10^{11}$ cells (the weight term $B/\varepsilon_{\log}$ adds under $1\%$), whereas the rule-A witnesses ($\Omega\approx0.69$)
and the $N=16$ witnesses need only $\sim10^6$--$10^7$; the loose rows reflect this cost, not a failure of
certification.

\emph{(c) Terminology.}  A window has \emph{verified bounds} when Lemma~\ref{lem:app-enclosure-window}(iii), evaluated
via Lemma~\ref{lem:app-arb}, gives $\Omega_{\rm hi}$ and $q_{\min}^{\rm lo}$ on all of $I$ (valid bounds need not establish
feasibility); it is \emph{certified feasible} when the same enclosure also proves $q_{\min}(I)\ge q_{\rm floor}$ and $s'_D(I)\le\delta_{\rm far}$; and a
certified-feasible LP witness is \emph{certified near-optimal} when, in addition, $\Omega_{\rm hi}\le1.25\,\Omega_{\rm ver}$ with
the interval-verified lower bound of Corollary~\ref{cor:app-interval}, and \emph{loose} otherwise.  Every other reported
$\Omega(f;I)$ is a value \emph{evaluated on a grid} ($128N+1$ energies with local
refinement), which satisfies $\Omega(f;\Pgrid)\le\Omega(f;I)$ and is therefore neither an
upper bound on the continuum value nor a proof of feasibility.
\end{remark}

\subsection{The boundary floor of standard decoding and its reduction by extended decoding}\label{sec:app-boundary}

Throughout this subsection $\kappa$ is the kernel \eqref{eq:app-kappa} of an
arbitrary control state, $a:=j_{\rm lo}-gN=\lceil gN\rceil-gN\in[0,1)$ is the
fractional offset of the lowest rule-A bin, $n_P=j_{\rm hi}-j_{\rm lo}+1=N-2j_{\rm lo}+1$
is the number of rule-A bins, and all statements refer to the exact finite
model of Definition~\ref{def:app-q}.  At $\Emin$ the accepted offsets are
$a,a+1,\dots,a+n_P-1$ and the rejected ones are $a-1,\dots,a-j_{\rm lo}$ (bins
$0,\dots,j_{\rm lo}-1$) and $a+n_P,\dots,a+n_P+j_{\rm lo}-2$ (bins
$j_{\rm hi}+1,\dots,N-1$); at $\Emax$ the accepted offsets are
$-a,-a-1,\dots,-a-(n_P-1)$, the rejected ones $-a+1,\dots,-a+j_{\rm lo}-1$ and,
after wrapping, $-a+j_{\rm lo},\dots,-a+2j_{\rm lo}-1$.  Define the edge masses
\[
\kappa_<(a)=\sum_{i=1}^{j_{\rm lo}}\kappa(a-i),\quad
w_{\min}=\sum_{i=n_P}^{n_P+j_{\rm lo}-2}\kappa(a+i),\quad
\kappa_>(a)=\sum_{i=1}^{j_{\rm lo}-1}\kappa(i-a),\quad
w_{\max}=\sum_{i=j_{\rm lo}}^{2j_{\rm lo}-1}\kappa(i-a),
\]
so that the accepted kernel mass is $1-\kappa_<(a)-w_{\min}$ at $\Emin$ and
$1-\kappa_>(a)-w_{\max}$ at $\Emax$.

\begin{lemma}[Exact edge identities, rule A]\label{lem:app-identity}
For every integer $1\le k\le n_P-1$,
\begin{align}
q(\Emin+kh)&=q(\Emin)+\sum_{i=1}^{k}\kappa(a-i)\,e^{\eta(i-a)}-\sum_{i=n_P-k}^{n_P-1}\kappa(a+i)\,e^{-\eta(a+i)},\label{eq:app-idmin}\\
q(\Emax-kh)&=q(\Emax)+\sum_{i=1}^{k}\kappa(i-a)\,e^{-\eta(i-a)}-\sum_{i=n_P-k}^{n_P-1}\kappa(-a-i)\,e^{\eta(a+i)}.\label{eq:app-idmax}
\end{align}
The last sum in \eqref{eq:app-idmax} consists of accepted bins decoding
$a+i\ge a+n_P-k$ bins below $\Emax$; it is bounded by $q^{\far}_D(\Emax)$
whenever $a+n_P-k>D$.
\end{lemma}
\begin{proof}
With $u:=j_{\rm lo}-x$ the rule-A distortion is $\Phi(u)=\sum_{i=0}^{n_P-1}\kappa(u+i)e^{-\eta(u+i)}$
($\zeta=0$), and $\Phi(u-1)-\Phi(u)=\kappa(u-1)e^{-\eta(u-1)}-\kappa(u+n_P-1)e^{-\eta(u+n_P-1)}$
by re-indexing.  Iterating $k$ times from $u=a$ (i.e.\ $x=gN$, $E=\Emin$) gives
\eqref{eq:app-idmin}; iterating in the other direction from $u=-a-(n_P-1)$ ($E=\Emax$),
i.e.\ $\Phi(u+1)-\Phi(u)=\kappa(u+n_P)e^{-\eta(u+n_P)}-\kappa(u)e^{-\eta u}$,
gives \eqref{eq:app-idmax}.
\end{proof}

\begin{proposition}[Boundary floor of rule A]\label{prop:app-floor}
Assume $q>0$ on $I$ and $j_{\rm lo}\le N(1-2g)$, so that the comparison energies in the proof lie inside $I$. Logarithmic forms below require positive logarithm arguments; in (iv) assume $w_{\min}+\epsilon_+<1$. The geometric condition holds for every $(N,g)$ pair certified in the experiments.
Let $\Omega_{\rm A}=\Omega(\rho_c;I)$ under rule A and
$\epsilon_+:=e^{-\eta(a+n_P-j_{\rm lo})}$ ($=e^{-\eta(N-3j_{\rm lo}+1+a)}\approx e^{-B(1-3g)/(1-2g)}$).
\begin{enumerate}
\item[(i)] (Lower edge, unconditional.)
\[
e^{\Omega_{\rm A}}\ \ge\ 1+\frac{e^{\eta(1-a)}\kappa_<(a)-\epsilon_+}{1-\kappa_<(a)-w_{\min}} .
\]
In particular, if $\kappa_<(a)\ge\tfrac12$ and $\epsilon_+<1$, then $\Omega_{\rm A}\ge\log 2+\log(1-\epsilon_+)$.
\item[(ii)] (Upper edge, under the far-leakage constraint $s'_D\le\delta_{\rm far}$ and $a+n_P-j_{\rm lo}+1>D$.)
\[
e^{\Omega_{\rm A}}\ \ge\ (1-\delta_{\rm far})\Big[1+e^{-\eta(D+gN-1)}\frac{\kappa_>(a)}{1-\kappa_>(a)-w_{\max}}\Big].
\]
\item[(iii)] (Integer $gN$.)  If $gN\in\Z$ then $a=0$ and
$\kappa_<(0)+\kappa_>(0)=1-\kappa(0)-\kappa_{\far}$ with
$\kappa_{\far}:=\sum_{i=gN}^{N-gN-1}\kappa(i)$ the mass at offsets at least $gN$
bins above (equivalently at least $gN+1$ below).  Hence
$\max\{\kappa_<(0),\kappa_>(0)\}\ge\tfrac12(1-\kappa(0)-\kappa_{\far})$.
\item[(iv)] (Symmetric kernels.)  If $\kappa(\Delta)=\kappa(-\Delta)$ (e.g.\ any real
symmetric window such as Kaiser, Dolph--Chebyshev or DPSS), then
$\kappa_>(a)=\kappa_<(a)-\kappa(a-j_{\rm lo})$; for integer $gN$ this gives
$\kappa_<(0)=\tfrac12(1-\kappa(0)-\kappa_{\far}+\kappa(gN))\ge\tfrac12(1-\kappa(0)-\kappa_{\far})$ and, by (i),
\[
\Omega_{\rm A}\ \ge\ \log\frac{2\,(1-w_{\min}-\epsilon_+)}{1+\kappa(0)+\kappa_{\far}-2w_{\min}}
\ \ge\ \log\frac{2}{1+\kappa(0)}-\kappa_{\far}-\frac{w_{\min}+\epsilon_+}{1-w_{\min}-\epsilon_+} .
\]
\end{enumerate}
\end{proposition}
\begin{proof}
(i) Take $k=j_{\rm lo}$ in \eqref{eq:app-idmin}.  Each term of the first sum has
$i\ge1$, so $e^{\eta(i-a)}\ge e^{\eta(1-a)}$ and the sum is $\ge e^{\eta(1-a)}\kappa_<(a)$;
the second sum is $\le e^{-\eta(a+n_P-j_{\rm lo})}\sum_i\kappa\le\epsilon_+$.
Since $b_j\le1$, $q(\Emin)\le\sum_{i=0}^{n_P-1}\kappa(a+i)=1-\kappa_<(a)-w_{\min}$.
The denominator is positive because $0<q(\Emin)\le1-\kappa_<(a)-w_{\min}$.  If the numerator
$e^{\eta(1-a)}\kappa_<(a)-\epsilon_+$ is nonnegative, dividing the lower bound on the increment by the upper bound on
$q(\Emin)$ gives $e^{\Omega_{\rm A}}\ge q(\Emin+j_{\rm lo}h)/q(\Emin)\ge1+(e^{\eta(1-a)}\kappa_<(a)-\epsilon_+)/(1-\kappa_<(a)-w_{\min})$;
if it is negative, the right-hand side is below $1$ and the bound holds trivially because $e^{\Omega_{\rm A}}\ge1$.
If $\kappa_<(a)\ge\frac12$ and $\epsilon_+\le\frac12$, the numerator is $\ge\frac12-\epsilon_+\ge0$ and the
denominator $\le\frac12$, so $e^{\Omega_{\rm A}}\ge2-2\epsilon_+$; if $\epsilon_+>\frac12$, then $2-2\epsilon_+<1$ and the bound is trivial.

(ii) Take $k=j_{\rm lo}-1$ in \eqref{eq:app-idmax}: the first sum is
$\ge e^{-\eta(j_{\rm lo}-1-a)}\kappa_>(a)=e^{-\eta(gN-1)}\kappa_>(a)$ and the second
is at most $q^{\far}_D(\Emax)\le\delta_{\rm far} q_{\min}\le\delta_{\rm far} q(\Emax)$.  Split
$q(\Emax)$ into offsets in $[-D,0]$ and below $-D$: the first part is at most
$e^{\eta D}$ times the accepted mass $1-\kappa_>(a)-w_{\max}$, the second is
$\le\delta_{\rm far} q(\Emax)$, so $q(\Emax)\le e^{\eta D}(1-\kappa_>(a)-w_{\max})/(1-\delta_{\rm far})$.
Combine: $e^{\Omega_{\rm A}}\ge q(\Emax-(j_{\rm lo}-1)h)/q(\Emax)\ge1-\delta_{\rm far}+e^{-\eta(gN-1)}\kappa_>(a)/q(\Emax)$.

(iii) For $a=0$ the sets $\{-1,\dots,-gN\}$, $\{1,\dots,gN-1\}$, $\{0\}$ and
$\{gN,\dots,N-gN-1\}$ partition $\Z_N$; use $\sum_{\Delta\in\Z_N}\kappa(\Delta)=1$.

(iv) Symmetry maps the offsets $i-a$, $1\le i\le j_{\rm lo}-1$, onto $a-i$.  For
$a=0$, $\kappa_<(0)=\kappa_>(0)+\kappa(-gN)$, and (iii) gives
$2\kappa_<(0)-\kappa(gN)=1-\kappa(0)-\kappa_{\far}$.  The right-hand side of (i)
is increasing in $\kappa_<$ (its derivative has the sign of
$e^{\eta(1-a)}(1-w_{\min})-\epsilon_+>0$), so we may insert
$\kappa_<=M:=\frac12(1-\kappa(0)-\kappa_{\far})$ and use $e^{\eta}\ge1$:
\[
e^{\Omega_{\rm A}}\ \ge\ 1+\frac{M-\epsilon_+}{1-M-w_{\min}}
=\frac{1-w_{\min}-\epsilon_+}{1-M-w_{\min}}
=\frac{2(1-w_{\min}-\epsilon_+)}{1+\kappa(0)+\kappa_{\far}-2w_{\min}} .
\]
For the second inequality use $-\log(1+\kappa(0)+\kappa_{\far}-2w_{\min})\ge-\log(1+\kappa(0))-\kappa_{\far}$
and $\log(1-y)\ge-y/(1-y)$ with $y=w_{\min}+\epsilon_+$.
\end{proof}

\begin{remark}[What the proposition does and does not show]\label{rem:app-floor}
(a) \emph{Role of the offset $a=\lceil gN\rceil-gN$; the hypothesis concerns the kernel.}
At $\Emin$ the two lattice points nearest to the true position are $a-1$
(rejected, distance $1-a$) and $a$ (accepted, distance $a$); at $\Emax$ they are
$1-a$ (rejected) and $-a$ (accepted).  If $a\ge\frac12$ the nearest bin is
\emph{rejected} at both edges; if $a<\frac12$ it is \emph{accepted} at both edges.
Symmetry of the window alone does \emph{not} imply the hypothesis $\kappa_<(a)\ge\frac12$
of (i): the real symmetric window $f_{15}=f_{16}=2^{-1/2}$ (all other $f_t=0$) at
$N=32$, $g=0.1$ ($a=0.8$) has $\kappa(\Delta)=[1+\cos(2\pi\Delta/N)]/N$ and
$\kappa_<(a)=0.2403$, because most of its mass lies more than $j_{\rm lo}$ bins from the
true position.  What pairing does give is the following.  Let
$\kappa_{\rm wrap}:=\sum_{i=j_{\rm lo}}^{n_P-1}\kappa(a+i)$ be the accepted mass at least
$j_{\rm lo}$ lattice points above the true position.  For a kernel that is symmetric
and non-increasing in $\abs\Delta$ on $[0,N/2]$ and $a\ge\frac12$, pairing the offsets
$a-k-1$ and $a+k$ ($0\le k\le j_{\rm lo}-1$; distances $k+1-a\le k+a$) gives
$\kappa(a-k-1)\ge\kappa(a+k)$, hence $\kappa_<(a)\ge\frac12(1-w_{\min}-\kappa_{\rm wrap})$
and, inserting this into (i) (whose right-hand side increases with $\kappa_<$),
\[
\Omega_{\rm A}\ \ge\ \log\frac{2(1-w_{\min}-\epsilon_+)}{1-w_{\min}+\kappa_{\rm wrap}}
\ \ge\ \log2-\kappa_{\rm wrap}-\frac{w_{\min}+\epsilon_+}{1-w_{\min}-\epsilon_+} ,
\]
which is informative only for kernels concentrated within $j_{\rm lo}$ bins
($\kappa_{\rm wrap}=0.38$ for the example above); the logarithmic form assumes $w_{\min}+\epsilon_+<1$.  For tapers with sidelobes, or when
$\kappa_{\rm wrap}$ is not small, the hypothesis is checked numerically.  With
$N=32$, $g=0.1$ one has $a=0.8$: the tuned Kaiser, Dolph--Chebyshev and DPSS tapers of
our experiments have $\kappa_<(a)=0.55$--$0.66$ and lie above $\log2$, and the
sampled LP optimum agrees with $\log(2-\delta_{\rm far})$ to six digits; with $N=64$, $g=0.1$ ($a=0.6$) these tapers
have $\kappa_<(a)=0.53$--$0.55$ and lie at $0.85$--$0.93$, and the best-found window at $0.6928$ (no LP
certificate at $N=64$).  (Ramped, i.e.\ asymmetric, tapers and the LP windows need not
meet the hypothesis and mostly do not.)  With $N=16$,
$g=0.1$ or $N=32$, $g=0.05$ one has $gN=1.6$, $a=0.4$: the first accepted bin
is only $0.4$ bins above the $\Emin$ position, the tested kernels reject less than
half of their mass at both edges, the unconditional floor (i) drops to
$\log(1+e^{0.6\eta}\kappa_<(a)/(1-\kappa_<(a)))$ with $\kappa_<(a)\approx0.24$--$0.42$,
and the far-constrained LP optima are $0.46$, $0.48$, $0.49$, $0.52$
($N=16$, $B=1,2,4,8$) and $0.52$ ($N=32$, $g=0.05$, $B=8$), all below $\log2=0.693$
(verification status of each row as in the experimental appendix).
What is proved is therefore conditional: (i) lower-bounds the worst-case log spread
$\Omega_{\rm A}$ over $I$, and hence the trace-distance \emph{guarantee} of
Theorem~\ref{thm:main-transfer}, for every window whose kernel satisfies
$\kappa_<(a)\ge\frac12$; it does not lower-bound the actual state or training error for a
particular Hamiltonian, whose spectrum may avoid the edges of $I$ (in our training runs
at $\eta=1.25$ standard decoding matches the exact-state loss).  That every
far-leakage-feasible window is pinned at $\log2$ when $a\ge\frac12$ is
Conjecture~\ref{conj:app-floor}, supported only in the verified cases; the certified
constrained optima lie between $0.46$ and $0.69$ in the geometries we verified; and
extended decoding reduces the lower-edge deficit as quantified in
Proposition~\ref{prop:app-modelB}(iii), which in the verified and tested regimes
lowers $\Omega$ by orders of magnitude.
(b) The upper-edge bound (ii) is weak because the accepted downward mass at
$\Emax$ is amplified by up to $e^{\eta D}$, and a kernel biased upward by a few
bins can trade rejected upper mass against amplified lower mass.  A one-sided
kernel with small $\kappa_<(a)$ therefore escapes (i), and (ii) alone does not
force $\log2$: the LP-optimal rule-A window at $N=32$, $B=8$ is such a kernel
(bias $+2.4$ bins, $\kappa_<(a)=0.17$, $q(\Emin)=q(\Emax)=\tfrac12q_{\max}$) and nevertheless
has a verified bracket $[0.6926,0.6933]$ around $\log2$, which we attribute to the far-leakage constraint together with the
continuum of fractional positions, which our lattice identities do not exploit.
(c) The far-leakage-constrained LP of Section~\ref{sec:app-convex} returns
$R^*_{\rm LP}=2-\delta_{\rm far}$ to six digits for rule~A at $N=32$, $g=0.1$,
$B\in\{1,2,4,8\}$ and $\delta_{\rm far}=10^{-3}$, i.e.\ $\log(2-\delta_{\rm far})=0.69265$, with
dual multipliers $\sum_i\lambda_i=2$, $\delta_{\rm far}\sum_i\xi_i=\delta_{\rm far}$.  The solver
value is not itself a certificate (nor is its agreement with the evaluated
solution); the rigorous statement is the interval-verified lower bound
$\underline\Omega_{\rm ver}$ of Corollary~\ref{cor:app-interval} computed from these
multipliers, together with a continuum-enclosed witness
(Lemma~\ref{lem:app-enclosure-window}).  These give $0.6926\le\Omega^*_{\rm A}\le0.6933$ for
each $B\in\{1,2,4,8\}$: the verified continuum brackets contain $\log(2-\delta_{\rm far})$, and the
sampled LP values agree with this expression to the reported precision.  Exact equality for
the continuum problem remains conjectural.  We therefore state:
\end{remark}

\begin{conjecture}[Two-sided $\log 2$ floor for $a\ge\frac12$]\label{conj:app-floor}
Fix $\delta_{\rm far}\in(0,1)$ and the locality $D=4$ used throughout (more generally, a fixed $D$
small compared with $N-gN-\lceil gN\rceil$).  For rule A with $a=\lceil gN\rceil-gN\ge\frac12$:
(a) every control state satisfying $s'_D(I)\le\delta_{\rm far}$ has
$e^{\Omega_{\rm A}}\ge2-\delta_{\rm far}-\varepsilon_{N,g,B}$, where $\varepsilon_{N,g,B}\ge0$ tends to $0$ with $\epsilon_+$
(i.e.\ is exponentially small in $B$); and (b) the bound is attained up to the same error, so that
$\Omega^*_{\rm A}=\log(2-\delta_{\rm far})$ up to exponentially small terms in $B$.  The restriction on $D$
is needed: for $D\ge N-gN-\lceil gN\rceil$ no accepted bin ever decodes more than $D$ bins below the
true position, the constraint is vacuous, and the unconstrained optimum
(grid-evaluated $\Omega=1.77\times10^{-6}$ at $N=32$, $B=8$) would violate (a).  The conjecture is supported, for
$(N,g)=(32,0.1)$, $D=4$ and $B\in\{1,2,4,8\}$ only, by the interval-verified lower bounds and
continuum-enclosed witnesses reported in the experimental appendix (brackets $[0.6926,0.6933]$); at $(64,0.1)$ the
best-found standard-rule window gives $0.6928$ on the grid (the LP did not converge
there, so no lower bound exists).  It is
proved here only for kernels with $\kappa_<(a)\ge\frac12$
(Proposition~\ref{prop:app-floor}(i)).  For $a<\frac12$ the
constrained optimum is strictly below $\log2$ and increases with $\eta$ (observed
$0.46$--$0.52$ at $a=0.4$); no closed form is claimed.
\end{conjecture}

\begin{proposition}[Extended decoding (rule B)]\label{prop:app-modelB}
Consider the accepted set $\Pacc_{\rm B}=\{j_{\rm lo}^{\rm B},\dots,N-1\}$ with
$j_{\rm lo}^{\rm B}=\max(1,\lceil gN\rceil-m_{\rm ext})$, and the reference
$\Eref=\widetilde E_{j_{\rm lo}^{\rm B}}$.
\begin{enumerate}
\item[(i)] (Admissibility and gauge cost.)  $b_j\le1$ on $\Pacc_{\rm B}$, $\zeta=-\eta(gN-j^{\rm B}_{\rm lo})$, and
\[
q_{\rm B}(E)=e^{-\eta(gN-j^{\rm B}_{\rm lo})}\sum_{j=j^{\rm B}_{\rm lo}}^{N-1}\kappa(j-x(E))\,e^{-\eta(j-x(E))} .
\]
Compared with the same accepted set weighted relative to $\Emin$ (which is
inadmissible, see below), every accept weight, and hence $q_{\rm B}$, carries the constant gauge factor
$e^{\zeta}=e^{-\eta(gN-j^{\rm B}_{\rm lo})}$ ($<1$ when $j^{\rm B}_{\rm lo}<gN$); the accepted state is unaffected
(Lemma~\ref{lem:app-gauge}).  The gauge factor is not the ratio of the rule-B and rule-A
acceptance probabilities, nor the rule-B acceptance relative to the ideal sampler, which is
$\pacc/\pid=\E_p[q_{\rm B}]$ (Lemma~\ref{lem:app-gauge}(iii)): rule B also accepts the bins
$j^{\rm B}_{\rm lo},\dots,\lceil gN\rceil-1$, so $q_{\rm B}(E)/q_{\rm A}(E)$ depends on $E$ and on the kernel.
The change of reference alone does not change $\Omega$; any reduction of $\Omega$ comes from the added bins.  The reference $\Emin$ itself is inadmissible for
$\Pacc_{\rm B}$ when $j^{\rm B}_{\rm lo}<gN$ because then $b_j>1$ for the bins decoding below $\Emin$.
\item[(ii)] (Local model and boundary error.)  Set $M_-:=gN-j^{\rm B}_{\rm lo}$
and $M_+:=gN-1$, and define the \emph{local tilted sum}
\[
\Lambda(x):=\sum_{j\in\Z:\ -M_-\le j-x\le M_+}\kappa(j-x)\,e^{-\eta(j-x)} .
\]
$\Lambda$ is $1$-periodic in $x$, every $j$ in the sum lies in $\Pacc_{\rm B}$ for
every $x\in[gN,N-gN]$, and $e^{-\zeta}q_{\rm B}(x)=\Lambda(x)+\Lambda_{\rm out}(x)$
with $\Lambda_{\rm out}(x)=\sum_{j\in\Pacc_{\rm B}:\ j-x\notin[-M_-,M_+]}\kappa(j-x)e^{-\eta(j-x)}\ge0$.
If $\inf_x\Lambda(x)>0$ (the local band carries kernel mass at every fractional position; this is
not implied by the parameter conditions alone and is checked for each window), then
\[
\Omega_{\rm B}\ \le\ \Omega_\Lambda+\frac{\sup_x\Lambda_{\rm out}(x)}{\inf_x\Lambda(x)},\qquad
\Omega_\Lambda:=\osc_{x\in[0,1)}\log\Lambda(x),
\]
and $\Lambda_{\rm out}$ consists of (a) the upper tail beyond $gN-1$ bins above,
weighted by at most $e^{-\eta(gN-1)}$; (b) the lower tail between $M_-$ and $D$
bins below, weighted by at most $e^{\eta D}$ (absent if $M_-\ge D$); (c) far
leakage more than $D$ bins below, including the wrapped upper tail beyond
offset $j_{\rm lo}^{\rm B}+gN$, bounded by $e^{-\zeta}\delta_{\rm far}\,q_{\min}$ under the
far-leakage constraint.
\item[(iii)] (Reduction of the lower-edge deficit.)  At $\Emin$ rule B accepts the
$m'=\lceil gN\rceil-j^{\rm B}_{\rm lo}$ ($=m_{\rm ext}$ unless $j^{\rm B}_{\rm lo}=1$) lattice points $a-1,\dots,a-m'$ that rule A
rejects, so the deficit entering Proposition~\ref{prop:app-floor}(i) is reduced
from $\kappa_<(a)$ to $\sum_{i=m'+1}^{\lceil gN\rceil}\kappa(a-i)$, the kernel mass on the
$j^{\rm B}_{\rm lo}$ lowest bins, all more than $m'$ lattice points below the true position; the lower-edge floor
disappears as soon as this mass is negligible.  At $\Emax$ no near-above offset is
rejected; the only rejected bins $0,\dots,j^{\rm B}_{\rm lo}-1$ catch the wrapped
upper tail at offsets $j_{\rm lo}^{\rm A}-a,\dots,j^{\rm A}_{\rm lo}-a+j^{\rm B}_{\rm lo}-1$
(with $j^{\rm A}_{\rm lo}=\lceil gN\rceil$).
\end{enumerate}
\end{proposition}
\begin{proof}
(i) $\widetilde E_j$ is increasing in $j$, so $\Eref=\widetilde E_{j^{\rm B}_{\rm lo}}=\min_{\Pacc_{\rm B}}\widetilde E_j$
and $b_j\le1$; $\Emin-\Eref=h(gN-j^{\rm B}_{\rm lo})$ gives $\zeta$; insert into \eqref{eq:app-q}.
(ii) Periodicity: replacing $x$ by $x+1$ and $j$ by $j+1$ maps the index set onto
itself.  For $x\ge gN$, $j\ge x-M_-\ge gN-M_-=j^{\rm B}_{\rm lo}$, and for $x\le N-gN$,
$j\le x+M_+\le N-1$.  The decomposition is by definition; then
$\inf q_{\rm B}\ge e^{\zeta}\inf\Lambda$, $\sup q_{\rm B}\le e^{\zeta}(\sup\Lambda+\sup\Lambda_{\rm out})$,
and $\log(A+C)\le\log A+C/A$ for $A>0$, $C\ge0$, applied with $A=\sup\Lambda/\inf\Lambda\ge1$.
The three pieces of $\Lambda_{\rm out}$ are the offset ranges $(M_+,\infty)$,
$[-D,-M_-)$ and $(-\infty,-D)$ intersected with $\Pacc_{\rm B}-x$; the weights are
monotone in the offset, and (c) is $e^{-\zeta}q^{\far}_D(x)$.
(iii) Compare the accepted offset sets of the two models at $x=gN$ and $x=N-gN$.
\end{proof}

\subsection{Thermal tail and the truncated certificate}\label{sec:app-thermal}

\begin{proposition}[Thermal tail]\label{prop:app-tail}
Let $H$ act on $n$ qubits with ground energy $E_0$ and let $c\ge0$.
\begin{enumerate}
\item[(i)] The Gibbs weight of the eigenvalues above $E_0+(n\ln2+c)/\beta$ is at most $e^{-c}$.
\item[(ii)] If only an upper bound $E_0\le E_0^+$ is known (e.g.\ $E_0^+=0$ for traceless
generators, Lemma~\ref{lem:app-enclosure}), the Gibbs weight outside
\[
\mathcal S_c:=\big[\Emin,\ E_0^++(n\ln2+c)/\beta\big]
\]
is at most $e^{-c}$; in bins, $\mathcal S_c$ has length $(E_0^+-\Emin)/h+(n\ln2+c)/\eta$.
\item[(iii)] For the interval $[\Emin,\Emin+(n\ln2+c)/\beta]$ measured from the lower end
of the enclosure, the tail weight is at most
\[
e^{-c}\,e^{\beta(E_0-\Emin)}\ \le\ e^{-c}\,e^{\beta(E_0^+-\Emin)}=e^{-c'},\qquad c':=c-\beta(E_0^+-\Emin),
\]
which equals $e^{-c}$ only when the enclosure is tight at the bottom ($E_0=\Emin$).
\end{enumerate}
\end{proposition}
\begin{proof}
$Z\ge\Tr\Pi_0e^{-\beta E_0}\ge e^{-\beta E_0}$, so every eigenvalue has weight
$p_a/\Tr\Pi_a\le e^{-\beta(E_a-E_0)}$, and at most $2^n$ eigenvalues (with multiplicity)
exceed any cut.  (i): each exceeding eigenvalue has weight $\le e^{-(n\ln2+c)}=2^{-n}e^{-c}$.
(ii): $E_a\notin \mathcal S_c$ implies $E_a>E_0+(n\ln2+c)/\beta$ because $E_0\le E_0^+$ (and $E_a\ge E_0\ge\Emin$).
(iii): $E_a>\Emin+(n\ln2+c)/\beta$ gives $E_a-E_0>(n\ln2+c)/\beta-(E_0-\Emin)$.
\end{proof}

\begin{remark}[The factor $e^{\beta(E_0-\Emin)}$ is real]
The bound cannot be measured from $\Emin$ without it: if all $2^n$ levels sit at
$E_0=\Emin+\Delta$ with $\Delta>(n\ln2+c)/\beta$, the whole Gibbs weight lies above
$\Emin+(n\ln2+c)/\beta$.  In an experiment whose enclosure is the exact spectral
range widened by a margin $\mu$ on each side, $E_0^+=\Emin+\mu$ is known and
$\beta(E_0^+-\Emin)=B\mu/\Delta E$ (for the $\pm2\%$ margin of the exact-Gibbs-state experiment, $E_0^+=\Emin+0.02\cdot\text{range}=\Emin+0.019\,\Delta E$
and $\beta(E_0^+-\Emin)=B\cdot0.02/1.04$, i.e.\ a factor $1.85$ at $B=32$); the clean alternative is to place
the cut at $E_0^++(n\ln2+c)/\beta$ as in (ii).
\end{remark}

\begin{theorem}[Truncated certificate: master inequality]\label{thm:app-trunc}
Let $p$ be a probability distribution on a finite set, $\widetilde p_a=p_aq_a/\sum_bp_bq_b$
with $q_a\ge0$ and $\sum_bp_bq_b>0$, let $S$ be a subset with $q_a>0$ on $S$, and write
$T$ for its complement, $P(T)=\sum_{a\in T}p_a$, $\widetilde P(T)=\sum_{a\in T}\widetilde p_a$.
With $q^S_{\min}=\min_Sq$, $q^S_{\max}=\max_Sq$ and $\Omega_S=\log(q^S_{\max}/q^S_{\min})$,
\begin{equation}
\Dtr(p,\widetilde p)\ \le\ P(S)\,\tanh\frac{\Omega_S}{4}+\max\big\{P(T),\ \widetilde P(T)\big\}.
\label{eq:app-trunc-master}
\end{equation}
\end{theorem}
\begin{proof}
Let $m=\sum_bp_bq_b=m_S+m_T$ with $m_S=\sum_{b\in S}p_bq_b$, $m_T=\sum_{b\in T}p_bq_b$.
Define the probability distributions on $S$: $p^S_a=p_a/P(S)$ and
$\widehat p_a=p_aq_a/m_S$.  Since $\widehat p$ is the $q$-reweighting of $p^S$ with
$q\in[q^S_{\min},q^S_{\max}]$, Theorem~\ref{thm:app-trace} gives
$\Dtr(p^S,\widehat p)\le\tanh(\Omega_S/4)$.  On $S$, $p_a=P(S)p^S_a$ and
$\widetilde p_a=p_aq_a/m=\widehat p_a\,m_S/m=\widehat p_a\,\widetilde P(S)$.  By the
triangle inequality $\abs{P(S)p^S_a-\widetilde P(S)\widehat p_a}\le P(S)\abs{p^S_a-\widehat p_a}+\abs{P(S)-\widetilde P(S)}\widehat p_a$, so
\[
\tfrac12\sum_{a\in S}\abs{p_a-\widetilde p_a}
\le P(S)\Dtr(p^S,\widehat p)+\tfrac12\abs{P(S)-\widetilde P(S)}
= P(S)\Dtr(p^S,\widehat p)+\tfrac12\abs{P(T)-\widetilde P(T)} ,
\]
and $\tfrac12\sum_{a\in T}\abs{p_a-\widetilde p_a}\le\tfrac12\big(P(T)+\widetilde P(T)\big)$.
Adding, and using $\frac12\abs{u-v}+\frac12(u+v)=\max\{u,v\}$, gives \eqref{eq:app-trunc-master}.
\end{proof}

\begin{corollary}[Two ways to bound the spurious tail weight]\label{cor:app-trunc}
In the setting of Theorem~\ref{thm:app-trunc} let $P(T)\le t<1$.
\begin{enumerate}
\item[(i)] (Cap on $q$.)  If $q_a\le Q$ on $T$, then
\[
\widetilde P(T)\le\frac{tQ}{(1-t)\,q^S_{\min}+tQ}
\]
and
\begin{equation*}
\begin{aligned}
\Dtr(p,\widetilde p)&\le\tanh\frac{\Omega_S}{4}+\max\Big\{t,\ \frac{tQ}{(1-t)q^S_{\min}+tQ}\Big\}\\
&\le\tanh\frac{\Omega_S}{4}+t+\frac{tQ}{(1-t)q^S_{\min}+tQ}.
\end{aligned}
\end{equation*}
\item[(ii)] (Cap on the accepted weight.)  Let $p$ be the Gibbs distribution of an
$n$-qubit $H$ over its eigenspaces, $\widetilde p$ the accepted distribution of the primitive,
so that $q_a=q(E_a)$ and $p_aq_a\propto W(E_a)\Tr\Pi_a$ with $W(E)=e^{-\beta(E-\Emin)}q(E)$
the acceptance probability given energy $E$.  Suppose $S\ni$ the ground eigenspace and
$W(E_a)\le W_{\rm cap}$ for $a\in T$.  Then, with $n_T:=\sum_{a\in T}\Tr\Pi_a\le2^n-1$,
\[
\widetilde P(T)\ \le\ \widetilde t:=\frac{n_TW_{\rm cap}}{q^S_{\min}\,e^{-\beta(E_0-\Emin)}+n_TW_{\rm cap}}
\ \le\ \frac{2^nW_{\rm cap}\,e^{\beta(E_0-\Emin)}}{q^S_{\min}},
\]
and therefore $\Dtr(\rho_\beta,\widetilde\rho)\le\tanh(\Omega_S/4)+\max\{t,\widetilde t\}$.
\end{enumerate}
\end{corollary}
\begin{proof}
$\widetilde P(T)=m_T/(m_S+m_T)$ is increasing in $m_T$ and decreasing in $m_S$.
(i) $m_T\le Q\,P(T)\le tQ$ and $m_S\ge q^S_{\min}P(S)\ge q^S_{\min}(1-t)$; insert into
\eqref{eq:app-trunc-master} with $P(S)\le1$; the last inequality is $\max\{u,v\}\le u+v$.
(ii) Write $m_T$ and $m_S$ in the common normalisation $p_aq_a=W(E_a)\Tr\Pi_a\,e^{-\beta\Emin}/Z$:
the ratio $\widetilde P(T)=\sum_TW(E_a)\Tr\Pi_a\big/\sum_{\rm all}W(E_a)\Tr\Pi_a$ is
unchanged.  The numerator is at most $n_TW_{\rm cap}$; the denominator is at least the
ground-state term $W(E_0)\Tr\Pi_0\ge q(E_0)e^{-\beta(E_0-\Emin)}\ge q^S_{\min}e^{-\beta(E_0-\Emin)}$
plus the tail sum.  The identification with $\Dtr(\rho_\beta,\widetilde\rho)$ is as in
Theorem~\ref{thm:app-trace}.
\end{proof}

\begin{corollary}[Spectrum-agnostic recipe]\label{cor:app-recipe}
Let $E_0\le E_0^+$, $\mathcal S_c$ as in Proposition~\ref{prop:app-tail}(ii), $S=\mathcal S_c\cap\spec H$,
and suppose the window satisfies $q\in[q^S_{\min},e^{\Omega_S}q^S_{\min}]$ on $\mathcal S_c$ and
\[
W(E)\ \le\ W_{\rm cap}:=q^S_{\min}\,e^{-(n\ln2+c)}\,e^{-\beta(E_0^+-\Emin)}
\qquad\text{on }I\setminus \mathcal S_c .
\]
Then $t\le e^{-c}$, $\widetilde t\le e^{-c}/(1+e^{-c})$ and
$\Dtr(\rho_\beta,\widetilde\rho)\le\tanh(\Omega_S/4)+e^{-c}$.  More generally, if
$W\le Q_{\rm eff}\,q^S_{\min}e^{-(n\ln2+c)}e^{-\beta(E_0^+-\Emin)}$ above $\mathcal S_c$ then
$\widetilde t\le Q_{\rm eff}e^{-c}$ and $\Dtr\le\tanh(\Omega_S/4)+\max\{1,Q_{\rm eff}\}e^{-c}$.
Every quantity on the right is a property of the window on the enclosure and of
$(n,\beta,E_0^+)$: the certificate depends on the Hamiltonian only through the
qubit count $n$ \emph{and} a ground-energy upper bound $E_0^+$, which is an input
($E_0^+=0$ for traceless generators; otherwise it must be supplied or verified).
\end{corollary}
\begin{proof}
Insert $n_T\le2^n$ and $E_0\le E_0^+$ into Corollary~\ref{cor:app-trunc}(ii):
$n_TW_{\rm cap}e^{\beta(E_0-\Emin)}/q^S_{\min}\le e^{-c}$, so $\widetilde t\le e^{-c}/(1+e^{-c})$;
$t\le e^{-c}$ by Proposition~\ref{prop:app-tail}(ii).
\end{proof}

\begin{remark}[Which form to use, and an invalid constant]\label{rem:app-trunc-constant}
(a) The two forms in Corollary~\ref{cor:app-trunc}(i) are both valid; the
$\max$ form is sharper by $\min\{t,\widetilde P(T)\}$ and is attained (e.g.\ $\Omega_S=0$,
$Q=0$: $\Dtr=t$).  A randomised search over $1.8\times10^5$ configurations, including
adversarial tails ($q=0$ or $q\sim10^{6}$ on random states, $\Omega_S=0$ with heavy
tails, Gibbs-like $p$), finds no violation of either form and a maximal ratio
$\Dtr/\text{bound}=1.000$ for the $\max$ form.
(b) The form $\tanh(\Omega_S/4)+\frac12e^{-c}(1+Q/q^S_{\min})$ is
\emph{not} valid: for $S=\{1\}$, $p=(1-\epsilon,\epsilon)$, $q=(1,Q)$ one has $\Omega_S=0$
and $\Dtr=\epsilon(1-\epsilon)(Q-1)/(1-\epsilon+\epsilon Q)$, which exceeds
$\frac\epsilon2(1+Q)$ e.g.\ for $\epsilon=0.01$, $Q=10$ ($0.082>0.055$), while
\eqref{eq:app-trunc-master} gives $0.092$.
(c) The cap on $W$ rather than on $q$ is what makes the certificate computable at
$B\gtrsim24$: $W$ is $O(1)$-conditioned, whereas $q=e^{\beta(E-\Emin)}W$ near $\Emax$ is
a sum of kernel entries of size $e^{-B}$ multiplied by $e^{B}$.  The cap
$W\le W_{\rm cap}$ above $\mathcal S_c$ is equivalent to the exponentially relaxing cap
$q(E)\le W_{\rm cap}e^{\beta(E-\Emin)}$, so it is again linear in $x$ and the design
problem (minimise $\Omega_S$ on $\mathcal S_c$ subject to the $W$-cap above $\mathcal S_c$, the
far-leakage constraint on $\mathcal S_c$, and $p\ge0$) is convex with the dual-certificate
structure of Theorem~\ref{thm:app-dual}.  Above $\mathcal S_c$ the far-leakage constraint is
unnecessary: the $W$-cap already bounds everything that enters the certificate.
(d) \emph{Numerical instantiation.}  Theorem~\ref{thm:app-trunc} and
Corollaries~\ref{cor:app-trunc}--\ref{cor:app-recipe} are exact inequalities.  When they
are instantiated for a specific window, their inputs $\Omega_S$, $q^S_{\min}$ and $Q_{\rm eff}$
(or $W_{\rm cap}$) must be an upper bound, a lower bound and an upper bound over the
continuous sets $\mathcal S_c$ and $I\setminus \mathcal S_c$.  If these inputs are evaluated on a grid, the
resulting number is a \emph{grid-evaluated expression of a valid bound}, not a rigorous
numerical bound.  Rigorous inputs can be obtained from Lemma~\ref{lem:app-enclosure-window}
applied to a cell partition of $\mathcal S_c$ (for $\Omega_S$ and $q^S_{\min}$) and of $I\setminus \mathcal S_c$
with $W_{\rm hi}(C):=e^{-\beta(E_l(C)-\Emin)}q_{\rm hi}(C)$, $E_l(C)$ the left endpoint of $C$
(for the cap), evaluated as in Lemma~\ref{lem:app-arb}; the truncated values reported in
the experimental sections are grid-evaluated in the above sense.
\end{remark}

\subsection{Robustness: what the far-leakage constraint does and does not buy}\label{sec:app-robust}

\begin{proposition}[Sensitivity of the full-interval objective to a uniform kernel floor]\label{prop:app-universal}
Let $n_P=\abs{\Pacc}$ and write $q_{\min}=\inf_Iq$, $q_{\max}=\sup_Iq$ for the
unperturbed window.
\begin{enumerate}
\item[(i)] (Uniform kernel floor.)  If $K'=(1-\epsilon)K+\epsilon/N$ (a fraction
$\epsilon$ of the attempts decodes uniformly at random), then
$q'(E)=(1-\epsilon)q(E)+\epsilon\,\varphi(E)$ with the window-independent function
\begin{gather*}
\varphi(E)=\frac{e^{\zeta}}N\sum_{j\in\Pacc}e^{-\eta(j-x(E))},\qquad
\varphi(\Emax)=\frac{e^{B}}{N}\cdot\frac{1-e^{-\eta n_P}}{1-e^{-\eta}}\quad\text{(rule B)},\\
\varphi(\Emin)\le\frac{e^{\zeta}e^{\eta(gN-j_{\rm lo})}}{N(1-e^{-\eta})}=\frac{1}{N(1-e^{-\eta})}\quad\text{(rule B)} .
\end{gather*}
Hence, for every window, with
$r:=\epsilon\varphi(\Emax)/((1-\epsilon)q_{\min})$ and $r_0:=\epsilon\varphi(\Emin)/((1-\epsilon)q(\Emin))$,
\[
\log\frac{(1-\epsilon)q(\Emax)+\epsilon\varphi(\Emax)}{(1-\epsilon)q(\Emin)+\epsilon\varphi(\Emin)}
\ \le\ \Omega'\ \le\ \Omega+\log(1+r),\qquad
\Omega'\ \ge\ \log(1+r)-\Omega-\log(1+r_0),
\]
and under rule B $r_0\le r\,e^{-B}/(1-e^{-\eta n_P})$.
\item[(ii)] (Low-distortion windows.)  The inequalities of (i) hold for every window, but they
determine $\Omega'$ only when the window's own distortion is small: if
$\Omega+\log(1+r_0)\ll\log(1+r)$, then $\Omega'=\log(1+r)$ up to an additive error of at most
$\Omega+\log(1+r_0)$, i.e.\ $\Omega'\approx r$ for $r\lesssim1$ and $\Omega'\approx\log r$ for $r\gg1$,
where $r\approx\epsilon\,e^{B}(1-e^{-\eta n_P})/(N(1-e^{-\eta})q_{\min})$ under rule B for small $\epsilon$.
Consequently a window with $\Omega\le\Omega_c$ keeps $\Omega'\le\Omega_c$ only if
$\log(1+r)\le2\Omega_c+\log(1+r_0)$; for $\Omega_c\lesssim1$ and $e^{-B}\ll1$ this requires a kernel floor
$\epsilon\lesssim\Omega_c\,Nq_{\min}(1-e^{-\eta})\,e^{-B}$ up to a constant factor.  No such
statement holds for every window: for $f_0=1$ (all other $f_t=0$) the kernel is already
uniform, $K=1/N$, so $K'=K$ and $\Omega'=\Omega=\osc\log\varphi$ for every $\epsilon$, although $r\ge\epsilon\,e^{B}(1-e^{-\eta n_P})/(1-\epsilon)$ under rule B.
\item[(iii)] (Scope.)  The model is a uniform floor on the kernel itself.  For window-amplitude noise
$f\mapsto(f+\epsilon\xi)/\norm{f+\epsilon\xi}_2$ with $\xi_t$ i.i.d.\ $\mathcal{CN}(0,1)$, the
\emph{averaged} kernel is, to leading order in $\epsilon$, of the form (i) with $\epsilon$ replaced by
$N\epsilon^2$, so (i)--(ii) apply to the averaged kernel; they do not bound the expected
distortion $\mathbb E\,\Omega'$ of a single random realisation, which is only measured (Appendix~\ref{app:details}, E3).
\end{enumerate}
\end{proposition}
\begin{proof}
(i) Insert $K'$ into \eqref{eq:app-q}: the $\epsilon/N$ term contributes
$\epsilon\frac{e^{\zeta}}N\sum_{j\in\Pacc}e^{-\eta(j-x)}$.  Under rule B at $\Emax$
($x=N-gN$) the offsets are $j-x=-(N-gN-j)$, $j=j_{\rm lo},\dots,N-1$, so the sum is
$e^{\eta(N-gN-j_{\rm lo})}\sum_{k=0}^{n_P-1}e^{-\eta k}$ and $e^{\zeta}=e^{-\eta(gN-j_{\rm lo})}$
gives $e^{\eta(N-2gN)}=e^{B}$.  At $\Emin$ the offsets are $\ge j_{\rm lo}-gN$ and the
geometric sum gives the stated bound.  The two-sided bound on $\Omega'$ uses
$q'\le(1-\epsilon)q+\epsilon\varphi(\Emax)$ and $q'\ge(1-\epsilon)q$ for the upper bound
(note $\varphi$ is increasing in $E$), and the definition of $\Omega'$ as a supremum
over pairs for the lower bound.  For the second lower bound, $q'(\Emax)\ge(1-\epsilon)q_{\min}(1+r)$
because $q(\Emax)\ge q_{\min}$, $q'(\Emin)=(1-\epsilon)q(\Emin)(1+r_0)$, and $q(\Emin)\le e^{\Omega}q_{\min}$.
Under rule B, $\varphi(\Emin)/\varphi(\Emax)\le e^{-B}/(1-e^{-\eta n_P})$ by the two displayed values and
$q_{\min}\le q(\Emin)$, which gives the bound on $r_0$.
(ii) Combine the two-sided bounds of (i); for $f_0=1$, $a_j(E)=N^{-1/2}$ for all $j$ and $E$.
(iii) $\mathbb E\abs{\sum_t\epsilon\xi_te^{i\theta_t}}^2/N=\epsilon^2$ for any phases $\theta_t$ and
$\mathbb E\norm{f+\epsilon\xi}_2^2=1+N\epsilon^2$; the cross terms have mean zero.
\end{proof}

\begin{remark}[Where the far-leakage constraint is active]
By Proposition~\ref{prop:app-universal}(ii), at scale $B$ no low-distortion window stays
low-distortion under kernel floors above $\sim e^{-B}$ (and, by (iii), the kernel averaged over
isotropic window-amplitude noise of size $\epsilon$ behaves in the same way with $\epsilon\to N\epsilon^2$), and the far-leakage
constraint does not change this.  What the constraint does is to exclude windows
whose \emph{certificate} is supported by amplified leakage.  In the extended-decoding
model with $m_{\rm ext}\ge$ the kernel spread the optimum does not use far leakage at all
(observed at $N=32$, $g=0.1$: the constrained and unconstrained optima coincide under rule B for $B\le16$),
so the constraint is inactive there.  At $N=16$, $g=0.1$ it is active under rule B as well (nonzero
far-leakage multipliers in Table~\ref{tab:lb}), and it is active, and necessary, under standard
decoding (Section~\ref{sec:app-boundary}), where the unconstrained optimum certifies
$\Omega\sim10^{-6}$ with pointwise share $\sup_Es_D(E)\approx1$ on the evaluation grid.  The universal $e^{B}$ sensitivity is the
quantitative reason for the thermally truncated objective of
Section~\ref{sec:app-thermal}, whose sensitivity scale is $e^{n\ln2+c}$ instead of $e^{B}$.
\end{remark}

\section{Experimental details}\label{app:exp}
\paragraph{Code and assets.}
All experiments use one Python module implementing the exact kernel \eqref{eq:kernel}, the distortion \eqref{eq:q}, both decoding models, the far-leakage quantities $s_D$ and $s'_D$, the grid matrices, the window families and tuners, the autocorrelation-domain LP with the verified dual bound and spectral factorisation, and an $f$-domain optimiser with analytic gradients (NumPy 2.4.4 / SciPy 1.17.1, BSD licence; interval arithmetic with mpmath 1.4.1, BSD licence; ball arithmetic with python-flint 0.9.0, bindings to FLINT 3.6.0 and its Arb module \citep{Johansson2017}, MIT and LGPL-3.0-or-later licences; the LP solver is HiGHS \citep{Huangfu2018}, MIT licence, through \texttt{scipy.optimize.linprog}, methods \texttt{highs-ds} and \texttt{highs-ipm}; pandas 3.0.2 and matplotlib 3.10.9 for tables and figures; Python 3.11.15).  The code repository (\coderepo) contains the numerical core, the LP window design and the learning experiments (the first-round window and Hamiltonian studies, E1, E1b, E3 and E5): the scripts, their result files (one CSV row per configuration or iteration with all parameters as columns), the stored windows as \texttt{.npy} files keyed by $(N,B,g,\text{model},m_{\rm ext},\text{name})$, the figure scripts, the experiment log and the reproducibility notes; every script has a \texttt{--quick} flag ($<2$\,min) and fixed seeds.  The verification pipeline described next, with the stored witnesses, certificates, multipliers and enclosure tables it produces, \texttt{paper\_numbers.md} (the single source of every number quoted in this paper, from which every table is generated by a script) and \texttt{ARTIFACT\_MAP.md}, is not yet in the public repository and will be added there; its \texttt{requirements.txt} pins the exact versions (NumPy 2.4.4, SciPy 1.17.1, highspy 1.15.1, pandas 3.0.2, matplotlib 3.10.9, mpmath 1.4.1, python-flint 0.9.0; Python 3.11.15).
\emph{Single verification entry point} (part of the verification pipeline, not yet in the public repository).  \texttt{python verify\_all.py [--quick]} recomputes every certificate from stored data only (no window optimisation) and re-runs the checks of the design selection and shifted enclosures: (1) the interval LP-bound checker for all $18$ LP rows, reading the clipped multipliers from text files in which every number is written with \texttt{float.hex} (an exact binary64 rational; \texttt{multipliers\_txt/}), (2) the interval-only continuum enclosure (Lemma~\ref{lem:app-arb}) of all $18$ stored witnesses, (3) the same enclosure of the $23$ tuned tapers of Table~\ref{tab:app-tapers}, (4) the design selection of Table~\ref{tab:app-design}, re-run from the published enclosure tables and compared row by row with the published choice, (5) the shifted-enclosure run of Table~\ref{tab:app-shift}, which asserts $\spec H_{\theta_t}\subseteq I_t$ at every step, and (6) numerical checks of the variance-aware theory (the sub-gamma identity, a Monte Carlo test of the squared-noise event with perfectly correlated outcomes, Lemmas~\ref{lem:app-pairing} and \ref{lem:app-jensen} on random families, Proposition~\ref{prop:app-schedule} on the design candidates, the projection onto $\Theta_\rho$, and the active far constraint at $N=16$).  It prints one certificate table (every bound with $12$ significant digits, lower bounds rounded down and upper bounds rounded up, with the three status columns of Table~\ref{tab:witness}), the SHA-256 of every verification script and of every input file it read, and the versions of Python, NumPy, pandas, mpmath and python-flint.  With \texttt{--quick} the enclosures use $2^{14}$ cells per witness and $2^{16}$ per taper (valid but looser bounds) and the shifted-enclosure run is shortened; a rerun from a fresh unpacking of the code archive in a new environment built only from \texttt{requirements.txt} passed every step in $2$\,min $21$\,s, with the design selection identical to the published choice in all $18$ rows.  Without \texttt{--quick} it uses the published cell counts: steps (1)--(2) take about $1.5$\,h on one core ($4$\,s for all lower bounds, $19$\,s to $18$\,min per enclosure) and step (3) about $1.7$\,h more; the whole run ($3.2$\,h) was executed from a fresh unpacking of the code archive in a new environment built only from \texttt{requirements.txt} and reproduced every printed bound, cell count and status flag of the $18$ witnesses and $23$ tapers, every row of the design selection, and the shifted-enclosure run with its per-step enclosure assertions.  The full-chain window \texttt{W-N16-B4-B-witness} is one of the $18$ rows; the full-chain learning run is reproduced by \texttt{qbm\_e5\_fullchain.py} ($15$\,s), which reads its $\Om_{\rm hi}$ and $q_{\min}^{\rm lo}$ from the canonical enclosure output.  \emph{Rounding convention} (paper and artifact): lower bounds are rounded down and upper bounds up, and so are grid-evaluated expressions of bounds (e.g.\ the truncated and full-interval certificate expressions of E1b); other values (grid evaluations of $\Om$, measured quantities, display ratios) are rounded to nearest.  \emph{Artifact map.}  \texttt{ARTIFACT\_MAP.md} lists, for each of the $101$ window identifiers that occur in the paper, the stored file and its SHA-256, its status, the script that produced it, every table row, text line and figure of the paper that uses it, and the result files whose rows carry it.
\emph{Remaining assumptions}, per verification path: LP lower bounds (interval checker), (M1) correctness of \texttt{mpmath.iv} (outward rounding at $96$ bits) and the exactness of the coefficient formulas; continuum enclosures (canonical path), (A1) correctness of FLINT/arb ball arithmetic, including faithful conversion of ball endpoints to binary64, and (A2) IEEE-754 correct rounding of $+,-,\times$; the FFT cross-check additionally relies on the floating-point accuracy of NumPy's FFT and is not used as a certificate.  Grid values, truncated bounds and all simulation results rest on ordinary floating-point evaluation and are labelled as such.

\paragraph{Compute.}
Two Intel Xeon cores at 2.10\,GHz of a shared virtual machine, 7\,GB RAM, Linux, no GPU; one process at a time.  Wall times: E5 learning 191\,s, TFIM with projective measurements 36\,s, box-enclosure run 7\,s, cost table 5\,s, margin-solved witnesses 398\,s, interval checker $4$\,s (all $18$ rows), interval-only (arb) enclosures $1.4$\,h ($19$--$137$\,s per near-optimal row, $18$\,min per loose row), FFT cross-check enclosures $660$\,s, full-chain run 15\,s, tuned-taper enclosures $23$--$24$\,s per $N=16$ window ($2^{20}$ cells), $4.7$--$5.6$\,min per $N=32$ window ($2^{22}$) and $38$\,min for the $N=32$, $B=16$ Chebyshev taper ($2^{25}$), design selection under $1$\,s plus $69$\,s of verification runs, shifted enclosures 15\,s, theory checks $33$--$50$\,s, E1 $\eta$ sweep 383\,s, E1b truncated objective 186\,s $+$ 270\,s, the stored window grid $4$--$160$\,s per configuration, the exact-Gibbs-state experiment about an hour.

\paragraph{Correctness gates.}
Thirteen tests are run before every experiment: kernel positivity and normalisation ($10^{-15}$); agreement of \eqref{eq:kernel} with a direct statevector simulation of the QPE circuit for an eigenstate and for a random noncommuting $4\times4$ Hamiltonian with maximally mixed input ($10^{-16}$), which verifies \eqref{eq:intro-state}; gauge invariance of the decoded-energy offset ($10^{-17}$); the phase-ramp covariance identity (a linear phase ramp of $s$ bins translates the kernel by $s$ bins in the decoded index; $10^{-14}$); Theorem~\ref{thm:app-trace} never violated over $2000$ random instances (maximal ratio $0.99999$) and attained by the two-point construction; mixed-state kernels equal to classical randomisation over an eigendecomposition and to $\Tr(M_i\rho_c)$ ($10^{-15}$); agreement with an independent reference implementation ($10^{-13}$); analytic gradients against finite differences ($5\times10^{-10}$); the rule-B gauge identity; consistency of $s_D$ and $s'_D$ with the grid matrices; an LP lower bound never beaten by $400$ random, tapered and perturbed windows; the spectral-factor round trip; and the dual identity $\sum_i\lambda_i-\dfar\sum_i\xi_i=R^*_{\rm LP}$ at solver precision.

\paragraph{Windows, tuning, evaluation (all experiments).}
Training grid: $8N+1$ equispaced energies including both endpoints of the enclosure.  One-parameter families---Kaiser $\beta_w$ (with $\beta_w=0$, i.e.\ rectangular, allowed), Dolph--Chebyshev sidelobe attenuation, DPSS time--bandwidth $NW$, Gaussian width---are tuned on the training grid by a coarse search followed by bounded scalar minimisation; two-parameter families (taper shape plus a linear phase ramp $f_t\mapsto f_te^{-2\pi ist/N}$ of $s$ bins, i.e.\ a decoded bias of $s$ bins) by grid search followed by Nelder--Mead from the three best starts.  \emph{LP \eqref{eq:lp}:} positivity of $p_x$ sampled at $64N$ points ($32N$ or \texttt{highs-ipm} where noted), cutting planes added at the exact minima of $p_x$ for at most $8$ rounds, HiGHS dual simplex with primal, dual and optimality tolerances $10^{-10}$, explicit throughput floor $r(0)\le1/q_{\rm floor}$ with $q_{\rm floor}=10^{-3}$, far-leakage rows $q^{\far}_i\le\dfar$ after the normalisation $\min_iq_i=1$ ($D=4$, $\dfar=10^{-3}$).  \emph{Interval-verified bound (checker):} Corollary~\ref{cor:app-interval} as implemented in \texttt{qbm\_cert\_checker.py} (mpmath 1.4.1, \texttt{mpmath.iv} at $96$ bits, outward rounding).  The clipped HiGHS multipliers $(\lambda,\mu,\xi,\nu,\nu_k)$, stored per row as \texttt{float.hex} text, are taken as exact rationals (their binary doubles); $E_i=i/(8N)$, the positivity angles $\vartheta_k$, $B$, $\Emin=0$, $\Emax=1$ and $D=4$ are exact; $g$, $\dfar$ and $q_{\rm floor}$ are the hull of the decimal value and its binary double, so the bound holds for the decimal problem ($g=1/10$ or $1/20$); the decoded energies, accept weights $b_j$, Fourier coefficients $\widehat b_d$, phases $e^{id\vartheta_i}$, ideal weights $e^{\beta E_i}$ and positivity rows $\pi_k$ are interval-evaluated from their exact formulas; $[\varrho]=\sum_i(\mu_i-\lambda_i)[a_i]+\sum_i\xi_i[a_i^{\far}]+\nu e_0-\sum_k\nu_k[\pi_k]$ from the nonzero multipliers, $\overline{\|\varrho\|}_1=\sum_d\max\{|\underline{[\varrho]_d}|,|\overline{[\varrho]_d}|\}$, and $\Omver$ is the lower end of the interval evaluation of $\log[(\sum_i\lambda_i-\dfar\sum_i\xi_i-(\nu+\overline{\|\varrho\|}_1)/q_{\rm floor})/\sum_i\mu_i]$.  The far sets are those of the LP (double comparison); an exact tie $\Et_j=E_i-Dh$ at an interior design energy is valid either way (one-sided limit of $\sup q^{\far}$) and is counted (at most one per row, none at $\Emax$).  Reliance: the exactness of the coefficient formulas and the inclusion property of the interval library; the multiplier-weighted coefficient errors and all rounding errors of Lemma~\ref{lem:app-verified} are absorbed, no separate forward-error analysis is made, and the solver's accuracy plays no role in validity.  The bound is finite only if $\sum_i\mu_i>0$ and the lower end of the logarithm's argument is positive, and it is informative (better than the trivial $\Om\ge0$) only if that lower end exceeds one (Corollary~\ref{cor:app-interval}); the checker tests the first two, and every row satisfies the third ($\Omver>0$).  All $18$ LP rows are informative ($\overline{\|\varrho\|}_1=4\times10^{-14}$ to $2\times10^{-9}$; $\Omver$ below the raw LP value by at most $6\times10^{-7}$); the checker runs in $4$\,s (Table~\ref{tab:lb}).  The dual value printed by the solver, $\sum_i\lambda_i$, is never used.  The complete printout for one $N=16$ row is reproduced at the end of this appendix.  \emph{Witness and its continuum enclosure:} the unpolished spectral factor (root finding on $z^{N-1}p(z)$ after the positivity repair $x_0\mapsto x_0+\epsilon$) of the LP re-solved with the tightened far bound $\dfar\cdot f$ on the ladder $f\in\{1,0.95,0.9,0.85,0.8,0.78,\dots,0.7,0.65,\dots,0.1\}$ (finer steps between $0.8$ and $0.7$, which is how $f=0.78$ arises), accepted at the first $f$ whose factor has $s'_D\le0.8\times10^{-3}$ on the $128N$ grid (accepted at $f=0.5$--$0.78$ for the $14$ near-optimal rows, grid $s'_D=0.74$--$0.80\times10^{-3}$; $f=0.78$, $0.8$ at $(32,1)$, $(32,2)$ and $f=1$ at $(32,4)$, $(32,8)$, rule B, where the constraint is slack), so that the enclosure can prove $s'_D(I)\le\dfar$.  \emph{Canonical enclosure} (\texttt{qbm\_enclosure\_arb.py}): Lemma~\ref{lem:app-enclosure-window} evaluated by the interval-only path of Lemma~\ref{lem:app-arb} (Remark~\ref{rem:app-arb-impl}): python-flint balls of $64$ bits; amplitudes at the cell centres by direct summation, $A=QG$ per batch of $4096$ cells, with no FFT; the per-cell sums in binary64 with one \texttt{np.nextafter} step after every addition, subtraction and multiplication and no library function or reduction; the stored double coefficients, the dyadic cell endpoints and $g$, $\dfar$ as exact rationals (the decimal problem), and far sets decided in exact rational arithmetic.  Only (A1) and (A2) enter; the largest amplitude-ball radius was $2.6\times10^{-18}$.  Cell counts: start at $2^{20}$, doubled until $\Om_{\rm hi}-\Om_{\rm grid}<5\%\,\Om_{\rm grid}$ and $s'^{\rm hi}_D\le10^{-3}$, i.e.\ $2^{20}$--$2^{22}$ for the $14$ near-optimal rows ($19$--$137$\,s each), and $2^{24}$ for the four $N=32$, $g=0.1$ rule-B rows, for which the rule does not stop ($18$\,min each); the output (\texttt{witness\_enclosures\_arb.csv}, $12$ significant digits) is the source of every $\Om_{\rm hi}$, $q_{\min}^{\rm lo}$ and $s'^{\rm hi}_D$ in the paper, rounded outward in the tables.  Status (Table~\ref{tab:witness}; Remark~\ref{rem:app-grid}): every enclosure is finite, so every row has \emph{verified bounds}; \emph{certified feasible} iff $s'^{\rm hi}_D\le\dfar$ and $q_{\min}^{\rm lo}\ge q_{\rm floor}$ (the throughput test; every row passes it with a wide margin, $q_{\min}^{\rm lo}\ge0.315$ against $q_{\rm floor}=10^{-3}$); \emph{certified near-optimal} iff in addition $\Omver>0$ and $\Om_{\rm hi}/\Omver\le1.25$, otherwise \emph{loose}.  All $18$ rows are certified feasible; $14$ are certified near-optimal, and the four $N=32$, $g=0.1$ rule-B rows are loose ($\Om_{\rm hi}=1.55$--$1.77\times10^{-5}$ against grid values $2\times10^{-8}$--$4.8\times10^{-7}$) although their $s'_D(I)\le\dfar$ and $q_{\min}(I)\ge0.485$--$0.913$ are proved by the same run (gradient-bias budgets $2\tanh(\Om_{\rm hi}/4)\le7.73$--$8.85\times10^{-6}$ per unit $\beta\|A_\ell\|$).  A cross-check by FFT (\texttt{qbm\_enclosure.py}) agrees with the canonical path to $2.4\times10^{-11}$ in $\Om_{\rm hi}$ at equal cell counts.  A $100$-bit \texttt{mpmath} evaluation at $100$ random cells per row confirms the amplitudes (observed deviations $3\times10^{-15}$ to $10^{-14}$); it is a check, not the argument.  A polished LP window (a few L-BFGS steps with a soft far penalty) can have $s'_D$ up to $1.9\times10^{-3}$ and is never quoted as a witness.  \emph{$f$-domain optimiser} (``task-aware''/``best found''): L-BFGS with analytic gradients on a smoothed range objective (annealed temperature $10^{-1}\to10^{-3}$) with a far-leakage penalty ($\mu=10^{4}$), starts from tuned Chebyshev, Chebyshev$+$ramp ($1$ and $2$ bins), DPSS$+$ramp, Kaiser$+$ramp, the previous-$B$ optimum (continuation in increasing $B$), the stored earlier optimum and the LP factor; a best-found window is quoted only if $s'_D\le\dfar$, and where none of the starts returns a feasible window the row says so.  \emph{Evaluation:} every reported $\Om$, $q_{\min}$, $s_D$ and $s'_D$ not marked as an enclosure is a grid evaluation on $128N+1$ energies with local one-dimensional refinement of both extrema (never below the plain $512N$ and $1024N$ grids on $23$ stored windows; the witnesses agree to $3\times10^{-8}$ across the three grids (relative $\le10^{-5}$ for the near-optimal rows)); a grid value is a lower bound on the window's own continuum $\Om$ and neither an upper bound nor a proof of feasibility (Remark~\ref{rem:app-grid}).  \emph{Window identifiers:} every stored window is referred to by \texttt{W-N$N$-B$B$-model[-g$g$][-m$m$]-name[-e1|-e8]} (\texttt{window\_ids.csv}: $630$ distinct identifiers---$462$ stored files, $11$ of them with a byte-identical copy in the other window folder, and $168$ identifiers of table rows without a stored file---with their grid $\Om$, $q_{\min}$, $s'_D$ and status; one identifier $=$ one file, and a re-tuned or re-saved file that differs from the first-round file of the same key carries the suffix \texttt{-e1} (E1 sweep) or \texttt{-e8} ($N=64$ run); names: \texttt{kaiser}, \texttt{cheb}, \texttt{dpss}, tuned tapers; \texttt{kaiserramp}, \texttt{dpssramp}, \texttt{chebramp}, ramped; \texttt{lpfar}/\texttt{lpunc}, polished LP factors with/without the far constraint; \texttt{fopt}/\texttt{func}, $f$-domain optima with/without it; \texttt{bestfound} (alias \texttt{taskaware}), the best feasible $f$-domain window; \texttt{witness}, the unpolished margin-solved LP factor; \texttt{truncopt} and \texttt{truncopt-qcap1.5}, the best-found truncated-objective windows with $Q_{\rm cap}=10$ and $1.5$).

\paragraph{E1: $\eta$ sweep (Section~\ref{sec:exp}).}
$N=32$, $g=0.1$, $B\in\{1,2,4,8,12,16,24,32\}$ ($\eta=B/25.6$), rule B ($m_{\rm ext}=3$) and rule A; windows as above plus Chebyshev$+$ramp.  Stored windows were re-evaluated and Kaiser$+$ramp re-tuned everywhere (the better of stored and re-tuned kept and flagged); the task-aware window for $B\le8$ is the feasible LP witness, for $B=12,16$ the best-found $f$-domain window.  The $N=16$ rows follow the same protocol.

\paragraph{E1b: truncated objective (Section~\ref{sec:exp}).}
$N=32$, $B\in\{24,32\}$ (plus $(16,8)$, $(16,16)$, $(8,8)$ as consistency checks, where $\cS_c$ covers $\ge97\%$ of the enclosure), rule B, $n=8$, $c=10$, cut at $E_{\rm cut}=\Emin+(n\ln2+c)/\beta$; $\cS_c$ covers $65\%$ ($16.6$ bins) at $B=24$ and $49\%$ ($12.4$ bins) at $B=32$.  Cap on the accepted weight: $W(E)\le Q_{\rm cap}\,q^S_{\min}e^{-(n\ln2+c)}$ above $E_{\rm cut}$ (equivalently $q(E)\le Q_{\rm cap}q^S_{\min}e^{\beta(E-E_{\rm cut})}$), $Q_{\rm cap}\in\{10,1.5\}$; far-leakage penalty (pointwise-share form) on $\cS_c$ only, so the truncated optima are reported with $s'_D$ evaluated on $\cS_c$ and are not feasible in the sense of \eqref{eq:far} on the full enclosure.  The $r$-domain truncated LP is reliable at $(16,8)$ (value $7.57\times10^{-3}$, equal to the full LP) and $(16,16)$ with tolerance $10^{-10}$ ($0.350$), and fails (HiGHS ``Solve error''/``Not Set'') at $N=32$, $B\ge24$ for all three formulations; the $N=32$ truncated optima are $f$-domain best-found windows from a four-stage augmented-Lagrangian schedule ($(\mu_{\far},\mu_{\rm cap})=(10^2,1)\to(10^5,10^3)$, each with $\tau=0.1\to10^{-3}$ and $300$ L-BFGS iterations), $4$--$18$\,s per start, starts from tuned Chebyshev and Kaiser.  Realised trace distances: $30$ random sparse Ising instances with $n=8$ (fields, ring couplings and a few random extra couplings, coefficients uniform in $[-1,1]$; the same instance stream as the exact-Gibbs-state experiment), exact diagonalisation, enclosure $=$ exact spectral range $\pm2\%$, accepted state \eqref{eq:intro-state}; $Q_{\rm eff}=\max_{E>E_{\rm cut}}q(E)e^{-\beta(E-E_{\rm cut})}/q^S_{\min}$ on the evaluation grid.  Truncation-bound values are quoted in the spectrum-agnostic $\max$ form of Corollary~\ref{cor:app-recipe}, $\tanh(\Om_S/4)+\max\{1,Q_{\rm eff}\}e^{-c}e^{\beta(E_0^+-\Emin)}$ with $E_0^+=\Emin+0.02\cdot\text{range}$ (factor $e^{\beta(E_0^+-\Emin)}=1.85$ at $B=32$, $1.59$ at $B=24$); the sum form with the cut at $\Emin$, $\tanh(\Om_S/4)+e^{-c}(1+Q_{\rm eff})$, which the experiment stores as well, is valid only if the ground energy equals $\Emin$ and is not quoted.  Because $\Om_S$, $q^S_{\min}$ and $Q_{\rm eff}$ are grid-evaluated, every quoted value is a \emph{grid-evaluated expression of the truncation bound}, not a rigorous numerical bound; the corollary itself is a theorem.  Every quoted value exceeds the realised trace distance of every instance ($360$ instance--window pairs).

\paragraph{Exact Gibbs states (Section~\ref{sec:exp}, Table~\ref{tab:exp4full}).}
$N=32$, $g=0.1$, $B\in\{8,16,32\}$; $30$ random sparse Ising instances with $n=8$ and $30$ random TFIM instances with $n=6$ (fields $Z_i$, couplings $Z_iZ_{i+1}$, transverse fields $X_i$); exact diagonalisation; enclosure $=$ exact spectral range widened by $2\%$ of the range on each side; the stored windows of the window grid at the same $(N,B,g,\text{model},m_{\rm ext})$; for each instance and window the exact accepted state, its trace distance to $\rho_\beta$, the certificate $\tanh(\Om_{\rm spec}/4)$ with $\Om_{\rm spec}$ on the actual eigenvalues, the acceptance relative to $p_\id$, and the guard-rejection rate.

\begin{figure}[h]\centering
\includegraphics[width=0.9\textwidth]{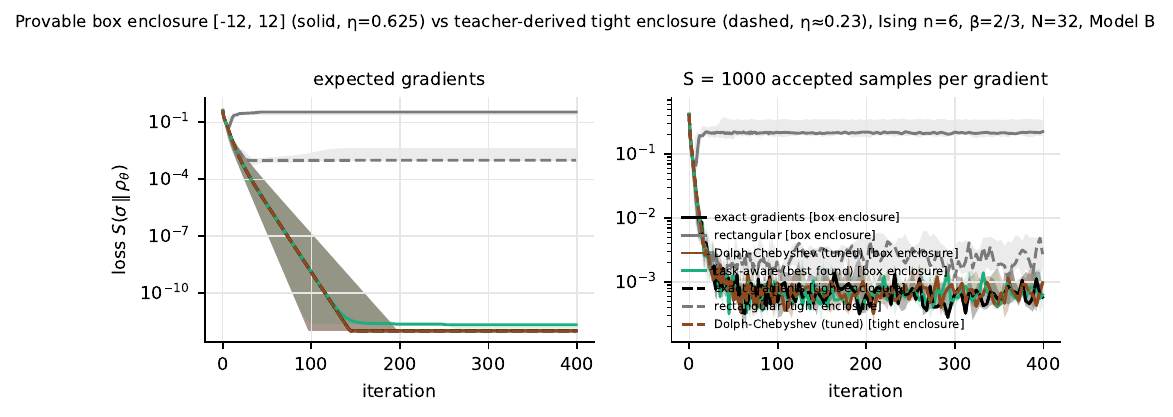}
\caption{\textbf{The provable box reaches the same loss as the tight enclosure, at higher cost.}  Provable box enclosure (solid) versus tight enclosure (dashed) at the same $\beta$: loss with expected gradients (left) and with $S=1000$ (right).  The smooth windows reach the same loss under both enclosures; the fixed box costs a $2.7\times$ coarser resolution and $\sim400\times$ more attempts per accepted sample (the shifted box of Table~\ref{tab:app-shift} needs $149\times$ less evolution time than the fixed box).  The rectangular window fails under the box enclosure but not under the tight one at $\eta=0.235$.  Windows: \texttt{W-N32-B16-B-cheb/rect/taskaware} (box) and \texttt{W-N32-B6.013-B-cheb-tightenc/rect} (tight).}
\label{fig:box}
\end{figure}

\begin{figure}[h]\centering
\includegraphics[width=\textwidth]{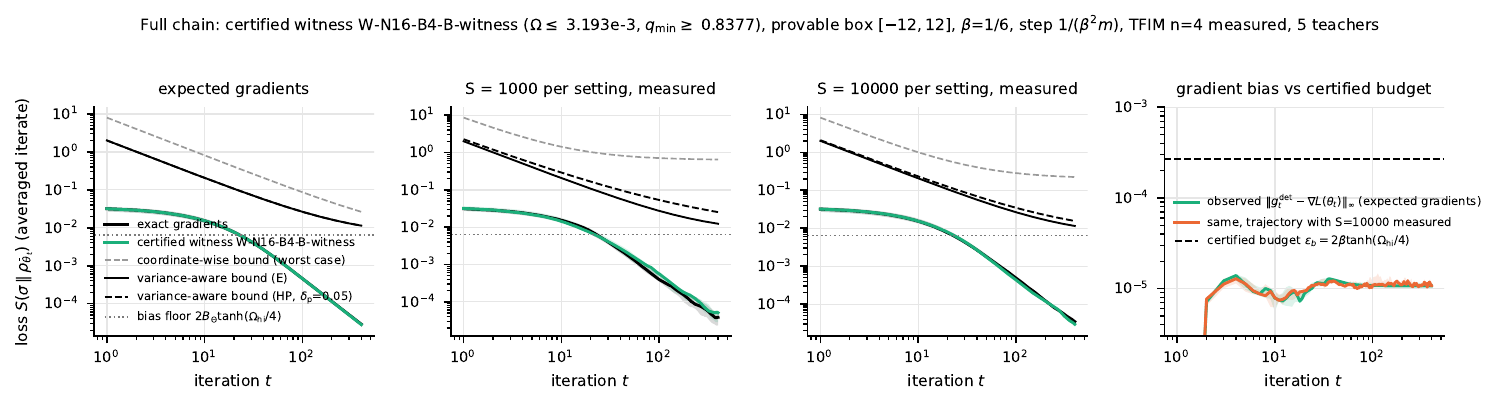}
\caption{\textbf{The full chain stays below every certified bound.}  Full chain ($n=4$, $\beta=1/6$, provable box; $\Om_{\rm hi}$ and $q_{\min}^{\rm lo}$ of \texttt{W-N16-B4-B-witness} from the arb path, A1/A2): averaged-iterate loss (median and IQR over $5$ teachers) with expected gradients and with $S=10^3$ and $10^4$ accepted states per setting, against the variance-aware bounds (E, solid black; HP, dashed black), the coordinate-wise bound (grey dashed) and the bias floor $2B_\Theta\tanh(\Om_{\rm hi}/4)$ (dotted); right: observed gradient bias against the certified budget $\epsilon_b$.}
\label{fig:fullchain}
\end{figure}

\paragraph{E5: QBM training (Section~\ref{sec:exp}).}
Teachers: Ising $n=6$ ring with fields ($m=12$: $Z_i$, $Z_iZ_{i+1}$) and TFIM-type $n=4$ ($Z_i$, $Z_iZ_{i+1}$, $X_i$; $m=12$); $\theta^\star\sim{\rm Unif}[-0.8,0.8]^{12}$, seeds $0$--$9$ (\texttt{default\_rng([seed, 5, kind])}).  Student initialised at $\theta=0$; projected gradient descent in the box $|\theta_\ell|\le1$; $T=400$ steps; loss $S(\sigma\Vert\rho_\theta)$ of the student's exact Gibbs state ($\sigma$: data state).  Enclosure: fixed, the teacher's exact spectral range widened to $1.25\times$ its length and centred (an oracle assumption about the spectrum), so $\beta=B/(1.25\,\text{range})$ is seed dependent ($1.5$--$2.7$ at $B=16$, $3.1$--$6.6$ at $B=32$); $N=32$, $g=0.1$, $B\in\{16,32\}$; rule B ($m_{\rm ext}=3$) and rule A.  Windows: rectangular, tuned Kaiser, Chebyshev, Kaiser$+$ramp, and the stored best task-aware window (rule B at $B=16$ and $32$; rule A at $B=16$ only---no rule-A task-aware window exists at $B=32$); the feasibility flag of every window ($s'_D\le\dfar$ on the enclosure) is carried into every table.  \emph{Gradient estimators.}  Expected value under the accepted state (deterministic), or $S$ accepted samples drawn multinomially from the accepted eigenstate distribution (\texttt{default\_rng([seed, B, shots, window index, model])}).  Ising: each accepted eigenstate is a computational-basis string and yields all $Z$-type expectations exactly.  TFIM, \emph{projective measurements} (the runs of Q3, the loss-versus-cost comparison and the full chain): the $Z$ family $\{Z_i,Z_iZ_{i+1}\}$ is measured in the computational basis and the $X$ family $\{X_i\}$ in the $X$ basis, one bit string per accepted state (outcome probabilities $|\langle x|a\rangle|^2$ and $|\langle x|H^{\otimes n}|a\rangle|^2$), $S$ accepted states per setting, i.e.\ $n_{\rm set}S=2S$ accepted states charged per gradient (\texttt{default\_rng([seed, B, shots, window index, 11])}, $5$ teachers).  TFIM, \emph{idealised eigenstate oracle} (the TFIM column of Table~\ref{tab:learn} and Table~\ref{tab:e5t16}): each accepted eigenstate $\ket a$ contributes $\bra aA_\ell\ket a$ for all $\ell$ exactly, a simplification that ignores the noncommutativity of the generators.  Teacher expectations are exact.  The exact-gradient baseline with finite shots samples the exact Gibbs distribution and is charged the ideal acceptance $p_\id$.  Step size $c_{\rm lr}/(\beta^2m)$ with $c_{\rm lr}$ tuned once per teacher on the exact deterministic run (largest $c_{\rm lr}\in\{1,2,4,8\}$ with a monotone loss); $c_{\rm lr}=8$ for $38/40$ teachers, $4$ for $2/40$.  With $c_{\rm lr}=32$ (admissible for the exact oracle on $2$ teachers) the first step pushes up to $28\%$ of the student levels outside the tight enclosure and every window, extended decoding included, stalls at loss $0.4$--$1.8$ (wrapped phases create a spurious fixed point); with $c_{\rm lr}\le8$ no smooth-window run ever leaves the enclosure (recorded as \texttt{out\_of\_enclosure\_frac}$=0$).  \emph{Resource axis:} cumulative Hamiltonian-evolution time $\sum_t(n_{\rm set}S/p_\acc(\theta_t))\,\tau(N-1)$ (standard binary QPE, $\tau=2\pi(1-2g)/\Delta E$), with $S=1000$ for the deterministic runs and $p_\acc$ including the extended-decoding gauge factor ($0.25$ at $B=16$, $0.064$ at $B=32$); window preparation, measurement-basis changes and Hamiltonian-simulation precision are excluded.  \emph{Loss versus cost (Figure~\ref{fig:pareto}, Table~\ref{tab:pareto}):} final loss (median over teachers) against the total evolution time to $T=400$ at $S=1000$, Ising (10 teachers) and TFIM with projective measurements (5 teachers), rule B, $\eta\in\{0.625,1.25\}$; feasibility from $s'_D$.  \emph{Box enclosure (Table~\ref{tab:e5box}, Figure~\ref{fig:box}):} Ising, $5$ teachers, $\beta=2/3$ fixed, rule B, $N=32$, $g=0.1$; the provable box $|E|\le R\sum_\ell\|A_\ell\|=12$ ($B=16$, $\eta=0.625$) against the tight enclosure at the same $\beta$ ($B=6.0$, $\eta=0.235$), deterministic and $S=1000$ (\texttt{default\_rng([seed, 16, shots, window index, 21])}), step $2/(\beta^2m)$; the task-aware window is the stored $B=16$ best-found window, which has no tight-enclosure counterpart at $B=6$.  \emph{Full chain (Table~\ref{tab:fullchain}, Figure~\ref{fig:fullchain}):} TFIM teacher ($n=4$, $m=12$, $R=1$), $5$ teachers, the certified witness \texttt{W-N16-B4-B-witness} ($N=16$, $g=0.1$, $B=4$, rule B, $m_{\rm ext}=3$; $\Om(f;I)\le\Om_{\rm hi}=3.193\times10^{-3}$, $\Omver=2.579\times10^{-3}$, $q_{\min}(I)\ge0.8377$, $s'_D(I)\le7.65\times10^{-4}$; arb path, A1/A2), the provable box $|E|\le R\sum_\ell\|A_\ell\|=12$ ($\Delta E=24$, $\beta=B/\Delta E=1/6$, $\eta=0.3125$), the theorem's step $1/(\beta^2m)=3$, projective measurements in the $Z$ and $X$ settings ($2S$ accepted states per gradient), $T=400$, $S\in\{\text{expected},10^3,10^4\}$ per setting.  The averaged iterate is $\bar\theta_T=\frac1T\sum_{t=1}^T\theta_t$ (the sum is taken after each projection step).  The bounds are evaluated with the enclosure constants ($a_{\max}=1$, $\delta_{\rm p}=0.05$, $R=1$).  Coordinate-wise Theorem~\ref{thm:app-learning} (for comparison): optimisation $2\beta^2m^2/T$, bias $4\beta m\tanh(\Om_{\rm hi}/4)$, shot $2\beta m\sqrt{2\log(2mT/\delta_{\rm p})/S}$.  Variance-aware Theorem~\ref{thm:app-learning-var}: optimisation $\beta^2R^2m^2/(2T)=0.005$, bias $2B_\Theta\tanh(\Om_{\rm hi}/4)$ with $B_\Theta\le2\beta Rm=4$, shot $1/S$ (E), or the martingale term $2\beta R\sqrt{2\sum_k|k|^2\log(2/\delta_{\rm p})/(ST)}$ with $\sum_k|k|^2=8^2+4^2=80$ plus $c_{T,\delta_{\rm p}}/S$ (HP); the realised $\gamma\,\frac1T\sum_t\|g_t-\nabla\Loss(\theta_t)\|^2$ is accumulated over all $T$ iterations.  Resource bound $T\,n_{\rm set}S\,\tau(N-1)/(q_{\min}^{\rm lo}p_\id^{\rm floor})$ with the old floor $p_\id^{\rm floor}=\max\{e^{-B},2^{-n}e^{-\beta(0-\Emin)}\}=0.0183$ and with the Jensen floor $e^{-\beta Rm}=e^{-2}$ (Lemma~\ref{lem:app-jensen}); the out-of-enclosure fraction is $0$ by construction.

\paragraph{Tuned tapers, design selection and shifted enclosures (Appendix~\ref{app:design}).}
\emph{Tapers:} \texttt{qbm\_taper\_enclosures.py} calls the canonical enclosure routine of \texttt{qbm\_enclosure\_arb.py} unchanged on the stored tuned tapers (the files of \texttt{window\_ids.csv}; Kaiser, Chebyshev, DPSS, Kaiser$+$ramp, DPSS$+$ramp, and Chebyshev$+$ramp at $N=32$), rule B, $g=0.1$, $m_{\rm ext}=3$, normalised units; $2^{20}$ cells at $N=16$ ($B\in\{4,8\}$), $2^{22}$ at $N=32$ ($B\in\{4,8\}$) and $2^{25}$ for \texttt{W-N32-B16-B-cheb}; output \texttt{taper\_enclosures\_arb.csv} ($12$ significant digits, rounded outward).  \emph{Design selection:} \texttt{qbm\_design\_select.py}; candidates and problem as in Table~\ref{tab:app-design}; for each candidate and target, an exhaustive search over the specified integer range of $T$ (every integer in $[T_{\rm lo},64T_{\rm lo}]$, $T_{\rm lo}$ the smallest $T$ whose optimisation term is below $\varepsilon'$; the best searched budget never lies at the upper end; this observation does not certify global integer optimality) with the closed-form minimal $S$ and a safety margin of $10^{-12}$; targets $\varepsilon\in\{0.2,0.1,0.05,0.03,0.02,0.01,0.005,0.002,0.001\}$, both versions.  Verification runs (HP choices at $\varepsilon\in\{0.1,0.03,0.01,0.001\}$): the full-chain trainer with the chosen window on $[-12,-12+B_c/\beta]$, the chosen $T$ and $S$, $5$ teachers, seeds \texttt{default\_rng([seed, B, S, round(1e6 eps), 101])}.  \emph{Shifted enclosures:} \texttt{qbm\_e5\_shift.py}.  Part A: Ising $n=6$, $\beta=2/3$, $5$ teachers (the teachers of the box-enclosure run), $N=32$, $g=0.1$, rule B, step $1/(\beta^2m)$, $T=400$, $\theta_0=0$, $S\in\{0,1000\}$, common random numbers \texttt{default\_rng([seed, S, 7])} for all modes; modes: fixed box $[-12,12]$ and shifted $[-\|\theta_t\|_a,-\|\theta_t\|_a+24]$ with \texttt{W-N32-B16-B-cheb} and with the exact sampler, and $\Theta_6$ (projection by soft-thresholding and clipping, Proposition~\ref{prop:app-shift}(b)) with fixed $[-6,6]$ and shifted $[-\|\theta_t\|_a,-\|\theta_t\|_a+12]$ and \texttt{W-N32-B8-B-witness}; the tight-oracle row is read from the box-enclosure run.  Part B: the full chain (box, \texttt{W-N16-B4-B-witness}, the full chain's seeds), fixed $[-12,12]$ against shifted $[-\|\theta_t\|_a,-\|\theta_t\|_a+24]$, $S\in\{0,10^3,10^4\}$.  Per run: losses, mean $p_\acc$, minimum $p_\id$, trajectory-evaluated expected total evolution time, the trajectory-certified bound $\sum_tn_{\rm set}S\,\tau(N-1)e^{\beta\|\theta_t\|_a}/q_{\min}^{\rm lo}$, the a priori bound and the bias term.

\paragraph{Certificate-checker printout (Q1).}
Output of \texttt{qbm\_cert\_checker.py} for the $N=16$ row \texttt{W-N16-B4-B-witness} (the full-chain window; ``model B'' in the program output is rule B), abridged only in the list of positivity multipliers $\nu_k$ (the full printout and the multiplier files belong to the verification pipeline, which is not yet in the public repository).  Multipliers are printed as the doubles the solver returned (clipped; exact \texttt{float.hex} values in \texttt{multipliers\_txt/}); every other quantity is an interval.
{\fontsize{7}{8.5}\selectfont
\begin{verbatim}
=== interval certificate check: N=16 B=4 g=0.1 model B m=3 (eta=0.3125); precision 96 bits; g in
      [0.0999999999999999999999999999987378, 0.100000000000000005551115123125783]; delta_far in
      [0.000999999999999999999999999999999211, 0.00100000000000000002081668171172169]; q_floor in
      [0.000999999999999999999999999999999211, 0.00100000000000000002081668171172169]
design grid: 129 energies E_i = i/128; positivity samples: 1103 angles (64N uniform + 79 cutting planes)
nonzero multipliers: lambda 3, mu 3, xi 3, nu_k 23, nu = 0; exact ties in far sets: 1
  lambda_i (q_i >= 1):   [0] E=0: 0.2624535678, [5] E=0.039062: 0.4585193917, [128] E=1: 0.2826921995
  mu_i (q_i <= R):       [110] E=0.85938: 0.8715914971, [119] E=0.92969: 0.03535772889, [124] E=0.96875: 0.09305077405
  xi_i (q_far_i <= delta): [124] E=0.96875: 0.3404739491, [125] E=0.97656: 0.1143492525, [128] E=1: 0.6276210124
  nu_k (p(theta_k) >= 0): [640] theta=3.926990817: 0.1140746597, [1035] theta=4.603057072: 1.45685555, [1044]
      theta=2.489646435: 0.5456309653, [1046] theta=3.229025839: 0.7742563543, [1063] theta=4.263702164: 2.372792943,
      [1074] theta=2.86278578: 0.7313779031, ... (23 nonzero nu_k in total; full list in the archive)
sum lambda in [1.00366515906427672399914285961131, 1.00366515906427672399914285961131];  sum mu in [1.0, 1.0];
      delta_far * sum xi in [0.00108244421398138229717389435789818, 0.00108244421398138231970679103106848]
residual [rho] (2N-1 = 31 coordinates): ||rho||_1 upper end = 7.239450e-13;  max coordinate half-width = 2.16e-14
bracket [(sum lambda - delta sum xi - (nu + ||rho||_1)/q_floor)/sum mu] lower end = 1.00258271413
Omega_ver (interval, q_floor = 1e-3) = 0.002579384652;  q_floor = 0.1: 0.002579385367   (0.1 s)
\end{verbatim}}

\section{Additional results}\label{app:more}

\subsection{Claim map}\label{app:claims}
Table~\ref{tab:status} lists what each claim of the paper rests on.
\begin{table}[h]\centering\small\setlength{\tabcolsep}{4pt}
\caption{\textbf{Claim map}: what each claim rests on.  M1: correct interval arithmetic (\texttt{mpmath}); A1: correct ball arithmetic (FLINT/Arb); A2: IEEE-754 rounding of $+,-,\times$.  Status labels as in Remark~\ref{rem:app-grid}(c).  Full chain: Q3 run with a verified window, provable box and the theorem's step; equiripple: all sidelobes of equal height.}
\label{tab:status}
\begin{tabular}{@{}>{\raggedright\arraybackslash}p{0.41\textwidth}>{\raggedright\arraybackslash}p{0.30\textwidth}>{\raggedright\arraybackslash}p{0.25\textwidth}@{}}
\toprule
claim (windows) & verification & status\\
\midrule
Theorems~\ref{thm:main-transfer}--\ref{thm:main-cert}, Prop.~\ref{prop:main-floor}; sensitivity laws & proofs, App.~\ref{app:theory} & theorem\\
variance-aware bound ($1/S$ shot term), exact acceptance floor (Theorem~\ref{thm:app-learning-var}, Lemmas~\ref{lem:app-pairing}, \ref{lem:app-jensen}) & proofs, App.~\ref{app:theory} & theorem (an instance of biased projected SGD)\\
$\Omver$ of the $18$ LP rows (\texttt{W-N$N$-B$B$-A/B}\allowbreak\texttt{[-g0.05]-witness}) & interval checker (M1) & interval-verified\\
$\Om_{\rm hi}$, $q_{\min}^{\rm lo}$, $s'^{\rm hi}_D$ of these $18$ & arb path (A1, A2) & verified bounds; certified feasible\\
near-optimality: $14$ / $4$ rows ($N{=}32$, $g{=}0.1$, B) & both paths above & certified near-optimal ($\le24\%$) / loose ($143$--$1466\times$)\\
$\Om_{\rm hi}$, $q_{\min}^{\rm lo}$, $s'^{\rm hi}_D$ of $23$ tuned tapers (\texttt{W-N16-B4/8-B-*}, \texttt{W-N32-B4/8-B-*}, \texttt{W-N32-B16-B-cheb}; Table~\ref{tab:app-tapers}) & arb path (A1, A2) & verified bounds; certified feasible at $N=32$ ($13$), not certified feasible at $N=16$ ($10$)\\
design selection (Table~\ref{tab:design}) & Definition~\ref{def:app-procedure}, Prop.~\ref{prop:app-design}; verification runs & theorem (minimum certified cost among the tested designs and searched integer budgets, for this bound); simulated losses and expected costs\\
shifted enclosures (\texttt{W-N32-B16-B-cheb}, \texttt{W-N32-B8-B-witness}, \texttt{W-N16-B4-B-witness}) & Prop.~\ref{prop:app-shift}, Lemma~\ref{lem:app-transfer}; exact simulation & theorem (validity, cost bound); expected costs evaluated along trajectories\\
full chain (\texttt{W-N16-B4-B-witness}) & Thm.~\ref{thm:main-learning}, arb constants & gradient and resource bounds informative; loss bound $210$--$430\times$ loose\\
truncated bounds, $\eta\ge0.94$ (\texttt{W-N32-B24/32-B-*}) & Thm.~\ref{thm:main-cert}(iii) with grid $\Om_S$ and cap & grid-evaluated expression\\
all other $\Om$, $s'_D$, $q_{\min}$, ratios & grid ($128N{+}1$, refined) & grid-evaluated\\
no feasible window at $\eta\ge0.94$; two-sided $\log2$ floor; approximately equiripple structure of the optima & local search / -- & search failure; conjecture; observed\\
realised $\Dtr$, perturbed $\Om$, losses; expected evolution costs & exact simulation & evaluated on simulated instances and trajectories\\
\bottomrule
\end{tabular}
\end{table}

\subsection{Details summarised in the main text}\label{app:details}
This subsection collects the numbers behind Sections~\ref{sec:design} and \ref{sec:exp} that the main text states only in summary.
\emph{Labels in the figures.}  Some plot legends predate the final terminology: ``Model A (frozen decoding)'' and ``Model B (extended decoding, $m=3$)'' denote rule A (standard decoding) and rule B (extended decoding) with $m_{\rm ext}=3$, where $m$ in a plot label is $m_{\rm ext}$, not the number of generators; ``continuum-valid'' denotes \emph{verified bounds} in the sense of Remark~\ref{rem:app-grid}; and ``exact gradients'' denotes the exact-Gibbs sampler, which in panels with $S$ accepted samples is measured with the same finite number of shots (exact states, noisy estimated gradients).  ``Witness'', ``best found'' and ``polished LP factor'' (\texttt{-lpfar}) are distinct windows; ``task-aware'' denotes the LP witness where one exists and otherwise the best feasible $f$-domain window in E1 and the main-text tables, but the stored $f$-domain optimum \texttt{-fopt}, whose feasibility is listed separately, in the E5 learning figures and tables.

\begin{figure}[h]\centering
\includegraphics[width=0.72\textwidth]{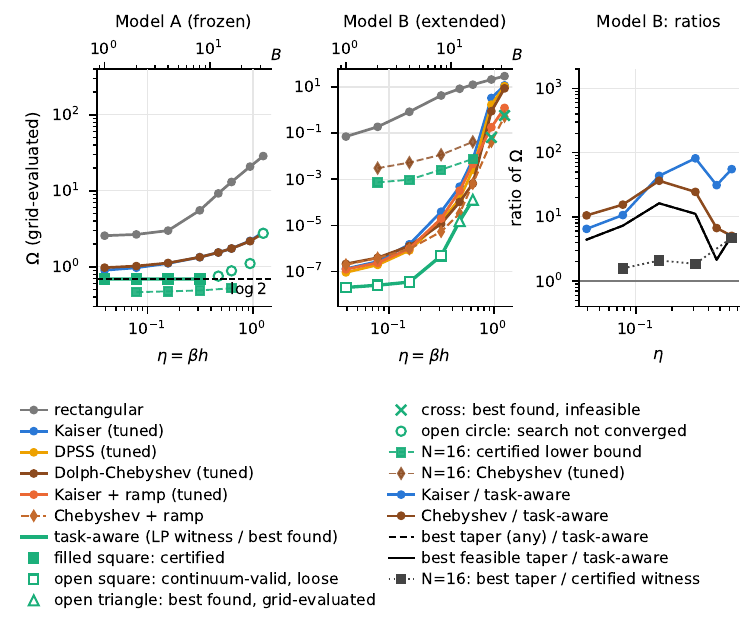}
\caption{\textbf{Verified windows across resolution.}  Grid-evaluated $\Om$ versus $\eta=\beta h$ at $N=32$, $g=0.1$ (E1).  Left, standard decoding (rule A): certified near-optimal $N=32$ witnesses (filled), certified $N=16$ optima (dashed), non-converged search (open circles).  Middle, extended decoding (rule B): filled $=$ certified near-optimal ($N=16$, dashed), open squares $=$ certified feasible but loose witnesses, triangles $=$ best found (grid-evaluated), crosses $=$ best found but infeasible.  Certified: interval checker (M1) and arb path (A1/A2).  Right: ratios to the task-aware window.}
\label{fig:eta}
\end{figure}

\paragraph{Far leakage and robustness (Section~\ref{sec:leak}).}
Without the far-leakage constraint the rule-A optimum at $N=32$, $B=8$ (\texttt{W-N32-B8-A-lpunc}) has $\Om=1.77\times10^{-6}$ with $s'_D=1$, i.e.\ its worst-case far-leakage contribution equals its minimum total distortion.  The energy-resolved share $\sup_Eq^{\far}_D(E)/q(E)$ is $1$ to six digits on the evaluation grid, so at the worst-case energy essentially all accepted weight comes from bins decoding far below the true energy, amplified by up to $e^{B}$ and engineered to make $q$ flat (at $\Emin$ rule A accepts no such bins, so this is not true at every energy).  In the exact model this is legitimate, but its small certificate does not survive a uniform kernel floor: a floor of $10^{-6}$ raises its $\Om$ to $7.3\times10^{-4}$ (grid-evaluated; trace-distance budget $1.8\times10^{-4}$, still far below the $0.17$ of $\log2$), while the constrained certificate ($\approx\log2$, Section~\ref{sec:floor}) is unchanged to three digits.  The constraint is linear in $r$; at $N=32$ it is \emph{slack} under rule B at $B\le16$ (multipliers $\sum_i\xi_i=0$ at $B=4,8$ and $\dfar\sum_i\xi_i\le3\times10^{-9}$ at $B=1,2$, Table~\ref{tab:lb}; $s'_D\le1.1\times10^{-4}$ for the best-found windows at $B=12,16$), but at $N=16$ it is active (grid LP optimum with/without it: $9.5\times10^{-4}/7.2\times10^{-5}$, $2.6\times10^{-3}/3.3\times10^{-4}$, $7.6\times10^{-3}/3.5\times10^{-3}$ at $B=2,4,8$).
What the constraint does \emph{not} buy is robustness of $\Om$ itself.  Proposition~\ref{prop:app-universal} gives exact two-sided bounds for a uniform kernel floor $\epsilon$ that hold for every window; for low-distortion windows they give $\Om'\approx\epsilon e^{B}(1-e^{-\eta n_P})/(Nq_{\min}(1-e^{-\eta}))$ while this is small (they say nothing useful for windows that are already strongly distorted: $f_0=1$ has a uniform kernel and is unaffected).  The kernel averaged over isotropic window-amplitude noise of size $\epsilon$ has, to leading order, a uniform floor $N\epsilon^2$; this concerns the averaged kernel, not the expected $\Om$ of a noisy realisation, which E3 measures.  A low-distortion full-interval certificate at scale $B$ thus needs uniform kernel floors $\lesssim e^{-B}$ (times $\Om\,Nq_{\min}(1-e^{-\eta})$), the reason for the truncated objective (sensitivity scale $e^{n\ln2+c}$).

\paragraph{The accuracy floor of standard decoding (Section~\ref{sec:floor}).}
At $N=32$, $B=16$ tuned Kaiser has $\Om=1.74$ on the full enclosure but far less on its interior (Figure~\ref{fig:profiles}).  A kernel with mass $\kappa_<$ below the first accepted bin has $q(\Emin)\le1-\kappa_<$ while an interior energy has $q\approx1$, which is the mechanism of Proposition~\ref{prop:main-floor} ($\kappa_<\ge\frac12$), with $\epsilon_+\approx e^{-B(1-3g)/(1-2g)}$ the wrap-around correction.  Symmetry of the window alone does not imply $\kappa_<\ge\frac12$ (Remark~\ref{rem:app-floor}(a)), so we check it: at $a=0.8$ ($N=32$, $g=0.1$) the tuned Kaiser, Dolph--Chebyshev and DPSS tapers have $\kappa_<=0.55$--$0.66$ and lie above $\log2$ (Table~\ref{tab:A}), whereas the ramped tapers, being asymmetric, need not (Kaiser$+$ramp: $0.59$ at $B=8$, infeasible); for the leakage-constrained problem at $N=32$, $B\in\{1,2,4,8\}$ the interval-verified lower bounds and the enclosed witnesses give $0.6926\le\Om^*_{\rm A}\le0.6933$, a bracket that contains $\log(2-\dfar)=0.69265$; the sampled LP values agree with this expression to six digits, and exact equality for the continuum problem remains conjectural (Conjecture~\ref{conj:app-floor}), although the LP optimiser is one-sided ($\kappa_<=0.17$), outside the proposition's hypothesis.  When $a<\frac12$ ($a=0.4$ at $N=16$, $g=0.1$ and at $N=32$, $g=0.05$) the verified lower bounds are $0.46$--$0.52$, growing with $\eta$, with near-optimal witnesses at most $1.6\%$ above.  In the verified geometries ($B\le8$) the brackets thus place the constrained optimum of the standard rule between $0.46$ and $0.69$; the two-sided $\log2$ statement for $a\ge\frac12$ and every $\eta$ is Conjecture~\ref{conj:app-floor}.  These are worst-case bounds over $I$; they do not bound the error for a Hamiltonian whose spectrum avoids the edges.
Extended decoding reduces the floor (Proposition~\ref{prop:app-modelB}): accepting additional bins changes the accepted state. For this enlarged accepted set, moving the reference from $\Emin$ to the lowest accepted decoded energy leaves the state unchanged (gauge) and multiplies every accept weight by the constant gauge factor $e^{-\eta(gN-\jlo)}$ ($0.25$, $0.064$ at $N=32$ and $B=16,32$); this factor is not the ratio of rule-B to rule-A acceptance, which also reflects the added bins and is reported through $q_{\min}$, while the lower-edge deficit shrinks to the kernel mass on the $\jlo$ lowest bins, all more than $\lceil gN\rceil-\jlo$ bins below the true position; tuned Kaiser improves from $1.74$ to $7.1\times10^{-3}$ (Table~\ref{tab:eta}).  Ramped windows buy the acceptance cost back (Table~\ref{tab:pareto}).

\begin{figure}[h]\centering
\includegraphics[width=0.42\textwidth]{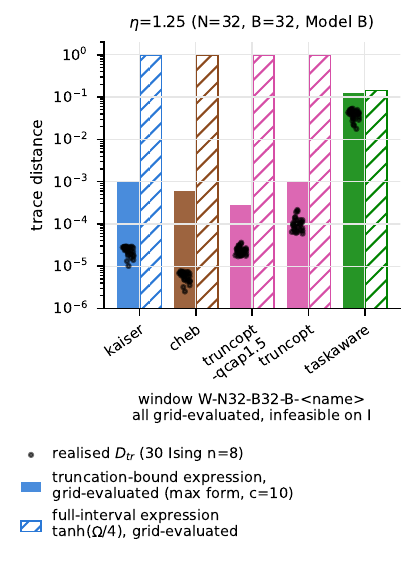}
\caption{\textbf{At $\eta=1.25$ the truncated bound is far tighter than the full-interval one and is never exceeded.}  $N=32$, rule B, $n=8$, $c=10$: grid-evaluated expression of the truncation bound (filled; max form with the factor $e^{\beta(E_0^+-\Emin)}$, grid values of $\Om_S$, $Q_{\rm eff}$; not a rigorous numerical bound), full-interval expression $\tanh(\Om/4)$ (hatched) and realised trace distances on $30$ random $8$-qubit Ising instances (dots) for \texttt{W-N32-B32-B-kaiser}, \texttt{-cheb}, \texttt{-truncopt-qcap1.5}, \texttt{-truncopt} and \texttt{-taskaware} (all grid-evaluated, infeasible on $I$), E1b.}
\label{fig:trunc}
\end{figure}

\paragraph{Thermal truncation (Theorem~\ref{thm:main-cert}(iii)).}
For $n$ qubits and any upper bound $E_0^+$ on the ground energy (a required input: $0$ for traceless generators, from exact diagonalisation in our experiments) the weight above $E_0^++(n\ln2+c)/\beta$ is at most $e^{-c}$ (Proposition~\ref{prop:app-tail}; measuring the cut from $\Emin$ instead costs a factor $e^{\beta(E_0^+-\Emin)}$, $1.85$ at $B=32$ below).  The theorem turns this into $\Dtr\le\tanh(\Om_S/4)+\max\{e^{-c},\tilde t\}$, where $\tilde t$ bounds the spurious accepted weight above $\cS_c$ through a cap on the accepted weight $W(E)$: with $W\le Q_{\rm eff}\,q^S_{\min}e^{-(n\ln2+c)}e^{-\beta(E_0^+-\Emin)}$ above $\cS_c$ the bound is $\tanh(\Om_S/4)+\max\{1,Q_{\rm eff}\}e^{-c}$.  The truncated design problem is again linear in $x$; in bins $\cS_c$ has length $(n\ln2+c)/\eta$, a strict sub-interval of the enclosure only for $\eta\gtrsim0.6$ ($n=8$, $c=10$).
We use three labels for trace-distance bounds: the \emph{spectrum-specific bound} $\tanh(\Om_{\rm spec}/4)$ with $\Om_{\rm spec}=\Om(f;\spec H)$ evaluated on the known eigenvalues of a simulated instance; the \emph{full-interval} (full-enclosure) \emph{bound} $\tanh(\Om(f;I)/4)$, verified when $\Om_{\rm hi}$ is used and grid-evaluated otherwise; and the \emph{truncated bound} of Corollary~\ref{cor:app-recipe}, whose numerical status is stated wherever it is quoted.
On exact Gibbs states of random sparse Ising ($n=8$) and transverse-field Ising ($n=6$) Hamiltonians ($30$ instances each; enclosure $=$ spectral range widened by $2\%$ per side, $E_0^+=\Emin+0.019\Delta E$) the spectrum-specific bound is never violated in any single instance--window pair ($1500$ pairs) but loose by up to $4\times10^4$ for Kaiser, whose error sits where the Gibbs weight is negligible.  At $B=32$ ($\eta=1.25$) tuned Kaiser has $\Om=11.7$ (full-interval expression $0.995$) but realises $2.3\times10^{-5}$, whereas the full-interval optimum ($\Om=0.58$) realises $3.9\times10^{-2}$.  In the truncated bound below, $\Om_S$ and $Q_{\rm eff}$ are grid-evaluated, so every number is a \emph{grid-evaluated expression} of the valid bound, not a rigorous numerical bound.  With $c=10$ ($\cS_c$ covers $49\%$ of the enclosure at $B=32$), tuned Kaiser and Chebyshev have $Q_{\rm eff}=1.00$ and truncated values $1.0\times10^{-3}$ and $6.1\times10^{-4}$ against full-interval values $0.995$ and $0.975$ (realised $2.3\times10^{-5}$, $5.9\times10^{-6}$).  A window optimised for the truncated objective (\texttt{W-N32-B32-B-truncopt-qcap1.5}, grid-evaluated) lowers $\Om_S$ by $3.3\times$ below Chebyshev and has the smallest value, $2.9\times10^{-4}$ (realised $2.4\times10^{-5}$).  No instance exceeds these values: by Corollary~\ref{cor:app-recipe}, evaluated on the grid, the Kaiser window with $\Om=11.7$ is good at $\eta=1.25$ (Figure~\ref{fig:trunc}).

\begin{figure}[h]\centering
\includegraphics[width=\textwidth]{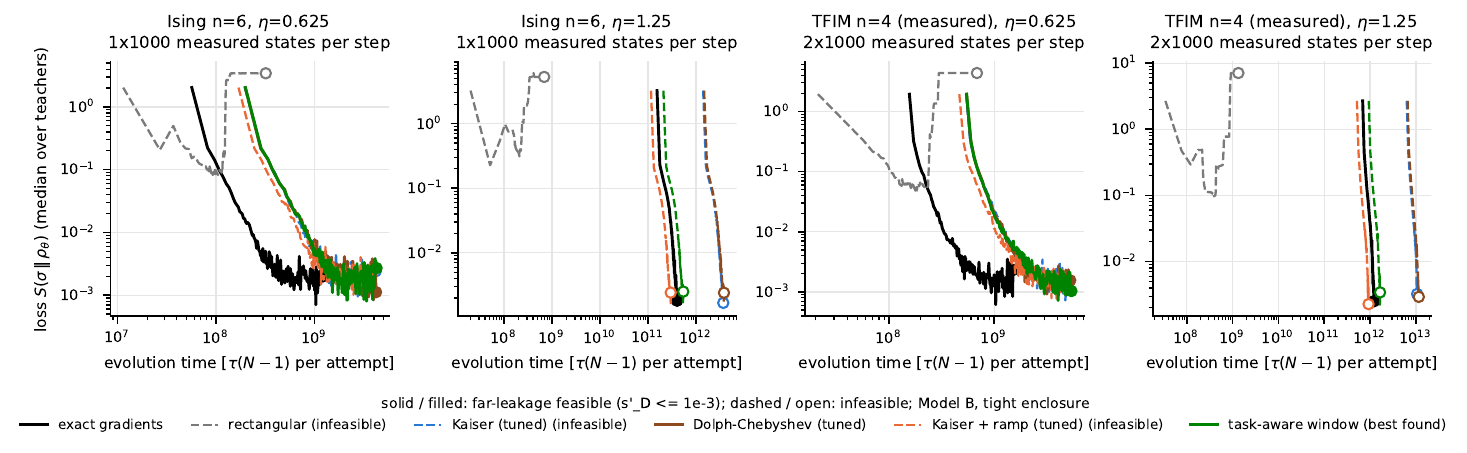}
\caption{\textbf{Loss versus cost, with feasibility marked.}  Loss versus total Hamiltonian-evolution time ($\tau(N-1)$ per attempt; preparation and basis changes excluded) at $S=1000$ accepted samples per setting, i.e.\ $n_{\rm set}S$ per gradient (E5; median over teachers), $N=32$, $g=0.1$, extended decoding, tight enclosure; Ising $n=6$ ($n_{\rm set}=1$, $1000$ per gradient) and TFIM $n=4$ with projective measurements ($n_{\rm set}=2$, $2000$ per gradient) at $\eta=0.625$ and $1.25$.  Solid/filled: feasible ($s'_D\le\dfar$); dashed/open: infeasible.  Windows as in Table~\ref{tab:pareto}: \texttt{W-N32-B$B$-B-rect/kaiser/cheb/kaiserramp/fopt} (task-aware $=$ \texttt{-fopt}).}
\label{fig:pareto}
\end{figure}

\paragraph{Training details (Section~\ref{sec:exp}, Q2--Q3).}
With expected gradients and extended decoding the gradient bias of every smooth window is $\le4\times10^{-6}$ at $\eta=0.625$; the rectangular window fails (loss $0.05$--$7$).  With projective measurements of the noncommuting TFIM generators the loss at $S=1000$ per setting ($2S$ per gradient) is $1.0$--$1.6\times10^{-3}$ for the smooth windows and $2.3\times10^{-3}$ for exact states, $5$--$12\times$ the loss of an idealised eigenstate oracle; in the full chain the measured gradient error is $0.89\times$ its Hoeffding budget at $S=1000$ (Table~\ref{tab:fullchaingrad}), and the fixed provable box costs $\sim400\times$ more attempts per accepted sample than the tight enclosure at the same loss to the displayed precision (the shifted enclosure of Proposition~\ref{prop:app-shift} removes most of this gap, Table~\ref{tab:app-shift}).  Cost at equal loss with consistent feasibility (Figure~\ref{fig:pareto}): at $\eta=0.625$ Kaiser$+$ramp costs $3.0$--$3.1\times$ and tuned Kaiser $3.4$--$3.5\times$ the ideal sampler, but both are infeasible; at $\eta=1.25$ the symmetric tapers cost $8.7$--$9.5\times$.  The provable box $|E|\le R\sum_\ell\|A_\ell\|=12$ gives a $2.7\times$ coarser resolution than the tight enclosure.

\subsection{The boundary mechanism and the structure of the optimum}
\begin{figure}[h]\centering
\includegraphics[width=\textwidth]{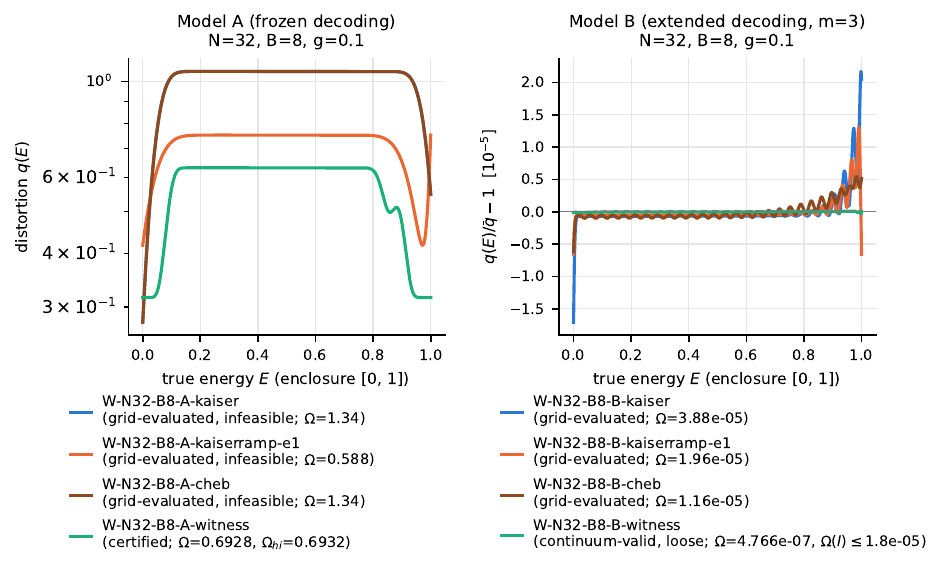}
\caption{\textbf{Extended decoding reduces the boundary distortion seen under standard decoding.}  Distortion profiles at $N=32$, $B=8$, $g=0.1$ (grid evaluations of $q$).  Left: standard decoding (rule A), $q(E)$ for \texttt{W-N32-B8-A-kaiser}, \texttt{W-N32-B8-A-kaiserramp-e1}, \texttt{W-N32-B8-A-cheb} (grid-evaluated, infeasible) and the certified near-optimal witness \texttt{W-N32-B8-A-witness} ($\Om=0.6928$ on the grid, $\Om_{\rm hi}=0.6932$ on the arb path, A1/A2); every plotted window has $\Om\ge\log(2-\dfar)$, the infeasible Kaiser$+$ramp taper excepted.  Right: extended decoding (rule B, $m_{\rm ext}=3$), relative deviation $q(E)/\bar q-1$ (units of $10^{-5}$) for \texttt{W-N32-B8-B-kaiser}, \texttt{W-N32-B8-B-kaiserramp-e1}, \texttt{W-N32-B8-B-cheb} (grid-evaluated) and the witness \texttt{W-N32-B8-B-witness} (certified feasible, loose: $\Om_{\rm hi}=1.77\times10^{-5}$ against the plotted grid value); only the interior scalloping remains.}
\label{fig:profiles}
\end{figure}

\begin{figure}[h]\centering
\includegraphics[width=\textwidth]{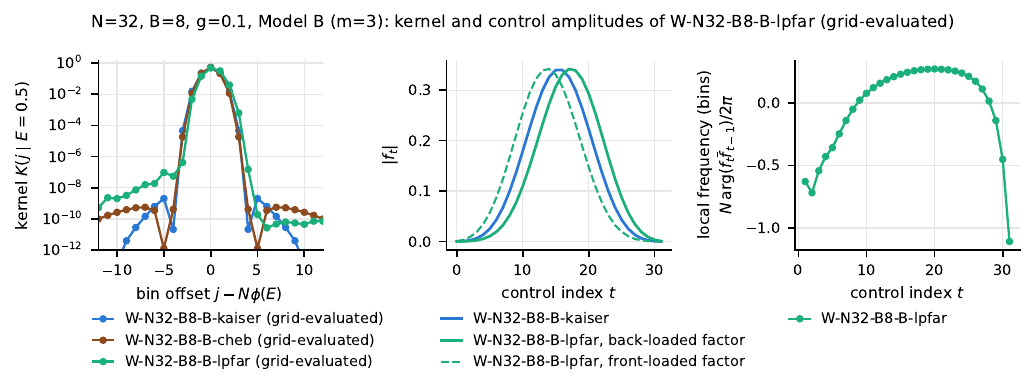}
\caption{\textbf{The far-constrained LP window is approximately equiripple, like Chebyshev.}  Structure of the polished far-constrained LP window \texttt{W-N32-B8-B-lpfar} at $N=32$, $B=8$, $g=0.1$ (rule B; $\Om=6.2\times10^{-6}$, grid-evaluated).  Left: kernel $K(j\mid E{=}0.5)$ versus bin offset for \texttt{W-N32-B8-B-kaiser}, \texttt{W-N32-B8-B-cheb} and \texttt{W-N32-B8-B-lpfar}; the latter keeps the main lobe of the conventional tapers but replaces Kaiser's decaying sidelobes by an approximately flat floor ($\sim10^{-8}$--$10^{-9}$), i.e.\ it is approximately equiripple like Chebyshev (the sidelobe maxima were not compared individually).  Middle: amplitude profiles of the back-loaded and front-loaded spectral factors of the same kernel against Kaiser (both give identical sampler statistics; Appendix~\ref{app:theory}).  Right: local frequency $N\arg(f_t\bar f_{t-1})/2\pi$: a slow chirp between $-1.1$ and $+0.27$ bins over the plotted range, within $\pm0.3$ bins for $t\approx8$--$28$, where the amplitude is concentrated.}
\label{fig:kernel}
\end{figure}

Figure~\ref{fig:profiles} shows the distortion profiles behind the boundary floor under both decoding rules, and Figure~\ref{fig:kernel} the structure of a far-constrained LP window.

\subsection{E1: interval-verified bounds, continuum-enclosed witnesses and full window tables}
\providecommand{\idsEoneB}{}\renewcommand{\idsEoneB}{Identifiers: column $c$ at $B$ is \texttt{W-N32-B$B$-B-}$c$ (\texttt{kaiser}, \texttt{dpss}, \texttt{cheb}, \texttt{chebramp}, \texttt{dpssramp}, \texttt{rect}); Kaiser$+$ramp: \texttt{W-N32-B1-B-kaiserramp}, \texttt{W-N32-B2-B-kaiserramp-e1}, \texttt{W-N32-B4-B-kaiserramp-e1}, \texttt{W-N32-B8-B-kaiserramp-e1}, \texttt{W-N32-B12-B-kaiserramp}, \texttt{W-N32-B16-B-kaiserramp-e1}, \texttt{W-N32-B24-B-kaiserramp}, \texttt{W-N32-B32-B-kaiserramp}.}
\providecommand{\idsEoneA}{}\renewcommand{\idsEoneA}{Identifiers: column $c$ at $B$ is \texttt{W-N32-B$B$-A-}$c$ (\texttt{kaiser}, \texttt{dpss}, \texttt{cheb}, \texttt{chebramp}, \texttt{dpssramp}, \texttt{rect}); Kaiser$+$ramp: \texttt{W-N32-B1-A-kaiserramp}, \texttt{W-N32-B2-A-kaiserramp-e1}, \texttt{W-N32-B4-A-kaiserramp}, \texttt{W-N32-B8-A-kaiserramp-e1}, \texttt{W-N32-B12-A-kaiserramp}, \texttt{W-N32-B16-A-kaiserramp-e1}, \texttt{W-N32-B24-A-kaiserramp}, \texttt{W-N32-B32-A-kaiserramp}.}

\begin{table}[h]\centering\scriptsize\setlength{\tabcolsep}{3pt}
\caption{Interval-verified lower bounds (Corollary~\ref{cor:app-interval}; $\dfar=10^{-3}$, $D=4$).  Verification path: interval checker \texttt{qbm\_cert\_checker.py} (\texttt{mpmath.iv}, $96$ bits, outward rounding; assumption M1: correctness of \texttt{mpmath} interval arithmetic), reading the clipped multipliers from their exact \texttt{float.hex} export (Appendix~\ref{app:exp}).  $\Om_{\rm LP}$ is the raw solver value; $\Omver$ the lower end of the interval evaluation with the multipliers as exact rationals ($\sum_i\mu_i>0$ in every row; printed rounded down), valid for every window of the continuum problem with $q_{\min}(I)\ge q_{\rm floor}$ and $s'_D(I)\le\dfar$; $\overline{\|\varrho\|}_1$ the interval upper bound of the residual norm; ``double, old'' the earlier double-precision recipe with an estimated coefficient term (uninformative, ``n.i.'', for the four $N=32$ rule-B rows); nnz the numbers of nonzero multipliers; ties the exact far-set ties (valid either way).  All $18$ rows are informative; the interval values lie below the raw LP values by at most $6\times10^{-7}$.}
\label{tab:lb}
\resizebox{\textwidth}{!}{%
\begin{tabular}{@{}l rrrl r r r r r l r@{}}
\toprule
window & $N$ & $B$ & $g$ & model & $\Om_{\rm LP}$ (raw) & $\Om_{\rm ver}$ (interval, $q_{\rm floor}{=}10^{-3}$) & interval, $q_{\rm floor}{=}0.1$ & $\overline{\|\varrho\|}_1$ (interval) & $\Om_{\rm ver}$ (double, old) & nnz $\lambda/\mu/\xi/\nu_k$ & ties\\
\midrule
\texttt{W-N16-B1-B-witness} & 16 & 1 & 0.1 & B & 7.30e-4 & 7.299e-4 & 7.299e-4 & 4e-14 & 7.29e-4 & 5/5/1/21 & 1\\
\texttt{W-N16-B2-B-witness} & 16 & 2 & 0.1 & B & 9.50e-4 & 9.502e-4 & 9.502e-4 & 9e-14 & 9.50e-4 & 4/2/2/24 & 0\\
\texttt{W-N16-B4-B-witness} & 16 & 4 & 0.1 & B & 2.58e-3 & 2.579e-3 & 2.579e-3 & 8e-13 & 2.57e-3 & 3/3/3/23 & 1\\
\texttt{W-N16-B8-B-witness} & 16 & 8 & 0.1 & B & 7.58e-3 & 7.577e-3 & 7.577e-3 & 6e-11 & 7.56e-3 & 3/1/2/26 & 0\\
\texttt{W-N16-B1-A-witness} & 16 & 1 & 0.1 & A & 0.4648 & 0.4648 & 0.4648 & 6e-13 & 0.4648 & 2/1/4/25 & 0\\
\texttt{W-N16-B2-A-witness} & 16 & 2 & 0.1 & A & 0.476 & 0.4759 & 0.4759 & 2e-12 & 0.4759 & 2/1/4/25 & 0\\
\texttt{W-N16-B4-A-witness} & 16 & 4 & 0.1 & A & 0.4895 & 0.4894 & 0.4894 & 5e-12 & 0.4894 & 2/1/5/24 & 0\\
\texttt{W-N16-B8-A-witness} & 16 & 8 & 0.1 & A & 0.5224 & 0.5224 & 0.5224 & 3e-10 & 0.5223 & 2/1/5/24 & 1\\
\texttt{W-N32-B1-A-witness} & 32 & 1 & 0.1 & A & 0.6926 & 0.6926 & 0.6926 & 8e-14 & 0.6926 & 11/20/4/29 & 0\\
\texttt{W-N32-B2-A-witness} & 32 & 2 & 0.1 & A & 0.6926 & 0.6926 & 0.6926 & 2e-13 & 0.6926 & 11/22/4/27 & 0\\
\texttt{W-N32-B4-A-witness} & 32 & 4 & 0.1 & A & 0.6926 & 0.6926 & 0.6926 & 6e-13 & 0.6926 & 12/11/5/36 & 0\\
\texttt{W-N32-B8-A-witness} & 32 & 8 & 0.1 & A & 0.6926 & 0.6926 & 0.6926 & 2e-11 & 0.6926 & 11/5/4/44 & 0\\
\texttt{W-N32-B8-A-g0.05-witness} & 32 & 8 & 0.05 & A & 0.5248 & 0.5248 & 0.5248 & 2e-9 & 0.5245 & 2/1/6/55 & 1\\
\texttt{W-N32-B8-B-g0.05-witness} & 32 & 8 & 0.05 & B & 7.17e-3 & 7.168e-3 & 7.168e-3 & 1e-10 & 7.12e-3 & 4/2/2/56 & 0\\
\texttt{W-N32-B1-B-witness} & 32 & 1 & 0.1 & B & 1.09e-8 & 1.085e-8 & 1.089e-8 & 4e-14 & n.i. & 14/19/1/30 & 0\\
\texttt{W-N32-B2-B-witness} & 32 & 2 & 0.1 & B & 1.35e-8 & 1.337e-8 & 1.346e-8 & 1e-13 & n.i. & 10/11/1/42 & 0\\
\texttt{W-N32-B4-B-witness} & 32 & 4 & 0.1 & B & 1.31e-8 & 1.234e-8 & 1.305e-8 & 8e-13 & n.i. & 8/8/0/48 & 0\\
\texttt{W-N32-B8-B-witness} & 32 & 8 & 0.1 & B & 1.69e-7 & 1.233e-7 & 1.689e-7 & 5e-11 & n.i. & 5/7/0/52 & 0\\
\bottomrule
\end{tabular}
}
\end{table}
\begin{table}[h]\centering\scriptsize\setlength{\tabcolsep}{3pt}
\caption{Continuum enclosures of the $18$ witnesses (Lemma~\ref{lem:app-enclosure-window}).  Verification path: the canonical interval-only evaluation of Lemma~\ref{lem:app-arb} (\texttt{qbm\_enclosure\_arb.py}; FLINT/arb ball arithmetic by direct summation, no FFT and no \texttt{libm}; assumptions A1: correctness of FLINT/arb, A2: IEEE-754 rounding of $+,-,\times$); $\Omver$, $\Om_{\rm hi}\ge\Om(f;I)$, $q_{\min}(I)\ge$ and $s'_D(I)\le$ are printed rounded outward (12 digits in the artifact).  $\Om$ (grid) is the grid evaluation; gap ($\Om$) $=\Om_{\rm hi}/\Omver-1$ and gap ($e^{\Om}$) $=e^{\Om_{\rm hi}-\Omver}-1$, with $\Omver$ from Table~\ref{tab:lb}, are upper bounds on the true gaps and are printed rounded up; the ratios $\Om_{\rm hi}/\Omver$ quoted for loose rows in the status column are display values rounded to nearest, not bounds.  Status (Remark~\ref{rem:app-grid}(c)): certified feasible ($s'_D(I)\le\dfar$ proved); verified bounds ($\Om_{\rm hi}$ and $q_{\min}(I)$ proved, valid inputs to Theorem~\ref{thm:main-learning} however loose); near-optimality (certified near-optimal if $\Om_{\rm hi}/\Omver\le1.25$, otherwise loose with the ratio).  All $18$ are certified feasible and $14$ are certified near-optimal; the four $N=32$, $g=0.1$ rule-B rows are loose because first-order cell bounds resolve $\Om\sim10^{-8}$--$10^{-7}$ to high relative accuracy only with $\sim10^{11}$ cells (Remark~\ref{rem:app-grid}(b)).}
\label{tab:witness}
\resizebox{\textwidth}{!}{%
\begin{tabular}{@{}l r r r r r r r r r c c l@{}}
\toprule
window & $\eta$ & $\Om_{\rm ver}$ & $\Om$ (grid) & $\Om_{\rm hi}$ (arb) & gap ($\Om$) & gap ($e^{\Om}$) & $q_{\min}(I)\ge$ & $s'_D(I)\le$ & cells & cert.\ feasible & verified bounds & near-optimality\\
\midrule
\texttt{W-N16-B1-B-witness} & 0.078 & 7.29e-4 & 8.38e-4 & 8.6342e-4 & 18.3\% & 0.02\% & 0.95146 & 7.87e-4 & $2^{22}$ & yes & yes & near-optimal\\
\texttt{W-N16-B2-B-witness} & 0.156 & 9.50e-4 & 1.10e-3 & 1.1278e-3 & 18.7\% & 0.02\% & 0.90441 & 7.82e-4 & $2^{22}$ & yes & yes & near-optimal\\
\texttt{W-N16-B4-B-witness} & 0.312 & 2.57e-3 & 3.08e-3 & 3.1925e-3 & 23.8\% & 0.07\% & 0.83777 & 7.65e-4 & $2^{20}$ & yes & yes & near-optimal\\
\texttt{W-N16-B8-B-witness} & 0.625 & 7.57e-3 & 8.86e-3 & 9.0277e-3 & 19.2\% & 0.15\% & 0.70335 & 8.62e-4 & $2^{20}$ & yes & yes & near-optimal\\
\texttt{W-N16-B1-A-witness} & 0.078 & 0.464 & 0.4681 & 0.46824 & 0.8\% & 0.35\% & 0.62921 & 7.89e-4 & $2^{20}$ & yes & yes & near-optimal\\
\texttt{W-N16-B2-A-witness} & 0.156 & 0.475 & 0.4787 & 0.47885 & 0.7\% & 0.29\% & 0.61961 & 7.88e-4 & $2^{20}$ & yes & yes & near-optimal\\
\texttt{W-N16-B4-A-witness} & 0.312 & 0.489 & 0.4911 & 0.49130 & 0.4\% & 0.19\% & 0.59504 & 8.12e-4 & $2^{20}$ & yes & yes & near-optimal\\
\texttt{W-N16-B8-A-witness} & 0.625 & 0.522 & 0.5303 & 0.53048 & 1.6\% & 0.81\% & 0.56115 & 8.30e-4 & $2^{20}$ & yes & yes & near-optimal\\
\texttt{W-N32-B1-A-witness} & 0.039 & 0.692 & 0.6928 & 0.69317 & 0.1\% & 0.06\% & 0.49003 & 8.12e-4 & $2^{20}$ & yes & yes & near-optimal\\
\texttt{W-N32-B2-A-witness} & 0.078 & 0.692 & 0.6928 & 0.69317 & 0.1\% & 0.06\% & 0.47058 & 8.18e-4 & $2^{20}$ & yes & yes & near-optimal\\
\texttt{W-N32-B4-A-witness} & 0.156 & 0.692 & 0.6928 & 0.69321 & 0.1\% & 0.06\% & 0.46235 & 8.32e-4 & $2^{20}$ & yes & yes & near-optimal\\
\texttt{W-N32-B8-A-witness} & 0.312 & 0.692 & 0.6928 & 0.69316 & 0.1\% & 0.06\% & 0.31547 & 9.14e-4 & $2^{21}$ & yes & yes & near-optimal\\
\texttt{W-N32-B8-A-g0.05-witness} & 0.278 & 0.524 & 0.5322 & 0.53271 & 1.5\% & 0.79\% & 0.58405 & 9.14e-4 & $2^{20}$ & yes & yes & near-optimal\\
\texttt{W-N32-B8-B-g0.05-witness} & 0.278 & 7.16e-3 & 7.67e-3 & 7.8767e-3 & 9.9\% & 0.08\% & 0.85880 & 8.74e-4 & $2^{21}$ & yes & yes & near-optimal\\
\texttt{W-N32-B1-B-witness} & 0.039 & 1.08e-8 & 2.03e-8 & 1.5916e-5 & -- & -- & 0.91331 & 7.81e-4 & $2^{24}$ & yes & yes & loose (1466$\times$)\\
\texttt{W-N32-B2-B-witness} & 0.078 & 1.33e-8 & 2.54e-8 & 1.5756e-5 & -- & -- & 0.82865 & 8.01e-4 & $2^{24}$ & yes & yes & loose (1178$\times$)\\
\texttt{W-N32-B4-B-witness} & 0.156 & 1.23e-8 & 3.47e-8 & 1.5447e-5 & -- & -- & 0.67071 & 3.71e-4 & $2^{24}$ & yes & yes & loose (1251$\times$)\\
\texttt{W-N32-B8-B-witness} & 0.312 & 1.23e-7 & 4.77e-7 & 1.7694e-5 & -- & -- & 0.48556 & 4.11e-5 & $2^{24}$ & yes & yes & loose (143$\times$)\\
\bottomrule
\end{tabular}
}
\end{table}
\begin{table}[h]\centering\scriptsize\setlength{\tabcolsep}{2.5pt}
\caption{\protect\raggedright Rule B ($m_{\rm ext}=3$), $N=32$, $g=0.1$: grid-evaluated $\Om$ of every window (E1).  ``$f$-dom.\ best'' is the multistart $f$-domain optimum with its $s'_D$ (infeasible when $s'_D>\dfar$); ``task-aware'' is the window quoted in the main text, of the stated kind (\texttt{W-N32-B$B$-B-witness} for $B\le8$, \texttt{-bestfound} for $B=12,16$, none found at $B\ge24$), with the interval-verified bound $\Omver$ (checker, M1) where an LP row exists; every $\Om$ is grid-evaluated; the status column gives that of the task-aware window (the $B\le8$ witnesses are certified feasible but loose, Table~\ref{tab:witness}).  Feasibility of the tapers (same files): Table~\ref{tab:e1farB}.  \idsEoneB}
\label{tab:e1B}
\resizebox{\textwidth}{!}{%
\begin{tabular}{@{}rrrrrrrrrrrrlrl@{}}
\toprule
$B$ & $\eta$ & rect & Kaiser & DPSS & Cheb. & K.+ramp & D.+ramp & C.+ramp & $f$-dom.\ best & its $s'_D$ & task-aware & kind & $\Om_{\rm ver}$ & status\\
\midrule
1 & 0.039 & 0.0706 & 1.3e-7 & 9.1e-8 & 2.1e-7 & 1.2e-7 & 8.9e-8 & 2.0e-7 & 8.7e-8 & 1.0000002e-3 & 2.0e-8 & witness & 1.085e-8 & certified feasible, loose\\
2 & 0.078 & 0.187 & 2.7e-7 & 1.9e-7 & 3.9e-7 & 2.4e-7 & 1.8e-7 & 3.9e-7 & 1.9e-7 & 1.2e-7 & 2.5e-8 & witness & 1.337e-8 & certified feasible, loose\\
4 & 0.156 & 0.839 & 1.5e-6 & 8.2e-7 & 1.3e-6 & 9.9e-7 & 5.6e-7 & 9.5e-7 & 4.4e-7 & 7.0e-7 & 3.5e-8 & witness & 1.234e-8 & certified feasible, loose\\
8 & 0.312 & 4.25 & 3.9e-5 & 1.5e-5 & 1.2e-5 & 2.0e-5 & 7.5e-6 & 5.3e-6 & 2.5e-6 & 1.6e-5 & 4.8e-7 & witness & 1.233e-7 & certified feasible, loose\\
12 & 0.469 & 8.36 & 4.8e-4 & 1.4e-4 & 1.0e-4 & 3.2e-4 & 7.6e-5 & 3.3e-5 & 1.5e-5 & 8.7e-6 & 1.5e-5 & best found & -- & grid-evaluated\\
16 & 0.625 & 12.5 & 7.1e-3 & 2.6e-3 & 6.5e-4 & 4.6e-3 & 1.3e-3 & 6.5e-4 & 1.3e-4 & 1.1e-4 & 1.3e-4 & best found & -- & grid-evaluated\\
24 & 0.938 & 21 & 3.31 & 1.7 & 0.887 & 0.178 & 0.0798 & 0.0423 & 0.065 & 4.1e-3 & -- & none found & -- & none feasible found\\
32 & 1.250 & 29.5 & 11.7 & 10.8 & 8.69 & 1.24 & 0.709 & 0.516 & 0.58 & 0.21 & -- & none found & -- & none feasible found\\
\bottomrule
\end{tabular}
}
\end{table}
\begin{table}[h]\centering\scriptsize\setlength{\tabcolsep}{2.5pt}
\caption{\protect\raggedright Rule A (standard decoding), $N=32$, $g=0.1$: grid-evaluated $\Om$ of every window (E1), columns as in Table~\ref{tab:e1B}.  For $B\in\{1,2,4,8\}$ the interval-verified lower bound $\Omver=0.6926$ (M1) has a continuum-enclosed witness \texttt{W-N32-B$B$-A-witness} with $\Om_{\rm hi}\le0.6933$ (arb path, A1/A2; $0.1\%$ above; certified near-optimal), a bracket that contains $\log(2-\dfar)=0.69265$; every tuned symmetric taper lies above $\log2$; the ramped tapers fall below the floor only where they violate the far-leakage constraint (Table~\ref{tab:e1farA}).  At $B=12$ tuned Kaiser, DPSS and Chebyshev, at $B=16$ tuned DPSS and Chebyshev are feasible ($\Om=1.54$, $1.74$); no feasible task-aware window was found at $B\ge12$ (the local $f$-domain search did not converge), and no feasible window at all at $B=24,32$.  \idsEoneA}
\label{tab:A}
\resizebox{\textwidth}{!}{%
\begin{tabular}{@{}rrrrrrrrrrrrlrl@{}}
\toprule
$B$ & $\eta$ & rect & Kaiser & DPSS & Cheb. & K.+ramp & D.+ramp & C.+ramp & $f$-dom.\ best & its $s'_D$ & task-aware & kind & $\Om_{\rm ver}$ & status\\
\midrule
1 & 0.039 & 2.57 & 0.903 & 0.953 & 0.976 & 0.836 & 0.902 & 0.966 & 0.693 & 1.1e-3 & 0.693 & witness & 0.6926 & certified near-optimal\\
2 & 0.078 & 2.67 & 0.973 & 1 & 1.02 & 0.835 & 0.902 & 0.93 & 0.693 & 1.1e-3 & 0.693 & witness & 0.6926 & certified near-optimal\\
4 & 0.156 & 3 & 1.11 & 1.11 & 1.12 & 0.823 & 0.903 & 0.93 & 0.693 & 1.2e-3 & 0.693 & witness & 0.6926 & certified near-optimal\\
8 & 0.312 & 5.54 & 1.34 & 1.34 & 1.34 & 0.588 & 0.902 & 0.93 & 0.694 & 2.0e-3 & 0.693 & witness & 0.6926 & certified near-optimal\\
12 & 0.469 & 9.24 & 1.54 & 1.54 & 1.54 & 0.662 & 0.739 & 0.93 & 0.755 & 1.2e-3 & -- & none found & -- & no feasible t.-a.\ window; tapers Kaiser, DPSS, Cheb. feasible\\
16 & 0.625 & 13.1 & 1.74 & 1.74 & 1.74 & 0.725 & 0.717 & 0.749 & 0.886 & 2.6e-3 & -- & none found & -- & no feasible t.-a.\ window; tapers DPSS, Cheb. feasible\\
24 & 0.938 & 20.8 & 2.19 & 2.17 & 2.17 & 0.84 & 0.695 & 0.753 & 1.11 & 2.7e-3 & -- & none found & -- & none feasible found\\
32 & 1.250 & 28.7 & 2.86 & 2.77 & 2.77 & 1.09 & 0.752 & 0.757 & 2.76 & 0.019 & -- & none found & -- & none feasible found\\
\bottomrule
\end{tabular}
}
\end{table}
\begin{table}[h]\centering\scriptsize\setlength{\tabcolsep}{3pt}
\caption{Rule B, $N=32$, $g=0.1$: worst-case relative throughput $q_{\min}$, pointwise far share $s_D=\sup_Eq^{\far}_D/q$ and the LP-form quantity $s'_D=\sup q^{\far}_D/\inf q$ of \eqref{eq:far} ($D=4$), for tuned Chebyshev, the ramped tapers, the $f$-domain task-aware window and the LP witness.  A window is feasible iff $s'_D\le\dfar=10^{-3}$; only $s'_D$ is used as the criterion.  At $B\ge24$ no listed window is feasible.  Same files and identifiers as Table~\ref{tab:e1B}.}
\label{tab:e1farB}
\resizebox{\textwidth}{!}{%
\begin{tabular}{@{}rrrrrrrrrrrr@{}}
\toprule
$B$ & Cheb.\ $q_{\min}$ & Cheb.\ $s_D$ & Cheb.\ $s'_D$ & K.+ramp $s'_D$ & D.+ramp $s'_D$ & C.+ramp $s'_D$ & t.-a.\ $q_{\min}$ & t.-a.\ $s_D$ & t.-a.\ $s'_D$ & witness $q_{\min}$ & witness $s'_D$\\
\midrule
1 & 0.918 & 1.1e-7 & 1.1e-7 & 7.4e-8 & 4.5e-8 & 1.0e-7 & 0.913 & 1.0000002e-3 & 1.0000002e-3 & 0.913 & 7.8e-4\\
2 & 0.843 & 1.8e-7 & 1.8e-7 & 1.8e-7 & 8.6e-8 & 1.7e-7 & 0.843 & 1.2e-7 & 1.2e-7 & 0.829 & 8.0e-4\\
4 & 0.714 & 6.8e-7 & 6.8e-7 & 1.4e-6 & 4.1e-7 & 5.7e-7 & 0.713 & 7.0e-7 & 7.0e-7 & 0.671 & 3.7e-4\\
8 & 0.516 & 6.4e-6 & 6.4e-6 & 1.5e-5 & 6.4e-6 & 4.7e-6 & 0.497 & 1.6e-5 & 1.6e-5 & 0.486 & 3.9e-5\\
12 & 0.38 & 4.2e-5 & 4.2e-5 & 2.3e-4 & 6.4e-5 & 5.3e-5 & 0.38 & 8.7e-6 & 8.7e-6 & -- & --\\
16 & 0.286 & 3.5e-4 & 3.5e-4 & 2.6e-3 & 7.7e-4 & 3.7e-4 & 0.283 & 1.1e-4 & 1.1e-4 & -- & --\\
24 & 0.168 & 0.59 & 1.4 & 0.07 & 0.035 & 0.015 & 0.402 & 3.6e-3 & 4.1e-3 & -- & --\\
32 & 0.104 & 1 & 6.0e3 & 1 & 0.39 & 0.2 & 0.441 & 0.12 & 0.21 & -- & --\\
\bottomrule
\end{tabular}
}
\end{table}
\begin{table}[h]\centering\scriptsize\setlength{\tabcolsep}{3pt}
\caption{Rule A, $N=32$, $g=0.1$: columns as in Table~\ref{tab:e1farB}; same files and identifiers as Table~\ref{tab:A}.  Only the witnesses are feasible for $B\le8$; the ramped Kaiser tapers below $\log2$ in Table~\ref{tab:A} have $s'_D\approx1.3$.}
\label{tab:e1farA}
\resizebox{\textwidth}{!}{%
\begin{tabular}{@{}rrrrrrrrrrrr@{}}
\toprule
$B$ & Cheb.\ $q_{\min}$ & Cheb.\ $s_D$ & Cheb.\ $s'_D$ & K.+ramp $s'_D$ & D.+ramp $s'_D$ & C.+ramp $s'_D$ & t.-a.\ $q_{\min}$ & t.-a.\ $s_D$ & t.-a.\ $s'_D$ & witness $q_{\min}$ & witness $s'_D$\\
\midrule
1 & 0.377 & 1.2e-3 & 2.3e-3 & 0.056 & 5.9e-3 & 2.6 & 0.49 & 1.1e-3 & 1.1e-3 & 0.49 & 8.0e-4\\
2 & 0.361 & 1.3e-3 & 2.8e-3 & 0.056 & 5.9e-3 & 1.8e-3 & 0.471 & 1.1e-3 & 1.1e-3 & 0.471 & 8.0e-4\\
4 & 0.33 & 1.7e-3 & 4.2e-3 & 0.056 & 5.8e-3 & 1.8e-3 & 0.459 & 1.1e-3 & 1.2e-3 & 0.463 & 7.9e-4\\
8 & 0.277 & 7.3e-4 & 2.4e-3 & 1.3 & 5.5e-3 & 1.6e-3 & 0.327 & 1.7e-3 & 2.0e-3 & 0.316 & 7.9e-4\\
12 & 0.233 & 2.0e-5 & 9.5e-5 & 1.3 & 0.7 & 1.5e-3 & 0.355 & 1.1e-3 & 1.2e-3 & -- & --\\
16 & 0.198 & 1.2e-4 & 3.7e-4 & 1.4 & 1.4 & 1.1 & 0.295 & 1.6e-3 & 2.6e-3 & -- & --\\
24 & 0.152 & 0.047 & 0.3 & 1.6 & 1.5 & 0.87 & 0.181 & 2.0e-3 & 2.7e-3 & -- & --\\
32 & 0.117 & 0.092 & 1.3 & 1.9 & 1.5 & 1.6 & 0.117 & 1.2e-3 & 0.019 & -- & --\\
\bottomrule
\end{tabular}
}
\end{table}
\subsection{E1b: truncated objective, and the exact-state experiment at all \texorpdfstring{$B$}{B}}
\begin{table}[h]\centering\scriptsize\setlength{\tabcolsep}{3pt}
\caption{E1b ($N=32$, rule B, $n=8$, $c=10$; all $\Om$, $Q_{\rm eff}$ and far values grid-evaluated, none enclosed on its interval): $\Om_S$ on $\cS_c$, full-interval $\Om$, $Q_{\rm eff}$, realised far share on $\cS_c$, the \emph{grid-evaluated expression} of the truncation bound $\tanh(\Om_S/4)+\max\{1,Q_{\rm eff}\}e^{-c}e^{\beta(E_0^+-\Emin)}$ (Corollary~\ref{cor:app-recipe}, $E_0^+=\Emin+0.02\cdot$range; the bound is a theorem, these numbers are not rigorous numerical bounds), the full-interval expression $\tanh(\Om/4)$ (grid), the realised trace distance on $30$ random Ising instances (mean and max) and the mean acceptance per attempt.  None of these windows satisfies \eqref{eq:far} on the full enclosure (Table~\ref{tab:e1farB}); the truncated optima are best-found windows.  The truncated optimum with $Q_{\rm cap}=10$ spends the cap allowance ($Q_{\rm eff}\approx10$, constraint active): its expression ($1.1\times10^{-3}$, $7.6\times10^{-4}$) is worse than Chebyshev's and its realised error is $9$--$18\times$ larger, because it places the allowed excess weight just above $\cS_c$, where the actual Gibbs weight of these instances is $3.5$--$7\times10^{-6}$, not $e^{-10}$; with $Q_{\rm cap}=1.5$ it has the smallest value of any window.}
\label{tab:e1b}
\resizebox{\textwidth}{!}{%
\begin{tabular}{@{}rr l rrr r rr rr r@{}}
\toprule
$B$ & $\eta$ & window & $\Om_S$ & $\Om$ (full) & $Q_{\rm eff}$ & far ($S_c$) & trunc.\ bound, grid expr. & full-interval expr. & $D_{\rm tr}$ mean & $D_{\rm tr}$ max & $p_{\rm acc}$\\
\midrule
32 & 1.25 & \texttt{W-N32-B32-B-kaiser} & 3.6e-3 & 11.7 & 1 & 1.9e-4 & 1.0e-3 & 0.995 & 2.3e-5 & 2.9e-5 & 5.9e-4\\
32 & 1.25 & \texttt{W-N32-B32-B-cheb} & 2.1e-3 & 8.69 & 1 & 5.5e-4 & 6.1e-4 & 0.975 & 5.9e-6 & 7.6e-6 & 5.7e-4\\
32 & 1.25 & \texttt{W-N32-B32-B-kaiserramp} & 1.02 & 1.24 & 2.77 & 0.301 & 0.25 & 0.3 & 0.0944 & 0.13 & 5.3e-3\\
32 & 1.25 & \texttt{W-N32-B32-B-taskaware} & 0.512 & 0.58 & 1.67 & 0.112 & 0.128 & 0.144 & 0.0394 & 0.0534 & 3.5e-3\\
32 & 1.25 & \texttt{W-N32-B32-B-truncopt} ($Q_{\rm cap}{=}10$) & 7.5e-4 & 18.8 & 10.2 & 1.6e-4 & 1.1e-3 & 1 & 1.0e-4 & 2.1e-4 & 5.9e-4\\
32 & 1.25 & \texttt{W-N32-B32-B-truncopt-qcap1.5} ($Q_{\rm cap}{=}1.5$) & 6.4e-4 & 16.1 & 1.52 & 8.9e-5 & 2.9e-4 & 1 & 2.4e-5 & 3.6e-5 & 5.7e-4\\
24 & 0.94 & \texttt{W-N32-B24-B-kaiser} & 1.7e-3 & 3.31 & 0.996 & 1.1e-4 & 5.1e-4 & 0.679 & 9.2e-6 & 1.2e-5 & 1.4e-3\\
24 & 0.94 & \texttt{W-N32-B24-B-cheb} & 9.9e-4 & 0.887 & 0.995 & 2.8e-4 & 3.2e-4 & 0.219 & 2.4e-6 & 3.1e-6 & 1.4e-3\\
24 & 0.94 & \texttt{W-N32-B24-B-kaiserramp} & 0.119 & 0.178 & 1.12 & 0.0124 & 0.0298 & 0.0446 & 6.5e-3 & 8.4e-3 & 3.4e-3\\
24 & 0.94 & \texttt{W-N32-B24-B-taskaware} & 0.0632 & 0.065 & 1.06 & 2.5e-3 & 0.0159 & 0.0163 & 2.0e-3 & 2.6e-3 & 3.5e-3\\
24 & 0.94 & \texttt{W-N32-B24-B-truncopt} ($Q_{\rm cap}{=}10$) & 1.2e-4 & 10.8 & 10 & 1.7e-5 & 7.6e-4 & 0.991 & 2.2e-5 & 4.8e-5 & 1.4e-3\\
24 & 0.94 & \texttt{W-N32-B24-B-truncopt-qcap1.5} ($Q_{\rm cap}{=}1.5$) & 2.8e-4 & 8.32 & 1.51 & 6.4e-5 & 1.8e-4 & 0.97 & 1.4e-5 & 1.9e-5 & 1.4e-3\\
\bottomrule
\end{tabular}
}
\end{table}
\begin{table}[h]\centering\small
\caption{Exact thermal states through the primitive ($N=32$, $g=0.1$, $B\in\{8,16,32\}$; $30$ random sparse Ising instances with $n=8$; enclosure $=$ exact spectral range widened by $2\%$ on each side).  Realised trace distance (mean and maximum over the $30$ instances) against the spectrum-specific bound $\tanh(\Om_{\rm spec}/4)$ (mean over the instances; the bound was checked instance by instance and never violated, so the mean is a summary, not the check), acceptance relative to the ideal sampler, and attempt-averaged guard rejection (a diagnostic only: an energy shifted by $Nh$ has the same QPE outcome probabilities, hence the same guard-rejection rate, while lying outside $I$; the provable box is the rigorous alternative).  The $n=6$ TFIM instances realise $1.0$--$1.9\times$ the Ising errors under rule A (e.g.\ Kaiser $0.106$ vs.\ $0.056$ at $B=8$) and $0.6$--$1.5\times$ under rule B, with the same certificates; \texttt{-lpfar} is the stored polished LP window and \texttt{-fopt} the stored $f$-domain window (best found at $N=32$).  This table is about certificate validity, not window comparison: $s'_D$ was not evaluated for its stored LP and $f$-domain windows; the tapers at the same $(N,B,g,\text{model})$ are those of Tables~\ref{tab:e1farB} and \ref{tab:e1farA} (Kaiser$+$ramp is infeasible at $B\ge16$).}
\label{tab:exp4full}
\resizebox{\textwidth}{!}{\begin{tabular}{@{}rllrrrrrr@{}}
\toprule
$B$ & model & window & family & $D_{\rm tr}$ (mean) & $D_{\rm tr}$ (max) & spec.\ bound $\tanh(\Omega_{\rm spec}/4)$ (mean) & $p_{\rm acc}/p_{\rm id}$ & guard rej.\\
\midrule
8 & A & \texttt{W-N32-B8-A-kaiserramp} & Ising & 0.0329 & 0.0549 & 0.138 & 0.72 & 0.013\\
8 & A & \texttt{W-N32-B8-A-kaiser} & Ising & 0.0563 & 0.0993 & 0.204 & 0.98 & 6.81e-3\\
8 & A & \texttt{W-N32-B8-A-lpfar} & Ising & 0.0802 & 0.146 & 0.172 & 0.59 & 0.0283\\
8 & A & \texttt{W-N32-B8-A-fopt} & Ising & 0.0697 & 0.13 & 0.172 & 0.63 & 0.0255\\
8 & A & \texttt{W-N32-B8-A-rect} & Ising & 0.0394 & 0.0624 & 0.561 & 1.01 & 7.13e-3\\
8 & B & \texttt{W-N32-B8-B-kaiserramp} & Ising & 2.61e-7 & 3.41e-7 & 4.98e-5 & 0.61 & 4.68e-9\\
8 & B & \texttt{W-N32-B8-B-kaiser} & Ising & 8.62e-9 & 1.15e-8 & 2.23e-6 & 0.52 & 1.62e-10\\
8 & B & \texttt{W-N32-B8-B-lpfar} & Ising & 1.80e-7 & 2.77e-7 & 6.20e-7 & 0.48 & 2.15e-8\\
8 & B & \texttt{W-N32-B8-B-fopt} & Ising & 1.35e-7 & 2.05e-7 & 5.19e-7 & 0.48 & 2.06e-8\\
8 & B & \texttt{W-N32-B8-B-rect} & Ising & 0.0501 & 0.0677 & 0.733 & 0.54 & 6.94e-4\\
16 & A & \texttt{W-N32-B16-A-kaiserramp} & Ising & 0.0705 & 0.105 & 0.174 & 0.57 & 9.66e-3\\
16 & A & \texttt{W-N32-B16-A-kaiser} & Ising & 0.14 & 0.228 & 0.231 & 0.91 & 5.29e-3\\
16 & A & \texttt{W-N32-B16-A-fopt} & Ising & 0.0846 & 0.127 & 0.161 & 0.59 & 9.71e-3\\
16 & A & \texttt{W-N32-B16-A-rect} & Ising & 0.11 & 0.209 & 0.985 & 1.00 & 7.13e-3\\
16 & B & \texttt{W-N32-B16-B-kaiserramp} & Ising & 1.52e-5 & 2.34e-5 & 2.93e-4 & 0.34 & 5.64e-8\\
16 & B & \texttt{W-N32-B16-B-kaiser} & Ising & 2.49e-6 & 3.87e-6 & 2.75e-4 & 0.29 & 1.50e-8\\
16 & B & \texttt{W-N32-B16-B-fopt} & Ising & 1.82e-6 & 2.73e-6 & 6.40e-5 & 0.29 & 5.95e-9\\
16 & B & \texttt{W-N32-B16-B-rect} & Ising & 0.221 & 0.376 & 0.995 & 0.36 & 6.94e-4\\
32 & B & \texttt{W-N32-B32-B-kaiserramp} & Ising & 0.0944 & 0.13 & 0.143 & 0.97 & 4.61e-4\\
32 & B & \texttt{W-N32-B32-B-kaiser} & Ising & 2.33e-5 & 2.92e-5 & 0.983 & 0.11 & 1.68e-8\\
32 & B & \texttt{W-N32-B32-B-fopt} & Ising & 0.0394 & 0.0534 & 0.0572 & 0.65 & 1.23e-4\\
32 & B & \texttt{W-N32-B32-B-rect} & Ising & 0.617 & 0.784 & 1 & 0.26 & 6.94e-4\\
\bottomrule
\end{tabular}
}
\end{table}
\begin{figure}[h]\centering
\includegraphics[width=0.76\textwidth]{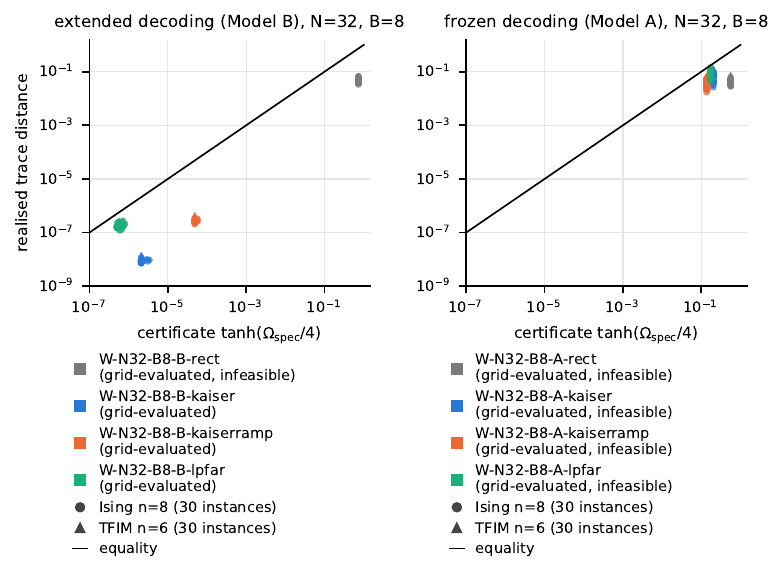}
\caption{\textbf{The spectrum-specific bound is never violated.}  Realised trace distance versus the spectrum-specific bound $\tanh(\Om_{\rm spec}/4)$ ($\Om$ evaluated on each instance's eigenvalues) for every instance and window at $B=8$ (Ising: circles; TFIM: triangles; the line is equality).  Left: extended decoding; right: standard decoding (plot labels ``Model A/B'': rule A/B).  The bound is never violated; it is loose by $1.5$--$4\times$ for the approximately equiripple LP window \texttt{W-N32-B8-B-lpfar} and by $\sim260\times$ for Kaiser at this $B$.}
\label{fig:ham}
\end{figure}
Truncated $\Om_S$ (grid-evaluated) on the stored full-interval windows ($c=10$): at $B=32$ tuned Kaiser has $\Om_S=3.6\times10^{-3}$, Kaiser$+$ramp $1.0$ and the full-interval optimum $0.51$; at $B=16$ ($c=6$, $\cS_c$ covers $72\%$) Kaiser has $\Om_S=6.6\times10^{-4}$ against its full-interval $7.1\times10^{-3}$; at $B=8$ the truncated and full intervals coincide.  Floor sensitivity at $B=32$: full-interval optimum $\Om$: $0.578\to2.26$ ($\epsilon=10^{-12}$) $\to6.67$ ($10^{-10}$); $\Om_S$ of Chebyshev: $2.09\times10^{-3}\to2.33\times10^{-3}$ ($10^{-10}$) $\to2.5\times10^{-2}$ ($10^{-8}$); truncated optimum ($Q_{\rm cap}=10$): $7.3\times10^{-4}\to9.5\times10^{-4}\to2.3\times10^{-2}$ (the unperturbed value differs from the $7.5\times10^{-4}$ of Table~\ref{tab:e1b} because the two runs evaluate $\Om_S$ on slightly different truncated intervals, covering $48.58\%$ and $48.57\%$ of $I$).

\subsection{E5: QBM training, all teachers, shot levels, cost and enclosures}
\begin{figure}[h]\centering
\includegraphics[width=\textwidth]{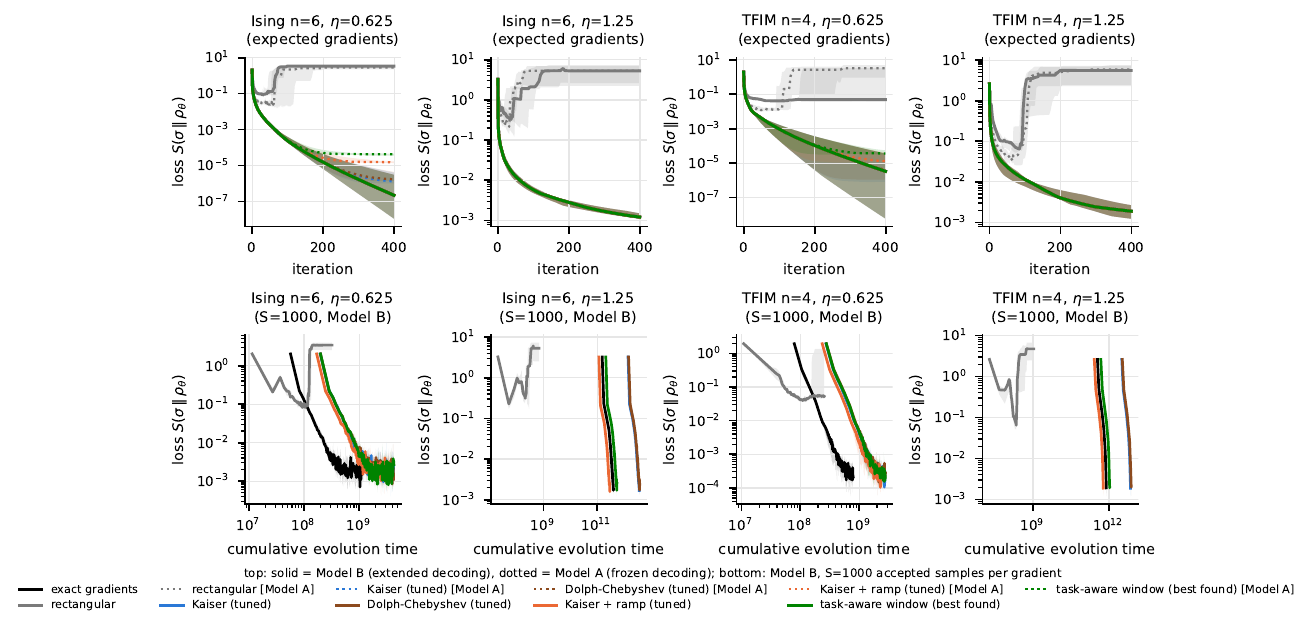}
\caption{\textbf{Every smooth window with extended decoding matches exact-Gibbs training loss to the reported precision.}  QBM training (E5; median and IQR over $10$ teachers; $N=32$, $g=0.1$, tight enclosure).  Top: loss with expected gradients for Ising $n=6$ and TFIM $n=4$ at $\eta=0.625$ and $1.25$; solid $=$ extended decoding (rule B), dotted $=$ standard decoding (rule A).  Bottom: loss versus cumulative Hamiltonian-evolution time ($\tau(N-1)$ per attempt) with $S=1000$ accepted samples per gradient, rule B; the TFIM panels here use the idealised eigenstate oracle (the projective-measurement runs are in Figures~\ref{fig:tfimm} and~\ref{fig:pareto}).  Windows: \texttt{W-N32-B$B$-model-rect/kaiser/cheb/kaiserramp/fopt} (the task-aware window of E5 is the stored $f$-domain optimum \texttt{-fopt}); feasibility of each window: Table~\ref{tab:pareto}.}
\label{fig:qbm}
\end{figure}
\begin{table}[h]\centering\scriptsize\setlength{\tabcolsep}{2.4pt}
\caption{E5, Ising teacher, $\eta=0.625$ ($B=16$): final loss (median over $10$ teachers) with expected gradients and its interquartile range (IQR), the trajectory maximum of the systematic gradient error (median over teachers), mean acceptance per attempt, cost per accepted sample relative to the ideal sampler ($\tau(N-1)$ per attempt; the ideal sampler is an accounting reference charged the same per attempt, not an implemented finite-QPE circuit), and final loss with $S\in\{10^2,10^3,10^4\}$ accepted samples per gradient.  Feasible ($s'_D\le\dfar$) under rule B: Chebyshev and task-aware; Kaiser ($s'_D=6.5\times10^{-3}$), Kaiser$+$ramp ($2.4\times10^{-3}$) and rectangular are not (Table~\ref{tab:pareto}).  Under rule A only tuned Chebyshev is feasible ($s'_D=3.7\times10^{-4}$, Table~\ref{tab:e1farA}); Kaiser ($3.3\times10^{-3}$), Kaiser$+$ramp ($1.4$), the $f$-domain optimum ($2.5\times10^{-3}$) and rectangular are not (grid-evaluated).}
\label{tab:e5i16}
\begin{tabular}{@{}ll rr r rr rrr@{}}
\toprule
model & window & final loss & IQR & bias (traj.\ max) & mean $p_{\rm acc}$ & cost/ideal & loss $S{=}10^2$ & $S{=}10^3$ & $S{=}10^4$\\
\midrule
exact & exact & 2.2e-7 & [1.1e-8, 3.1e-6] & 0 & 8.4e-3 & 1 & 0.0146 & 2.0e-3 & 1.4e-4\\
B & \texttt{W-N32-B16-B-rect} & 3.43 & [2.57, 3.85] & 2.87 & 0.0474 & 0.178 & 3.5 & 3.43 & 3.42\\
B & \texttt{W-N32-B16-B-kaiser} & 2.2e-7 & [1.1e-8, 3.1e-6] & 2.6e-8 & 2.4e-3 & 3.46 & 0.0278 & 2.4e-3 & 2.5e-4\\
B & \texttt{W-N32-B16-B-cheb} & 2.2e-7 & [1.1e-8, 3.1e-6] & 1.2e-7 & 2.4e-3 & 3.5 & 0.0163 & 1.1e-3 & 1.8e-4\\
B & \texttt{W-N32-B16-B-kaiserramp} & 2.2e-7 & [1.1e-8, 3.1e-6] & 3.5e-8 & 2.8e-3 & 2.98 & 0.0226 & 1.9e-3 & 3.0e-4\\
B & \texttt{W-N32-B16-B-fopt} & 2.2e-7 & [1.1e-8, 3.1e-6] & 4.4e-6 & 2.4e-3 & 3.5 & 0.0281 & 2.7e-3 & 1.6e-4\\
A & \texttt{W-N32-B16-A-rect} & 2.83 & [2.23, 3.4] & 2.69 & 0.0325 & 0.259 & 3.26 & 2.85 & 2.84\\
A & \texttt{W-N32-B16-A-kaiser} & 1.3e-6 & [1.0e-6, 4.1e-6] & 1.9e-3 & 9.5e-3 & 0.885 & 0.0187 & 1.8e-3 & 2.1e-4\\
A & \texttt{W-N32-B16-A-cheb} & 1.7e-6 & [1.4e-6, 4.5e-6] & 2.3e-3 & 9.5e-3 & 0.884 & 0.0212 & 1.3e-3 & 1.6e-4\\
A & \texttt{W-N32-B16-A-kaiserramp} & 1.5e-5 & [1.4e-5, 1.7e-5] & 7.5e-3 & 5.5e-3 & 1.54 & 0.0161 & 2.2e-3 & 1.6e-4\\
A & \texttt{W-N32-B16-A-fopt} & 4.2e-5 & [3.6e-5, 4.6e-5] & 0.0121 & 5.8e-3 & 1.46 & 0.0217 & 2.0e-3 & 2.1e-4\\
\bottomrule
\end{tabular}

\end{table}
\begin{table}[h]\centering\scriptsize\setlength{\tabcolsep}{2.4pt}
\caption{E5, Ising teacher, $\eta=1.25$ ($B=32$); columns as in Table~\ref{tab:e5i16}.  No window is feasible at this $\eta$ (Table~\ref{tab:pareto}); no rule-A task-aware window exists at $B=32$.}
\label{tab:e5i32}
\begin{tabular}{@{}ll rr r rr rrr@{}}
\toprule
model & window & final loss & IQR & bias (traj.\ max) & mean $p_{\rm acc}$ & cost/ideal & loss $S{=}10^2$ & $S{=}10^3$ & $S{=}10^4$\\
\midrule
exact & exact & 1.2e-3 & [1.1e-3, 1.5e-3] & 0 & 1.8e-4 & 1 & 8.5e-3 & 1.8e-3 & 1.4e-3\\
B & \texttt{W-N32-B32-B-rect} & 5.29 & [2.61, 7.33] & 7.38 & 0.0176 & 0.0105 & 4.34 & 5.29 & 5.29\\
B & \texttt{W-N32-B32-B-kaiser} & 1.2e-3 & [1.1e-3, 1.5e-3] & 6.5e-5 & 2.0e-5 & 9.17 & 5.7e-3 & 1.7e-3 & 1.5e-3\\
B & \texttt{W-N32-B32-B-cheb} & 1.2e-3 & [1.1e-3, 1.5e-3] & 1.8e-4 & 1.9e-5 & 9.59 & 3.1e-3 & 2.4e-3 & 1.4e-3\\
B & \texttt{W-N32-B32-B-kaiserramp} & 1.2e-3 & [1.1e-3, 1.5e-3] & 8.7e-7 & 2.5e-4 & 0.75 & 7.5e-3 & 2.4e-3 & 1.5e-3\\
B & \texttt{W-N32-B32-B-fopt} & 1.2e-3 & [1.1e-3, 1.5e-3] & 4.4e-6 & 1.4e-4 & 1.36 & 5.9e-3 & 2.5e-3 & 1.3e-3\\
A & \texttt{W-N32-B32-A-rect} & 5.3 & [2.24, 6.95] & 6.62 & 0.0128 & 0.0144 & 5.08 & 3.67 & 5.3\\
A & \texttt{W-N32-B32-A-kaiser} & 1.2e-3 & [1.1e-3, 1.5e-3] & 5.2e-4 & 3.7e-4 & 0.494 & 5.7e-3 & 1.7e-3 & 1.2e-3\\
A & \texttt{W-N32-B32-A-cheb} & 1.2e-3 & [1.1e-3, 1.5e-3] & 1.0e-4 & 3.4e-4 & 0.542 & 8.1e-3 & 1.8e-3 & 1.4e-3\\
A & \texttt{W-N32-B32-A-kaiserramp} & 1.2e-3 & [1.1e-3, 1.5e-3] & 8.3e-8 & 7.4e-5 & 2.49 & 4.1e-3 & 1.8e-3 & 1.2e-3\\
\bottomrule
\end{tabular}

\end{table}
\begin{table}[h]\centering\scriptsize\setlength{\tabcolsep}{2.4pt}
\caption{E5, TFIM teacher ($n=4$), $\eta=0.625$ ($B=16$), \emph{idealised eigenstate oracle} (each accepted eigenstate contributes all generator expectations exactly); columns as in Table~\ref{tab:e5i16}; feasibility of each window: Table~\ref{tab:pareto}.  The projective-measurement runs quoted in the main text are in Table~\ref{tab:e5tfimm}.}
\label{tab:e5t16}
\begin{tabular}{@{}ll rr r rr rrr@{}}
\toprule
model & window & final loss & IQR & bias (traj.\ max) & mean $p_{\rm acc}$ & cost/ideal & loss $S{=}10^2$ & $S{=}10^3$ & $S{=}10^4$\\
\midrule
exact & exact & 3.4e-6 & [6.0e-9, 3.6e-5] & 0 & 0.0158 & 1 & 1.6e-3 & 2.0e-4 & 3.5e-5\\
B & \texttt{W-N32-B16-B-rect} & 0.049 & [0.039, 3.28] & 1.31 & 0.0484 & 0.327 & 3.46 & 0.0525 & 0.0493\\
B & \texttt{W-N32-B16-B-kaiser} & 3.4e-6 & [6.0e-9, 3.6e-5] & 2.7e-8 & 4.6e-3 & 3.46 & 2.0e-3 & 3.0e-4 & 4.0e-5\\
B & \texttt{W-N32-B16-B-cheb} & 3.4e-6 & [6.0e-9, 3.6e-5] & 7.6e-8 & 4.5e-3 & 3.5 & 2.3e-3 & 2.8e-4 & 5.1e-5\\
B & \texttt{W-N32-B16-B-kaiserramp} & 3.4e-6 & [6.0e-9, 3.6e-5] & 3.4e-8 & 5.3e-3 & 2.98 & 5.0e-3 & 2.4e-4 & 5.0e-5\\
B & \texttt{W-N32-B16-B-fopt} & 3.4e-6 & [6.0e-9, 3.6e-5] & 3.5e-6 & 4.5e-3 & 3.5 & 2.5e-3 & 2.1e-4 & 3.0e-5\\
A & \texttt{W-N32-B16-A-rect} & 3.28 & [0.92, 4.93] & 2.72 & 0.0331 & 0.478 & 3.93 & 3.96 & 3.28\\
A & \texttt{W-N32-B16-A-kaiser} & 3.8e-6 & [8.3e-7, 3.6e-5] & 1.1e-3 & 0.0179 & 0.884 & 2.4e-3 & 1.5e-4 & 4.3e-5\\
A & \texttt{W-N32-B16-A-cheb} & 4.0e-6 & [1.1e-6, 3.6e-5] & 1.3e-3 & 0.0179 & 0.883 & 3.4e-3 & 2.2e-4 & 3.6e-5\\
A & \texttt{W-N32-B16-A-kaiserramp} & 1.3e-5 & [1.2e-5, 4.1e-5] & 4.4e-3 & 0.0103 & 1.53 & 9.5e-4 & 2.5e-4 & 4.3e-5\\
A & \texttt{W-N32-B16-A-fopt} & 3.7e-5 & [3.1e-5, 5.6e-5] & 7.5e-3 & 0.0109 & 1.45 & 2.2e-3 & 3.3e-4 & 1.0e-4\\
\bottomrule
\end{tabular}

\end{table}
\begin{table}[h]\centering\scriptsize\setlength{\tabcolsep}{2.4pt}
\caption{E5, TFIM teacher ($n=4$), $\eta=1.25$ ($B=32$), idealised eigenstate oracle; columns as in Table~\ref{tab:e5i16}; no window is feasible at this $\eta$ (Table~\ref{tab:pareto}).}
\label{tab:e5t32}
\begin{tabular}{@{}ll rr r rr rrr@{}}
\toprule
model & window & final loss & IQR & bias (traj.\ max) & mean $p_{\rm acc}$ & cost/ideal & loss $S{=}10^2$ & $S{=}10^3$ & $S{=}10^4$\\
\midrule
exact & exact & 1.9e-3 & [1.2e-3, 2.6e-3] & 0 & 4.5e-4 & 1 & 2.4e-3 & 1.9e-3 & 1.9e-3\\
B & \texttt{W-N32-B32-B-rect} & 5.57 & [2.45, 7.21] & 6.69 & 0.0214 & 0.0213 & 4.72 & 4.71 & 5.57\\
B & \texttt{W-N32-B32-B-kaiser} & 1.9e-3 & [1.2e-3, 2.6e-3] & 2.7e-4 & 5.0e-5 & 9.17 & 2.1e-3 & 1.9e-3 & 1.9e-3\\
B & \texttt{W-N32-B32-B-cheb} & 1.9e-3 & [1.2e-3, 2.6e-3] & 7.7e-4 & 4.7e-5 & 9.59 & 2.3e-3 & 2.1e-3 & 1.9e-3\\
B & \texttt{W-N32-B32-B-kaiserramp} & 1.9e-3 & [1.2e-3, 2.6e-3] & 3.2e-8 & 6.1e-4 & 0.75 & 2.8e-3 & 1.9e-3 & 1.9e-3\\
B & \texttt{W-N32-B32-B-fopt} & 1.9e-3 & [1.2e-3, 2.6e-3] & 1.4e-5 & 3.3e-4 & 1.36 & 2.5e-3 & 2.0e-3 & 1.9e-3\\
A & \texttt{W-N32-B32-A-rect} & 5.93 & [2.28, 7.56] & 5.27 & 9.9e-3 & 0.0457 & 5.91 & 5.93 & 5.93\\
A & \texttt{W-N32-B32-A-kaiser} & 1.9e-3 & [1.2e-3, 2.6e-3] & 6.6e-5 & 9.2e-4 & 0.496 & 2.4e-3 & 1.9e-3 & 1.9e-3\\
A & \texttt{W-N32-B32-A-cheb} & 1.9e-3 & [1.2e-3, 2.6e-3] & 9.0e-6 & 8.4e-4 & 0.542 & 2.2e-3 & 2.1e-3 & 1.9e-3\\
A & \texttt{W-N32-B32-A-kaiserramp} & 1.9e-3 & [1.2e-3, 2.6e-3] & 6.6e-9 & 1.8e-4 & 2.49 & 2.3e-3 & 2.2e-3 & 1.9e-3\\
\bottomrule
\end{tabular}

\end{table}
\begin{table}[h]\centering\scriptsize\setlength{\tabcolsep}{3pt}
\caption{TFIM teacher ($n=4$) with \emph{projective measurements} ($Z$-basis setting for $Z_i,Z_iZ_{i+1}$, $X$-basis setting for $X_i$; $2S$ accepted states per gradient; rule B; $5$ teachers; medians): final loss with expected gradients and with $S\in\{10^2,10^3,10^4\}$ accepted states per setting, IQR at $S=10^3$, acceptance at the last iterate, total evolution time to $400$ steps at $S=10^3$ ($\tau(N-1)$ per attempt) and the number of measured states.  At $\eta=1.25$ the optimisation error after $400$ steps ($\sim2\times10^{-3}$) exceeds every smooth window's bias.  Feasibility of each window: Table~\ref{tab:pareto} (at $\eta=0.625$ Chebyshev and task-aware; at $\eta=1.25$ none).}
\label{tab:e5tfimm}
\resizebox{\textwidth}{!}{%
\begin{tabular}{@{}rrl r rrr r r r r@{}}
\toprule
$B$ & $\eta$ & window & loss (exp.\ grad.) & loss $S{=}10^2$ & $S{=}10^3$ & $S{=}10^4$ & IQR ($S{=}10^3$) & $p_{\rm acc}$ (last) & evolution time ($S{=}10^3$) & measured states\\
\midrule
16 & 0.625 & exact & 2.2e-8 & 0.0142 & 2.3e-3 & 1.3e-4 & [1.6e-3, 2.4e-3] & 0.0155 & 1.5e9 & 8.0e5\\
16 & 0.625 & \texttt{W-N32-B16-B-rect} & 0.055 & 4.36 & 4.36 & 4.36 & [1.35, 5.14] & 0.0316 & 6.8e8 & 8.0e5\\
16 & 0.625 & \texttt{W-N32-B16-B-kaiser} & 2.2e-8 & 0.0117 & 1.5e-3 & 2.0e-4 & [1.4e-3, 1.5e-3] & 4.7e-3 & 5.2e9 & 8.0e5\\
16 & 0.625 & \texttt{W-N32-B16-B-cheb} & 2.2e-8 & 0.0172 & 1.6e-3 & 1.3e-4 & [8.2e-4, 1.9e-3] & 4.7e-3 & 5.3e9 & 8.0e5\\
16 & 0.625 & \texttt{W-N32-B16-B-kaiserramp} & 2.2e-8 & 0.0128 & 1.2e-3 & 1.9e-4 & [1.0e-3, 1.8e-3] & 5.2e-3 & 4.7e9 & 8.0e5\\
16 & 0.625 & \texttt{W-N32-B16-B-fopt} & 2.2e-8 & 0.0159 & 1.0e-3 & 1.1e-4 & [1.0e-3, 3.1e-3] & 4.7e-3 & 5.4e9 & 8.0e5\\
32 & 1.250 & exact & 2.0e-3 & 0.013 & 2.5e-3 & 2.1e-3 & [2.3e-3, 2.9e-3] & 5.4e-4 & 1.2e12 & 8.0e5\\
32 & 1.250 & \texttt{W-N32-B32-B-rect} & 7.09 & 7.09 & 7.09 & 7.09 & [0.775, 7.25] & 0.0217 & 1.3e9 & 8.0e5\\
32 & 1.250 & \texttt{W-N32-B32-B-kaiser} & 2.0e-3 & 0.0107 & 3.2e-3 & 2.1e-3 & [2.7e-3, 3.5e-3] & 4.9e-5 & 1.1e13 & 8.0e5\\
32 & 1.250 & \texttt{W-N32-B32-B-cheb} & 2.0e-3 & 0.0109 & 2.9e-3 & 2.1e-3 & [2.1e-3, 4.0e-3] & 4.8e-5 & 1.2e13 & 8.0e5\\
32 & 1.250 & \texttt{W-N32-B32-B-kaiserramp} & 2.0e-3 & 4.4e-3 & 2.3e-3 & 2.0e-3 & [2.2e-3, 3.5e-3] & 5.9e-4 & 9.3e11 & 8.0e5\\
32 & 1.250 & \texttt{W-N32-B32-B-fopt} & 2.0e-3 & 8.9e-3 & 3.4e-3 & 2.1e-3 & [2.5e-3, 3.4e-3] & 3.4e-4 & 1.7e12 & 8.0e5\\
\bottomrule
\end{tabular}
}
\end{table}
\begin{figure}[h]\centering
\includegraphics[width=\textwidth]{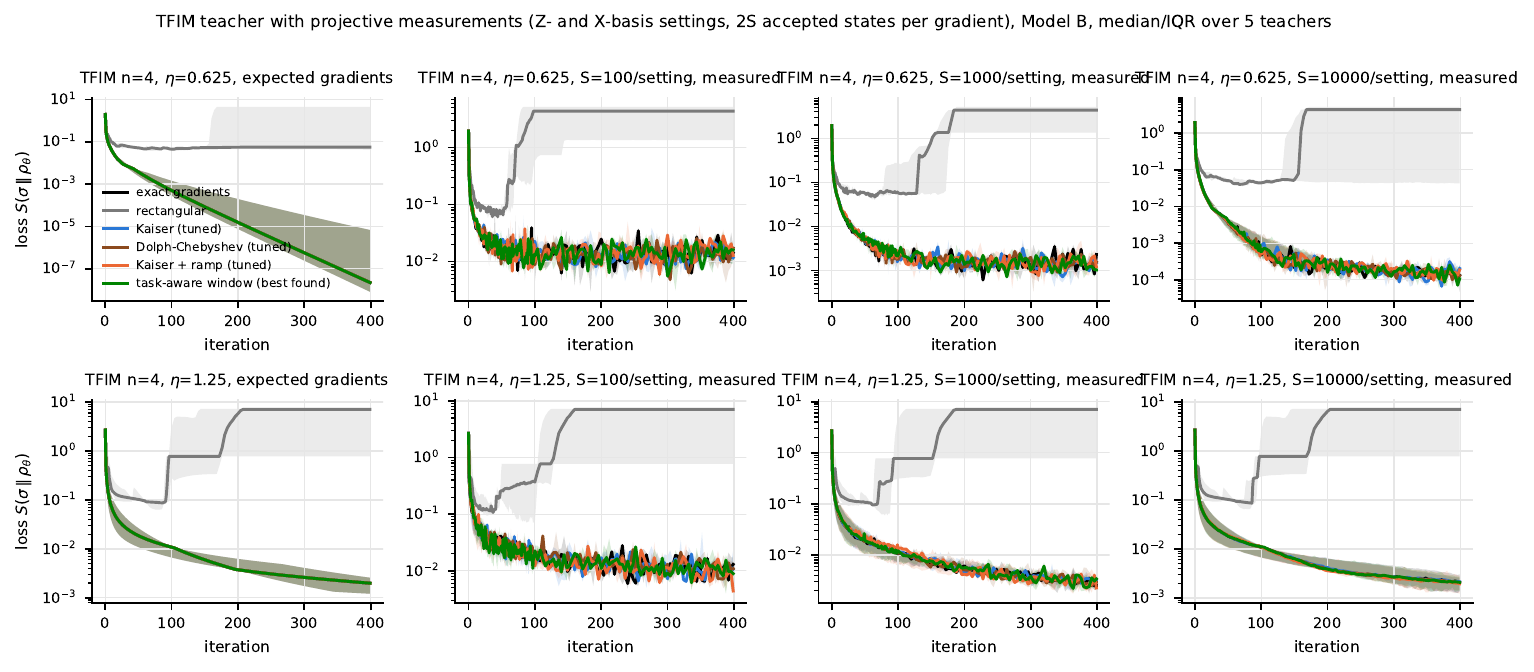}
\caption{\textbf{With projective measurements, smooth windows match the exact oracle within the teacher spread.}  TFIM teacher with projective measurements (rule B, median and IQR over $5$ teachers): loss versus iteration with expected gradients and with $S\in\{100,1000,10^4\}$ accepted states per setting at $\eta=0.625$ (top) and $1.25$ (bottom).  All smooth windows and the exact oracle coincide within the teacher spread; the rectangular window fails.  Windows: \texttt{W-N32-B$B$-B-rect/kaiser/cheb/kaiserramp/fopt}, $B=16,32$ (task-aware $=$ \texttt{-fopt}).}
\label{fig:tfimm}
\end{figure}
\begin{table}[h]\centering\scriptsize\setlength{\tabcolsep}{3pt}
\caption{Loss versus total cost (Figure~\ref{fig:pareto}): $s'_D$ and feasibility of each window, trajectory-mean acceptance, total evolution time relative to the ideal sampler, final loss at $S=1000$ (median, IQR) and the absolute total evolution time ($\tau(N-1)$ per attempt; window preparation, basis changes and Hamiltonian-simulation precision excluded), for the Ising teacher ($10$ teachers) and the TFIM teacher with projective measurements ($5$ teachers), rule B.}
\label{tab:pareto}
\resizebox{\textwidth}{!}{%
\begin{tabular}{@{}lrl rl r r r r r@{}}
\toprule
teacher & $\eta$ & window & $s'_D$ & feasible & $p_{\rm acc}$ (traj.\ mean) & cost / ideal & loss ($S{=}10^3$) & IQR & evolution time\\
\midrule
Ising $n{=}6$ & 0.625 & exact & -- & n/a (exact) & 6.9e-3 & 1 & 2.0e-3 & [1.7e-3, 2.9e-3] & 1.2e9\\
Ising $n{=}6$ & 0.625 & \texttt{W-N32-B16-B-rect} & 2.8e5 & no & 0.0415 & 0.267 & 3.43 & [2.57, 3.95] & 3.2e8\\
Ising $n{=}6$ & 0.625 & \texttt{W-N32-B16-B-kaiser} & 6.5e-3 & no & 2.0e-3 & 3.48 & 2.4e-3 & [8.2e-4, 3.3e-3] & 4.2e9\\
Ising $n{=}6$ & 0.625 & \texttt{W-N32-B16-B-cheb} & 3.5e-4 & yes & 2.0e-3 & 3.51 & 1.1e-3 & [7.1e-4, 2.4e-3] & 4.2e9\\
Ising $n{=}6$ & 0.625 & \texttt{W-N32-B16-B-kaiserramp} & 2.4e-3 & no & 2.3e-3 & 2.99 & 1.9e-3 & [1.3e-3, 5.0e-3] & 3.6e9\\
Ising $n{=}6$ & 0.625 & \texttt{W-N32-B16-B-fopt} & 2.7e-4 & yes & 2.0e-3 & 3.55 & 2.7e-3 & [1.4e-3, 3.6e-3] & 4.3e9\\
Ising $n{=}6$ & 1.250 & exact & -- & n/a (exact) & 7.9e-5 & 1 & 1.8e-3 & [1.4e-3, 2.2e-3] & 4.0e11\\
Ising $n{=}6$ & 1.250 & \texttt{W-N32-B32-B-rect} & 6.4e12 & no & 0.0199 & 1.7e-3 & 5.29 & [2.52, 7.32] & 6.9e8\\
Ising $n{=}6$ & 1.250 & \texttt{W-N32-B32-B-kaiser} & 1.2e5 & no & 8.5e-6 & 9.19 & 1.7e-3 & [1.6e-3, 2.0e-3] & 3.7e12\\
Ising $n{=}6$ & 1.250 & \texttt{W-N32-B32-B-cheb} & 6.0e3 & no & 8.2e-6 & 9.5 & 2.4e-3 & [1.6e-3, 3.3e-3] & 3.8e12\\
Ising $n{=}6$ & 1.250 & \texttt{W-N32-B32-B-kaiserramp} & 1 & no & 1.1e-4 & 0.737 & 2.4e-3 & [1.9e-3, 3.4e-3] & 3.0e11\\
Ising $n{=}6$ & 1.250 & \texttt{W-N32-B32-B-fopt} & 0.21 & no & 5.8e-5 & 1.34 & 2.5e-3 & [1.4e-3, 2.7e-3] & 5.4e11\\
TFIM $n{=}4$ (measured) & 0.625 & exact & -- & n/a (exact) & 0.0118 & 1 & 2.3e-3 & [1.6e-3, 2.4e-3] & 1.5e9\\
TFIM $n{=}4$ (measured) & 0.625 & \texttt{W-N32-B16-B-rect} & 2.8e5 & no & 0.0374 & 0.455 & 4.36 & [1.35, 5.14] & 6.8e8\\
TFIM $n{=}4$ (measured) & 0.625 & \texttt{W-N32-B16-B-kaiser} & 6.5e-3 & no & 3.4e-3 & 3.44 & 1.5e-3 & [1.4e-3, 1.5e-3] & 5.2e9\\
TFIM $n{=}4$ (measured) & 0.625 & \texttt{W-N32-B16-B-cheb} & 3.5e-4 & yes & 3.4e-3 & 3.51 & 1.6e-3 & [8.2e-4, 1.9e-3] & 5.3e9\\
TFIM $n{=}4$ (measured) & 0.625 & \texttt{W-N32-B16-B-kaiserramp} & 2.4e-3 & no & 3.9e-3 & 3.11 & 1.2e-3 & [1.0e-3, 1.8e-3] & 4.7e9\\
TFIM $n{=}4$ (measured) & 0.625 & \texttt{W-N32-B16-B-fopt} & 2.7e-4 & yes & 3.3e-3 & 3.6 & 1.0e-3 & [1.0e-3, 3.1e-3] & 5.4e9\\
TFIM $n{=}4$ (measured) & 1.250 & exact & -- & n/a (exact) & 1.7e-4 & 1 & 2.5e-3 & [2.3e-3, 2.9e-3] & 1.2e12\\
TFIM $n{=}4$ (measured) & 1.250 & \texttt{W-N32-B32-B-rect} & 6.4e12 & no & 0.0268 & 1.1e-3 & 7.09 & [0.775, 7.25] & 1.3e9\\
TFIM $n{=}4$ (measured) & 1.250 & \texttt{W-N32-B32-B-kaiser} & 1.2e5 & no & 1.6e-5 & 8.75 & 3.2e-3 & [2.7e-3, 3.5e-3] & 1.1e13\\
TFIM $n{=}4$ (measured) & 1.250 & \texttt{W-N32-B32-B-cheb} & 6.0e3 & no & 1.5e-5 & 9.51 & 2.9e-3 & [2.1e-3, 4.0e-3] & 1.2e13\\
TFIM $n{=}4$ (measured) & 1.250 & \texttt{W-N32-B32-B-kaiserramp} & 1 & no & 1.9e-4 & 0.762 & 2.3e-3 & [2.2e-3, 3.5e-3] & 9.3e11\\
TFIM $n{=}4$ (measured) & 1.250 & \texttt{W-N32-B32-B-fopt} & 0.21 & no & 1.1e-4 & 1.36 & 3.4e-3 & [2.5e-3, 3.4e-3] & 1.7e12\\
\bottomrule
\end{tabular}
}
\end{table}
\begin{table}[h]\centering\scriptsize\setlength{\tabcolsep}{3pt}
\caption{Provable box enclosure $|E|\le12$ versus the teacher-derived tight enclosure at the same $\beta=2/3$ (Ising $n=6$, $N=32$, $g=0.1$, rule B, $5$ teachers, medians): thermal range $B$, temperature per bin $\eta$, bin width $h$, extended-decoding gauge factor, acceptance at the last iterate, the ratio of the ideal acceptance under the box enclosure to it ($p_{\rm acc}^{\rm ideal,box}/p_{\rm acc}$), final loss and total evolution time over all $400$ steps (n/a for expected-gradient rows, $S=0$: exact expectations are a simulation oracle with no sampling cost).  The task-aware window is the stored $B=16$ best-found window (no tight-enclosure counterpart exists at $B=6$).  Feasibility of the box rows ($B=16$) is as in Table~\ref{tab:pareto} (Chebyshev and task-aware feasible, rectangular not); $s'_D$ was not evaluated for the tight rows ($B=6.0$).}
\label{tab:e5box}
\resizebox{\textwidth}{!}{%
\begin{tabular}{@{}ll r rr rr rr r r r@{}}
\toprule
enclosure & window & $S$ & $B$ & $\eta$ & $h$ & gauge & $p_{\rm acc}$ (last) & $p_{\rm acc}^{\rm ideal,box}/p_{\rm acc}$ & final loss & IQR & evolution time\\
\midrule
box & \texttt{W-N32-B16-B-cheb} & 0 & 16 & 0.625 & 0.938 & 0.253 & 1.5e-4 & 3.5 & 1.6e-15 & [1.3e-15, 1.7e-15] & n/a\\
box & \texttt{W-N32-B16-B-cheb} & 1000 & 16 & 0.625 & 0.938 & 0.253 & 1.5e-4 & 3.52 & 9.7e-4 & [5.6e-4, 9.8e-4] & 1.7e10\\
box & exact & 0 & 16 & 0.625 & 0.938 & 0.253 & 5.4e-4 & 1 & 0 & [0, 0] & n/a\\
box & exact & 1000 & 16 & 0.625 & 0.938 & 0.253 & 5.4e-4 & 0.997 & 5.8e-4 & [5.7e-4, 7.7e-4] & 4.8e9\\
box & \texttt{W-N32-B16-B-rect} & 0 & 16 & 0.625 & 0.938 & 0.253 & 1.8e-3 & 0.309 & 0.346 & [0.236, 0.367] & n/a\\
box & \texttt{W-N32-B16-B-rect} & 1000 & 16 & 0.625 & 0.938 & 0.253 & 1.6e-3 & 0.341 & 0.223 & [0.189, 0.342] & 1.7e9\\
box & \texttt{W-N32-B16-B-taskaware} & 0 & 16 & 0.625 & 0.938 & 0.253 & 1.5e-4 & 3.53 & 2.1e-12 & [1.3e-12, 2.2e-12] & n/a\\
box & \texttt{W-N32-B16-B-taskaware} & 1000 & 16 & 0.625 & 0.938 & 0.253 & 1.5e-4 & 3.53 & 6.3e-4 & [4.3e-4, 7.8e-4] & 1.7e10\\
tight & \texttt{W-N32-B6.013-B-cheb-tightenc} & 0 & 6.01 & 0.235 & 0.352 & 0.598 & 0.0632 & 8.6e-3 & 4.9e-15 & [4.7e-15, 8.7e-15] & n/a\\
tight & \texttt{W-N32-B6.013-B-cheb-tightenc} & 1000 & 6.01 & 0.235 & 0.352 & 0.598 & 0.0628 & 8.6e-3 & 9.7e-4 & [5.6e-4, 9.8e-4] & 1.2e8\\
tight & exact & 0 & 6.01 & 0.235 & 0.352 & 0.598 & 0.102 & 5.3e-3 & 0 & [0, 0] & n/a\\
tight & exact & 1000 & 6.01 & 0.235 & 0.352 & 0.598 & 0.102 & 5.3e-3 & 5.8e-4 & [5.7e-4, 7.7e-4] & 7.2e7\\
tight & \texttt{W-N32-B6.013-B-rect} & 0 & 6.01 & 0.235 & 0.352 & 0.598 & 0.0687 & 7.9e-3 & 9.9e-4 & [9.1e-4, 4.4e-3] & n/a\\
tight & \texttt{W-N32-B6.013-B-rect} & 1000 & 6.01 & 0.235 & 0.352 & 0.598 & 0.0697 & 7.8e-3 & 2.7e-3 & [1.6e-3, 5.0e-3] & 1.1e8\\
\bottomrule
\end{tabular}
}
\end{table}
\begin{figure}[h]\centering
\includegraphics[width=0.8\textwidth]{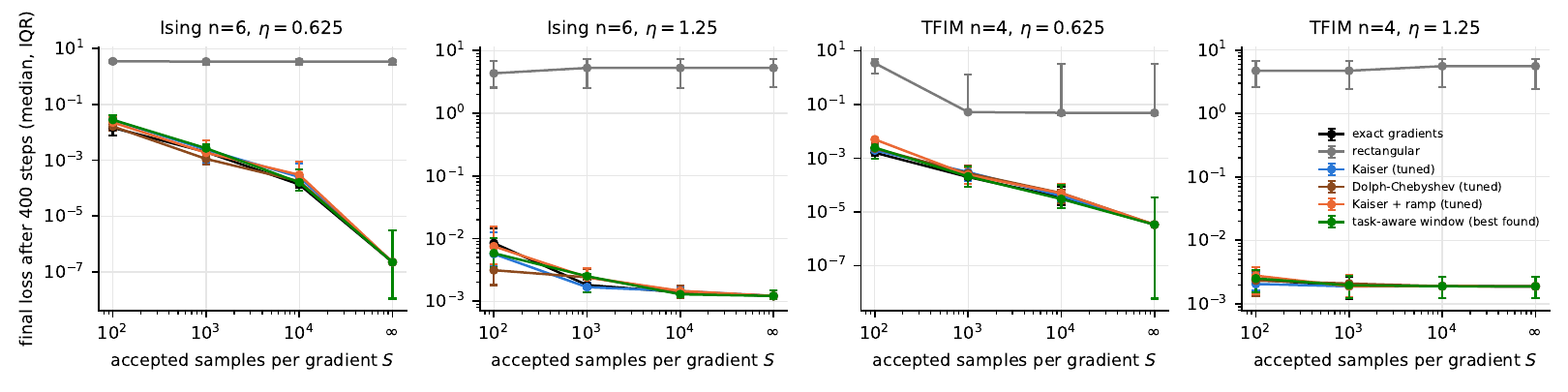}
\caption{\textbf{Final loss falls with the number of samples per gradient.}  E5: final loss versus the number of accepted samples per gradient $S$ (the exact oracle at $S=\infty$ is the deterministic run); median over $10$ teachers (Ising; TFIM with the idealised eigenstate oracle).  Windows as in Tables~\ref{tab:e5i16}--\ref{tab:e5t32}.}
\label{fig:shots}
\end{figure}
\begin{table}[h]\centering\footnotesize
\caption{Full chain, loss level (Section~\ref{sec:exp}, Q3; protocol in Appendix~\ref{app:exp}): certified witness \texttt{W-N16-B4-B-witness} ($\Om_{\rm hi}=3.1925\times10^{-3}$, $q_{\min}^{\rm lo}=0.83777$; arb path, A1/A2), provable box $|E|\le12$, $\beta=1/6$, theorem step $1/(\beta^2m)=3$, projective TFIM measurements ($n=4$; $S$ accepted states per setting, $2S$ per gradient), $T=400$, $5$ teachers; data expectations assumed known.  Averaged-iterate loss (median, maximum over teachers) against the bounds evaluated with the enclosure constants.  Columns 5--9: the coordinate-wise (worst-case) Theorem~\ref{thm:app-learning}; columns 10--12: the variance-aware Theorem~\ref{thm:app-learning-var} ($\delta_{\rm p}=0.05$, averaged iterate over $\theta_1,\dots,\theta_T$).  The variance-aware bound is $210\times$ (E) and $430\times$ (HP) the maximum observed loss at $S=10^3$, the coordinate-wise one $1.1\times10^4\times$.  Each teacher has one shot realisation, so the spread is mostly teacher variability; the runs are demonstrations consistent with the theorem, not an empirical test of the probability level $0.95$ of (HP).}
\label{tab:fullchain}
\setlength{\tabcolsep}{3.5pt}
\begin{tabular}{@{}l r rr rrrr r rr r@{}}
\toprule
 & & & & \multicolumn{5}{c}{coordinate-wise (worst case)} & \multicolumn{3}{c}{variance-aware bound}\\ \cmidrule(lr){5-9}\cmidrule(l){10-12}
 & $S$ & median $\Loss(\bar\theta_T)$ & max & opt. & bias & shot & bound & max/bd. & (E) & (HP) & max/(E)\\
\midrule
exact & expected & 2.9e-5 & 3.9e-5 & 0.02 & -- & 0 & 0.02 & 1.9e-3 & 5.0e-3 & 5.0e-3 & 7.8e-3\\
exact & 1000 & 3.8e-5 & 5.5e-5 & 0.02 & -- & 0.624 & 0.644 & 8.6e-5 & 6.0e-3 & 0.0191 & 9.2e-3\\
exact & 10000 & 3.5e-5 & 3.9e-5 & 0.02 & -- & 0.198 & 0.218 & 1.8e-4 & 5.1e-3 & 9.2e-3 & 7.7e-3\\
witness & expected & 2.8e-5 & 3.8e-5 & 0.02 & 6.4e-3 & 0 & 0.0264 & 1.4e-3 & 0.0114 & 0.0114 & 3.3e-3\\
witness & 1000 & 5.1e-5 & 5.9e-5 & 0.02 & 6.4e-3 & 0.624 & 0.651 & 9.1e-5 & 0.0124 & 0.0254 & 4.8e-3\\
witness & 10000 & 3.0e-5 & 3.8e-5 & 0.02 & 6.4e-3 & 0.198 & 0.224 & 1.7e-4 & 0.0115 & 0.0156 & 3.3e-3\\
\bottomrule
\end{tabular}

\end{table}
\begin{table}[h]\centering\footnotesize
\caption{Full chain, gradient level: observed deterministic bias $\max_t\|g^{\rm det}_t-\nabla\Loss(\theta_t)\|_\infty$ against the certified per-coordinate budget $\epsilon_b=2\beta\tanh(\Om_{\rm hi}/4)$, and measured gradient error $\max_t\|g_t-\nabla\Loss(\theta_t)\|_\infty$ against $\epsilon_b+\epsilon_s$ with the Hoeffding term $\epsilon_s=\beta\sqrt{2\log(2mT/\delta_{\rm p})/S}$ ($\delta_{\rm p}=0.05$; $\epsilon_s=$ shot term$/(2Rm)$).  These guarantees are informative (budget about $15\times$ the observed bias; measured error $0.89\times$ its budget).}
\label{tab:fullchaingrad}
\begin{tabular}{@{}l r rrr rrr@{}}
\toprule
window & $S$ & det.\ bias & budget $\epsilon_b$ & bias$/\epsilon_b$ & grad.\ error & budget $\epsilon_b{+}\epsilon_s$ & error/budget\\
\midrule
exact oracle & expected & -- & -- & -- & 0 & -- & --\\
exact oracle & 1000 & -- & -- & -- & 0.0222 & 0.026 & 0.856\\
exact oracle & 10000 & -- & -- & -- & 6.2e-3 & 8.3e-3 & 0.751\\
\texttt{W-N16-B4-B-witness} & expected & 1.7e-5 & 2.7e-4 & 0.07 & 1.7e-5 & 2.7e-4 & 0.0651\\
\texttt{W-N16-B4-B-witness} & 1000 & 2.2e-5 & 2.7e-4 & 0.08 & 0.0234 & 0.0263 & 0.889\\
\texttt{W-N16-B4-B-witness} & 10000 & 1.8e-5 & 2.7e-4 & 0.07 & 6.8e-3 & 8.5e-3 & 0.796\\
\bottomrule
\end{tabular}

\end{table}
\begin{table}[h]\centering\footnotesize
\caption{Full chain, resources: mean acceptance per attempt against the certified floors $q_{\min}^{\rm lo}p_\id^{\rm floor}$ (``old'': the floor $p_\id^{\rm floor}\ge\max\{e^{-B},2^{-n}e^{\beta\Emin}\}\ge0.0183$ of the coordinate-wise Theorem~\ref{thm:app-learning}; Jensen floor $e^{-\beta Rm}=e^{-2}\ge0.1353$, Lemma~\ref{lem:app-jensen}), and total ideal Hamiltonian-evolution time over all $T=400$ steps ($\tau(N-1)$ per attempt; window preparation, basis changes, simulation precision, compilation and fault tolerance excluded) against the resource bound of Theorem~\ref{thm:main-learning} (rounded up).  Expected-gradient rows use exact expectations, a simulation oracle with no sampling cost, so their evolution time is not applicable (n/a); only finite-shot rows are costed.  With the Jensen floor the trajectory-evaluated expected time is $0.956$--$0.972\times$ the bound (old floor: $0.13\times$).}
\label{tab:fullchainres}
\resizebox{\textwidth}{!}{%
\begin{tabular}{@{}l r r rr r rr rr@{}}
\toprule
 & & & \multicolumn{2}{c}{floor $q_{\min}^{\rm lo}p_\id^{\rm floor}$} & & \multicolumn{2}{c}{resource bound} & \multicolumn{2}{c}{time/bound}\\ \cmidrule(lr){4-5}\cmidrule(lr){7-8}\cmidrule(l){9-10}
window & $S$ & mean $p_{\rm acc}$ & old & Jensen & evolution time & old & Jensen & old & Jensen\\
\midrule
exact oracle & expected & 0.14 & -- & -- & n/a & n/a & n/a & n/a & n/a\\
exact oracle & 1000 & 0.14 & -- & -- & 1.8e7 & -- & -- & -- & --\\
exact oracle & 10000 & 0.14 & -- & -- & 1.8e8 & -- & -- & -- & --\\
\texttt{W-N16-B4-B-witness} & expected & 0.117 & 0.0153 & 0.113 & n/a & n/a & n/a & n/a & n/a\\
\texttt{W-N16-B4-B-witness} & 1000 & 0.117 & 0.0153 & 0.113 & 2.1e7 & 1.7e8 & 2.3e7 & 0.13 & 0.956--0.972\\
\texttt{W-N16-B4-B-witness} & 10000 & 0.117 & 0.0153 & 0.113 & 2.1e8 & 1.7e9 & 2.3e8 & 0.13 & 0.956--0.972\\
\bottomrule
\end{tabular}
}
\end{table}
Systematic gradient bias (median over teachers of the trajectory maximum, deterministic runs): rule B, $\eta=0.625$: Kaiser $2.6\times10^{-8}$, Chebyshev $1.2\times10^{-7}$, Kaiser$+$ramp $3.5\times10^{-8}$, task-aware $4.4\times10^{-6}$ (Ising); $2.7\times10^{-8}$, $7.6\times10^{-8}$, $3.4\times10^{-8}$, $3.5\times10^{-6}$ (TFIM).  Rule B, $\eta=1.25$: $6.5\times10^{-5}$, $1.8\times10^{-4}$, $8.7\times10^{-7}$, $4.4\times10^{-6}$ (Ising).  Rule A, $\eta=0.625$: $2.0\times10^{-3}$, $2.3\times10^{-3}$, $7.5\times10^{-3}$, $1.2\times10^{-2}$ (Ising).  Every value is bounded by $2\beta\tanh(\Om_{\rm spec}/4)$ at every iterate.  Acceptance and total cost at both $\eta$ are in Table~\ref{tab:pareto}.

\subsection{Certified tapers, design selection and shifted enclosures}\label{app:design}
\paragraph{Tuned tapers through the canonical verifier (Q1).}
Table~\ref{tab:app-tapers} applies the canonical arb path (Lemma~\ref{lem:app-arb}; A1/A2; the code of Table~\ref{tab:witness}, unchanged) to the stored tuned tapers, rule B, $g=0.1$, $m_{\rm ext}=3$, in normalised units, so every bound holds for every enclosure of the same thermal range (Lemma~\ref{lem:app-transfer}).  At $N=16$ ($2^{20}$ cells, $23$--$24$\,s per window) all ten tapers have verified bounds ($\Om_{\rm hi}$ and $q_{\min}^{\rm lo}$ valid on all of $I$) but are not certified feasible ($s'_D(I)\le2.9\times10^{-3}$ to $5.9\times10^{-2}$, all above $\dfar$; their grid-evaluated $s'_D\ge2.8\times10^{-3}$, a floating-point lower bound on $s'_D(I)$, indicates that they are in fact infeasible): at $B=4$, $\Om_{\rm hi}=5.9\times10^{-3}$--$1.2\times10^{-2}$ and $q_{\min}(I)\ge0.817$--$0.836$, against the witness's $3.193\times10^{-3}$ and $0.8377$; at $B=8$, $\Om_{\rm hi}=4.2\times10^{-2}$--$9.2\times10^{-2}$.  At $N=32$, $B\in\{4,8\}$ ($2^{22}$ cells, $4.7$--$5.6$\,min per window) all twelve are certified feasible, with $\Om_{\rm hi}=5.4\times10^{-5}$--$3.8\times10^{-4}$ and $q_{\min}(I)\ge0.704$--$0.713$ ($B=4$) and $0.493$--$0.612$ ($B=8$), at or above the LP witnesses' $0.670$ and $0.485$; their ratios $\Om_{\rm hi}/\Omver=5\times10^2$--$4\times10^3$ leave them not certified near-optimal (a loose certificate, as for the four loose LP witnesses, not a proof of suboptimality), so they are valid learning inputs without a near-optimality certificate.  The $N=32$, $B=16$ Chebyshev taper ($2^{25}$ cells, $38$\,min) has $\Om_{\rm hi}\le9.36\times10^{-4}$, $q_{\min}(I)\ge0.2858$ and $s'_D(I)\le6.33\times10^{-4}$, so it is certified feasible; it is the window of the shifted-enclosure run below.  Every row is a valid input to Theorem~\ref{thm:app-learning-var} whatever its far-leakage status, and each verification is a one-off classical cost, reusable for every problem with the same $(N,g,B,\text{rule})$.
\begin{table}[h]\centering\scriptsize\setlength{\tabcolsep}{3pt}
\caption{Tuned tapers through the canonical arb path (Lemma~\ref{lem:app-arb}; FLINT/arb ball arithmetic by direct summation, assumptions A1, A2; the code of Table~\ref{tab:witness}), rule B, $g=0.1$, $m_{\rm ext}=3$, normalised units (valid for every enclosure of thermal range $B$, Lemma~\ref{lem:app-transfer}).  Cells: number of enclosure cells.  $\Om_{\rm hi}$ and $s'^{\rm hi}_D$ are rounded up and $q_{\min}^{\rm lo}$ down (12 digits in the artifact); cert.\ feasible: $s'_D(I)\le\dfar$ proved; $\Om_{\rm hi}/\Omver$: display ratio (rounded to nearest) to the interval-verified lower bound of the same $(N,B)$, none at $N=32$, $B=16$; arb s: wall time of the enclosure.  Every row has verified bounds ($\Om_{\rm hi}$ and $q_{\min}^{\rm lo}$ valid on all of $I$; a valid learning input however loose); the $13$ rows at $N=32$ are certified feasible, the $10$ rows at $N=16$ are not certified feasible.}
\label{tab:app-tapers}
\begin{tabular}{@{}l rr r rrr c r r@{}}
\toprule
window & $N$ & $B$ & cells & $\Om_{\rm hi}$ & $q_{\min}^{\rm lo}$ & $s'^{\rm hi}_D$ & cert.\ feasible & $\Om_{\rm hi}/\Om_{\rm ver}$ & arb s\\
\midrule
\texttt{W-N16-B4-B-kaiserramp} & 16 & 4 & $2^{20}$ & 5.9e-3 & 0.817 & 2.9e-3 & no & 2.3 & 23\\
\texttt{W-N16-B4-B-dpssramp} & 16 & 4 & $2^{20}$ & 6.6e-3 & 0.817 & 2.9e-3 & no & 2.5 & 23\\
\texttt{W-N16-B4-B-kaiser} & 16 & 4 & $2^{20}$ & 8.8e-3 & 0.836 & 4.8e-3 & no & 3.4 & 23\\
\texttt{W-N16-B4-B-dpss} & 16 & 4 & $2^{20}$ & 9.9e-3 & 0.835 & 4.0e-3 & no & 3.8 & 23\\
\texttt{W-N16-B4-B-cheb} & 16 & 4 & $2^{20}$ & 0.0117 & 0.834 & 4.7e-3 & no & 4.5 & 23\\
\texttt{W-N16-B8-B-cheb} & 16 & 8 & $2^{20}$ & 0.042 & 0.71 & 0.0135 & no & 5.5 & 23\\
\texttt{W-N16-B8-B-dpssramp} & 16 & 8 & $2^{20}$ & 0.0492 & 0.706 & 0.0305 & no & 6.5 & 24\\
\texttt{W-N16-B8-B-dpss} & 16 & 8 & $2^{20}$ & 0.0496 & 0.712 & 0.0262 & no & 6.5 & 23\\
\texttt{W-N16-B8-B-kaiserramp} & 16 & 8 & $2^{20}$ & 0.0858 & 0.732 & 0.0586 & no & 11 & 23\\
\texttt{W-N16-B8-B-kaiser} & 16 & 8 & $2^{20}$ & 0.0919 & 0.691 & 0.02 & no & 12 & 23\\
\texttt{W-N32-B4-B-dpssramp} & 32 & 4 & $2^{22}$ & 5.4e-5 & 0.707 & 6.1e-7 & yes & 4e3 & 280\\
\texttt{W-N32-B4-B-dpss} & 32 & 4 & $2^{22}$ & 5.4e-5 & 0.713 & 7.0e-7 & yes & 4e3 & 282\\
\texttt{W-N32-B4-B-chebramp} & 32 & 4 & $2^{22}$ & 5.5e-5 & 0.708 & 8.1e-7 & yes & 4e3 & 282\\
\texttt{W-N32-B4-B-kaiserramp} & 32 & 4 & $2^{22}$ & 5.5e-5 & 0.704 & 1.7e-6 & yes & 4e3 & 285\\
\texttt{W-N32-B4-B-cheb} & 32 & 4 & $2^{22}$ & 5.5e-5 & 0.713 & 9.4e-7 & yes & 4e3 & 289\\
\texttt{W-N32-B4-B-kaiser} & 32 & 4 & $2^{22}$ & 5.5e-5 & 0.713 & 1.6e-6 & yes & 4e3 & 286\\
\texttt{W-N32-B8-B-chebramp} & 32 & 8 & $2^{22}$ & 6.8e-5 & 0.493 & 9.8e-6 & yes & 5e2 & 335\\
\texttt{W-N32-B8-B-dpssramp} & 32 & 8 & $2^{22}$ & 7.0e-5 & 0.495 & 1.2e-5 & yes & 6e2 & 304\\
\texttt{W-N32-B8-B-cheb} & 32 & 8 & $2^{22}$ & 7.2e-5 & 0.516 & 1.3e-5 & yes & 6e2 & 304\\
\texttt{W-N32-B8-B-dpss} & 32 & 8 & $2^{22}$ & 7.6e-5 & 0.516 & 1.6e-5 & yes & 6e2 & 286\\
\texttt{W-N32-B8-B-kaiser} & 32 & 8 & $2^{22}$ & 1.1e-4 & 0.517 & 3.2e-5 & yes & 8e2 & 292\\
\texttt{W-N32-B8-B-kaiserramp} & 32 & 8 & $2^{22}$ & 3.8e-4 & 0.612 & 2.6e-4 & yes & 3e3 & 298\\
\texttt{W-N32-B16-B-cheb} & 32 & 16 & $2^{25}$ & 9.4e-4 & 0.285 & 6.4e-4 & yes & -- & 2303\\
\bottomrule
\end{tabular}

\end{table}

\paragraph{Design selection (Q3).}
Definition~\ref{def:app-procedure} states the procedure and Proposition~\ref{prop:app-design} proves that its output meets the target at the certified cost, and states its scope.  In words: each verified candidate is a register size $N$, guard $g$, decoding rule, window and thermal range $B_c$ at least that of the family; padding the enclosure upward to $[\Emin,\Emin+B_c/\beta]$ is allowed and leaves the ideal (Jensen) acceptance floor unchanged, because that floor depends only on $\Emin$ (the actual acceptance can change through $q$ and $q_{\min}^{\rm lo}$), while it shortens every attempt, at the price of a coarser resolution that enters only through the certified $\Om_{\rm hi}$ and $q_{\min}^{\rm lo}$.  For each candidate the procedure (1) subtracts the certified bias term $2B_\Theta\tanh(\Om_{\rm hi}/4)$ from $\varepsilon$ and discards the candidate if nothing remains; (2) finds the integer budget $(T,S)$ of least $TS$ for which the (E) or (HP) bound of Theorem~\ref{thm:app-learning-var} is at most $\varepsilon$; and (3) computes the certified cost $n_{\rm set}TS\,\tau(N-1)/(q_{\min}^{\rm lo}p_\id^{\rm floor})$ with $\tau=2\pi(1-2g)\beta/B_c$.  It returns the candidate of least certified cost.  Here the problem is the full chain of Q3 (TFIM $n=4$, $m=12$, $\beta=1/6$, $R=1$, box, $n_{\rm set}=2$, $\delta_{\rm p}=0.05$, $\theta_0=0$, step $1/(\beta^2m)$, $\Emin=-12$, $B_\Theta=4$, Jensen floor $e^{-2}$), and the candidates are the $10$ verified LP witnesses and the $23$ tapers of Table~\ref{tab:app-tapers} with $B_c\in\{4,8,16\}$ ($33$ candidates).  The choices (Table~\ref{tab:app-design}, both versions) are: for $\varepsilon\ge0.1$, $N=16$ padded to $B_c=8$; for $\varepsilon=0.05$, the fixed full-chain design ($N=16$, $B=4$); for $\varepsilon=0.03$--$0.01$, the $N=32$ Kaiser$+$ramp taper (the largest $q_{\min}^{\rm lo}$ at $N=32$, $B=8$: $0.612$); for $\varepsilon=0.005$, the $N=32$ Chebyshev taper; for $\varepsilon\le0.002$, the $N=32$, $B=8$ LP witness (the smallest $\Om_{\rm hi}$).  The fixed design is infeasible below $\varepsilon=0.00639$ (its bias floor), every rule-A candidate on the whole grid (bias floor $\ge0.977$), and the $B=16$ Chebyshev taper is never chosen (bias floor $1.87\times10^{-3}$).  The (E) costs are $15$--$17\times$ lower than the (HP) costs.  Attribution against the coordinate-wise Corollary~\ref{cor:app-resources} for the fixed design: the theorem accounts for $2.0\times10^3$--$3.8\times10^4$ (HP) or $3.3\times10^4$--$5.8\times10^5$ (E) at $\varepsilon=0.1$--$0.02$, the Jensen floor for $e^2=7.389$, and the design choice for $1.00$--$4.6$ where the fixed design is feasible; the design-choice factors are modest, and their main role is feasibility near the bias floors.  At $N=32$ the verified LP witness and the verified tapers are within about $20\%$ of each other in cost: certification, not window shape, is what makes them usable, and which one is chosen depends on throughput (Kaiser$+$ramp) versus bias (LP witness).  Proposition~\ref{prop:app-schedule} (state-independent schedules do not lower the certified cost) was also checked numerically on $24$ (design pair, $\varepsilon$) cases of this candidate set (\texttt{qbm\_theory\_checks.py}, check 4).
Table~\ref{tab:app-design-verify} runs the HP choices: every maximum loss over $5$ teachers is below $\varepsilon$ by $2$--$4$ orders of magnitude (the bound is worst-case), no iterate leaves its enclosure, and the trajectory-evaluated expected time is $0.953$--$0.973\times$ the cost bound, because the Jensen floor is attained at $\theta_0=0$ and $p_\acc$ stays near $q_{\min}^{\rm lo}e^{-2}$ along these short trajectories.
\begin{table}[h]\centering\scriptsize\setlength{\tabcolsep}{3pt}
\caption{\textbf{Certified design selection.}  Design selection (Definition~\ref{def:app-procedure}) on the full grid of targets $\varepsilon$, in expectation (E) and with probability $\ge0.95$ (HP).  Problem: the full chain (TFIM $n=4$, $m=12$, $\beta=1/6$, $R=1$, box, $n_{\rm set}=2$, $\delta_{\rm p}=0.05$, $\theta_0=0$, step $1/(\beta^2m)$, $\Emin=-12$, $B_\Theta=4$, Jensen floor $e^{-2}$); candidates: $10$ verified LP witnesses and $23$ tapers with arb continuum bounds (Table~\ref{tab:app-tapers}; certified feasible only at $N=32$), $B_c\in\{4,8,16\}$, enclosure $[\Emin,\Emin+B_c/\beta]$.  Cost bound: certified bound on the expected total evolution time ($\tau(N-1)$ per attempt; rounded up).  fixed, small-$\Om$, taper, LP wit.: cost of the fixed design \texttt{W-N16-B4-B-witness}, of the smallest-$\Om_{\rm hi}$ design, of the best taper and of the best LP witness divided by the chosen design's cost (ratios to nearest; $1$ $=$ chosen; infeas.: bias term $\ge\varepsilon$).  old Cor.: Corollary~\ref{cor:app-resources} (coordinate-wise theorem, old floor) for the fixed design; theory: old corollary over the new theorem at the old floor; design: fixed design over chosen; the floor factor is $e^2=7.389$ throughout.  The chosen design has the minimum certified cost among the tested designs and searched integer budgets, for this bound only.  The ``old Cor.'' and ``theory'' factors measure how much a sufficient bound improves; they are not observed speedups and do not show that the chosen budget is close to the least needed.}
\label{tab:app-design}
\resizebox{\textwidth}{!}{%
\begin{tabular}{@{}ll l r rr r rrrr r rr@{}}
\toprule
$\varepsilon$ &  & chosen & $B_c$ & $T$ & $S$ & cost bound & fixed & small-$\Om$ & taper & LP wit. & old Cor. & theory & design\\
\midrule
0.2 & E & \texttt{W-N16-B8-B-witness} & 8 & 22 & 11 & 8.0e3 & 1.5 & 3.7 & 1.6 & 1 & 1.3e9 & 1.4e4 & 1.5\\
0.2 & HP & \texttt{W-N16-B8-B-witness} & 8 & 83 & 49 & 1.4e5 & 1.5 & 3.6 & 1.6 & 1 & 1.3e9 & 8.5e2 & 1.5\\
0.1 & E & \texttt{W-N16-B8-B-witness} & 8 & 46 & 26 & 4.0e4 & 1.3 & 3 & 1.5 & 1 & 1.3e10 & 3.3e4 & 1.3\\
0.1 & HP & \texttt{W-N16-B8-B-witness} & 8 & 185 & 104 & 6.4e5 & 1.3 & 2.9 & 1.5 & 1 & 1.3e10 & 2.0e3 & 1.3\\
0.05 & E & \texttt{W-N16-B4-B-witness} & 4 & 88 & 48 & 2.4e5 & 1 & 2 & 1.1 & 1 & 1.5e11 & 8.4e4 & 1\\
0.05 & HP & \texttt{W-N16-B4-B-witness} & 4 & 355 & 187 & 3.7e6 & 1 & 2 & 1.1 & 1 & 1.5e11 & 5.3e3 & 1\\
0.03 & E & \texttt{W-N32-B8-B-kaiserramp} & 8 & 132 & 71 & 7.4e5 & 1.1 & 1.7 & 1 & 1.1 & 1.2e12 & 2.0e5 & 1.1\\
0.03 & HP & \texttt{W-N32-B8-B-kaiserramp} & 8 & 531 & 275 & 1.2e7 & 1.1 & 1.7 & 1 & 1.1 & 1.2e12 & 1.3e4 & 1.1\\
0.02 & E & \texttt{W-N32-B8-B-kaiserramp} & 8 & 202 & 107 & 1.7e6 & 1.4 & 1.7 & 1 & 1.2 & 1.1e13 & 5.8e5 & 1.4\\
0.02 & HP & \texttt{W-N32-B8-B-kaiserramp} & 8 & 788 & 424 & 2.7e7 & 1.4 & 1.7 & 1 & 1.2 & 1.1e13 & 3.8e4 & 1.4\\
0.01 & E & \texttt{W-N32-B8-B-kaiserramp} & 8 & 425 & 220 & 7.4e6 & 4.6 & 1.6 & 1 & 1.1 & infeas. & -- & 4.6\\
0.01 & HP & \texttt{W-N32-B8-B-kaiserramp} & 8 & 1665 & 859 & 1.2e8 & 4.6 & 1.6 & 1 & 1.1 & infeas. & -- & 4.6\\
0.005 & E & \texttt{W-N32-B8-B-cheb} & 8 & 808 & 420 & 3.2e7 & infeas. & 1.5 & 1 & 1 & infeas. & -- & --\\
0.005 & HP & \texttt{W-N32-B8-B-cheb} & 8 & 3154 & 1634 & 4.8e8 & infeas. & 1.5 & 1 & 1 & infeas. & -- & --\\
0.002 & E & \texttt{W-N32-B8-B-witness} & 8 & 2067 & 1003 & 2.1e8 & infeas. & 1.4 & 1.1 & 1 & infeas. & -- & --\\
0.002 & HP & \texttt{W-N32-B8-B-witness} & 8 & 7845 & 3988 & 3.1e9 & infeas. & 1.4 & 1.1 & 1 & infeas. & -- & --\\
0.001 & E & \texttt{W-N32-B8-B-witness} & 8 & 4116 & 2089 & 8.5e8 & infeas. & 1.4 & 1.2 & 1 & infeas. & -- & --\\
0.001 & HP & \texttt{W-N32-B8-B-witness} & 8 & 15961 & 8103 & 1.3e10 & infeas. & 1.4 & 1.2 & 1 & infeas. & -- & --\\
\bottomrule
\end{tabular}
}
\end{table}
\begin{table}[h]\centering\scriptsize\setlength{\tabcolsep}{3pt}
\caption{\textbf{Every chosen design meets its target with a wide margin.}  Verification runs of the HP choices of Table~\ref{tab:design}: the full chain with the chosen window on the padded enclosure $[-12,-12+B_c/\beta]$, the chosen $T$ and $S$, $5$ teachers, averaged iterate over $\theta_1,\dots,\theta_T$.  max loss: maximum over teachers of $\Loss(\bar\theta_T)$ (observed; to nearest); $\le\varepsilon$: whether it meets the target; time/bound: trajectory-evaluated expected total evolution time over the certified cost bound (minimum--maximum over teachers); time (median): trajectory-evaluated expected total evolution time; out frac: fraction of iterates whose spectrum leaves the enclosure.  Total wall time $69$\,s.}
\label{tab:app-design-verify}
\begin{tabular}{@{}l l r rr r r c c r r@{}}
\toprule
$\varepsilon$ & chosen & $B_c$ & $T$ & $S$ & cost bound & max loss & $\le\varepsilon$ & time/bound & time (median) & out frac\\
\midrule
0.1 & \texttt{W-N16-B8-B-witness} & 8 & 185 & 104 & 6.4e5 & 5.9e-4 & yes & 0.953--0.964 & 6.1e5 & 0\\
0.03 & \texttt{W-N32-B8-B-kaiserramp} & 8 & 531 & 275 & 1.2e7 & 5.3e-5 & yes & 0.957--0.973 & 1.1e7 & 0\\
0.01 & \texttt{W-N32-B8-B-kaiserramp} & 8 & 1665 & 859 & 1.2e8 & 7.8e-6 & yes & 0.957--0.973 & 1.1e8 & 0\\
0.001 & \texttt{W-N32-B8-B-witness} & 8 & 15961 & 8103 & 1.3e10 & 9.3e-8 & yes & 0.957--0.973 & 1.2e10 & 0\\
\bottomrule
\end{tabular}

\end{table}

\paragraph{Shifted enclosures (Q3).}
Proposition~\ref{prop:app-shift} runs iterate $t$ on $I_t=[-\|\theta_t\|_a,-\|\theta_t\|_a+\Delta E]$, which contains $\spec H_{\theta_t}$ for every possible trajectory; we assert this, and $p_\id\ge$ the Jensen floor, at every step.  \emph{Part A} (Ising $n=6$, $\beta=2/3$, box, $5$ teachers, $T=400$, $S=1000$, $N=32$, $g=0.1$, rule B): with the verified \texttt{W-N32-B16-B-cheb} ($2^{25}$ cells) the shifted enclosure $[-\|\theta_t\|_a,-\|\theta_t\|_a+24]$ needs a median trajectory-evaluated expected evolution time of $1.16\times10^8$ against $1.73\times10^{10}$ for the fixed box $[-12,12]$, i.e.\ $149\times$ less; it is $0.93\times$ the trajectory-evaluated expected time of the separate tight (oracle) enclosure run of Table~\ref{tab:e5box} ($1.25\times10^8$; teacher-derived enclosure, $B\approx6$, step $2/(\beta^2m)$; last-iterate loss $9.7\times10^{-4}$).  The mean acceptance is $0.0292$ against $1.5\times10^{-4}$, and the losses are the same to the displayed precision in every mode of this run (median averaged iterate $7.2\times10^{-4}$).  The \emph{trajectory-certified} bound (Proposition~\ref{prop:app-shift}(iii) evaluated on the realised parameter path, which bounds the conditional expected cost of the run actually performed) is $1.87\times10^8$, $145\times$ below the a priori bound $2.71\times10^{10}$, which is unchanged from the fixed box; the trajectory-evaluated expected time is at most $0.73\times$ the trajectory bound in every run ($0.62$ as a ratio of medians).  The exact sampler on the shifted enclosure needs $520\times$ less time than the fixed-box Chebyshev run.  On the domain $\Theta_6=\Theta\cap\{\|\theta\|_a\le6\}$ (Proposition~\ref{prop:app-shift}(b); $B=8$, \texttt{W-N32-B8-B-witness}) the fixed and shifted enclosures need $46\times$ and $126\times$ less time than the fixed box, and the projection onto $\Theta_6$ is never active.  The certified bias terms $2B_\Theta\tanh(\Om_{\rm hi}/4)$ are $7.49\times10^{-3}$ on the box ($B_\Theta=16$) and $7.08\times10^{-5}$ on $\Theta_6$ ($B_\Theta=8$).  \emph{Part B} (TFIM full chain, \texttt{W-N16-B4-B-witness}): the shift reduces the evolution time by $3.17\times$ ($S=1000$) and $3.19\times$ ($S=10^4$), with mean acceptance $0.387$ against $0.118$ and trajectory-evaluated expected time at most $0.972\times$ the trajectory bound; the losses agree within the teacher spread but are not bit-identical, because the shifted run draws different shot-noise realisations (averaged-iterate medians $3.2\times10^{-5}$ against $5.1\times10^{-5}$ at $S=1000$, $3.2\times10^{-5}$ against $3.0\times10^{-5}$ at $S=10^4$).  As Remark~\ref{rem:app-shift} states, only the lower end of the enclosure adapts: the thermal range, hence resolution and bias floor, is set by the whole domain, and on the box the a priori bound is unchanged.
\begin{table}[h]\centering\scriptsize\setlength{\tabcolsep}{3pt}
\caption{Shifted enclosures $I_t=[-\|\theta_t\|_a,-\|\theta_t\|_a+\Delta E]$ (Proposition~\ref{prop:app-shift}), $S\ge1000$.  Part A: Ising $n=6$, $\beta=2/3$, box ($B_\Theta=16$) or $\Theta_6$ ($B_\Theta=8$), $N=32$, $g=0.1$, rule B, step $1/(\beta^2m)$, $T=400$, $5$ teachers; part B: TFIM full chain ($\beta=1/6$, \texttt{W-N16-B4-B-witness}).  \texttt{W-N32-B16-B-cheb} is verified on the arb path at $2^{25}$ cells and \texttt{W-N32-B8-B-witness} at $2^{24}$ (A1/A2).  Bias term $2B_\Theta\tanh(\Om_{\rm hi}/4)$ (rounded up); $\Loss(\bar\theta_T)$: median averaged-iterate loss; time: median trajectory-evaluated expected evolution time ($\tau(N-1)$ per attempt); traj.\ bound: median trajectory-certified bound (Proposition~\ref{prop:app-shift}(iii) on the realised parameter path; for a fixed enclosure it equals the a priori bound; rounded up); time/bound: maximum over teachers; $\times$box: fixed-box time over this time (same part and $S$); $\times$oracle: this time over the tight-oracle time.  Exact-sampler rows ($q=1$) are references.  The tight-oracle row is the run of Table~\ref{tab:e5box} (teacher-derived enclosure, an oracle assumption; step $2/(\beta^2m)$), not re-run; its loss is that of the last iterate (``last'').}
\label{tab:app-shift}
\resizebox{\textwidth}{!}{%
\begin{tabular}{@{}l l r l r r r r r r r r r@{}}
\toprule
 & domain, enclosure & $S$ & window & $B$ & bias term & $\Loss(\bar\theta_T)$ & mean $p_{\rm acc}$ & time & traj.\ bound & time/bound & $\times$box & $\times$oracle\\
\midrule
A & box, fixed & 1000 & \texttt{W-N32-B16-B-cheb} & 16 & 7.5e-3 & 7.2e-4 & 1.5e-4 & 1.7e10 & 2.8e10 & 0.733 & 1 & 139\\
A & box, fixed, exact & 1000 & exact & 16 & 0 & 7.2e-4 & 5.3e-4 & 4.9e9 & 7.8e9 & 0.734 & 3.5 & 40\\
A & box, shifted & 1000 & \texttt{W-N32-B16-B-cheb} & 16 & 7.5e-3 & 7.2e-4 & 0.0292 & 1.2e8 & 1.9e8 & 0.723 & 149 & 0.93\\
A & box, shifted, exact & 1000 & exact & 16 & 0 & 7.2e-4 & 0.102 & 3.3e7 & 5.4e7 & 0.724 & 520 & 0.27\\
A & $\Theta_6$, fixed & 1000 & \texttt{W-N32-B8-B-witness} & 8 & 7.1e-5 & 7.2e-4 & 0.014 & 3.7e8 & 5.9e8 & 0.734 & 46 & 3\\
A & $\Theta_6$, shifted & 1000 & \texttt{W-N32-B8-B-witness} & 8 & 7.1e-5 & 7.2e-4 & 0.0496 & 1.4e8 & 2.2e8 & 0.724 & 126 & 1.1\\
B & box, fixed & 1000 & \texttt{W-N16-B4-B-witness} & 4 & 6.4e-3 & 5.1e-5 & 0.118 & 2.1e7 & 2.3e7 & 0.971 & 1 & --\\
B & box, fixed & 10000 & \texttt{W-N16-B4-B-witness} & 4 & 6.4e-3 & 3.0e-5 & 0.118 & 2.1e8 & 2.3e8 & 0.972 & 1 & --\\
B & box, shifted & 1000 & \texttt{W-N16-B4-B-witness} & 4 & 6.4e-3 & 3.2e-5 & 0.387 & 6.7e6 & 7.1e6 & 0.972 & 3.2 & --\\
B & box, shifted & 10000 & \texttt{W-N16-B4-B-witness} & 4 & 6.4e-3 & 3.2e-5 & 0.389 & 6.7e7 & 7.0e7 & 0.972 & 3.2 & --\\
A & tight oracle (assumption) & 1000 & \texttt{W-N32-B6.013-B-cheb-tightenc} & 6.01 & -- & 9.7e-4 (last) & 0.0628 & 1.2e8 & n/a & n/a & 139 & 1\\
\bottomrule
\end{tabular}
}
\end{table}
\begin{figure}[h]\centering
\includegraphics[width=\textwidth]{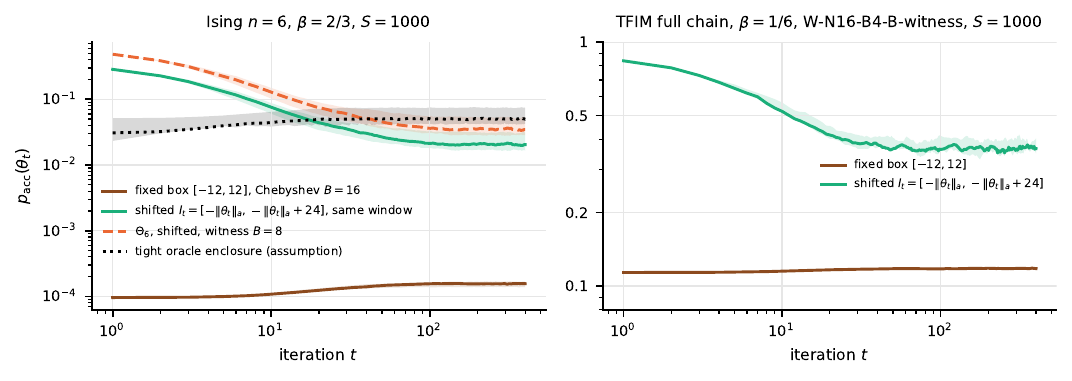}
\caption{\textbf{Shifted enclosures raise the acceptance per attempt.}  Acceptance per attempt $p_\acc(\theta_t)$ versus iteration (median and IQR over $5$ teachers, $S=1000$).  Left, Ising $n=6$, $\beta=2/3$: fixed box $[-12,12]$ with the verified \texttt{W-N32-B16-B-cheb} ($B=16$); shifted $I_t=[-\|\theta_t\|_a,-\|\theta_t\|_a+24]$ with the same window; $\Theta_6$ shifted with \texttt{W-N32-B8-B-witness} ($B=8$); and the tight (oracle) enclosure, which is the run of Table~\ref{tab:e5box} (an assumption on the spectrum; step $2/(\beta^2m)$, Chebyshev at $B\approx6$).  Right, TFIM full chain ($\beta=1/6$, \texttt{W-N16-B4-B-witness}): fixed box versus shifted enclosure.  Every shifted iterate is certified: $\spec H_{\theta_t}\subseteq I_t$ is provable and was asserted at every step.}
\label{fig:shift}
\end{figure}


\begin{thebibliography}{59}
\providecommand{\natexlab}[1]{#1}
\providecommand{\url}[1]{\texttt{#1}}
\expandafter\ifx\csname urlstyle\endcsname\relax
  \providecommand{\doi}[1]{doi: #1}\else
  \providecommand{\doi}{doi: \begingroup \urlstyle{rm}\Url}\fi

\bibitem[Ackley et~al.(1985)Ackley, Hinton, and Sejnowski]{Ackley1985}
David~H. Ackley, Geoffrey~E. Hinton, and Terrence~J. Sejnowski.
\newblock A learning algorithm for {B}oltzmann machines.
\newblock \emph{Cognitive Science}, 9\penalty0 (1):\penalty0 147--169, 1985.
\newblock \doi{10.1207/s15516709cog0901_7}.

\bibitem[Ajalloeian and Stich(2020)]{Ajalloeian2020}
Ahmad Ajalloeian and Sebastian~U. Stich.
\newblock On the convergence of {SGD} with biased gradients.
\newblock arXiv preprint arXiv:2008.00051, 2020.
\newblock Version~2 (2021).

\bibitem[Amin et~al.(2018)Amin, Andriyash, Rolfe, Kulchytskyy, and
  Melko]{Amin2018}
Mohammad~H. Amin, Evgeny Andriyash, Jason Rolfe, Bohdan Kulchytskyy, and Roger
  Melko.
\newblock Quantum {B}oltzmann machine.
\newblock \emph{Physical Review X}, 8\penalty0 (2):\penalty0 021050, 2018.
\newblock \doi{10.1103/PhysRevX.8.021050}.

\bibitem[Anshu et~al.(2021)Anshu, Arunachalam, Kuwahara, and
  Soleimanifar]{Anshu2021}
Anurag Anshu, Srinivasan Arunachalam, Tomotaka Kuwahara, and Mehdi
  Soleimanifar.
\newblock Sample-efficient learning of interacting quantum systems.
\newblock \emph{Nature Physics}, 17\penalty0 (8):\penalty0 931--935, 2021.
\newblock \doi{10.1038/s41567-021-01232-0}.

\bibitem[Atar and Zeitouni(1997)]{AtarZeitouni1997}
Rami Atar and Ofer Zeitouni.
\newblock Exponential stability for nonlinear filtering.
\newblock \emph{Annales de l'Institut Henri Poincar{\'e} (B) Probability and
  Statistics}, 33\penalty0 (6):\penalty0 697--725, 1997.
\newblock \doi{10.1016/S0246-0203(97)80110-0}.

\bibitem[Bakshi et~al.(2024)Bakshi, Liu, Moitra, and Tang]{Bakshi2024}
Ainesh Bakshi, Allen Liu, Ankur Moitra, and Ewin Tang.
\newblock Learning quantum {H}amiltonians at any temperature in polynomial
  time.
\newblock In \emph{Proceedings of the 56th Annual ACM Symposium on Theory of
  Computing (STOC)}, 2024.
\newblock \doi{10.1145/3618260.3649619}.

\bibitem[Birkhoff(1957)]{Birkhoff1957}
Garrett Birkhoff.
\newblock Extensions of {J}entzsch's theorem.
\newblock \emph{Transactions of the American Mathematical Society}, 85\penalty0
  (1):\penalty0 219--227, 1957.

\bibitem[Boucheron et~al.(2013)Boucheron, Lugosi, and Massart]{BLM2013}
St{\'e}phane Boucheron, G{\'a}bor Lugosi, and Pascal Massart.
\newblock \emph{Concentration Inequalities: A Nonasymptotic Theory of
  Independence}.
\newblock Oxford University Press, Oxford, 2013.
\newblock \doi{10.1093/acprof:oso/9780199535255.001.0001}.

\bibitem[Bushell(1973)]{Bushell1973}
P.~J. Bushell.
\newblock Hilbert's metric and positive contraction mappings in a {B}anach
  space.
\newblock \emph{Archive for Rational Mechanics and Analysis}, 52\penalty0
  (4):\penalty0 330--338, 1973.

\bibitem[Carreira-Perpi{\~n}{\'a}n and Hinton(2005)]{CarreiraPerpinan2005}
Miguel~{\'A}. Carreira-Perpi{\~n}{\'a}n and Geoffrey~E. Hinton.
\newblock On contrastive divergence learning.
\newblock In \emph{Proceedings of the Tenth International Workshop on
  Artificial Intelligence and Statistics}, volume~R5 of \emph{Proceedings of
  Machine Learning Research}, pages 33--40, 2005.

\bibitem[Chen et~al.(2023)Chen, Kastoryano, Brand{\~a}o, and
  Gily{\'e}n]{Chen2023}
Chi-Fang Chen, Michael~J. Kastoryano, Fernando G. S.~L. Brand{\~a}o, and
  Andr{\'a}s Gily{\'e}n.
\newblock Quantum thermal state preparation.
\newblock arXiv preprint arXiv:2303.18224, 2023.

\bibitem[Chiang and Wocjan(2010)]{ChiangWocjan2010}
Chen-Fu Chiang and Pawel Wocjan.
\newblock Quantum algorithm for preparing thermal {G}ibbs states -- detailed
  analysis.
\newblock In \emph{Quantum Cryptography and Computing}, NATO Science for Peace
  and Security Series, pages 138--147. IOS Press, 2010.
\newblock arXiv:1001.1130.

\bibitem[Childs et~al.(2021)Childs, Su, Tran, Wiebe, and Zhu]{Childs2021}
Andrew~M. Childs, Yuan Su, Minh~C. Tran, Nathan Wiebe, and Shuchen Zhu.
\newblock Theory of {T}rotter error with commutator scaling.
\newblock \emph{Physical Review X}, 11\penalty0 (1):\penalty0 011020, 2021.
\newblock \doi{10.1103/PhysRevX.11.011020}.

\bibitem[Chowdhury and Somma(2017)]{Chowdhury2017}
Anirban~Narayan Chowdhury and Rolando~D. Somma.
\newblock Quantum algorithms for {G}ibbs sampling and hitting-time estimation.
\newblock \emph{Quantum Information and Computation}, 17\penalty0
  (1--2):\penalty0 41--64, 2017.
\newblock \doi{10.26421/QIC17.1-2-3}.

\bibitem[Cleve et~al.(1998)Cleve, Ekert, Macchiavello, and Mosca]{Cleve1998}
Richard Cleve, Artur Ekert, Chiara Macchiavello, and Michele Mosca.
\newblock Quantum algorithms revisited.
\newblock \emph{Proceedings of the Royal Society of London A}, 454\penalty0
  (1969):\penalty0 339--354, 1998.
\newblock \doi{10.1098/rspa.1998.0164}.

\bibitem[Cohen and Fausti(2023)]{CohenFausti2023}
Samuel~N. Cohen and Eliana Fausti.
\newblock Hyperbolic contractivity and the {H}ilbert metric on probability
  measures.
\newblock arXiv preprint arXiv:2309.02413, 2023.
\newblock Version~2 (2024): Theorem 5.1, Corollary 5.2.1 and Remark 15 (sharp
  total-variation bound).

\bibitem[Coopmans and Benedetti(2024)]{Coopmans2024}
Luuk Coopmans and Marcello Benedetti.
\newblock On the sample complexity of quantum {B}oltzmann machine learning.
\newblock \emph{Communications Physics}, 7\penalty0 (1):\penalty0 274, 2024.
\newblock \doi{10.1038/s42005-024-01763-x}.

\bibitem[Devolder et~al.(2014)Devolder, Glineur, and Nesterov]{Devolder2014}
Olivier Devolder, Fran{\c{c}}ois Glineur, and Yurii Nesterov.
\newblock First-order methods of smooth convex optimization with inexact
  oracle.
\newblock \emph{Mathematical Programming}, 146\penalty0 (1--2):\penalty0
  37--75, 2014.
\newblock \doi{10.1007/s10107-013-0677-5}.

\bibitem[Dolph(1946)]{Dolph1946}
C.~L. Dolph.
\newblock A current distribution for broadside arrays which optimizes the
  relationship between beam width and side-lobe level.
\newblock \emph{Proceedings of the IRE}, 34\penalty0 (6):\penalty0 335--348,
  1946.
\newblock \doi{10.1109/JRPROC.1946.225956}.

\bibitem[Dumitrescu(2007)]{Dumitrescu2007}
Bogdan Dumitrescu.
\newblock \emph{Positive Trigonometric Polynomials and Signal Processing
  Applications}.
\newblock Springer, Dordrecht, 2007.
\newblock \doi{10.1007/978-1-4020-5125-8}.

\bibitem[Gorgi and Mirsohi(2026{\natexlab{a}})]{GorgiMirsohi2026audit}
Melika Gorgi and Kourosh Mirsohi.
\newblock Auditing {B}ayesian graph alignment: Diagnostic comparisons and
  reference failure.
\newblock arXiv preprint arXiv:2609.23232, 2026{\natexlab{a}}.

\bibitem[Gorgi and Mirsohi(2026{\natexlab{b}})]{GorgiMirsohi2026LoG}
Melika Gorgi and Kourosh Mirsohi.
\newblock Good scores, wrong marginals: Auditing posterior inference for
  {B}ayesian graph alignment.
\newblock In \emph{Learning on Graphs Conference (LoG)}, 2026{\natexlab{b}}.
\newblock Extended abstract.

\bibitem[Greenaway et~al.(2024)Greenaway, Pol, and Sim]{Greenaway2024}
Sean Greenaway, William Pol, and Sukin Sim.
\newblock A case study against {QSVT}: {A}ssessment of quantum phase estimation
  improved by signal processing techniques.
\newblock arXiv preprint arXiv:2404.01396, 2024.

\bibitem[Haah et~al.(2022)Haah, Kothari, and Tang]{Haah2022}
Jeongwan Haah, Robin Kothari, and Ewin Tang.
\newblock Optimal learning of quantum {H}amiltonians from high-temperature
  {G}ibbs states.
\newblock In \emph{IEEE 63rd Annual Symposium on Foundations of Computer
  Science (FOCS)}, pages 135--146, 2022.
\newblock \doi{10.1109/FOCS54457.2022.00020}.

\bibitem[Harris(1978)]{Harris1978}
Fredric~J. Harris.
\newblock On the use of windows for harmonic analysis with the discrete
  {F}ourier transform.
\newblock \emph{Proceedings of the IEEE}, 66\penalty0 (1):\penalty0 51--83,
  1978.
\newblock \doi{10.1109/PROC.1978.10837}.

\bibitem[Higham(2002)]{Higham2002}
Nicholas~J. Higham.
\newblock \emph{Accuracy and Stability of Numerical Algorithms}.
\newblock SIAM, Philadelphia, second edition, 2002.
\newblock \doi{10.1137/1.9780898718027}.

\bibitem[Hinton(2002)]{Hinton2002}
Geoffrey~E. Hinton.
\newblock Training products of experts by minimizing contrastive divergence.
\newblock \emph{Neural Computation}, 14\penalty0 (8):\penalty0 1771--1800,
  2002.
\newblock \doi{10.1162/089976602760128018}.

\bibitem[Hu et~al.(2021)Hu, Seiler, and Lessard]{Hu2021}
Bin Hu, Peter Seiler, and Laurent Lessard.
\newblock Analysis of biased stochastic gradient descent using sequential
  semidefinite programs.
\newblock \emph{Mathematical Programming}, 187\penalty0 (1--2):\penalty0
  383--408, 2021.
\newblock \doi{10.1007/s10107-020-01486-1}.

\bibitem[Huangfu and Hall(2018)]{Huangfu2018}
Qi~Huangfu and J.~A.~Julian Hall.
\newblock Parallelizing the dual revised simplex method.
\newblock \emph{Mathematical Programming Computation}, 10\penalty0
  (1):\penalty0 119--142, 2018.
\newblock \doi{10.1007/s12532-017-0130-5}.

\bibitem[Imai and Hayashi(2009)]{ImaiHayashi2009}
Hiroshi Imai and Masahito Hayashi.
\newblock Fourier analytic approach to phase estimation in quantum systems.
\newblock \emph{New Journal of Physics}, 11\penalty0 (4):\penalty0 043034,
  2009.
\newblock \doi{10.1088/1367-2630/11/4/043034}.

\bibitem[Johansson(2017)]{Johansson2017}
Fredrik Johansson.
\newblock Arb: Efficient arbitrary-precision midpoint-radius interval
  arithmetic.
\newblock \emph{IEEE Transactions on Computers}, 66\penalty0 (8):\penalty0
  1281--1292, 2017.
\newblock \doi{10.1109/TC.2017.2690633}.

\bibitem[Kaiser and Schafer(1980)]{KaiserSchafer1980}
James~F. Kaiser and Ronald~W. Schafer.
\newblock On the use of the {$I_0$}-sinh window for spectrum analysis.
\newblock \emph{IEEE Transactions on Acoustics, Speech, and Signal
  Processing}, 28\penalty0 (1):\penalty0 105--107, 1980.
\newblock \doi{10.1109/TASSP.1980.1163349}.

\bibitem[Kastoryano and Brand{\~a}o(2016)]{Kastoryano2016}
Michael~J. Kastoryano and Fernando G. S.~L. Brand{\~a}o.
\newblock Quantum {G}ibbs samplers: The commuting case.
\newblock \emph{Communications in Mathematical Physics}, 344\penalty0
  (3):\penalty0 915--957, 2016.
\newblock \doi{10.1007/s00220-016-2641-8}.

\bibitem[Kieferov{\'a} and Wiebe(2017)]{Kieferova2017}
M{\'a}ria Kieferov{\'a} and Nathan Wiebe.
\newblock Tomography and generative training with quantum {B}oltzmann machines.
\newblock \emph{Physical Review A}, 96\penalty0 (6):\penalty0 062327, 2017.
\newblock \doi{10.1103/PhysRevA.96.062327}.

\bibitem[Kitaev(1995)]{Kitaev1995}
A.~Yu. Kitaev.
\newblock Quantum measurements and the {A}belian stabilizer problem.
\newblock arXiv preprint arXiv:quant-ph/9511026, 1995.

\bibitem[Kristjuhan and Berry(2026)]{Kristjuhan2026}
Kaur Kristjuhan and Dominic~W. Berry.
\newblock Quantum phase estimation with optimal confidence interval using three
  control qubits.
\newblock \emph{Quantum}, 10:\penalty0 2193, 2026.
\newblock \doi{10.22331/q-2026-08-19-2193}.

\bibitem[Lan(2012)]{Lan2012}
Guanghui Lan.
\newblock An optimal method for stochastic composite optimization.
\newblock \emph{Mathematical Programming}, 133\penalty0 (1--2):\penalty0
  365--397, 2012.
\newblock \doi{10.1007/s10107-010-0434-y}.

\bibitem[Laurent and Massart(2000)]{LaurentMassart2000}
B{\'e}atrice Laurent and Pascal Massart.
\newblock Adaptive estimation of a quadratic functional by model selection.
\newblock \emph{The Annals of Statistics}, 28\penalty0 (5):\penalty0
  1302--1338, 2000.
\newblock \doi{10.1214/aos/1015957395}.

\bibitem[Low and Chuang(2019)]{LowChuang2019}
Guang~Hao Low and Isaac~L. Chuang.
\newblock Hamiltonian simulation by qubitization.
\newblock \emph{Quantum}, 3:\penalty0 163, 2019.
\newblock \doi{10.22331/q-2019-07-12-163}.

\bibitem[Minervini et~al.(2026)Minervini, Patel, and Wilde]{Minervini2026}
Michele Minervini, Dhrumil Patel, and Mark~M. Wilde.
\newblock Evolved quantum {B}oltzmann machines.
\newblock \emph{Physical Review A}, 113\penalty0 (3):\penalty0 032427, 2026.
\newblock \doi{10.1103/k2hw-r25g}.

\bibitem[Mirsohi(2026)]{Mirsohi2026haar}
Kourosh Mirsohi.
\newblock Exact {H}aar statistics of planar $k$-purity in multipartite quantum
  systems.
\newblock arXiv preprint arXiv:2608.28914, 2026.

\bibitem[Mirsohi et~al.(2026{\natexlab{a}})Mirsohi, Gorgi, and
  Hajihashemi]{Mirsohi2026triangle}
Kourosh Mirsohi, Melika Gorgi, and Erfan Hajihashemi.
\newblock Vertex ordering for exact triangle listing: Concave geometry and
  certified rounding.
\newblock arXiv preprint arXiv:2610.24314, 2026{\natexlab{a}}.

\bibitem[Mirsohi et~al.(2026{\natexlab{b}})Mirsohi, Gorgi, and Zakeri]{Mirsohi2026silent}
Kourosh Mirsohi, Melika Gorgi, and Ali Zakeri.
\newblock Certifying and correcting silent {MCMC} failures: From variable
  selection to protein alignment.
\newblock arXiv preprint arXiv:2612.25593, 2026{\natexlab{b}}.

\bibitem[Moore et~al.(2009)Moore, Kearfott, and Cloud]{Moore2009}
Ramon~E. Moore, R.~Baker Kearfott, and Michael~J. Cloud.
\newblock \emph{Introduction to Interval Analysis}.
\newblock SIAM, Philadelphia, 2009.
\newblock \doi{10.1137/1.9780898717716}.

\bibitem[Nemirovski et~al.(2009)Nemirovski, Juditsky, Lan, and
  Shapiro]{Nemirovski2009}
Arkadi Nemirovski, Anatoli Juditsky, Guanghui Lan, and Alexander Shapiro.
\newblock Robust stochastic approximation approach to stochastic programming.
\newblock \emph{SIAM Journal on Optimization}, 19\penalty0 (4):\penalty0
  1574--1609, 2009.
\newblock \doi{10.1137/070704277}.

\bibitem[Patel et~al.(2026)Patel, Tan, Suba{\c{s}}{\i}, and
  Sornborger]{Patel2026}
Dhrumil Patel, Shi Jie~Samuel Tan, Yi{\u{g}}it Suba{\c{s}}{\i}, and Andrew~T.
  Sornborger.
\newblock Optimal coherent quantum phase estimation via tapering.
\newblock \emph{PRX Quantum}, 7\penalty0 (2):\penalty0 020302, 2026.
\newblock \doi{10.1103/l5y6-6zxv}.

\bibitem[Poulin and Wocjan(2009)]{Poulin2009}
David Poulin and Pawel Wocjan.
\newblock Sampling from the thermal quantum {G}ibbs state and evaluating
  partition functions with a quantum computer.
\newblock \emph{Physical Review Letters}, 103\penalty0 (22):\penalty0 220502,
  2009.
\newblock \doi{10.1103/PhysRevLett.103.220502}.

\bibitem[Rall(2021)]{Rall2021}
Patrick Rall.
\newblock Faster coherent quantum algorithms for phase, energy, and amplitude
  estimation.
\newblock \emph{Quantum}, 5:\penalty0 566, 2021.
\newblock \doi{10.22331/q-2021-10-19-566}.

\bibitem[Reeb et~al.(2011)Reeb, Kastoryano, and Wolf]{Reeb2011}
David Reeb, Michael~J. Kastoryano, and Michael~M. Wolf.
\newblock Hilbert's projective metric in quantum information theory.
\newblock \emph{Journal of Mathematical Physics}, 52\penalty0 (8):\penalty0
  082201, 2011.
\newblock \doi{10.1063/1.3615729}.

\bibitem[Rendon et~al.(2022)Rendon, Izubuchi, and Kikuchi]{Rendon2022}
Gumaro Rendon, Taku Izubuchi, and Yuta Kikuchi.
\newblock Effects of cosine tapering window on quantum phase estimation.
\newblock \emph{Physical Review D}, 106\penalty0 (3):\penalty0 034503, 2022.
\newblock \doi{10.1103/PhysRevD.106.034503}.

\bibitem[Rump(2010)]{Rump2010}
Siegfried~M. Rump.
\newblock Verification methods: Rigorous results using floating-point
  arithmetic.
\newblock \emph{Acta Numerica}, 19:\penalty0 287--449, 2010.
\newblock \doi{10.1017/S096249291000005X}.

\bibitem[Sakuma et~al.(2026)Sakuma, Wada, Kanno, Keithley, Sugisaki, Abe,
  Nakamura, and Yamamoto]{Sakuma2026}
Rei Sakuma, Kaito Wada, Shu Kanno, Kimberlee Keithley, Kenji Sugisaki, Takashi
  Abe, Hajime Nakamura, and Naoki Yamamoto.
\newblock Quantum-phase-estimation-based filtering: Performance analysis and
  application to low-energy spectral calculations.
\newblock \emph{Physical Review A}, 113\penalty0 (1):\penalty0 012602, 2026.
\newblock \doi{10.1103/m85k-7q32}.

\bibitem[Schmidt et~al.(2011)Schmidt, Le~Roux, and Bach]{Schmidt2011}
Mark Schmidt, Nicolas Le~Roux, and Francis Bach.
\newblock Convergence rates of inexact proximal-gradient methods for convex
  optimization.
\newblock In \emph{Advances in Neural Information Processing Systems},
  volume~24, pages 1458--1466, 2011.

\bibitem[Slepian(1978)]{Slepian1978}
David Slepian.
\newblock Prolate spheroidal wave functions, {F}ourier analysis, and
  uncertainty---{V}: {T}he discrete case.
\newblock \emph{Bell System Technical Journal}, 57\penalty0 (5):\penalty0
  1371--1430, 1978.
\newblock \doi{10.1002/j.1538-7305.1978.tb02104.x}.

\bibitem[Temme et~al.(2011)Temme, Osborne, Vollbrecht, Poulin, and
  Verstraete]{Temme2011}
Kristan Temme, Tobias~J. Osborne, Karl~G. Vollbrecht, David Poulin, and Frank
  Verstraete.
\newblock Quantum {M}etropolis sampling.
\newblock \emph{Nature}, 471\penalty0 (7336):\penalty0 87--90, 2011.
\newblock \doi{10.1038/nature09770}.

\bibitem[Tieleman(2008)]{Tieleman2008}
Tijmen Tieleman.
\newblock Training restricted {B}oltzmann machines using approximations to the
  likelihood gradient.
\newblock In \emph{Proceedings of the 25th International Conference on Machine
  Learning (ICML)}, pages 1064--1071, 2008.
\newblock \doi{10.1145/1390156.1390290}.

\bibitem[Wiebe et~al.(2014)Wiebe, Kapoor, and Svore]{Wiebe2014}
Nathan Wiebe, Ashish Kapoor, and Krysta~M. Svore.
\newblock Quantum deep learning.
\newblock arXiv preprint arXiv:1412.3489, 2014.

\bibitem[Wu et~al.(1999)Wu, Boyd, and Vandenberghe]{Wu1999}
Shao-Po Wu, Stephen Boyd, and Lieven Vandenberghe.
\newblock {FIR} filter design via spectral factorization and convex
  optimization.
\newblock In Biswa~Nath Datta, editor, \emph{Applied and Computational Control,
  Signals, and Circuits}, volume~1, pages 215--245. Birkh{\"a}user, Boston,
  1999.
\newblock \doi{10.1007/978-1-4612-0571-5_5}.

\bibitem[Zoufal et~al.(2021)Zoufal, Lucchi, and Woerner]{Zoufal2021}
Christa Zoufal, Aur{\'e}lien Lucchi, and Stefan Woerner.
\newblock Variational quantum {B}oltzmann machines.
\newblock \emph{Quantum Machine Intelligence}, 3\penalty0 (1):\penalty0 7,
  2021.
\newblock \doi{10.1007/s42484-020-00033-7}.

\end{thebibliography}
\end{document}